\documentclass[12pt]{article}
\usepackage[utf8]{inputenc}
\usepackage[letterpaper]{geometry}
\usepackage{color}
\usepackage{mathrsfs}
\usepackage{amsmath}
\usepackage{amssymb}
\usepackage{setspace,needspace}
\IfFileExists{uwasy.fd}{\usepackage{wasysym}}{}
\IfFileExists{uesint.fd}{\usepackage{esint}}{}
\usepackage{cancel}
\usepackage[authoryear,longnamesfirst]{natbib}
\usepackage{booktabs}
\usepackage{siunitx}
\usepackage[hang,flushmargin]{footmisc}

\usepackage[bookmarks=true,bookmarksnumbered=false,bookmarksopen=true,bookmarksopenlevel=1,
 breaklinks=true,pdfborder={0 0 1},backref=false,colorlinks=true]
 {hyperref}
\hypersetup{colorlinks=false}

\usepackage{multirow}
\usepackage{array}
\usepackage{subcaption}

\makeatletter

\usepackage{amsfonts}\usepackage{bm}\usepackage{dsfont}\usepackage{tabularx}
\usepackage{lipsum}\usepackage{ltablex}\usepackage{makecell}\usepackage{caption}\usepackage{float}\usepackage{graphicx}\usepackage{soul}\usepackage{rotating}

\providecommand{\U}[1]{\protect\rule{.1in}{.1in}}

\newtheorem{theorem}{Theorem}[section]

\newtheorem{assumption}{Assumption}
\newtheorem{bassumption}{Assumption}

\newtheorem{screenassumption}{Assumption}[section]

\newtheorem{corollary}[theorem]{Corollary}

\newtheorem{lemma}[theorem]{Lemma}
\newtheorem{proposition}[theorem]{Proposition}\newtheorem{remark}{Remark}[section]

\newenvironment{proof}[1][Proof]{\noindent\textbf{#1.} }{\ \rule{0.5em}{0.5em}}

\numberwithin{equation}{section}

\newcommand{\Keywords}[1]{\par\noindent {\small{\em Keywords\/}: #1}} 
\newcommand{\JEL}[1]{\par\noindent {\small{\em JEL classification\/}: #1}} 

\let\np@articletitle\@maketitle
\newcommand{\supplementtitle}[3]{%
  \begingroup
    \def\@title{#1}%
    \def\@author{#2}%
    \def\@date{#3}%
    \let\newpage\relax 
    \np@articletitle
  \endgroup
}
\makeatother
\newcommand{\npctE}{\mathbb E}
\newcommand{\npctI}{\mathcal L}
\newcommand{\npctV}{\mathcal V_I}
\newcommand{\npctB}{\mathcal B_I}

\newcommand{\npcttr}{\operatorname{tr}}

\allowdisplaybreaks[2]

\begin{document}
\title{Time-Varying Asset Pricing Models with Omitted Factors:
Nonparametric Estimation and Testing}
\author{
{Jianhua Mei}\thanks{Research School of Economics, The Australian National University,
Canberra, ACT 0200, Australia. Email: \href{mailto:jianhua.mei@anu.edu.au}{jianhua.mei@anu.edu.au}.} \\
{\normalsize The Australian National University}
\and
{Thomas T. Yang}\thanks{Research School of Economics, The Australian National University,
Canberra, ACT 0200, Australia. Email: \href{mailto:tao.yang@anu.edu.au}{tao.yang@anu.edu.au}.} \\
{\normalsize The Australian National University}
\and
{Yonghui Zhang}\thanks{Corresponding author. School of Economics, Renmin University of China, Beijing, 100872, China. Email: \href{mailto:yonghui.zhang@ruc.edu.cn}{yonghui.zhang@ruc.edu.cn}.} \\
{\normalsize Renmin University of China}
}
\date{December 29, 2026}

\maketitle
\renewenvironment{abstract}{\small\begingroup\centering\textbf{Abstract}\par\endgroup\vspace{0.1em}\noindent\ignorespaces}{\par\vspace{0.2em}}
\begin{abstract}
Standard estimators of risk premia are biased if some priced
factors are omitted, and typically treat premia as constant over
time. We
propose a nonparametric three-pass estimator of time-varying risk
premia, robust to omitted factors: local principal components
recover the latent factor space, a cross-sectional regression
estimates the latent risk prices, and a local time-series regression
estimates an observable factor's exposures. The premium is the product of the last two estimates, so the latent
rotation cancels and premia are comparable across dates. We derive the
joint limiting distribution of the estimated premia at each date
and propose a consistent covariance estimator. We also propose an
$L^2$-distance-based test of whether an observable factor's
premium is constant over time, using a dependent multiplier
bootstrap. Finally, which of many factors have
nonzero premia at each date is identified through screening with
asymptotic false discovery rate control. In daily US equity data, individual tests reject constancy
of the size and illiquidity premia, though only the rejection for the
illiquidity premium survives Holm adjustment, and screening evidence of nonzero premia
partially reemerges after 2010.
\end{abstract}
\Keywords{false discovery rate, kernel smoothing, latent factors, multiplier bootstrap, risk premium, screening}
\JEL{C12, C14, C23, C58, G12}

\newpage\doublespacing
\section{Introduction}
One of the central implications of asset pricing models is
that some risk factors, for example intermediary capital or
aggregate liquidity, should command a risk premium
\citep{Cochrane2005}: investors should
be compensated for the priced component of those factors---the part
of their variation spanned by the sources of risk that carry
compensation.

When the factor is itself a portfolio, this implication is easy to
test in the data: the premium can be computed directly as the
average excess return of the portfolio, as for the market factor
in the capital asset pricing model. Most theoretical models,
however, imply that investors are concerned about nontradable
risks---risks that are not themselves portfolios, such as
consumption, inflation, or housing wealth. Estimating the
premium of a nontradable factor therefore requires a tradable
payoff that replicates the priced component of that risk, as in the
mimicking-portfolio approach of \citet{Breeden1989}. The object
we estimate is the expected excess return of this mimicking
payoff, the priced component of the factor's projection onto the
latent factors; it coincides with the factor's own premium whenever
the residual component carries no compensation.

Estimators of premia---most prominently, two-pass
cross-sectional regressions \citep{Shanken1992}, such as
Fama--MacBeth \citep{Fama1973}, and mimicking-portfolio
projections \citep{Breeden1989}---share a common weakness: omitted
variable bias. When the estimation does not fully account for all
priced sources of risk, the estimate of a factor's premium is
biased: the two-pass estimator attributes a risk premium to
the factor's entire variation, including the component unrelated to
the priced risks. Section~\ref{Sec:Model Setup} quantifies this bias in
an orthonormal benchmark. A further
limitation is that standard estimators treat premia as constant over
time, even though expected returns move with business conditions
\citep{FamaFrench1989} and economic risk premia display substantial
time variation \citep{Ferson1991}; a constant-premium estimator
then recovers only the time average, so its pricing errors and
pointwise inferences are misleading. Existing
time-varying approaches condition the premium on instruments or
estimate short-window conditional betas and alphas
\citep{Gagliardini2016,AngKristensen2012}; we instead model
exposures and latent risk prices as smooth functions of rescaled time, the
natural setting for the kernel-based local inference that we
develop for large panels.

We extend the three-pass framework of \citet{Giglio2021},
which solves the omitted variable problem in the static case, to
this time-varying setting. Their starting point is a rotation invariance
result: the premium of an observable factor is invariant to
rotations of the latent factor space, so estimation requires only
the span of the priced factors, not their identities. Each pass becomes
nonparametric: local principal components, following
\citet{Su2017}, recover the factor space from a large panel of
test asset returns at each date; a cross-sectional regression of locally smoothed
returns on the estimated loadings recovers the latent risk prices;
and a local time-series regression of the observable factor on the
latent factors estimates its exposures. The invariance carries over at each date, so the estimated
premium is comparable across dates even though the estimated factor
coordinates change from window to window. The number of latent
factors is selected by a local information criterion; we establish
its pointwise consistency.

Our estimator sits between two literatures. A growing
literature studies time-varying factor models.
\citet{Su2017} estimate loadings and factors that vary over
time and develop tests of loading stability. \citet{FuSuWang2024}
test whether the factor structure itself is time-varying rather
than static, and \citet{Cheung2024} studies its identification.
\citet{WuZhouHong2026} develop inference under local
stationarity, and \citet{SuJinWang2025} estimate state-varying
factor models by a sieve method, letting the loadings vary over
observed state variables. These papers estimate or test the factor
structure itself and do not deliver risk prices. A separate line of
work estimates time-varying risk premia: \citet{Gagliardini2016}
recover conditional betas and premia from instruments,
\citet{MassacciSarnoTrapani2026} let the latent factor structure
differ across market states, and \citet{Zaffaroni2025} assesses
the pricing ability of conditional latent factor models as the
cross section grows. The two agendas answer different questions:
time-varying factor models describe how the common sources of
return variation and their loadings evolve, whereas asset pricing
asks how much compensation, per unit of exposure, those sources
command. The latent risk prices are the
economically interesting objects, and they are what we estimate. Our paper
combines the two agendas: we
estimate time-varying risk premia of observable factors with the
omitted-factor robustness of the three-pass structure and with
full inference, in a kernel-smoothing framework in which exposures
and latent risk prices vary smoothly in rescaled time, the
bandwidth $h$ shrinks as $(N,T)$ grow, and the effective local
sample size $Th$ diverges.

To our knowledge, no existing test in a kernel-based setting
robust to omitted factors formally assesses the constancy of the
premium itself. Related tests target loading stability
\citep{Su2017}, exposure spans \citep{LiaoTodorov2024},
time-varying betas and alphas
\citep{AngKristensen2012,CattaneoCrumpFengWang2022,FengMaWang2026},
or hypotheses on instrument-based conditional premia
through Wald statistics \citep{Gagliardini2016}.

Our main contributions are as follows. First, we derive the joint
limiting distribution of the estimated premia at any fixed interior
date and propose a consistent covariance estimator that accounts for the
estimation error in the latent risk prices and exposures, delivering
feasible pointwise inference on each premium. Second, we develop an
$L^2$-distance-based test of premium constancy that averages the
squared deviation of the estimated premium from its interval mean,
following \citet{ZhangWu2012}, with a dependent multiplier bootstrap
that remains valid under overlapping estimation windows; the test is
consistent against fixed alternatives. Third, we provide a screening
procedure for many candidate long--short portfolio premia at each
date, asymptotically controlling the false discovery rate across the
family through the dependence-adjusted Benjamini--Yekutieli procedure
with two refinement iterations ($\mathrm{dBY}^{2}$).

In simulations, we benchmark the estimator against the local
two-pass estimator under an omitted priced factor: our estimator is
approximately unbiased, while the two-pass estimator is severely
biased by the omission (its mean premium ranges between 0.69 and
1.25 across evaluation dates, against a true value of 0.24, with
path RMSE---time-averaged estimation error over the evaluation
path---about ten times ours); the path RMSE falls by
a factor of 1.8 in the benchmark design and by a factor of almost
four in the long-panel design (which also raises $K$ to 7); and
the constancy test's size is modestly above nominal in every
design (7.1--7.2\% in the smallest panel). Power grows from 31\%
to 100\% as the panel expands. The screening procedure yields
empirical FDRs of 2.00\% and 4.40\% in the long-panel simulations
with $D=200$; in the benchmark designs with $D=100$, the all-null FDR
falls from 11.10\% to 5.20\% as the panel grows, approaching the
nominal level. In the data, the daily
constancy tests reject for SMB (small-minus-big)
and for the tradable Amihud illiquidity portfolio. Only the Amihud rejection survives Holm adjustment
across the six factors, with monthly corroboration. The estimated
Amihud premium averages $2.39$ basis points per day in the first
third of the sample and $-2.14$ in the middle third, paralleling
evidence that the illiquidity premium has diminished
\citep{BenRephaelKadanWohl2015}. For momentum, the estimated
premium and the local mean return diverge most sharply around the
2009 rebound, when average momentum returns turned strongly negative
while the estimated premium fell only toward zero
\citep{DanielMoskowitz2016}. A daily screen over 143 continuously
observed portfolios selects none of the 359,645 factor-days (portfolio-day
pairs) in 2001--2010, a period in which the documented
predictability of many characteristics declined markedly
\citep{Green2017,ChoyLewisTan2023} and post-publication returns
decayed \citep{McLeanPontiff2016}; evidence of nonzero premia
partially reemerges in 2011--2015.

The remainder is organized as follows.
Section~\ref{Sec:Model and Estimation} introduces the model, the
estimator, and the inference procedures. Section~\ref{Sec:Asymptotic}
establishes the pointwise and full-path asymptotic results.
Sections~\ref{Sec:Simulation} and~\ref{Sec:Application} present the
simulations and the empirical application. Section~\ref{Sec:Conclusion}
concludes. The appendix contains the proofs, the boundary-point theory, the asymptotic
theory of factor-number selection and of false discovery rate
control, and supplementary simulation and empirical results.

\textbf{Notation.} Bold letters denote vectors and matrices.
For a matrix $\bm{A}$, $\|\bm{A}\|$ is the Frobenius norm and
$\lambda_j(\bm{A})$ the $j$-th largest eigenvalue when $\bm{A}$ is
symmetric; $\operatorname{vec}(\bm{A})$ stacks the columns of $\bm{A}$ into a vector,
$\otimes$ denotes the Kronecker product, and $\mathbb I_d$ is the
$d\times d$ identity matrix. $\mathrm{cum}(X_1,\ldots,X_k)$
denotes the $k$-th order joint cumulant of $X_1,\ldots,X_k$; for
zero-mean variables, the fourth-order cumulant is the fourth moment
minus the products of second moments. $O_P(\cdot)$ and $o_P(\cdot)$
are the usual stochastic order symbols, $a\asymp b$ means $a=O(b)$
and $b=O(a)$, and $M$ denotes a generic positive constant that may
change from line to line. Finally, $(N,T)\to\infty$ denotes that the
cross-sectional and time-series dimensions diverge to infinity
jointly.

\section{Model, Estimation, and Inference}\label{Sec:Model and Estimation}

We introduce the return panel and the observable factors, describe
the three estimation steps---local principal components, a
cross-sectional regression of locally smoothed returns, and a
local time-series regression---and
explain how the estimated premia can be used for inference at a
given date and over time.

\subsection{Model Setup}\label{Sec:Model Setup}
Our model is the time-varying analogue of the static three-pass framework in
\citet{Giglio2021}. We consider the following time-varying asset pricing model
for excess returns:
\begin{equation}
\bm{r}_{t} = \bm{\beta}_{t}\bm\gamma_{t} +
\bm{\beta}_{t}\bm{v}_{t} + \bm{u}_{t}, \quad t = 1, \dots, T, \label{model_1}
\end{equation}
where $\bm{r}_{t}$ denotes an $N \times 1$ vector of excess asset
returns, $\bm{u}_{t}$ is an $N \times 1$ vector of idiosyncratic
errors, and $\bm{v}_{t}$
is a $\kappa \times 1$ vector of latent factor innovations with $\mathbb E[\bm v_t]=\bm 0$. The $N \times \kappa$ factor loading (beta)
matrix $\bm{\beta}_{t}$ and the $\kappa \times 1$ vector of latent risk prices
$\bm\gamma_{t}$ are both modeled as deterministic smooth functions of
rescaled time, satisfying
\[
\bm{\beta}_{t} = \bm{\beta}(t/T)
\text{ and } \bm\gamma_{t} = \bm\gamma(t/T),
\]
where all elements in
$\bm{\beta}(\cdot)$ and $\bm\gamma(\cdot)$ are unknown
smooth functions on $[0,1]$. This allows the betas and their
associated latent risk prices to evolve gradually over time, which may reflect low-frequency
variation in risk pricing associated with business cycles, shifts in investor sentiment,
and changing macroeconomic conditions.

Model~\eqref{model_1} is a factor representation of returns: under the law of one price there exists a stochastic discount factor $M_{t-1,t}$ such that $\mathbb E[M_{t-1,t}\bm r_t\mid\mathcal F_{t-1}]=\bm 0$ for every excess return $\bm r_t$ \citep{HansenRichard1987}, where $\mathcal F_{t-1}$ denotes the information set at date $t-1$. Only the component of $M_{t-1,t}$ spanned by the constant and $\bm v_t$ prices factor-spanned payoffs. Under the normalization $\mathbb E[M_{t-1,t}\mid\mathcal F_{t-1}]=1$, the projection of $M_{t-1,t}$ onto this span conditional on $\mathcal F_{t-1}$ is
\begin{equation}
M_{t-1,t}=1-\bm\gamma_t^{\prime}\Sigma_{\bm v}^{-1}\bm v_t,
\label{eq:sdf}
\end{equation}
so that $\bm\gamma_t=-\mathbb E[\bm v_tM_{t-1,t}\mid\mathcal F_{t-1}]$ are the latent risk prices \citep{Cochrane2005}; here $\Sigma_{\bm v}:=\mathbb E[\bm v_t\bm v_t^{\prime}]$ is positive definite by Assumption~\ref{A:2}(i), stated in
Section~\ref{sec:pointwise}. We impose the conditional restrictions $\mathbb E[\bm v_t\mid\mathcal F_{t-1}]=\bm 0$, $\mathbb E[\bm v_t\bm v_t^{\prime}\mid\mathcal F_{t-1}]=\Sigma_{\bm v}$, $\mathbb E[\bm u_t\mid\mathcal F_{t-1},\bm v_t]=\bm 0$, $\mathbb E[\bm z_t\mid\mathcal F_{t-1}]=\bm 0$, and $\mathbb E[\bm v_t\bm z_t^{\prime}\mid\mathcal F_{t-1}]=\bm 0$. Combining $\mathbb E[M_{t-1,t}\mid\mathcal F_{t-1}]=1$ with the pricing equation gives $\mathbb E[\bm r_t\mid\mathcal F_{t-1}]=-\operatorname{Cov}(M_{t-1,t},\bm r_t\mid\mathcal F_{t-1})$, and evaluating the covariance yields
\[
\mathbb E[\bm r_t\mid\mathcal F_{t-1}]
=\mathbb E\!\left[\big(\bm\gamma_t^{\prime}\Sigma_{\bm v}^{-1}\bm v_t\big)\bm r_t\mid\mathcal F_{t-1}\right]
=\bm\beta_t\bm\gamma_t,
\]
using $\mathbb E[\bm v_t\bm r_t^{\prime}\mid\mathcal F_{t-1}]=\Sigma_{\bm v}\bm\beta_t^{\prime}$. Thus $\bm\beta_t\bm\gamma_t$ is the vector of conditional expected excess returns, with exposures $\bm\beta_t$ to the latent factor innovations and latent risk prices $\bm\gamma_t$. Absence of arbitrage would further require $M_{t-1,t}>0$.

We are interested in the premia of $D$ observable factors---tradable portfolios or nontradable risks---collected in the vector $\bm{g}_{t}$, which relates to the latent factor innovations $\bm{v}_{t}$ as follows:
\begin{equation}
\bm{g}_{t} = \bm{c}_{t} + \bm{\theta}_{t}
\bm{v}_{t} + \bm{z}_{t}, \quad t = 1, \dots, T,
\label{model_2}
\end{equation}
where $\bm{z}_{t}$ is a $D \times 1$ vector of factor-specific
innovations with $\mathbb E[\bm{z}_{t}] = \bm{0}$ and
$\operatorname{Cov}(\bm{z}_{t}, \bm{v}_{t}) = \bm{0}$. In parallel with the return dynamics in~\eqref{model_1}, both the $D \times 1$ intercept vector $\bm{c}_{t} =
\bm{c}(t/T)$ and the $D \times \kappa$ coefficient matrix
$\bm{\theta}_{t} = \bm{\theta}(t/T)$ are modeled as deterministic
smooth functions of rescaled time.

If the $j$-th observable factor $g_{jt}$ is a tradable portfolio with excess return, the pricing equation $\mathbb E[M_{t-1,t}g_{jt}\mid\mathcal F_{t-1}]=0$ applies to it. Substituting~\eqref{model_2} and using $\mathbb E[\bm z_t\mid\mathcal F_{t-1}]=\bm 0$ and $\mathbb E[\bm v_t\bm z_t^{\prime}\mid\mathcal F_{t-1}]=\bm 0$ yields
\[
c_{jt}=\bm\theta_{jt}^{\prime}\bm\gamma_t=\lambda_{gjt}\quad\text{with}\quad \alpha_{jt}:=c_{jt}-\bm\theta_{jt}^{\prime}\bm\gamma_t=0,
\]
\noindent where $\bm\theta_{jt}^{\prime}$ is the $j$-th row of $\bm\theta_t$ and $c_{jt}$ the $j$-th element of $\bm c_t$. The intercept $c_{jt}$ therefore equals the factor's expected excess return, which in turn equals the compensation for its exposure to the latent factors, $\bm\theta_{jt}^{\prime}\bm\gamma_t$. The deviation $\alpha_{jt}$ is the factor's pricing error (alpha): it is zero for a factor priced by the kernel~\eqref{eq:sdf}, but~\eqref{model_2} leaves $c_{jt}$ unrestricted, so a nonzero alpha is possible and testable in the data. If $g_{jt}$ is nontradable, it is not a payoff and the pricing equation does not apply to it directly. We then define its premium through the factor-mimicking portfolio: $\lambda_{gjt}=\bm\theta_{jt}^{\prime}\bm\gamma_t$ is the expected excess return of any tradable portfolio whose exposure to the latent factors is $\bm\theta_{jt}$, that is, of the mimicking portfolio spanned by the latent factors, whenever such a portfolio exists.

Given~\eqref{model_1} and~\eqref{model_2}, the time-varying premia of the observable factors $\bm{g}_{t}$
are:
\begin{equation}
\bm\lambda_{gt} = \bm{\theta}_{t}\bm\gamma_{t},
\quad t = 1, \dots, T. \label{model_3}
\end{equation}
$\bm\lambda_{gt}$ is the primary object of interest,
measuring the premia of the observable factors $\bm{g}_{t}$ implied by their exposures to the latent factor innovations. Without the zero-alpha restriction, $\alpha_{jt}$ may differ from zero and $\lambda_{gjt}$ is the projected premium attributable to the spanned latent factors. Time-varying factor models deliver the loadings, the factors, and the exposures, but not the compensation per unit of exposure: the latent risk prices $\bm\gamma_t$ and the premia~\eqref{model_3} are the objects of economic interest, and identifying them requires the pricing restriction~\eqref{eq:sdf} rather than the factor structure alone.

A traditional two-pass estimator that prices returns with the observable factors alone does not recover~\eqref{model_3}. With time-constant loadings and time-series betas $\bm\beta_{g,i}:=\Sigma_{\bm g}^{-1}\bm\theta\Sigma_{\bm v}\bm\beta_i$, where $\Sigma_{\bm g}:=\mathbb E[\bm g_t\bm g_t^{\prime}]$, the population cross-sectional coefficient is
\[
\bm\lambda^{*}=\Sigma_{\bm g}\big(\bm\theta\Sigma_{\bm v}G\Sigma_{\bm v}\bm\theta^{\prime}\big)^{-1}\bm\theta\Sigma_{\bm v}G\bm\gamma,
\]
with $G:=\mathbb E[\bm\beta_i\bm\beta_i^{\prime}]$, whereas the true projection premium is $\bm\theta\bm\gamma$; Appendix~\ref{app:local-two-pass} gives the derivation. In the orthonormal benchmark $G=\mathbb I_\kappa$, $\Sigma_{\bm v}=\mathbb I_\kappa$, and $\Sigma_{\bm z}=\sigma_z^{2}\mathbb I_D$, with the factor priced by a single-factor two-pass regression as in the simulation benchmark, the two-pass premium of factor $j$ is $(1+\sigma_z^{2}/\|\bm\theta_j\|^{2})\,\bm\theta_j^{\prime}\bm\gamma$: the estimator attributes a risk premium to the factor's entire variance, including the unpriced factor-specific component $\bm z_t$, so the omitted variable bias is $\sigma_z^{2}\|\bm\theta_j\|^{-2}\bm\theta_j^{\prime}\bm\gamma$ and grows further when the exposures of the omitted latent factors are correlated with the included exposures. The simulation design in Section~\ref{Sec:Simulation} reproduces this bias.

\subsection{Nonparametric Three-Pass Estimator} \label{Sec:NP3PE}

At a target date $\ell$, we combine the three passes of \citet{Giglio2021} with the local principal components of \citet{Su2017} to form the nonparametric three-pass estimator (NP3PE).

\noindent \textbf{Step 1. Local principal components.} Denote by $\bm{\beta}_{i}(t/T)$ (or $\bm{\beta}_{it}$) the transpose of the $i$-th row of $\bm{\beta}(t/T)$, a $\kappa \times 1$ vector. We first locally demean returns using kernel weights. Specifically, define the locally smoothed return $\bar{r}_{it} = \sum_{s=1}^{T} k_{h,st} r_{is}/\sum_{s=1}^{T} k_{h,st}$, where the kernel weight is $k_{h,st} = h^{-1} k\!\left(\frac{s - t}{Th}\right)$ for a kernel function $k$. The locally demeaned return is then $\dot{r}_{it} = r_{it} - \bar{r}_{it}$. To estimate $\{\bm{\beta}_{i\ell}\}_{i=1}^{N}$ and $\{\bm{v}_{t}\}_{t=1}^{T}$, we follow \citet{Su2017}: define $\dot{\bm{r}}_{i}^{(\ell)} = \left(k_{h,1\ell}^{1/2}\dot{r}_{i1}, \dots, k_{h,T\ell}^{1/2}\dot{r}_{iT}\right)^{\prime}$ and construct the $T \times N$ matrix $\dot{\bm{R}}^{(\ell)} = \left(\dot{\bm{r}}_{1}^{(\ell)}, \dots, \dot{\bm{r}}_{N}^{(\ell)}\right)$.
Let $\widehat{\bm{V}}^{(\ell)}$ be the $T \times K$ matrix whose columns are $\sqrt{T}$ times the eigenvectors corresponding to the $K$ largest eigenvalues of $\dot{\bm{R}}^{(\ell)}\dot{\bm{R}}^{(\ell)\prime }$, ordered in descending magnitude. The number of factors $K$ is
selected by a local information criterion: at each interior date
$\ell$, $\widehat K_\ell$ minimizes
$\texttt{IC}_\ell(\kappa)=\ln\texttt{SSR}_\ell(\kappa)+\kappa\,m(N,T,h)$
over $\kappa\le\kappa_{\max}$, where $\texttt{SSR}_\ell(\kappa)$ is
the locally weighted sum of squared residuals from Step 1 fitted
with $\kappa$ factors and the penalty $m(N,T,h)$ is of order
$C_{NT,h}^{-2}\ln(C_{NT,h}^2)$ with
$C_{NT,h}=\min(\sqrt N,\sqrt{Th},h^{-1})$; Appendix
Proposition~\ref{Prop:FactorNumber} establishes its pointwise
consistency.
The estimator of the time-varying factor loadings is then given by
\[
\widehat{\bm{\beta}}_{\ell} = \left(\widehat{\bm{\beta}}_{1\ell}, \dots, \widehat{\bm{\beta}}_{N\ell}\right)^{\prime} = \dot{\bm{R}}^{(\ell)\prime }\widehat{\bm{V}}^{(\ell)}/T.
\]

\vspace{0.3cm}
\noindent \textbf{Step 2. Cross-sectional regression of locally smoothed returns.} Using the locally smoothed returns $\bar{r}_{it}$ from Step 1, collect $\bar{\bm{r}}_{\ell} = \left(\bar{r}_{1\ell}, \dots, \bar{r}_{N\ell}\right)^{\prime}$ and estimate $\bm\gamma_{\ell}$ via cross-sectional OLS:
\[
\widehat{\bm\gamma}_{\ell} = \left(\widehat{\bm{\beta}}_{\ell}^{\prime}\widehat{\bm{\beta}}_{\ell}\right)^{-1}\widehat{\bm{\beta}}_{\ell}^{\prime}\bar{\bm{r}}_{\ell}.
\]

\vspace{0.3cm}
\noindent \textbf{Step 3. Local time-series regression.} We apply the same local demeaning to the observable factors. Define $\dot{\bm{g}}_{t} = \bm{g}_{t} - \bar{\bm{g}}_{t}$, where $\bar{\bm{g}}_{t}$ is the locally smoothed vector of observable factors. Construct the $T \times D$ weighted matrix $\dot{\bm{G}}^{(\ell)} = \left(\dot{\bm{g}}_{1}^{(\ell)}, \dots, \dot{\bm{g}}_{D}^{(\ell)}\right)$, where each column is $\dot{\bm{g}}_{d}^{(\ell)} = \left(k_{h,1\ell}^{1/2}\dot{g}_{d1}, \dots, k_{h,T\ell}^{1/2}\dot{g}_{dT}\right)^{\prime}$.
The local constant estimator of $\bm{\theta}_{\ell}$ is obtained by regressing $\dot{\bm{G}}^{(\ell)}$ on $\widehat{\bm{V}}^{(\ell)}$:
\[
\widehat{\bm{\theta}}_{\ell} = \dot{\bm{G}}^{(\ell)\prime }\widehat{\bm{V}}^{(\ell)}\left(\widehat{\bm{V}}^{(\ell)\prime }\widehat{\bm{V}}^{(\ell)}\right)^{-1}.
\]

\noindent \textbf{Final Estimates.} Repeating Steps 1–3 yields the estimator of the time-varying premia for the observable factors:
\[
\widehat{\bm\lambda}_{g\ell} = \widehat{\bm{\theta}}_{\ell}\,\widehat{\bm\gamma}_{\ell}, \quad \ell = 1,2,\dots,T.
\]

Both regressions use the same local factor estimates, so the rotation
of the estimated latent risk prices cancels that of the estimated
exposures in their product, making the premium comparable across
dates even when the estimated factor coordinates change from one
window to the next. The estimator is defined at every date, including
the boundary dates, where one-sided kernel windows induce a smoothing
bias; Appendix~\ref{App:Boundary} develops the boundary correction
and the corresponding distribution theory.

\subsection{Inference on Observable Factor Risk Premia}
\label{Sec:Inference}

A premium may be positive at every date and still vary considerably
in magnitude, and it may change sign over time and average close
to zero. We therefore ask two complementary questions about the
premium on factor $j$: whether it is nonzero at a given date, and
whether it is constant over an interval. The first underlies the
pointwise tests below, and the second the constancy test.

\paragraph{Pointwise inference.}
At a fixed interior date $\ell$, we test $H_0:\lambda_{g\ell,j}=0$ using
\[
\widehat t_{j,\ell}=\frac{\sqrt{Th}\,\widehat\lambda_{g\ell,j}}{\sqrt{\widehat\Phi_{\ell,jj}}},
\]
where $\widehat\Phi_\ell$ estimates the limiting covariance of
$\sqrt{Th}(\widehat{\bm\lambda}_{g\ell}
-\bm\lambda_{g\ell})$. It accounts for uncertainty in
the estimated latent risk prices and exposures, including their covariance.
Appendix~\ref{Sec:Feasible Inference} describes the
heteroskedasticity- and autocorrelation-consistent (HAC) estimator
of \citet{Newey1987} with Bartlett weights.

\paragraph{Testing for time variation.}
To test whether the premium itself varies, let $\bm\theta_j(u)$
denote the transpose of row $j$ of the exposure matrix in~\eqref{model_2} and write $\lambda_{gj}(u)=\bm\theta_j(u)^{\prime}\bm\gamma(u)$.
For a prespecified factor $j$ and interval $\mathcal I=[a,b]\subset(0,1)$,
we test
\[
    H_0:\ \lambda_{gj}(u)=c \quad \text{for all }u\in\mathcal I
    \quad \text{and some }c\in\mathbb R
\]
against the alternative that $\lambda_{gj}(u)$ is nonconstant on $\mathcal I$.

This object differs from the loading-stability test of
\citet{Su2017}, the exposure-span test of
\citet{LiaoTodorov2024}, and the time-varying beta and alpha
tests of \citet{CattaneoCrumpFengWang2022} and
\citet{FengMaWang2026}: here exposures and latent risk prices may
both vary, and the null restricts only their product
$\lambda_{gj}(u)$.

Let $\npctI=\{\ell:\ell/T\in\mathcal I\}$ and $m=|\npctI|$.
At each $\ell\in\npctI$, we estimate the premium by
$\widehat\lambda_{g\ell,j}$ using
the same latent dimension $K$ throughout.
The squared $L^2$ distance from the best constant fit is
\begin{equation}\label{eq:L2_statistic}
    Q_j
    =\min_{c\in\mathbb R}
      \frac{1}{m}\sum_{\ell\in\npctI}
      (\widehat\lambda_{g\ell,j}-c)^2
    =\frac{1}{m}\sum_{\ell\in\npctI}
      \bigl(\widehat\lambda_{g\ell,j}
      -\overline{\widehat\lambda}_j\bigr)^2,
\end{equation}
where $\overline{\widehat\lambda}_j
=m^{-1}\sum_{\ell\in\npctI}\widehat\lambda_{g\ell,j}$.

Overlapping kernel windows induce dependence across estimated
premia at different dates. We account for this dependence using
a dependent multiplier bootstrap. Let
$\widehat f_{\ell t}:=h\,\widehat s_{j,t}^{(\ell)}$ denote the estimated
local score for factor $j$ at evaluation date $\ell$, where
$\widehat{\bm s}_t^{(\ell)}:=\widehat{\bm z}_t^{(\ell)}\big(\widehat{\bm v}_t^{(\ell)\prime }\widehat{\bm\gamma}_\ell\big)+\widehat{\bm\theta}_\ell\,k_{h,t\ell}^{1/2}\widehat{\bm v}_t^{(\ell)}$
is the vector of local scores,
$\widehat{\bm z}_t^{(\ell)}:=\dot{\bm g}_t^{(\ell)}-\widehat{\bm\theta}_\ell\widehat{\bm v}_t^{(\ell)}$
is the vector of local residuals, $\dot{\bm g}_t^{(\ell)\prime }$ is the
$t$-th row of $\dot{\bm G}^{(\ell)}$, and $\widehat{\bm v}_t^{(\ell)\prime }$ is the
$t$-th row of $\widehat{\bm V}^{(\ell)}$.

For each draw, generate a centered Gaussian multiplier sequence
$\{\xi_t\}_{t=1}^T$ independently of the data, with
$\operatorname{Cov}(\xi_t,\xi_s)=p((t-s)/q)$, where $p$ is
the Parzen taper and $q$ is the multiplier bandwidth.
Using the same sequence across all evaluation dates, compute
$G_\ell^*=\frac{1}{Th}\sum_{t=1}^T \widehat f_{\ell t}\xi_t$ and
\begin{equation}\label{npct:qstar}
    Q_j^*=\frac{1}{m}\sum_{\ell\in\npctI} \bigl(G_\ell^*-\bar G^*\bigr)^2,
\end{equation}
where $\bar G^*=m^{-1}\sum_{\ell\in\npctI}G_\ell^*$.
We reject $H_0$ when $Q_j$ exceeds the conditional
$(1-\alpha)$ quantile $c^*_{1-\alpha}$ of $Q_j^*$ given
the data. Section~\ref{Sec:Constancy} establishes the
asymptotic validity of the test.

\paragraph{Multiple testing across factors.}
The empirical factor zoo confronts researchers with hundreds of
candidate characteristics, and at each date one would like to know
which of them command nonzero premia; testing them one by one at
nominal size produces many spurious discoveries. At a fixed
interior date $\ell$, we therefore screen a family of $D$ factors
by testing $H_{0,j}:\lambda_{g\ell,j}=0$ for each $j$ and control
the false discovery rate of the family rather than the
significance level of each individual test. The statistics are
dependent---they are built from the same panel, the same kernel
window, and the same estimated latent factors, and the common
latent factor innovations can induce mixed-sign dependence---so the
Benjamini--Hochberg procedure is not justified, while the
Benjamini--Yekutieli correction, though valid under arbitrary
dependence, is conservative and discards the dependence structure
actually present. We use the signed statistics
$\widehat t_{j,\ell}$ and the correlation matrix implied by
$\widehat\Phi_\ell$ to implement the capped version of the
dependence-adjusted Benjamini--Yekutieli procedure with two
refinement iterations ($\mathrm{dBY}^{2}$) of
\citet{FithianLei2022}, which calibrates a separate threshold for
each factor to its estimated correlation with the remaining
statistics, thereby exploiting the estimated dependence instead of
the worst-case penalty of the Benjamini--Yekutieli correction.
Appendix~\ref{Sec:Screening} describes the procedure and
establishes asymptotic false discovery rate control for a fixed
family under the stated conditions.

\section{Asymptotic Properties}\label{Sec:Asymptotic}
\subsection{Pointwise Estimation and Feasible Inference}\label{sec:pointwise}

We first derive the joint limiting distribution of the estimators
at an interior date and establish the consistency of the feasible
covariance estimator, which justify the pointwise inference in
Section~\ref{Sec:Inference}. We impose the following assumptions.

\begin{assumption}\label{A:1} Time-varying factor structure and
identification:
\begin{enumerate}
\item[(i)] The model in~\eqref{model_1} and~\eqref{model_2} is the true data-generating
process, with $\mathbb E[\bm{v}_{t}\mid\mathcal F_{t-1}]=\bm{0}$,
$\mathbb E[\bm{v}_{t}\bm{v}_{t}^{\prime}\mid\mathcal F_{t-1}]=\Sigma_{\bm v}$,
$\mathbb E[\bm{u}_{t}\mid\mathcal F_{t-1},\bm{v}_{t}]=\bm{0}$,
$\mathbb E[\bm{z}_{t}\mid\mathcal F_{t-1}]=\bm{0}$, and
$\mathbb E[\bm{z}_{t}\bm{v}_{t}^{\prime}\mid\mathcal F_{t-1}]=\bm{0}$.
\item[(ii)] The time-varying parameter functions $\bm{\beta}_{i}(\cdot)$,
$\bm\gamma(\cdot)$, $\bm{c}(\cdot)$, and $\bm{\theta}(\cdot)$ are
deterministic and twice continuously differentiable on the unit
interval $[0,1]$, with uniformly bounded first and second
derivatives.
\item[(iii)] $\sup_{t}\big\|N^{-1}\bm{\beta}_{t}^{\prime}\bm{\beta}_{t}-\Sigma_{\bm{\beta}_{t}}\big\|=O\left(N^{-1/2}\right)$
for positive definite $\kappa\times\kappa$ matrices $\Sigma_{\bm{\beta}_{t}}$,
and $\min_{t}\lambda_{\min}\left\{ \Sigma_{\bm{\beta}_{t}}\right\} >C>0.$
\end{enumerate}
\end{assumption}

\begin{assumption}\label{A:2} Moment conditions and weak dependence:
\begin{enumerate}
\item[(i)] Each component of $\bm{v}_{t}$, $\bm{u}_{t}$, and $\bm{z}_{t}$
has a uniformly bounded eighth moment, and
$\Sigma_{\bm{v}}:=\mathbb E\left[\bm{v}_{t}\bm{v}_{t}^{\prime}\right]$ and
$\Sigma_{\bm{z}}:=\mathbb E\left[\bm{z}_{t}\bm{z}_{t}^{\prime}\right]$ are positive definite.
\item[(ii)] For all $i,j\le\kappa$,
$\sup_t\sum_{\tau=-\infty}^{\infty}\left|\mathbb E\left[v_{i,t}v_{j,t+\tau}\right]\right|\leq M<\infty$,
and for all $i,j\le D$,
$\sup_t\sum_{\tau=-\infty}^{\infty}\left|\mathbb E\left[z_{i,t}z_{j,t+\tau}\right]\right|\leq M<\infty$.
\item[(iii)] For all $i,j,k,l\le\kappa$,
$\sup_t\sum_{a,b,c}\left|\mathrm{cum}\!\left(v_{i,t},\,v_{j,t+a},\,v_{k,t+b},\,v_{l,t+c}\right)\right|\le M<\infty$,
for all $i,j,k,l\le D$,
$\sup_t\sum_{a,b,c}\left|\mathrm{cum}\!\left(z_{i,t},\,z_{j,t+a},\,z_{k,t+b},\,z_{l,t+c}\right)\right|\le M<\infty$,
and for all $i,k\le\kappa$ and $j,l\le D$,
$\sup_t\sum_{a,b,c}\left|\mathrm{cum}\!\left(v_{i,t},\,z_{j,t+a},\,v_{k,t+b},\,z_{l,t+c}\right)\right|\le M<\infty$, where the sums run over all integers.
\end{enumerate}
\end{assumption}

\Needspace{3\baselineskip}
\begin{assumption}\label{A:3} Kernel function and bandwidth conditions:
\begin{enumerate}
\item[(i)] The kernel function $k(\cdot)$ is a bounded, nonnegative, symmetric,
second-order kernel of bounded variation with compact support $[-1,1]$, satisfying $\int k(u)du=1$.
\item[(ii)] As $(N,T)\to\infty$, the bandwidth $h\to0$ satisfies $Nh\to\infty$,
$Th\to\infty$, $Th/N^{2}\to0$, $Nh^{4}\to0$, and the undersmoothing
condition $Th^{5}\to0$.
\end{enumerate}
\end{assumption}
\begin{assumption}\label{A:4} Idiosyncratic errors
and cross-sectional dependence:
\begin{enumerate}
\item[(i)] For every $s$, $\sum_{t=1}^{T}\big\|N^{-1}\mathbb E[\bm{u}_{t}^{\prime}\bm{u}_{s}]\big\|\leq M<\infty$.
\item[(ii)] For every $t$, $\frac{1}{N}\sum_{s=1}^{T}\sum_{i=1}^{N}\sum_{j=1}^{N}\left|\mathbb E\left[u_{it}u_{js}\right]\right|\leq M<\infty$.
\item[(iii)] For every $\left(t,s\right)$, $\mathbb E\!\left[\left|N^{-1/2}\left(\bm{u}_{s}^{\prime}\bm{u}_{t}-\mathbb E[\bm{u}_{s}^{\prime}\bm{u}_{t}]\right)\right|^{4}\right]\leq M<\infty$.
\item[(iv)] For all $\ell$, $\mathbb E\left(\frac{1}{N}\sum_{i=1}^{N}\left\| \frac{h^{1/2}}{\sqrt{T}}\sum_{t=1}^{T}k_{h,t\ell}\bm{v}_{t}u_{it}\right\| ^{2}\right)\leq M<\infty$.
\item[(v)] For every $\left(\ell,t\right)$, $\mathbb E\left\| N^{-1/2}\bm{\beta}_{\ell}^{\prime}\bm{u}_{t}\right\| ^{4}\leq M<\infty$.
\item[(vi)] For all $\ell$, $\mathbb E\left\| \frac{h^{1/2}}{\sqrt{NT}}\sum_{i=1}^{N}\sum_{t=1}^{T}k_{h,t\ell}\bm{v}_{t}u_{it}\bm{\beta}_{i\ell}^{\prime}\right\| ^{2}\leq M<\infty$.
\end{enumerate}
\end{assumption}

\begin{assumption}\label{A:5} Projection residuals and weak dependence:
\begin{enumerate}
\item[(i)] For all $\ell$, $\mathbb E\left\| \frac{h^{1/2}}{\sqrt{T}}\sum_{t=1}^{T}k_{h,t\ell}\bm{v}_{t}\bm{z}_{t}^{\prime}\right\| ^{2}\leq M<\infty$.
\item[(ii)] For all $\ell$ and $i$, $\mathbb E\left\| \frac{h^{1/2}}{\sqrt{T}}\sum_{t=1}^{T}k_{h,t\ell}\bm{z}_{t}u_{it}\right\| ^{2}\leq M<\infty$.
\item[(iii)] For all $\ell$, $\mathbb E\left\| \frac{h^{1/2}}{\sqrt{NT}}\sum_{i=1}^{N}\sum_{t=1}^{T}k_{h,t\ell}\bm{\beta}_{i\ell}u_{it}\bm{z}_{t}^{\prime}\right\| ^{2}\leq M<\infty$.
\item[(iv)] For each interior date $\ell$, let $w_{h,st}=k_{h,st}/\sum_r k_{h,rt}$ and let $(x,y)=(\bm v,\bm z)$ or $(\bm z,\bm v)$. Then
$\|T^{-1}\sum_{t,s}k_{h,t\ell}w_{h,st}\mathbb E[x_ty_s^{\prime}]\|=O((Th)^{-1})$.
\end{enumerate}
\end{assumption}

\begin{assumption}\label{A:6} Joint central limit theorem.
For each interior point $\ell$, a joint central limit theorem holds:
$\sqrt{Th}\left(\begin{smallmatrix}\operatorname{vec}(\bm{Z}^{(\ell)\prime }\bm{V}^{(\ell)}/T)\\
\bar{\bm{v}}_{\ell}
\end{smallmatrix}\right)\overset{d}{\longrightarrow}\mathcal{N}(\bm{0},\Pi^{(\ell)})$,
where $\bm{Z}^{(\ell)}$ and $\bm{V}^{(\ell)}$ have rows
$k_{h,t\ell}^{1/2}\bm{z}_{t}^{\prime}$ and $k_{h,t\ell}^{1/2}\bm{v}_{t}^{\prime}$,
$\bar{\bm{v}}_{\ell}:=\sum_{t}w_{h,t\ell}\bm{v}_{t}$. The covariance
matrix $\Pi^{(\ell)}$ is positive definite and partitioned conformably as
$\big(\begin{smallmatrix}\Pi_{11,\ell}&\Pi_{12,\ell}\\
\Pi_{21,\ell}&\Pi_{22,\ell}\end{smallmatrix}\big)$ with
$\Pi_{21,\ell}=\Pi_{12,\ell}^{\prime}$, where, for
$(\bm u_{1,t},\bm u_{2,t}):=\big(\operatorname{vec}(\bm z_t\bm v_t^{\prime}),\bm v_t\big)$,
\[
\Pi_{ab,\ell}=\lim_{T\to\infty}\frac{h}{T}\mathbb E\Big[\Big(\textstyle\sum_{t=1}^{T}k_{h,t\ell}\bm u_{a,t}\Big)\Big(\textstyle\sum_{s=1}^{T}k_{h,s\ell}\bm u_{b,s}\Big)^{\prime}\Big],\quad a,b\in\{1,2\},
\]
which exist under Assumption~\ref{A:2}(ii).

\end{assumption}

Assumption~\ref{A:1} generalizes the model in \citet{Giglio2021}
to the time-varying case. Assumption~\ref{A:2}(i) imposes moment bounds, and
Assumption~\ref{A:2}(ii)--(iii) impose the covariance and
fourth-order cumulant summability conditions that
parallel those in \citet[Assumption~A]{Andrews1991}. Assumption~\ref{A:3}(i) specifies the kernel. We discuss the bandwidth
restrictions in Assumption~\ref{A:3}(ii) after Theorem~\ref{thm:local-expansion}.
Assumption~\ref{A:4} allows for weak cross-sectional
and temporal dependence as well as heteroskedasticity in the idiosyncratic
errors. Assumption~\ref{A:4}(iv)--(vi) are the local kernel-weighted analogues
of the moment conditions in \citet{Bai2003} adapted to the nonparametric
setting of \citet{Su2017}, and Assumption~\ref{A:5} gives the nonparametric
analogues of the regularity conditions in \citet{Giglio2021}.
Assumption~\ref{A:5}(iv) controls the two orders in which a local mean enters the third-pass expansion in Appendix Lemma~\ref{Lemma:4}; for the Epanechnikov kernel, both bounds follow from Assumption~\ref{A:2}(ii), as shown in the proof.
Assumption~\ref{A:6} is the kernel-weighted analogue of the joint
central limit condition in \citet[Assumption~A11]{Giglio2021}.

We now establish the large-sample properties of the intermediate
estimators $\widehat{\bm\gamma}_{\ell}$ and $\widehat{\bm\theta}_{\ell}$ and
of the final estimator $\widehat{\bm\lambda}_{g\ell}$. As in the static
three-pass framework of \citet{Giglio2021}, the latent factor space is
identified only up to a rotation, but $\widehat{\bm\lambda}_{g\ell}$
remains rotation invariant. The rotation matrix is
$H^{(\ell)}:=\big(N^{-1}\bm\beta_\ell^{\prime}\bm\beta_\ell\big)\big(T^{-1}\bm V^{(\ell)\prime}\widehat{\bm V}^{(\ell)}\big)\big(\bm S_{NT}^{(\ell)}\big)^{-1}$,
where $\bm S_{NT}^{(\ell)}$ is the $K\times K$ diagonal matrix of the $K$
largest eigenvalues of $(NT)^{-1}\dot{\bm R}^{(\ell)}\dot{\bm R}^{(\ell)\prime}$
and $\bm V^{(\ell)}$ has rows $k_{h,t\ell}^{1/2}\bm v_t^{\prime}$, as in
Assumption~\ref{A:6} and Step 1 above.

\begin{theorem}\label{thm:local-expansion}
Suppose that Assumptions~\ref{A:1}--\ref{A:5} hold, with $K=\kappa$. For a fixed
interior $\ell$, there exists an invertible matrix $H^{(\ell)}$, defined above, such that
\begin{align*}
\widehat{\bm\gamma}_{\ell}-H^{(\ell)\prime }\bm\gamma_{\ell} & =H^{(\ell)\prime }\bar{\bm{v}}_{\ell}+O_{P}\left(N^{-1}+T^{-1}h^{-1}+h^{2}\right),\\
\widehat{\bm{\theta}}_{\ell}-\bm{\theta}_{\ell}(H^{(\ell)})^{-1\prime } & =T^{-1}\bm{Z}^{(\ell)\prime }\bm{V}^{(\ell)}H^{(\ell)}+O_{P}\left(N^{-1}+T^{-1}h^{-1}+h^{2}\right).
\end{align*}
If Assumption~\ref{A:6} also holds,
\[
\sqrt{Th}\left(\widehat{\bm\lambda}_{g\ell}-\bm{\theta}_{\ell}\bm\gamma_{\ell}\right)\xrightarrow{d}\mathcal{N}\left(\bm{0},\Phi_{\ell}\right),
\]
where
$\Phi_{\ell}=\left(\bm\gamma_{\ell}^{\prime}\Sigma_{\bm{v}}^{-1}\otimes\mathbb{I}_{D}\right)\Pi_{11,\ell}\left(\Sigma_{\bm{v}}^{-1}\bm\gamma_{\ell}\otimes\mathbb{I}_{D}\right)+\left(\bm\gamma_{\ell}^{\prime}\Sigma_{\bm{v}}^{-1}\otimes\mathbb{I}_{D}\right)\Pi_{12,\ell}\bm{\theta}_{\ell}^{\prime}+\bm{\theta}_{\ell}\Pi_{21,\ell}\left(\Sigma_{\bm{v}}^{-1}\bm\gamma_{\ell}\otimes\mathbb{I}_{D}\right)+\bm{\theta}_{\ell}\Pi_{22,\ell}\bm{\theta}_{\ell}^{\prime}$,
with the submatrices $\Pi_{11,\ell}$, $\Pi_{12,\ell}$, $\Pi_{21,\ell}$, $\Pi_{22,\ell}$ the blocks of $\Pi^{(\ell)}$ in Assumption~\ref{A:6}. 
\end{theorem}

Theorem~\ref{thm:local-expansion} provides asymptotic expansions
for the local estimators of $\bm\gamma_{\ell}$ and $\bm{\theta}_{\ell}$.
In both cases, the leading terms are of order $O_{P}\left((Th)^{-1/2}\right)$
and the remainder
$O_{P}\left(N^{-1}+T^{-1}h^{-1}+h^{2}\right)$ collects smaller-order
effects. The second part of the theorem shows that, under
Assumption~\ref{A:6}, the final estimator of the premia of the
observable factors is asymptotically normal after normalization by
$\sqrt{Th}$.
For asymptotic normality, the remainder $N^{-1}+T^{-1}h^{-1}+h^{2}$
must be $o((Th)^{-1/2})$; balancing the last two terms gives
$h\asymp T^{-1/3}$, and Assumption~\ref{A:3}(ii) then requires
$N/T^{1/3}\to\infty$ and $N/T^{4/3}\to0$.

For feasible inference, we estimate $\Phi_{\ell}$ by a
Newey--West covariance estimator. Define the fitted
scores
$\widehat{\bm\xi}_{t}^{(\ell)}:=\big(\operatorname{vec}(\widehat{\bm z}_{t}^{(\ell)}\widehat{\bm v}_{t}^{(\ell)\prime })^{\prime},\;k_{h,t\ell}^{1/2}\widehat{\bm v}_{t}^{(\ell)\prime }\big)^{\prime}$,
where $\widehat{\bm z}_{t}^{(\ell)}$ is the vector of local residuals and
$\widehat{\bm v}_{t}^{(\ell)\prime }$ the $t$-th row of $\widehat{\bm V}^{(\ell)}$,
both as defined in Section~\ref{Sec:Inference}. With truncation
lag $q_L$, specified in Assumption~\ref{A:7}(i) below, the
Newey--West estimator is
\[
\widehat\Pi^{(\ell)}:=\frac{h}{T}\left[\sum_{t=1}^{T}\widehat{\bm\xi}_{t}^{(\ell)}\widehat{\bm\xi}_{t}^{(\ell)\prime }+\sum_{m=1}^{q_L}w_{m}\sum_{t=m+1}^{T}\Big(\widehat{\bm\xi}_{t}^{(\ell)}\widehat{\bm\xi}_{t-m}^{(\ell)\prime }+\widehat{\bm\xi}_{t-m}^{(\ell)}\widehat{\bm\xi}_{t}^{(\ell)\prime }\Big)\right],
\]
with Bartlett weights $w_{m}:=1-m/(q_L+1)$, and
$\widehat\Phi_{\ell}:=\widehat{\bm W}_{\ell}\widehat\Pi^{(\ell)}\widehat{\bm W}_{\ell}^{\prime}$
with $\widehat{\bm W}_{\ell}:=\big(\widehat{\bm\gamma}_{\ell}^{\prime}\otimes\mathbb I_{D},\;\widehat{\bm\theta}_{\ell}\big)$;
here $\widehat{\bm\gamma}_\ell$ and $\widehat{\bm v}_t^{(\ell)}$ are in the local
coordinates of Theorem~\ref{thm:local-expansion}, in which
$\widehat{\bm v}_t^{(\ell)}$ estimates
$H^{(\ell)\prime}k_{h,t\ell}^{1/2}\bm v_t$ and
$H^{(\ell)}H^{(\ell)\prime}\to_P\Sigma_{\bm v}^{-1}$ (Appendix Lemma~\ref{Lemma:2}(ii)), so the $\Sigma_{\bm v}^{-1}$ factors of
$\Phi_\ell$ are built into the estimates and no separate estimate of
$\Sigma_{\bm v}$ is needed.
For the large-sample analysis, define the true-process HAC
estimator $\check{\Pi}^{0}$, obtained by replacing
$\widehat{\bm\xi}_{t}^{(\ell)}$ in $\widehat\Pi^{(\ell)}$ by
$\bm{\xi}_{t}^{0}:=\big(k_{h,t\ell}\operatorname{vec}(\bm{z}_{t}\bm{v}_{t}^{\prime})^{\prime},\; k_{h,t\ell}\bm{v}_{t}^{\prime}\big)^{\prime}$.
Let $\tau_{NT}:=N^{-1}+T^{-1}h^{-1}+h^{2}$.

\begin{assumption}\label{A:7} HAC regularity:
\begin{enumerate}
\item[(i)] The truncation lag satisfies $q_L\to\infty$ and
$q_L\,\tau_{NT}^{1/2}\to0$ as $(N,T)\to\infty$.
\item[(ii)] For the true process, $\check{\Pi}^{0}\to_P\Pi^{(\ell)}$.
\item[(iii)] $\frac{1}{T}\sum_{t=1}^{T}\Big\|\widehat{\bm{v}}_{t}^{(\ell)}-H^{(\ell)\prime }k_{h,t\ell}^{1/2}\bm{v}_{t}\Big\|^{4}=O_{P}\big(h^{-1}\tau_{NT}^{2}\big)$, where $\widehat{\bm{v}}_{t}^{(\ell)\prime }$ is the $t$-th row of $\widehat{\bm{V}}^{(\ell)}$.
\end{enumerate}
\end{assumption}

Assumption~\ref{A:7}(i) controls the accumulated plug-in error across lags; for
$h\asymp T^{-1/3}$ it becomes $q_L=o(\min\{N^{1/2},T^{1/3}\})$.
Assumption~\ref{A:7}(ii)--(iii) are maintained high-level assumptions
on the true-process HAC estimator and the local-PCA error.

\begin{proposition}[Consistency of the feasible variance estimator]\label{Prop:VarConsistency}
Suppose Assumptions~\ref{A:1}--\ref{A:7} hold and let $\ell$ be a fixed
interior point. Then $\widehat{\Phi}_{\ell}\to_P\Phi_{\ell}$.
\end{proposition}

Appendix~\ref{APP:mainproof} proves the result by rotation invariance and
an $O_{P}(q_L\tau_{NT}^{1/2})$ bound on the plug-in error. The
proof of the corollary below is also given there.

\begin{corollary}\label{Cor:tstat}
Suppose the conditions of Proposition~\ref{Prop:VarConsistency} hold and
$\Phi_{\ell,jj}>0$ for $j=1,\dots,D$. Let
$\widehat{R}_{\ell}:=\operatorname{diag}(\widehat{\Phi}_{\ell})^{-1/2}\widehat{\Phi}_{\ell}\operatorname{diag}(\widehat{\Phi}_{\ell})^{-1/2}$
and $R_{\ell}$ its population counterpart. Then
$\widehat{R}_{\ell}\to_PR_{\ell}$, and under $H_{0}:\lambda_{g\ell,j}=0$
the $t$-statistic
$\widehat t_{j,\ell}=\sqrt{Th}\,\widehat\lambda_{g\ell,j}/\widehat\Phi_{\ell,jj}^{1/2}$
satisfies $\widehat t_{j,\ell}\xrightarrow{d}\mathcal{N}(0,1)$. More generally,
writing $\mathcal{H}_{0}\subseteq\{1,\dots,D\}$ for the set of indices with
$\lambda_{g\ell,j}=0$, the subvector
$(\widehat t_{j,\ell})_{j\in\mathcal{H}_{0}}$ converges in distribution to
$\mathcal{N}(\bm{0},R_{\ell,\mathcal{H}_{0}\mathcal{H}_{0}})$ jointly with
$\widehat{R}_{\ell}\to_PR_{\ell}$, and $|\widehat t_{j,\ell}|\to_P\infty$
for $j\notin\mathcal{H}_{0}$.
\end{corollary}

\begin{remark}[Boundary dates]\label{Rem:Boundary}
Pointwise inference uses interior dates. At the sample endpoints the kernel weights are normalized over the available observations, as in \citet{Su2017} following \citet{Hong2005} and \citet[p.~31]{LiRacine2007}, and with local constant smoothing the resulting bias is of order $h$; Appendix~\ref{App:Boundary} removes this boundary bias. The empirical figures mark the interior interval used for the constancy test of Section~\ref{Sec:Constancy}.
\end{remark}

\subsection{Testing the Constancy of an Observable Factor Premium}
\label{Sec:Constancy}

We derive the null distribution of the $L^2$ statistic in~\eqref{eq:L2_statistic} and establish the validity of the
dependent multiplier bootstrap in~\eqref{npct:qstar}.
Beyond the
pointwise results of Section~\ref{sec:pointwise}, full-path
inference requires control of the estimation errors accumulated
over the evaluation interval and the dependence induced by
overlapping kernel windows.

Fix $j$ and let
$\widehat{\bm\theta}_{j\ell}$ denote the $j$-th row of
$\widehat{\bm\theta}_\ell$ as a column.
Let $L=b-a$. For any square-integrable function $g$ on
$\mathcal I$, define
$D_{\mathcal I}(g)=\frac{1}{L}\int_{\mathcal I} \bigl(g(u)-\bar g_{\mathcal I}\bigr)^2\,du$,
with $\bar g_{\mathcal I}=\frac{1}{L}\int_{\mathcal I} g(u)\,du$.
The population distance $D_{\mathcal I}(\lambda_{gj})$ is zero under the null
and strictly positive under a fixed alternative.

For the asymptotic analysis, write $n=Th$, $\tau_t=t/T$,
$w_{\ell t}=k((t-\ell)/n)$ and
$\Sigma_{\bm v}=\npctE(\bm v_t\bm v_t^{\prime})$.
For a random vector $Y$, let
$\|Y\|_p=(\npctE\|Y\|^p)^{1/p}$.
We impose the following additional assumptions.

\begin{assumption}\label{ass:path-model} Model and bandwidth.
Maintain Assumption~\ref{A:1} and the kernel conditions in Assumption~\ref{A:3}(i).
The number of pervasive factors is \(K\) for all kernel windows
centered in \(\mathcal I\), with \(K\) correctly specified and \(\Sigma_{\bm v}\) positive definite.
The kernel satisfies \(k\in C^1([-1,1])\) and \(k(-1)=k(1)=0\).
As \(N,T\to\infty\), \(h\to0\), \(Th^{3/2}\to\infty\), and
\(\sqrt T\,\tau_{NT}\to0\).
\end{assumption}

\begin{assumption}\label{ass:path-dependence} Score dependence and variance.
Let
\(\bm X_t=(\bm v_t^{\prime},z_{jt}\bm v_t^{\prime})^{\prime}\) and
\(\bm d(u)=(\bm\theta_j(u)^{\prime},\bm\gamma(u)^{\prime}\Sigma_{\bm v}^{-1})^{\prime}\).
The centered stationary process \(\bm X_t\) is causal in i.i.d.\ innovations (see \citet{Wu2005}),
with \(\|\bm X_0\|_4<\infty\) and \(\bm\Gamma_s=\npctE(\bm X_0\bm X_s^{\prime})\).
Replacing the time-zero innovation by an independent copy gives \(\bm X_s^{(0)}\). Assume
\(\sum_{s\ge0}\|\bm X_s-\bm X_s^{(0)}\|_4<\infty\) and
\(\sum_{s\in\mathbb Z}(1+|s|)^2\|\bm\Gamma_s\|<\infty\).
Each fourth-order component cumulant is absolutely summable over its three
free lags. With \(\bm\Omega=\sum_s\bm\Gamma_s\) and
\(\omega(u)=\bm d(u)^{\prime}\bm\Omega\bm d(u)\), assume \(\int_{\mathcal I}\omega(u)^2\,du>0\).
\end{assumption}

\Needspace{10\baselineskip}
\begin{assumption}\label{ass:path-expansion} First-stage expansions.
Let \((\bm A_\ell^{\prime},\bm C_\ell^{\prime})^{\prime}=n^{-1}\sum_t w_{\ell t}\bm X_t\).
There exist nonsingular local rotations \(H^{(\ell)}\) such that
\[
(H^{(\ell)})^{-1\prime }\widehat{\bm\gamma}_\ell=\bm\gamma(\tau_\ell)+\bm A_\ell+\bm e_{\gamma\ell}\quad\text{and}\quad H^{(\ell)}\widehat{\bm\theta}_{j\ell}=\bm\theta_j(\tau_\ell)+\Sigma_{\bm v}^{-1}\bm C_\ell+\bm e_{\theta\ell},
\]
where
\(\sup_{\ell\in\npctI}(\|\bm e_{\gamma\ell}\|_4+\|\bm e_{\theta\ell}\|_4)
\le C \tau_{NT}\).
\end{assumption}

\begin{assumption}\label{ass:path-score} Score estimation.
Let \(f_{\ell t}=w_{\ell t}\bm d(\tau_\ell)^{\prime}\bm X_t\) and
\(e_\ell:=\bigl(n^{-1}\sum_t(\widehat f_{\ell t}-f_{\ell t})^2\bigr)^{1/2}\).
The fitted score satisfies \(\widehat f_{\ell t}=0\) for \(|t-\ell|>n\), and
for some deterministic \(b_{NT}\to0\),
\(\sup_{\ell\in\npctI}\|e_\ell\|_4\le C b_{NT}\).
\end{assumption}

\begin{assumption}\label{ass:path-multiplier} Bootstrap multipliers.
Given the panel, let \(\xi\sim N(0,R_q)\) with
\((R_q)_{ts}=p((t-s)/q)\), where \(p\) is the Parzen taper; and let
\(\eta_T=q b_{NT}+q/\sqrt n+q^{-2}+n^{-1}=o(\sqrt h)\), with \(q\to\infty\) and \(q=o(n)\).
\end{assumption}

Assumption~\ref{ass:path-model} keeps the number of pervasive factors fixed
across windows; the condition $Th^{3/2}\to\infty$, together with the
dependence restrictions of Assumption~\ref{ass:path-dependence} (the
physical-dependence conditions of \citet{Wu2005}), allows us to apply the
quadratic-form limit of \citet[Lemma~A.5]{ZhangWu2012} to the leading
score $\bm d(u)^{\prime}\bm X_t$, whose long-run variance
$\omega(u)=\bm d(u)^{\prime}\bm\Omega\bm d(u)$ may vary with $u$ and satisfies
$\int_{\mathcal I}\omega(u)^2\,du>0$. Assumption~\ref{ass:path-expansion} bounds the $L^4$ norms of the two rotation-adjusted remainders
uniformly over evaluation dates; since the leading score contributes
$O_P((Th)^{-1/2})$, its average cross product with the remainder is
$O_P(\sqrt T\,\tau_{NT})$ at the $T\sqrt h$ scale, which explains why
Assumption~\ref{ass:path-model} requires $\sqrt T\,\tau_{NT}\to0$ while
the pointwise result of Theorem~\ref{thm:local-expansion} needs only
$\sqrt{Th}\,\tau_{NT}\to0$.

Assumptions~\ref{ass:path-score}
and~\ref{ass:path-multiplier} govern bootstrap calibration following
the dependent multiplier bootstrap of \citet{Shao2010}: estimating the
scores contributes $qb_{NT}$ to the covariance error, sampling
variation $q/\sqrt n$, the Parzen taper $q^{-2}$, and kernel-weight
shifts $n^{-1}$, and the restriction $\eta_T=o(\sqrt h)$ ensures the
error in matching the positive null mean is $o_P((T\sqrt h)^{-1})$.
Appendix Proposition~\ref{npct:firststage} verifies these
for the Gaussian panel of Appendix~\ref{app:gaussian}.

\Needspace{4\baselineskip}
\begin{theorem}\label{npct:thm}
Under Assumptions~\ref{ass:path-model}--\ref{ass:path-expansion} and the null hypothesis,
\[
 T\sqrt h\{Q_j-\npctB/(Th)\}\ \Rightarrow\ N(0,\npctV),
\]
where $\npctB=(R_k/L)\int_{\mathcal I}\omega(u)\,du$ and
$\npctV=(2J_k/L^2)\int_{\mathcal I}\omega(u)^2\,du$, with
$R_k=\int k(u)^2du$, $J_k=\int c_k(x)^2dx$ for
$c_k(x)=\int k(y)k(y+x)\,dy$, and
$\omega(u)=\bm d(u)^{\prime}\bm\Omega\bm d(u)$ from
Assumption~\ref{ass:path-dependence}. Under a fixed alternative satisfying
Assumptions~\ref{ass:path-model}--\ref{ass:path-expansion},
$Q_j\to_P D_{\mathcal I}(\lambda_{gj})$. Under Assumptions~\ref{ass:path-model}--\ref{ass:path-multiplier}, the bootstrap statistic obeys the same limit,
\[
 T\sqrt h\{Q_j^*-\npctB/(Th)\}\ \Rightarrow\ N(0,\npctV),
\]
conditionally in probability; consequently $\Pr(Q_j>c^*_{1-\alpha})\to\alpha$ under $H_0$ for each fixed $0<\alpha<1$, and the rejection probability tends to one under a fixed alternative.
\end{theorem}

Even under a constant premium, estimation noise contributes a positive mean $\npctB/(Th)$ to $Q_j$, with fluctuations of order $(T\sqrt h)^{-1}$ around it. Adjacent estimates share returns through overlapping windows, and the common multiplier sequence in~\eqref{npct:qstar} mimics the demeaning in $Q_j$. Appendix~\ref{app:path-proof} gives the proof.

\section{Simulation Studies}\label{Sec:Simulation}

\subsection{Simulation Design}\label{sec:simdgp}

We evaluate the finite-sample performance of NP3PE in estimating
time-varying risk premia and of the proposed $L^2$-distance-based
test in detecting departures from constancy. Asset loadings and observable-factor
exposures vary smoothly over time. Only the first latent factor carries a nonzero latent risk price.
At $u=t/T$, the risk premium on observable factor $j$ is
\[
    \lambda_{gj}(u)=\theta_{j1}(u)a(u)\quad\text{with}\quad a(u)=0.6+0.2\sin(2\pi u).
\]
We consider two constant premium paths and one time-varying alternative.
Setting $\theta_{j1}(u)=0$ gives a zero premium. An exposure of
$\theta_{j1}(u)=0.24/a(u)$ offsets the changes in the latent risk
price, keeping the premium constant at $0.24$. Under the alternative,
$\theta_{j1}(u)=0.4[1+0.3\sin(2\pi u)]$, so the exposure and the latent risk price move
together and the premium ranges from $0.112$ to $0.416$.

The benchmark design uses
$(T,N)\in\{(200,100),(500,250),(1000,500)\}$,
with $K=3$ latent factors and evaluation interval $\mathcal I=[0.2,0.8]$.
Motivated by the daily application, we also consider a long-panel
design with $(T,N)=(10{,}000,200)$, $K=7$, and $\mathcal I=[0.15,0.85]$.
The four additional latent factors carry zero risk prices, leaving
the true premium paths unchanged.

For path estimation and constancy testing, we fix $K$ at its true
value and consider two target factors sharing the same true premium
path but subject to distinct idiosyncratic shocks. Under the alternative,
these are the first two of the $20\%$ of factors that have nonzero premia. We estimate their
premia at every date in $\mathcal I$ using the Epanechnikov kernel and bandwidth
$h=T^{-1/3}$. We test each path for constancy at the $5\%$ significance
level using the dependent multiplier bootstrap with 999 Parzen multiplier draws per panel.

For pointwise inference and simultaneous factor screening, we
consider $D\in\{50,100\}$ observable factors in the benchmark
design and $D\in\{150,200\}$ in the long-panel design.
In the all-null configuration, all observable factors have zero
risk premia. In the mixed configuration, $20\%$ of the observable factors
have time-varying risk premia following the alternative specified
above, while the remaining $80\%$ have zero risk premia.
Appendix~\ref{app:simulation} provides further details.

\subsection{Estimation of Time-Varying Risk Premia}

\begin{figure}[!htbp]
    \centering
    \includegraphics[width=0.95\textwidth]
    {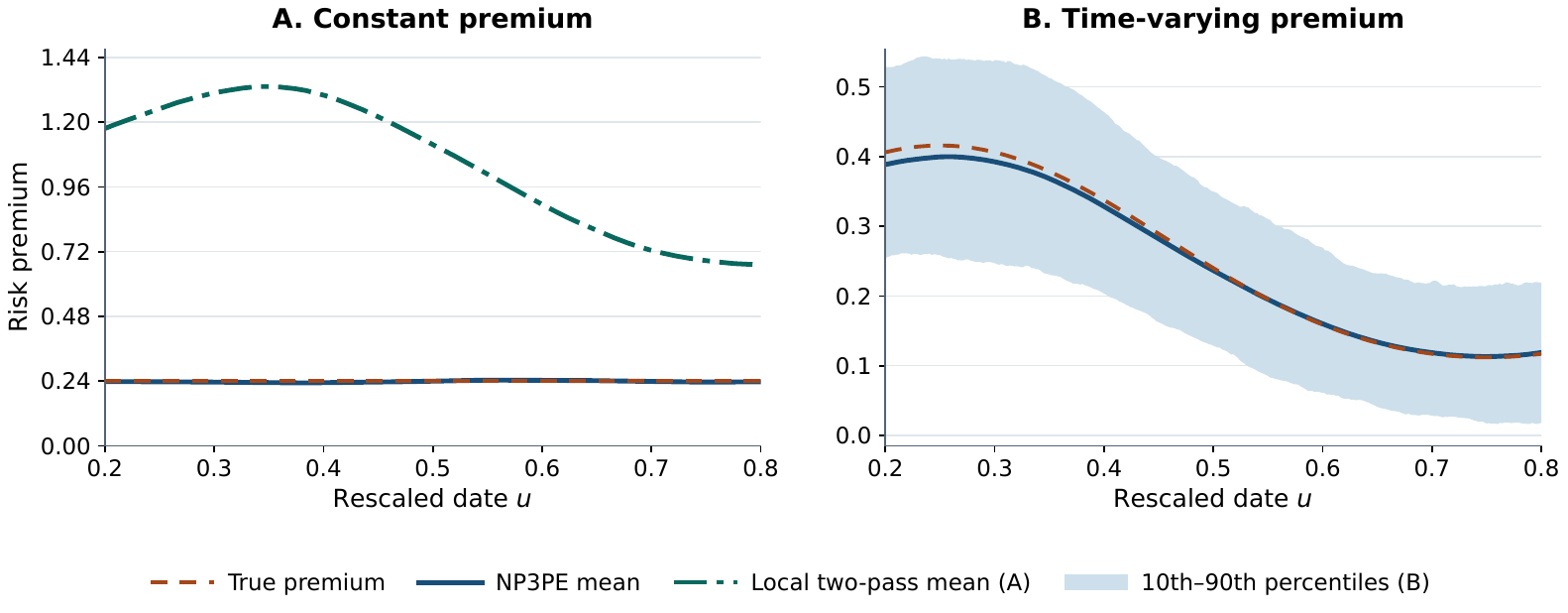}

    \caption{Estimating Constant and Time-Varying Risk Premia}
    \label{fig:simpath}

    \begin{minipage}{0.97\textwidth}
    \footnotesize
    \textit{Notes.} Panel A compares the Monte Carlo means of
    NP3PE and the local two-pass estimator under a constant
    risk premium, averaging over the two target factors within
    each replication. Panel B reports the Monte Carlo mean of
    NP3PE for a representative factor with a time-varying risk
    premium. The shaded region spans the pointwise 10th and
    90th percentiles of the estimates across replications.
    Both panels are based on 1,000 independent replications.
Both panels use $(T,N)=(500,250)$ and an Epanechnikov kernel with
$h=T^{-1/3}$ and $K=3$ latent factors; the true premium is $0.24$ in
Panel A.
    \end{minipage}
\end{figure}

We first assess path estimation. Figure~\ref{fig:simpath} illustrates the finite-sample performance of NP3PE for $(T,N)=(500,250)$. Panel A compares NP3PE with
a local two-pass estimator under a constant risk premium of $0.24$.
Although both the observable-factor exposure and the latent risk
price vary over time, the mean NP3PE estimate remains close to
the true constant premium. In contrast, the mean local two-pass
estimate falls from $1.2497$ at $u=0.25$ to $0.6866$ at $u=0.75$.
Noise in the observable factor attenuates first-pass loadings by
an amount that varies with exposure, inducing variation in the
second-pass slope (Appendix~\ref{app:local-two-pass}).
The path RMSE is $0.0934$ for NP3PE and $0.9492$ for the local
two-pass estimator, a factor of ten larger.

Panel B shows that NP3PE closely tracks the time-varying risk
premium throughout the evaluation interval. The mean estimate is $0.400$ at the peak and $0.113$ at the trough, against true values of $0.416$ and $0.112$.

Appendix Table~\ref{tab:time_varying_estimation} in
Appendix~\ref{app:pointwise-sim} reports the pointwise estimation
accuracy and coverage probabilities of the nominal $95\%$
confidence intervals. In the mixed configuration with $D=100$,
the RMSE at $u=0.25$ decreases from $0.126$ to $0.070$
as the panel grows from $(200,100)$ to $(1000,500)$, while
coverage improves from $90.15\%$ to $93.46\%$, remaining slightly
below the nominal $95\%$ level in the benchmark panels, a deficit
reflecting finite-sample smoothing bias that shrinks with the
panel size. In the
long-panel design, coverage ranges from $94.25\%$ to $94.82\%$
across all evaluation dates and configurations.

\subsection{Testing the Constancy of Risk Premia}

Table~\ref{tab:full_path_size_power} reports the empirical size
and power of the proposed $L^2$-distance-based test, together with the path RMSE
under the time-varying alternative. The path RMSE
is the square root of the mean squared estimation error over all
evaluation dates, both target factors, and all replications.

\begin{table}[htbp]
\centering
\small
\caption{Path Estimation and the Size and Power of the Constancy Test}
\label{tab:full_path_size_power}
\begin{tabular}{lcccc}
\toprule
$(T,N)$ & Path RMSE & \multicolumn{2}{c}{Size} & Power \\
\cmidrule(lr){3-4}
& & $\lambda_g=0$ & $\lambda_g=0.24$ & \\
\midrule
\multicolumn{5}{l}{\textit{Panel A. Benchmark design}}\\
$(200,100)$ & 0.1281 & 7.08 (0.45) & 7.20 (0.48) & 31.40 (1.29) \\
$(500,250)$ & 0.0945 & 5.88 (0.42) & 5.53 (0.41) & 58.30 (1.36) \\
$(1000,500)$ & 0.0723 & 6.05 (0.41) & 5.78 (0.42) & 82.70 (1.04) \\
\midrule
\multicolumn{5}{l}{\textit{Panel B. Long-panel design}}\\
$(10,000,200)$ & 0.0340 & 6.30 (0.59) & 6.25 (0.65) & 100.00 (0.00) \\
\bottomrule
\end{tabular}

\par\smallskip
\begin{minipage}{0.97\linewidth}
\footnotesize
\textit{Notes.} Rejection rates in percent at the nominal $5\%$ level, with panel-level Monte Carlo standard errors in parentheses; each cell uses 1,000 independent panels except the Panel A size estimates (2,000), with 999 bootstrap draws per panel. $K=3$ in the benchmark design and $K=7$ in the long-panel design; $\lambda_g$ is the factor premium; the exposure $0.24/a(u)$ gives $\lambda_g=0.24$; the constancy test uses a Parzen multiplier bandwidth $q=5,6,7,9$ for $T=200,500,1000,10{,}000$, respectively. All designs use an Epanechnikov kernel with $h=T^{-1/3}$; the evaluation intervals are $\mathcal I=[0.2,0.8]$ (benchmark) and $[0.15,0.85]$ (long panel), and path RMSE is in observed-factor premium units.
\end{minipage}
\end{table}

In the benchmark design, the smallest panel shows mild oversizing
($7.08\%$ and $7.20\%$), reflecting the bootstrap calibration error
at small $T$, while the two larger designs have
rejection rates between $5.53\%$ and $6.05\%$; path RMSE falls and
power rises from $31.4\%$ to $82.7\%$ as the panel grows against
the same time-varying alternative. In the long-panel design, path
RMSE falls further, the empirical sizes remain modestly above the nominal $5\%$ under
both constant premia, and power reaches $100\%$.

Appendix~\ref{app:screen-sim} reports additional results on
simultaneous factor screening.
In the long-panel design with $D=200$, the feasible $\mathrm{dBY}^{2}$
procedure achieves an FDR of $2.00\%$ under the all-null
configuration and $4.40\%$ under the mixed
configuration, with power reaching $100\%$. In the benchmark
designs with $D=100$, the all-null FDR falls from $11.10\%$ to $5.20\%$ as
the panel grows, approaching the nominal $5\%$ level.


\section{Empirical Application}\label{Sec:Application}

\subsection{Data and Implementation}

We estimate risk premia for four tradable factors and two nontradable
factors in the US equity market. Our main panel contains daily excess
returns on 192 portfolios from Kenneth French's Data Library over
14,600 trading days from January 1965 through December 2022. It
comprises seven sets of 25 characteristic-sorted portfolios and 17
industry portfolios. For the monthly comparison, we use 202
portfolios over the same years, taking the monthly returns as
supplied, without deducting the risk-free rate.

The tradable portfolios are the market, size (SMB), momentum, and
illiquidity (Amihud). French's data provide SMB and the market
excess return. We add the risk-free rate to the latter to obtain
the total market return. The daily momentum portfolio and the
long--short portfolio sorted on the illiquidity measure of
\citet{Amihud2002} come from the Open Source Asset Pricing database
of \citet{Chen2022}. The monthly comparison uses French momentum.

The two nontradable risks capture shocks to aggregate volatility and
intermediary capital. Following the first-difference approach of
\citet{Ang2006b}, we measure volatility shocks by the change in the
modern Cboe Volatility Index ($\Delta\mathrm{VIX}$) between consecutive
equity trading days. For intermediary capital risk, we use the daily
innovations in the intermediary capital ratio of
\citet[henceforth HKM]{He2017}.

The daily change in the VIX is usable from December 1997 and the
daily HKM capital shock from January 2, 2008 (3,777
trading days); each factor's constancy test uses the central 70\%
of its own sample.

Daily returns give more observations per local
fit \citep{AngKristensen2012,SavorWilson2014}. We fix
$K=7$ at the daily frequency, following the empirical specification
of \citet{Giglio2021}; the monthly path fixes $K=7$, the modal selection of the local
information criterion (Appendix~\ref{Sec:FactorNum}), with
the maximum selection ($K=8$) as a robustness check. We use an Epanechnikov kernel with
$h=T^{-1/3}$, where $T$ is the
length of each factor's estimation sample.

We evaluate the daily estimates over $\mathcal I=[0.15,0.85]$,
leaving room for the local estimation and demeaning windows at
every evaluation date.
For the four tradable portfolios, the interval runs from October 1973
through April 2014. Appendix~\ref{app:daily-trim} compares three
trimming fractions. The monthly analysis and the benchmark simulations use
$\mathcal I=[0.2,0.8]$; the long-panel design uses
$\mathcal I=[0.15,0.85]$.

\subsection{Estimated Risk Premium Paths}

\begin{figure}[!htbp]
\centering
\includegraphics[width=0.8\linewidth]{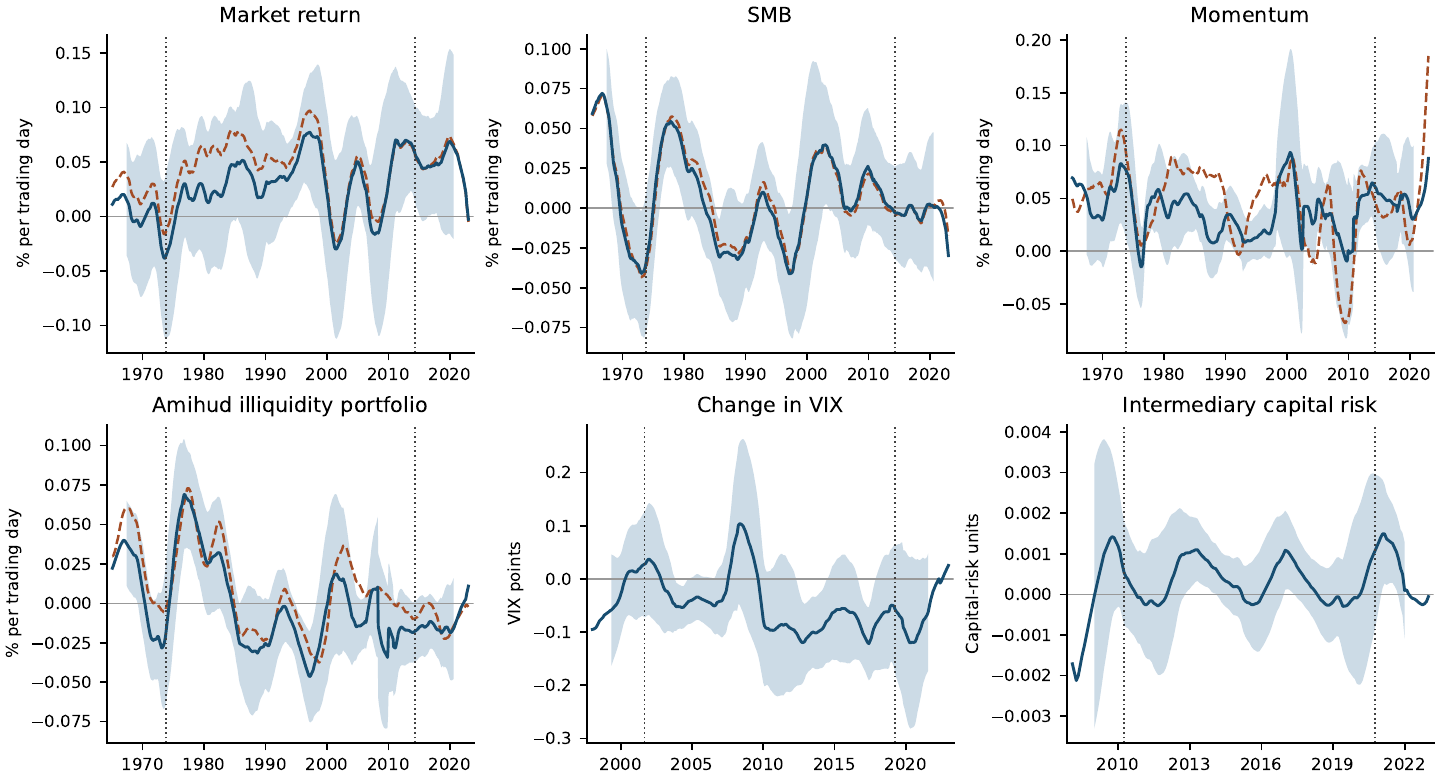}
\caption{Daily Estimates of Risk Premia}\label{fig:dayconstant}
\begin{minipage}{.96\linewidth}
\footnotesize\textit{Notes.} Solid lines show the last available
daily NP3PE estimate in each month. Dashed lines show local mean
returns for the four tradable portfolios, using the total return for
the market. Shading gives pointwise 95\% confidence intervals at
interior dates based on Bartlett HAC standard errors. Dotted lines
mark the central 70\% of each estimation sample. The constancy test
uses every trading day in this interval. All estimates use $K=7$
latent factors and an Epanechnikov kernel with $h=T^{-1/3}$. Units
are percent per day for tradable portfolios, VIX points for
volatility, and the capital-ratio's own units for intermediary
capital risk. Period averages: the Amihud premium is 2.39 basis
points per day in 1973--1987 and $-2.14$ in 1987--2000; the momentum
premium is 3.93 against a local mean return of 5.80 in 1973--1987
and 3.40 against 1.77 in 2000--2014; the volatility premium
averages $-0.047$ VIX points and is negative on 82\% of evaluation
days.
\end{minipage}
\end{figure}

Figure~\ref{fig:dayconstant} shows how the six estimated premia
evolve over time. The market premium rises to a peak in the late
1990s, falls below zero after the dot-com boom, and recovers in the
mid-2000s. A second decline around the global financial crisis gives
way to a recovery in the early 2010s.

The size and illiquidity premia share several turning points.
Both estimates are positive in the late 1970s and early
1980s and turn negative in the second half of the 1980s---for the
size premium, a well-documented weakening \citep{vanDijk2011}---and
reach another trough in the late 1990s, when the market premium is
near its peak. Both rebound in the early 2000s. By the end of the
evaluation interval, the SMB estimate is close to zero and the
Amihud estimate is negative. For the Amihud portfolio, the estimated
premium averages 2.39 basis points per day in the first third of
the interval (1973--1987) and $-2.14$ in the middle third
(1987--2000). This decline is consistent with the long-run decline
of the liquidity premium documented by
\citet{BenRephaelKadanWohl2015}.

Momentum illustrates how the gap between the estimated
premium and the local mean return changes over time.
\citet[Table~B1]{Giglio2021} report a static three-pass
estimate of 49 basis points per month against an average
return of 69 basis points per month. In our daily sample, the ordering reverses
across periods: in 1973--1987 the estimated premium averages 3.93
basis points per day, compared with a local mean return of 5.80
basis points per day, and in 2000--2014 the corresponding averages
are 3.40 and 1.77 basis points per day
(Figure~\ref{fig:dayconstant}). The gap is widest
around 2009, when the local mean return turns sharply
negative, consistent with the momentum crash documented
by \citet{DanielMoskowitz2016}.

For tradable factors measured in excess returns, the zero-alpha restriction in Section~\ref{Sec:Model Setup} is $c_{jt}=\bm\theta_{jt}^{\prime}\bm\gamma_t$. The comparison between the estimated premium and the local mean return in Figure~\ref{fig:dayconstant} therefore provides a diagnostic check of this restriction; the gap estimates the pricing error $\alpha_{jt}$. 

For the two nontradable risks, the return panel allows us to estimate
the compensation, $\bm\theta_t\bm\gamma_t$, for the component of each risk that is spanned by the latent factors, which equals the expected excess return of the corresponding mimicking portfolio. The
estimated volatility premium averages $-0.047$ VIX points and is
negative on 82\% of the evaluation days. It remains negative
throughout the final third of the interval (May 2013--March 2019).
Under the spanning interpretation, the negative sign is consistent with, but does not by itself establish, investors accepting lower
expected returns on stocks that hedge increases in aggregate
volatility \citep{Ang2006b}.

\citet[Table~3, Panel~B]{He2017} report a correlation of
0.78 between quarterly market excess returns and
intermediary capital shocks over 1970Q1--2012Q4.
A strong correlation between factor realizations does
not necessarily imply that their risk premia move
together over time. We therefore examine the comovement
of the estimated premia for market risk and intermediary
capital risk.

We estimate the market, HKM, and volatility premia jointly on
the 3,777 trading days shared by the three series, using the same
test portfolios, locally estimated latent components, and
bandwidth. Over the 2,644 common evaluation
days from April 2010 through September 2020, the correlation between
daily total market returns and capital shocks is 0.79 and that
between their estimated premia is 0.77; the estimated volatility
premium moves oppositely, with correlations of $-0.93$ and $-0.71$ with the market and HKM premia, respectively. All three signs persist
across the samples and trimming fractions in
Appendix Table~\ref{tab:common-premia}, Panel~A.

\subsection{Constancy Tests in the Data}

To assess the fluctuations in Figure~\ref{fig:dayconstant}, we test
whether each premium equals an unknown constant throughout its
evaluation interval. The $L^2$-distance-based statistic averages the squared
deviations of the estimated premium from its interval mean. We
use the dependent multiplier bootstrap to obtain critical values.

Table~\ref{tab:monthlyconstant} reports the results. At the 5\%
level, the individual daily tests reject constancy for SMB
($p=0.0225$) and the Amihud portfolio ($p=0.0027$). Only the Amihud
rejection survives Holm adjustment across the six daily tests
($p=0.0162$). The monthly $p$-values are 0.0001 for Amihud and
0.0524 for SMB. Both individual daily tests reject under all three trimming
fractions in Appendix~\ref{app:daily-trim}, which also reports
the separate library-wide comparison.

\begin{table}[!htbp]
\centering
\small
\caption{Tests of a Constant Factor Premium}\label{tab:monthlyconstant}
\begin{tabular}{lrr}
\toprule
Factor & Daily (15\% trim) & Monthly (20\% trim)\\
\midrule
Market return & 0.7075 & 0.3781\\
SMB & 0.0225 & 0.0524\\
Momentum & 0.4042 & 0.5147\\
Amihud illiquidity portfolio & 0.0027 & 0.0001\\
Change in VIX & 0.2608 & ---\\
Intermediary capital risk & 0.7507 & 0.1393\\
\bottomrule
\end{tabular}\par\smallskip
\begin{minipage}{.94\linewidth}
\footnotesize\textit{Notes.} Entries are unadjusted $p$-values
for the null hypothesis of a constant premium at an unknown level. Each test
uses $K=7$ and 9,999 bootstrap draws with Parzen multipliers.
The indicated fraction is trimmed from each end of the sample.
A dash denotes an unavailable monthly estimate. Each test uses an
Epanechnikov kernel with $h=T^{-1/3}$ and the Bartlett HAC and
Parzen multiplier lags of Appendix Table~\ref{tab:coverage},
which gives the evaluation dates and the Holm adjustments for the
six tests at each frequency.
\end{minipage}
\end{table}

The estimated market and HKM premia move together on their common
April 2010--September 2020 interval, but the deviations of each
path from its mean are small relative to estimation uncertainty.
Both $L^2$-distance-based statistics fall below their 95\% bootstrap critical
values (market $p=0.9576$, HKM $p=0.7507$, Appendix
Table~\ref{tab:common-premia}, Panel~B). The market $p$-value of 0.7075 in
Table~\ref{tab:monthlyconstant} uses the longer market sample.

\subsection{Calendar-Time Evidence for Nonzero Premia}\label{Sec:Application_Screening}

We examine how many factors have a premium distinguishable
from zero on a given day. The daily factor library comprises
212 long--short portfolios from the Open Source Asset Pricing
database of \citet{Chen2022}. A portfolio is eligible at date $t$ if its returns are available
throughout the local estimation and demeaning windows. We test all eligible
portfolios each day using $\mathrm{dBY}^{2}$ at 5\% with the joint
Bartlett HAC correlation matrix. The daily family ranges from 144 to 210 portfolios.
Appendix Proposition~\ref{Prop:FDR} establishes asymptotic control of the
false discovery rate at a fixed interior date.

\begin{figure}[!htbp]
\centering
\includegraphics[width=0.78\linewidth]{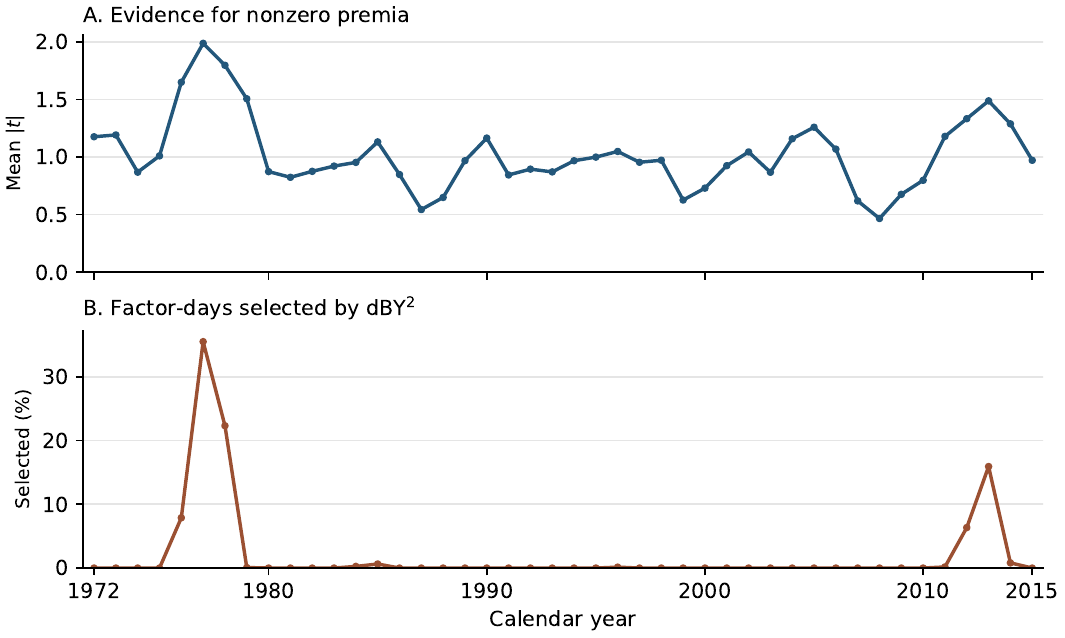}
\caption{Calendar-Time Variation in Evidence for Nonzero Factor Premia}\label{fig:zoo_calendar}
\begin{minipage}{.95\linewidth}
\footnotesize\textit{Notes.} Panel A reports the annual mean of
the absolute daily $t$-statistics. Panel B reports the annual
percentage of factor-days selected by $\mathrm{dBY}^{2}$. We test
all eligible factors each day and then compute both summaries for
the same 143 portfolios. Each test uses $K=7$,
$h=T^{-1/3}$, and a Bartlett HAC lag of $\lceil 2(Th)^{1/4}\rceil$.
\end{minipage}
\end{figure}

Figure~\ref{fig:zoo_calendar} follows the 143 portfolios
eligible on all 11,100 trading days from 1972 through 2015. The
1972--2015 window is dictated by the monthly frequency, whose
one-sided local window of about $6.5$ years ($T^{2/3}$ months at
$T=696$) confines evaluation to the interior of the 1965--2022
sample; retaining complete calendar years for the annual summaries
then leaves 1972--2015, which the daily screen adopts for
cross-frequency comparability. The figure reports the
mean absolute $t$-statistic and the share of factor-days for which
we reject the null of a zero premium.

Evidence for nonzero premia is strongest in the late 1970s: the
mean absolute $t$-statistic is 1.34 in 1972--1980, and the selected
share peaks at 35.49\% in 1977. The mean absolute $t$-statistic
falls to about 0.89 in each of the next three decades. In 2001--2010,
the procedure selects none of the 359,645 factor-days. In 2011--2015,
the mean absolute $t$-statistic rises to 1.25 and the selected share
reaches 4.64\% (8,355 of 179,894 factor-days). For momentum, the
daily procedure rejects a zero premium on 544 of the 1,258 trading
days in 2011--2015.\footnote{
This count is obtained by summing the daily rejection
indicators for the \texttt{Mom12m} portfolio after applying
$\mathrm{dBY}^{2}$ at the 5\% level across all eligible
portfolios on each trading day.} A persistent premium can generate repeated
rejections of zero even when the path test does not reject
constancy, as for momentum over October 1973--April 2014
($p=0.4042$).

Among the 136 portfolios common to the daily and monthly samples,
both frequencies show weak evidence in the 2000s and a recovery
in the early 2010s. The largest contrast occurs in 1981--1990,
when the selected share is 8.41\% at the monthly frequency and
0.10\% at the daily frequency (Appendix~\ref{app:matched-zoo}).
The two frequencies differ in both the calendar span of the
estimation window and the panel of test assets.

The zero selections in the 2000s parallel the documented decline
in the predictive content of stock characteristics \citep{Green2017}
and the attenuation of anomaly returns \citep{ChoyLewisTan2023}. In
our fixed set of 143 portfolios, evidence for nonzero premia
reemerges in the early 2010s, though well below its late-1970s
level---a partial recovery in contrast to that attenuation.

\section{Conclusion}\label{Sec:Conclusion}
We estimate the premium for exposure to an observable factor
when some priced factors are unobserved. The three passes allow both exposures and latent risk prices to vary
over time. The product of their estimates gives a premium in
the observable factor's own units. For a tradable factor measured in excess returns, this premium equals its expected excess return under the zero-alpha restriction $c_{jt}=\bm\theta_{jt}^{\prime}\bm\gamma_t$; for a nontradable risk it equals the expected excess return of the mimicking portfolio spanned by the latent factors. We can compare this premium across
dates without aligning the estimated latent factors.

Pointwise inference measures the uncertainty about that premium
at a given date, and the $L^2$-distance-based test asks whether a
single level describes it over an interval; a dependent multiplier
bootstrap accounts for the overlap of local windows and the
estimation of the common level. We establish asymptotic size control
and consistency against fixed alternatives.

In daily US equity data, individual tests reject constancy for
SMB and the Amihud illiquidity portfolio, though only the Amihud
rejection survives Holm adjustment across the six factors. Among 143
continuously observed portfolios, the daily screen selects no
factor-days in 2001--2010 and 4.64\% in 2011--2015, so the evidence
for nonzero premia is weak in the 2000s and partially recovers in
the early 2010s.

\clearpage
\singlespacing
\pdfbookmark[0]{References}{np.references}
\bibliography{reference_new}

\clearpage
\setstretch{1.15}
\setcounter{table}{0}
\setcounter{figure}{0}
\renewcommand{\thetable}{S\arabic{table}}
\renewcommand{\thefigure}{S\arabic{figure}}
\renewcommand{\theHtable}{supp.\arabic{table}}
\renewcommand{\theHfigure}{supp.\arabic{figure}}
\pdfbookmark[0]{Online Supplement}{np.supplement}
\supplementtitle{Online Supplement to \\
\large\textbf{Time-Varying Asset Pricing Models with Omitted Factors: Nonparametric Estimation and Testing}}
  {Jianhua Mei, Thomas T. Yang, and Yonghui Zhang}
  {December 29, 2026}
\vspace{-2em}
\noindent This supplement contains the proofs of the main results and the additional simulation and empirical results referenced there. Appendix~\ref{app:pointwise} proves the pointwise estimation and inference results, Appendix~\ref{App:Boundary} develops the boundary-point estimation and inference theory, Appendix~\ref{app:path} proves the full-path constancy test, Appendix~\ref{Sec:FactorNum} determines the number of latent factors and establishes the consistency of the selection rule, and Appendix~\ref{Sec:Screening} develops the multiple-testing procedure and its asymptotic false discovery rate control. The final two appendices collect the simulation details and the additional empirical results, including the sensitivity analyses. References to results of the main text retain the main text's numbering.

\appendix

\section{Pointwise Estimation and Inference}\label{app:pointwise}
\subsection{Local Scores and Feasible Covariance Estimation}\label{Sec:Feasible Inference}
\noindent\emph{Notation.}
\begin{itemize}
    \item \emph{Kernel and local averages:} $k_{h, t\ell} = \frac{1}{h}k\left(\frac{t-\ell}{Th}\right)$ is the rescaled kernel, $w_{h, t\ell} = k_{h, t\ell} / \sum_{s=1}^{T}k_{h, s\ell}$ the normalized local weight, $\bar{x}_{\ell} = \sum_{t=1}^{T} w_{h, t\ell} x_{t}$ the local kernel-weighted average of $x_{t}$ around $\ell$, and $\dot{x}_{t} = x_{t} - \bar{x}_{t}$ the locally demeaned variable.

    \item \emph{Rates:} throughout, $\tau_{NT}:=N^{-1}+T^{-1}h^{-1}+h^{2}$.

    \item \emph{PCA and latent factor innovations:} $\bm S_{NT}^{(\ell)}$ is the $K \times K$ diagonal matrix of the $K$ largest eigenvalues of the locally demeaned covariance matrix $\frac{1}{NT}\dot{\bm R}^{(\ell)}\dot{\bm R}^{(\ell)\prime }$, and $\widehat{\bm V}^{(\ell)}$ is the corresponding $T \times K$ eigenvector matrix normalized so that $\frac{1}{T}\widehat{\bm V}^{(\ell)\prime }\widehat{\bm V}^{(\ell)} = \mathbb{I}_K$.

    \item \emph{Rotation and approximation:} the local rotation matrix is
    \[
    H^{(\ell)} = \left(\frac{1}{N}\bm\beta_\ell^{\prime}\bm\beta_\ell\right) \left(\frac{1}{T}\bm V^{(\ell)\prime }\widehat{\bm V}^{(\ell)}\right) \left(\bm S_{NT}^{(\ell)}\right)^{-1},
    \]
    and $\bm{D}(t,\ell) = (\bm{d}_{1}(t,\ell),\dots,\bm{d}_{N}(t,\ell))^{\prime}$ with $\bm{d}_{i}(t,\ell) = \beta_{it} - \beta_{i\ell}$.

    \item \emph{Cumulants:} let $\mathrm{cum}(\cdot)$ denote the joint cumulant. For zero-mean variables, the fourth-order moment decomposes into the fourth-order cumulant plus products of second moments; for any indices $i,j$ and times $t,s,u,v$,
    \begin{align*}
    \mathbb E[v_{i,t}v_{j,s}v_{i,u}v_{j,v}] =\;& \mathrm{cum}(v_{i,t},v_{j,s},v_{i,u},v_{j,v}) \notag \\
    &+\mathbb E[v_{i,t}v_{j,s}]\mathbb E[v_{i,u}v_{j,v}]
    +\mathbb E[v_{i,t}v_{i,u}]\mathbb E[v_{j,s}v_{j,v}]
    +\mathbb E[v_{i,t}v_{j,v}]\mathbb E[v_{j,s}v_{i,u}].
    \end{align*}

\end{itemize}

As stated in Assumption~\ref{A:6} of the main text, the true asymptotic covariance matrix $\Pi^{(\ell)}$ is partitioned as:
\begin{equation}
\Pi^{(\ell)}=\begin{pmatrix}\Pi_{11,\ell} & \Pi_{12,\ell}\\
\Pi_{21,\ell} & \Pi_{22,\ell}
\end{pmatrix}, \label{eq:Pi_l}
\end{equation}
with $\Pi_{12,\ell}=\Pi_{21,\ell}^{\prime }$. Assuming the limits exist, the block matrices are the limits of their respective weighted long-run covariances:
\begin{align*}
\Pi_{11,\ell} & =\lim_{T\to\infty}\frac{h}{T}\mathbb E\Bigg[\left(\sum_{t=1}^{T}k_{h,t\ell}\operatorname{vec}(\bm{z}_{t}\bm{v}_{t}^{\prime})\right)\left(\sum_{s=1}^{T}k_{h,s\ell}\operatorname{vec}(\bm{z}_{s}\bm{v}_{s}^{\prime})\right)^{\prime}\Bigg],\\
\Pi_{22,\ell} & =\lim_{T\to\infty}\frac{h}{T}\mathbb E\Bigg[\left(\sum_{t=1}^{T}k_{h,t\ell}\bm{v}_{t}\right)\left(\sum_{s=1}^{T}k_{h,s\ell}\bm{v}_{s}\right)^{\prime}\Bigg],\\
\Pi_{12,\ell} & =\lim_{T\to\infty}\frac{h}{T}\mathbb E\Bigg[\left(\sum_{t=1}^{T}k_{h,t\ell}\operatorname{vec}(\bm{z}_{t}\bm{v}_{t}^{\prime})\right)\left(\sum_{s=1}^{T}k_{h,s\ell}\bm{v}_{s}\right)^{\prime}\Bigg].
\end{align*}
The unnormalized kernel sums in these limits are asymptotically equivalent to the normalized weights of $\bar{\bm v}_{\ell}$ in Assumption~\ref{A:6}, since $\sum_r k_{h,r\ell}\to1$.

Throughout this section $\ell$ is a fixed interior point and $K=K_{\ell}$ is
the true number of factors at $\ell$. All quantities below are expressed in
the local coordinate system induced by the rotation matrix $H^{(\ell)}$ of
Theorem~\ref{thm:local-expansion}: $\widehat{\bm\gamma}_{\ell}$ estimates
$H^{(\ell)\prime }\bm\gamma_{\ell}$, $\widehat{\bm{\theta}}_{\ell}$ estimates
$\bm{\theta}_{\ell}(H^{(\ell)})^{-1\prime }$, and the $t$-th row of
$\widehat{\bm{V}}^{(\ell)}$, written $\widehat{\bm{v}}_{t}^{(\ell)}$ ($K\times1$),
estimates $H^{(\ell)\prime }k_{h,t\ell}^{1/2}\bm{v}_{t}$. Let
$\dot{\bm{g}}_{t}^{(\ell)}:=k_{h,t\ell}^{1/2}\dot{\bm{g}}_{t}$ denote the
$t$-th row of $\dot{\bm{G}}^{(\ell)}$ (a $D\times1$ vector) and define the
local residuals
\begin{equation}
\widehat{\bm{z}}_{t}^{(\ell)}:=\dot{\bm{g}}_{t}^{(\ell)}-\widehat{\bm{\theta}}_{\ell}\widehat{\bm{v}}_{t}^{(\ell)},
\quad t=1,\dots,T.\label{eq:zhat}
\end{equation}
Stack the two components that drive the leading term of Theorem
\ref{thm:local-expansion} into the $(DK+K)\times1$ vector
\begin{equation}
\widehat{\bm{\xi}}_{t}^{(\ell)}:=\begin{pmatrix}\widehat{\bm{a}}_{t}^{(\ell)}\\ \widehat{\bm{b}}_{t}^{(\ell)} \end{pmatrix}\text{ with }\widehat{\bm{a}}_{t}^{(\ell)}:=\operatorname{vec}\big(\widehat{\bm{z}}_{t}^{(\ell)}\widehat{\bm{v}}_{t}^{(\ell)\prime }\big) \text{ and }\widehat{\bm{b}}_{t}^{(\ell)}:=k_{h,t\ell}^{1/2}\widehat{\bm{v}}_{t}^{(\ell)}.\label{eq:xihat}
\end{equation}
$\widehat{\bm{a}}_{t}^{(\ell)}$ already carries the weight
$k_{h,t\ell}$ (both $\widehat{\bm{z}}_{t}^{(\ell)}$ and $\widehat{\bm{v}}_{t}^{(\ell)}$
carry $k_{h,t\ell}^{1/2}$), and $\widehat{\bm{b}}_{t}^{(\ell)}$ carries
$k_{h,t\ell}$ by construction, so that $T^{-1}\sum_{t}\widehat{\bm{\xi}}_{t}^{(\ell)}$
is the sample analogue of the vector
$\big(\operatorname{vec}(T^{-1}\bm{Z}^{(\ell)\prime }\bm{V}^{(\ell)})^{\prime},\,\bar{\bm{v}}_{\ell}^{\prime}\big)^{\prime}$
in Assumption~\ref{A:6}, up to the rotation $H^{(\ell)}$.

The Newey--West \citep{Newey1987} estimator of the local long-run covariance is
\begin{equation}
\widehat{\Pi}^{(\ell)}:=\frac{h}{T}\left[\sum_{t=1}^{T}\widehat{\bm{\xi}}_{t}^{(\ell)}\widehat{\bm{\xi}}_{t}^{(\ell)\prime }+\sum_{m=1}^{q_L}w_{m}\sum_{t=m+1}^{T}\Big(\widehat{\bm{\xi}}_{t}^{(\ell)}\widehat{\bm{\xi}}_{t-m}^{(\ell)\prime }+\widehat{\bm{\xi}}_{t-m}^{(\ell)}\widehat{\bm{\xi}}_{t}^{(\ell)\prime }\Big)\right],\label{eq:Pihat}
\end{equation}
with Bartlett weights $w_{m}:=1-m/(q_L+1)$,
partitioned conformably into $\widehat{\Pi}_{11,\ell}$ ($DK\times DK$),
$\widehat{\Pi}_{12,\ell}=\widehat{\Pi}_{21,\ell}^{\prime}$ ($DK\times K$) and
$\widehat{\Pi}_{22,\ell}$ ($K\times K$). With
\begin{equation}
\widehat{\bm W}_{\ell}:=\big(\widehat{\bm\gamma}_{\ell}^{\prime}\otimes\mathbb{I}_{D},\;\widehat{\bm{\theta}}_{\ell}\big)\quad(D\times(DK+K)),\label{eq:What}
\end{equation}
the feasible variance estimator is
\begin{equation}
\widehat{\Phi}_{\ell}:=\widehat{\bm W}_{\ell}\widehat{\Pi}^{(\ell)}\widehat{\bm W}_{\ell}^{\prime}.
\label{eq:Phihat}
\end{equation}
The full quadratic form retains both cross-covariance blocks and all
off-diagonal entries.

\begin{remark}[Local coordinates and $\Sigma_{\bm{v}}$]\label{Rem:LocalCoord}
\emph{The PCA normalization and Lemma~\ref{Lemma:2}(ii) imply
$H^{(\ell)}H^{(\ell)\prime }\to_P\Sigma_{\bm{v}}^{-1}$, so the
rotation absorbs $\Sigma_{\bm{v}}^{-1}$ and no separate estimate is needed.
All covariance blocks must use the same local-PCA output at $\ell$;
mixing factors estimated in different local coordinate systems would
invalidate the rotation cancellation.}
\end{remark}

\subsection{The Joint Covariance Across Factors}

The estimator (\ref{eq:Phihat}) is a $D\times D$ matrix, and the screening
procedure of Section~\ref{Sec:Screening} uses it in full. For computation,
(\ref{eq:Phihat}) is the long-run variance of a single $D$-dimensional
series: with
\begin{equation}
\widehat{\bm{s}}_{t}^{(\ell)}:=\widehat{\bm{z}}_{t}^{(\ell)}\big(\widehat{\bm{v}}_{t}^{(\ell)\prime }\widehat{\bm\gamma}_{\ell}\big)
+\widehat{\bm{\theta}}_{\ell}\,k_{h,t\ell}^{1/2}\widehat{\bm{v}}_{t}^{(\ell)}
=\widehat{\bm W}_{\ell}\widehat{\bm{\xi}}_{t}^{(\ell)},\quad t=1,\dots,T,
\label{eq:s_series}
\end{equation}
$\widehat{\Phi}_{\ell}$ equals the Newey--West estimator (\ref{eq:Pihat})
applied to $\{\widehat{\bm{s}}_{t}^{(\ell)}\}$. The $j$-th component of
$\widehat{\bm{s}}_{t}^{(\ell)}$ involves only the residual
$\widehat{z}_{j,t}^{(\ell)}$ of factor $j$ and quantities common to all
factors, so the factor-by-factor estimation of Section~\ref{Sec:NP3PE}
suffices to assemble the full matrix.

The matrix entering the dependence adjustment is the correlation matrix
implied by $\widehat{\Phi}_{\ell}$ directly, whose consistency is
established in Proposition~\ref{Prop:VarConsistency}. For a factor-adjusted robustness comparison following
\citet{FanHanGu2012}, one may also use the
structured decomposition implied by (\ref{eq:dep_structure}): with
$\widehat{\Delta}_{\ell}:=\operatorname{diag}(\widehat{\Phi}_{\ell})$,
\begin{equation}
\check{\bm B}_\ell :=\widehat\Delta_\ell^{-1/2}\widehat{\bm\theta}_\ell\widehat\Pi_{22,\ell}^{1/2},
\label{eq:R_structured}
\end{equation}
and
\begin{equation}
\tilde R_\ell :=\check{\bm B}_\ell\check{\bm B}_\ell^{\prime}+\operatorname{diag}\big((1-\|\check{\bm B}_{j,\ell}\|^2)\vee c_0\big)_{j=1}^{D},\quad
\widehat R_\ell^{\mathrm{s}} :=\operatorname{diag}(\tilde R_\ell)^{-1/2}\tilde R_\ell\operatorname{diag}(\tilde R_\ell)^{-1/2},
\label{eq:R_rescaled}
\end{equation}
where $c_{0}>0$ is a small constant ensuring positive definiteness and the
final rescaling restores a unit diagonal, so that $\widehat{R}_{\ell}^{\mathrm{s}}$
is a correlation matrix. The loadings $\check{\bm B}_\ell$ capture the rank-$K$
common component; $\widehat{R}_{\ell}^{\mathrm{s}}$ treats the
factor-specific component as diagonal and ignores its cross-covariance
with the common component. It coincides with the probability limit of
the unstructured estimate only if the products
$z_{j,t}(\bm{v}_{t}^{\prime}\Sigma_{\bm{v}}^{-1}\bm\gamma_{\ell})$ are, in the
long run, uncorrelated across $j$ and uncorrelated with $\bm{v}_{t}$, and
the truncation at $c_{0}$ is inactive in the limit, i.e.\
$1-\|\check{\bm B}_{j,\ell}\|^{2}>c_{0}$ for all $j$; a truncation level
$c_{0}=c_{0,NT}\to0$ removes the latter requirement. The gap between
$\widehat{R}_{\ell}^{\mathrm{s}}$ and the unstructured correlation matrix
measures the approximation error from the diagonal structure and the
ignored cross-covariances.

Proposition~\ref{Prop:VarConsistency} and Theorem~\ref{thm:local-expansion} yield a feasible pointwise $t$-statistic
for testing $H_{0}:\lambda_{g\ell,d}=0$ for the $d$-th observable factor at
time $\ell$:
\begin{equation}
\widehat t_{d,\ell}=\frac{\sqrt{Th}\,\widehat\lambda_{g\ell,d}}{\sqrt{\widehat{\Phi}_{\ell,dd}}},
\label{eq:tstat}
\end{equation}
where $\widehat{\Phi}_{\ell,dd}$ denotes the $d$-th diagonal element of
$\widehat{\Phi}_{\ell}$. Under $H_{0}$, $\widehat t_{d,\ell}$ converges in distribution to a standard normal. These test statistics are
subsequently used in the factor screening procedure described in
Section~\ref{Sec:Screening}.

\medskip
\subsection{Proofs of the Pointwise Results}\label{APP:mainproof}
The proofs use Lemmas~\ref{Lemma:1}--\ref{Lemma:4} and~\ref{Lemma:6} in Appendix~\ref{APP:lemmas}.

    \noindent \textbf{Proof of Theorem~\ref{thm:local-expansion}.}

    \noindent \emph{Part 1: Expansion of $\widehat{\bm\gamma}_{\ell}$.}
Write \(L_t x=\sum_s w_{h,st}x_s\), \(\mu_t=\bm\beta_t\bm\gamma_t\), \(D_s=\bm\beta_s-\bm\beta_\ell\), \(n=Th\), and \(\tau_{NT}=N^{-1}+n^{-1}+h^2\). At the target date the exact decomposition is
\begin{equation}
 \bar{\bm r}_\ell=\bm\beta_\ell(\bm\gamma_\ell+\bar{\bm v}_\ell)+\bm\delta_\ell\quad\text{with}\quad
 \bm\delta_\ell=L_\ell(D_s\bm v_s)+(L_\ell\mu-\mu_\ell)+\bar{\bm u}_\ell.
 \label{eq:rbar_decomp}
\end{equation}
Here \(L_\ell(D_s\bm v_s)\) denotes the weighted average over \(s\). With \(\bm B=\bm\beta_\ell\), \(\widehat{\bm B}=\widehat{\bm\beta}_\ell\), and \(H=H^{(\ell)}\), the cross-sectional normal equations give
\[
\widehat{\bm\gamma}_\ell-H^{\prime}(\bm\gamma_\ell+\bar{\bm v}_\ell)
=(\widehat{\bm B}^{\prime}\widehat{\bm B}/N)^{-1}\big\{\widehat{\bm B}^{\prime}(\bm B-\widehat{\bm B} H^{\prime})(\bm\gamma_\ell+\bar{\bm v}_\ell)/N+\widehat{\bm B}^{\prime}\bm\delta_\ell/N\big\}.
\]
Substitute \(\widehat{\bm B}=\bm B H^{-1\prime }+\bm E_B\). Lemmas~\ref{Lemma:2}(i) and~\ref{Lemma:3}(ii) bound the first projected matrix by \(O_P(\tau_{NT})\). Parts (v) and (vi) of Lemma~\ref{Lemma:3} give the same bound for the second projection, including the local mean of the asset errors. Since the inverse Gram matrix is bounded in probability and \(\bar{\bm v}_\ell=O_P(n^{-1/2})\), the claimed expansion follows.

    \noindent \emph{Part 2: Expansion of $\widehat{\bm{\theta}}_{\ell}$.}
With the weights above, write
\[
 \dot{\bm g}_t=\bm\theta_\ell\bm v_t+\bm z_t+\bm e_t\quad\text{with}\quad \bm e_t=(\bm c_t-L_t\bm c)+(\bm\theta_t-\bm\theta_\ell)\bm v_t -L_t(\bm\theta\bm v)-L_t\bm z.
\]
Let \(\bm V,\bm Z,\bm E\) stack the rows \(\bm v_t^{\prime},\bm z_t^{\prime},\bm e_t^{\prime}\), each multiplied by \(\sqrt{k_{h,t\ell}}\), and let \(\bm G=\widehat{\bm V}-\bm V H\).
The PCA normalization \(\widehat{\bm V}^{\prime}\widehat{\bm V}/T=\mathbb I_K\) gives the exact third-pass identity
\[
\widehat{\bm\theta}_\ell-\bm\theta_\ell H^{-1\prime }-T^{-1}\bm Z^{\prime}\bm V H
=-\bm\theta_\ell H^{-1\prime }\bm G^{\prime}\widehat{\bm V}/T+\bm Z^{\prime}\bm G/T+\bm E^{\prime}\bm V H/T+\bm E^{\prime}\bm G/T.
\]
Lemma~\ref{Lemma:4}(v), (i), (iv), and (ii), respectively, bound these four terms by \(O_P(\tau_{NT})\).

    \noindent By definition, the premium estimator is given by $\widehat{\bm\lambda}_{g\ell} = \widehat{\bm{\theta}}_{\ell} \widehat{\bm\gamma}_{\ell}$. Substituting the expansions in Theorem~\ref{thm:local-expansion},
    \begin{align*}
    \widehat{\bm\lambda}_{g\ell} &= \left( \bm{\theta}_{\ell} H^{(\ell)-1\prime } + T^{-1} \bm{Z}^{(\ell)\prime } \bm{V}^{(\ell)} H^{(\ell)} + O_{P}(\tau_{NT}) \right) \left( H^{(\ell)\prime }\bm\gamma_{\ell} + H^{(\ell)\prime } \bar{\bm{v}}_{\ell} + O_{P}(\tau_{NT}) \right) \\
    &= \bm{\theta}_{\ell} H^{(\ell)-1\prime } H^{(\ell)\prime } \bm\gamma_{\ell} + \bm{\theta}_{\ell} H^{(\ell)-1\prime } H^{(\ell)\prime } \bar{\bm{v}}_{\ell} + T^{-1} \bm{Z}^{(\ell)\prime } \bm{V}^{(\ell)} H^{(\ell)} H^{(\ell)\prime } \bm\gamma_{\ell} + O_{P}(\tau_{NT}),
    \end{align*}
    where $\tau_{NT} = N^{-1} + T^{-1}h^{-1} + h^{2}$. Because $H^{(\ell)-1\prime } H^{(\ell)\prime } = \mathbb{I}_{K}$ and $H^{(\ell)} H^{(\ell)\prime } \to_P \Sigma_{\bm{v}}^{-1}$ by Lemma~\ref{Lemma:2}(ii), the expansion simplifies to:
    \[
    \widehat{\bm\lambda}_{g\ell} - \bm{\theta}_{\ell}\bm\gamma_{\ell} = \bm{\theta}_{\ell} \bar{\bm{v}}_{\ell} + \frac{1}{T} \bm{Z}^{(\ell)\prime } \bm{V}^{(\ell)} \Sigma_{\bm{v}}^{-1} \bm\gamma_{\ell} + O_{P}\left(N^{-1} + T^{-1}h^{-1} + h^{2}\right).
    \]
    Suppose, in addition, that Assumption~\ref{A:6} holds and the bandwidth satisfies the undersmoothing condition (e.g., \(Th^{5} \to 0\), \(Th/N^{2} \to 0\)), so that $\sqrt{Th} O_{P}(N^{-1} + T^{-1}h^{-1} + h^{2}) = o_{P}(1)$.

    Applying the vectorization identity $\operatorname{vec}(ABC) = (C^{\prime} \otimes A)\operatorname{vec}(B)$, the dominant terms are linear combinations of the vectors in Assumption~\ref{A:6}:
    \[
    \widehat{\bm\lambda}_{g\ell} - \bm{\theta}_{\ell}\bm\gamma_{\ell} =
    \begin{pmatrix}
    \bm\gamma_{\ell}^{\prime } \Sigma_{\bm{v}}^{-1} \otimes \mathbb{I}_{D}, & \bm{\theta}_{\ell}
    \end{pmatrix}
    \begin{pmatrix}
    T^{-1} \operatorname{vec}\left(\bm{Z}^{(\ell)\prime }\bm{V}^{(\ell)}\right)\\
    \bar{\bm{v}}_{\ell}
    \end{pmatrix}
    + o_{P}\left(T^{-1/2}h^{-1/2}\right).
    \]
    By the joint central limit theorem in Assumption~\ref{A:6} and Slutsky's theorem, joint asymptotic normality is preserved under linear maps. Multiplying by $\sqrt{Th}$ gives:
    \[
    \sqrt{Th}\left(\widehat{\bm\lambda}_{g\ell} - \bm{\theta}_{\ell}\bm\gamma_{\ell} \right) \xrightarrow{d} \mathcal{N} \left( \bm{0}, \Phi_{\ell} \right),
    \]
    where the asymptotic covariance matrix $\Phi_{\ell}$ is given by the quadratic form $\Phi_{\ell} = \bm W \Pi^{(\ell)} \bm W^{\prime}$ with $\bm W = \big(\bm\gamma_{\ell}^{\prime } \Sigma_{\bm{v}}^{-1} \otimes \mathbb{I}_{D}, \bm{\theta}_{\ell}\big)$:
    \begin{align*}
    \Phi_{\ell} &= \left(\bm\gamma_{\ell}^{\prime } \Sigma_{\bm{v}}^{-1} \otimes \mathbb{I}_{D}\right) \Pi_{11,\ell} \left(\Sigma_{\bm{v}}^{-1}\bm\gamma_{\ell} \otimes \mathbb{I}_{D}\right)
    + \left(\bm\gamma_{\ell}^{\prime } \Sigma_{\bm{v}}^{-1} \otimes \mathbb{I}_{D}\right) \Pi_{12,\ell} \bm{\theta}_{\ell}^{\prime } \\
    &\quad + \bm{\theta}_{\ell} \Pi_{21,\ell} \left(\Sigma_{\bm{v}}^{-1}\bm\gamma_{\ell} \otimes \mathbb{I}_{D}\right)
    + \bm{\theta}_{\ell} \Pi_{22,\ell} \bm{\theta}_{\ell}^{\prime }.
    \end{align*}
    \rule{0.5em}{0.5em}

\noindent \textbf{Proof of Proposition~\ref{Prop:VarConsistency}.}
Let $\mathcal{H}:=\operatorname{diag}\big(H^{(\ell)\prime }\otimes\mathbb{I}_{D},\,H^{(\ell)\prime }\big)$
and define the rotated population matrix and the rotated population weights
\[
\tilde{\Pi}^{(\ell)}:=\mathcal{H}\,\Pi^{(\ell)}\mathcal{H}^{\prime}\quad\text{and}\quad \tilde{\bm W}_{\ell}:=\big(\bm\gamma_{\ell}^{\prime}\Sigma_{\bm{v}}^{-1}(H^{(\ell)})^{-1\prime }\otimes\mathbb{I}_{D},\;\bm{\theta}_{\ell}(H^{(\ell)})^{-1\prime }\big).
\]

\noindent \emph{Step 0: Rotation invariance.}
For any invertible $H^{(\ell)}$, set
$\bm W_{\ell}^{0}:=(\bm\gamma_{\ell}^{\prime}\Sigma_{\bm{v}}^{-1}\otimes\mathbb{I}_{D},
\bm{\theta}_{\ell})$. Since $\tilde{\bm W}_{\ell}\mathcal{H}=\bm W_{\ell}^{0}$,
\[
\tilde{\bm W}_{\ell}\tilde{\Pi}^{(\ell)}\tilde{\bm W}_{\ell}^{\prime}
=\bm W_{\ell}^{0}\Pi^{(\ell)}\bm W_{\ell}^{0\prime }=\Phi_{\ell}.
\]
Hence
\begin{equation}
\widehat{\Phi}_{\ell}-\Phi_{\ell}
=(\widehat{\bm W}_{\ell}-\tilde{\bm W}_{\ell})\widehat{\Pi}^{(\ell)}\widehat{\bm W}_{\ell}^{\prime}
+\tilde{\bm W}_{\ell}\big(\widehat{\Pi}^{(\ell)}-\tilde{\Pi}^{(\ell)}\big)\widehat{\bm W}_{\ell}^{\prime}
+\tilde{\bm W}_{\ell}\tilde{\Pi}^{(\ell)}(\widehat{\bm W}_{\ell}-\tilde{\bm W}_{\ell})^{\prime},
\label{eq:Phi_decomp}
\end{equation}
and it suffices to show (a) $\widehat{\bm W}_{\ell}-\tilde{\bm W}_{\ell}=o_{P}(1)$ with
$\tilde{\bm W}_{\ell}=O_{P}(1)$, and (b) $\widehat{\Pi}^{(\ell)}-\tilde{\Pi}^{(\ell)}=o_{P}(1)$
with $\tilde{\Pi}^{(\ell)}=O_{P}(1)$.

\noindent \emph{Step 1: The weights.}
$\tilde{\bm W}_{\ell}=O_{P}(1)$ by Lemma~\ref{Lemma:6}(i). For the first block of
$\widehat{\bm W}_{\ell}-\tilde{\bm W}_{\ell}$,
\[
\widehat{\bm\gamma}_{\ell}-(H^{(\ell)})^{-1}\Sigma_{\bm{v}}^{-1}\bm\gamma_{\ell}
=\big(\widehat{\bm\gamma}_{\ell}-H^{(\ell)\prime }\bm\gamma_{\ell}\big)
+(H^{(\ell)})^{-1}\big(H^{(\ell)}H^{(\ell)\prime }-\Sigma_{\bm{v}}^{-1}\big)\bm\gamma_{\ell}.
\]
By Theorem~\ref{thm:local-expansion},
$\widehat{\bm\gamma}_{\ell}-H^{(\ell)\prime }\bm\gamma_{\ell}=H^{(\ell)\prime }\bar{\bm{v}}_{\ell}+O_{P}(\tau_{NT})$
and $\bar{\bm{v}}_{\ell}=O_{P}((Th)^{-1/2})$ by Assumption~\ref{A:6}; the
second term is $o_{P}(1)$ by Lemma~\ref{Lemma:2}(ii) and Lemma~\ref{Lemma:6}(i).
For the second block, Theorem~\ref{thm:local-expansion} gives
$\widehat{\bm{\theta}}_{\ell}-\bm{\theta}_{\ell}(H^{(\ell)})^{-1\prime }
=T^{-1}\bm{Z}^{(\ell)\prime }\bm{V}^{(\ell)}H^{(\ell)}+O_{P}(\tau_{NT})
=O_{P}((Th)^{-1/2})+O_{P}(\tau_{NT})=o_{P}(1)$, again by Assumption
\ref{A:6} and Lemma~\ref{Lemma:6}(i).

\noindent \emph{Step 2: The infeasible HAC estimator in local coordinates.}
Let $\check{\Pi}^{(\ell)}$ denote (\ref{eq:Pihat}) with
$\widehat{\bm{\xi}}_{t}^{(\ell)}$ replaced by $\bm{\xi}_{t}:=\mathcal{H}\bm{\xi}_{t}^{0}$,
where $\bm{\xi}_{t}^{0}$ is defined before Assumption~\ref{A:7}. Since
$\mathcal{H}$ does not depend on $t$, $\check{\Pi}^{(\ell)}=\mathcal{H}\check{\Pi}^{0}\mathcal{H}^{\prime}$,
and therefore
\[
\check{\Pi}^{(\ell)}-\tilde{\Pi}^{(\ell)}=\mathcal{H}\big(\check{\Pi}^{0}-\Pi^{(\ell)}\big)\mathcal{H}^{\prime}=o_{P}(1)
\]
by Assumption~\ref{A:7}(ii) and Lemma~\ref{Lemma:6}(i). In particular
$\check{\Pi}^{(\ell)}=O_{P}(1)$ and $\tilde{\Pi}^{(\ell)}=O_{P}(1)$.

\noindent \emph{Step 3: Replacing $\bm{\xi}_{t}$ by $\widehat{\bm{\xi}}_{t}^{(\ell)}$.}
This is the step specific to the NP3PE plug-in. Write
$\bm{\delta}_{t}:=\widehat{\bm{\xi}}_{t}^{(\ell)}-\bm{\xi}_{t}$. For each lag
$m\in\{0,\dots,q_L\}$ let
$S_{m}:=T^{-1}\sum_{t=m+1}^{T}\big(\widehat{\bm{\xi}}_{t}^{(\ell)}\widehat{\bm{\xi}}_{t-m}^{(\ell)\prime }-\bm{\xi}_{t}\bm{\xi}_{t-m}^{\prime}\big)$.
The identity
$\widehat{\bm{\xi}}_{t}^{(\ell)}\widehat{\bm{\xi}}_{t-m}^{(\ell)\prime }-\bm{\xi}_{t}\bm{\xi}_{t-m}^{\prime}=\bm{\delta}_{t}\widehat{\bm{\xi}}_{t-m}^{(\ell)\prime }+\bm{\xi}_{t}\bm{\delta}_{t-m}^{\prime}$
and the Cauchy--Schwarz inequality give
\[
h\|S_{m}\|\le\Big(h\,T^{-1}\sum_{t}\|\bm{\delta}_{t}\|^{2}\Big)^{1/2}
\Big[\Big(h\,T^{-1}\sum_{t}\|\widehat{\bm{\xi}}_{t}^{(\ell)}\|^{2}\Big)^{1/2}+\Big(h\,T^{-1}\sum_{t}\|\bm{\xi}_{t}\|^{2}\Big)^{1/2}\Big].
\]
Since $|w_{m}|\le1$ and there are at most $2q_L+1$ such sums,
\begin{equation}
\big\|\widehat{\Pi}^{(\ell)}-\check{\Pi}^{(\ell)}\big\|\le(2q_L+1)\max_{0\le m\le q_L}h\|S_{m}\|.\label{eq:Pi_diff}
\end{equation}

\noindent \emph{(3a) Level terms.} By Lemma~\ref{Lemma:6}(i) and (iii),
\[
h\,T^{-1}\textstyle\sum_{t}\|\bm{\xi}_{t}\|^{2}\le\|\mathcal{H}\|^{2}\,h\,T^{-1}\textstyle\sum_{t}k_{h,t\ell}^{2}\big(\|\bm{z}_{t}\|^{2}\|\bm{v}_{t}\|^{2}+\|\bm{v}_{t}\|^{2}\big)=O_{P}(1),
\]
using $\|\bm{z}\|^{2}\|\bm{v}\|^{2}\le\frac{1}{2}(\|\bm{z}\|^{4}+\|\bm{v}\|^{4})$. Then
\[
h\,T^{-1}\textstyle\sum_{t}\|\widehat{\bm{\xi}}_{t}^{(\ell)}\|^{2}\le2h\,T^{-1}\textstyle\sum_{t}\|\bm{\xi}_{t}\|^{2}+2h\,T^{-1}\textstyle\sum_{t}\|\bm{\delta}_{t}\|^{2}=O_{P}(1)
\]
once (3b) is established.

\noindent \emph{(3b) Error terms.} Write $\bm{\delta}_{t}=(\bm{\delta}_{a,t}^{\prime},\bm{\delta}_{b,t}^{\prime})^{\prime}$
conformably with (\ref{eq:xihat}), and let
$\bm{d}_{t}:=\widehat{\bm{v}}_{t}^{(\ell)}-H^{(\ell)\prime }k_{h,t\ell}^{1/2}\bm{v}_{t}$ and
$\bm{r}_{t}:=\widehat{\bm{z}}_{t}^{(\ell)}-k_{h,t\ell}^{1/2}\bm{z}_{t}$ as in Lemma~\ref{Lemma:6}.
For the second block, $\bm{\delta}_{b,t}=k_{h,t\ell}^{1/2}\bm{d}_{t}$, so
\[
h\,T^{-1}\sum_{t}\|\bm{\delta}_{b,t}\|^{2}\le h\,\big(\max_{t}k_{h,t\ell}\big)\,T^{-1}\sum_{t}\|\bm{d}_{t}\|^{2}
\le\big(\sup_{u}k(u)\big)\,O_{P}(\tau_{NT})=O_{P}(\tau_{NT}),
\]
by Lemma~\ref{Lemma:1}(ii). For the first block, using (\ref{eq:xihat}) and
$\widehat{\bm{z}}_{t}^{(\ell)}\widehat{\bm{v}}_{t}^{(\ell)\prime }-k_{h,t\ell}\bm{z}_{t}\bm{v}_{t}^{\prime}H^{(\ell)}
=\bm{r}_{t}\widehat{\bm{v}}_{t}^{(\ell)\prime }+k_{h,t\ell}^{1/2}\bm{z}_{t}\bm{d}_{t}^{\prime}$,
\[
h\,T^{-1}\sum_{t}\|\bm{\delta}_{a,t}\|^{2}
\le2h\,T^{-1}\sum_{t}\|\bm{r}_{t}\|^{2}\|\widehat{\bm{v}}_{t}^{(\ell)}\|^{2}
+2h\,T^{-1}\sum_{t}k_{h,t\ell}\|\bm{z}_{t}\|^{2}\|\bm{d}_{t}\|^{2}.
\]
By Cauchy--Schwarz and Lemma~\ref{Lemma:6}(ii)--(iii), the first term is bounded by
\[2h\big(T^{-1}\sum_{t}\|\bm{r}_{t}\|^{4}\big)^{1/2}\big(T^{-1}\sum_{t}\|\widehat{\bm{v}}_{t}^{(\ell)}\|^{4}\big)^{1/2}
=O_{P}(\tau_{NT}).\]
By Cauchy--Schwarz, Assumption~\ref{A:7}(iii), and Lemma~\ref{Lemma:6}(iii), the second term is bounded by
\[2h\big(T^{-1}\sum_{t}k_{h,t\ell}^{2}\|\bm{z}_{t}\|^{4}\big)^{1/2}\big(T^{-1}\sum_{t}\|\bm{d}_{t}\|^{4}\big)^{1/2}
=O_{P}(\tau_{NT}).\]
Hence $h\,T^{-1}\sum_{t}\|\bm{\delta}_{t}\|^{2}=O_{P}(\tau_{NT})$.

\noindent \emph{(3c) Conclusion of Step 3.} Combining (3a) and (3b) with (\ref{eq:Pi_diff}),
\[
\big\|\widehat{\Pi}^{(\ell)}-\check{\Pi}^{(\ell)}\big\|=O_{P}\big(q_L\,\tau_{NT}^{1/2}\big)=o_{P}(1)
\]
by Assumption~\ref{A:7}(i), and
(\ref{eq:Phi_decomp}) yields $\widehat{\Phi}_{\ell}\to_P\Phi_{\ell}$.

\rule{0.5em}{0.5em}

\noindent \textbf{Proof of Corollary~\ref{Cor:tstat}.}
Since $\Phi_{\ell,jj}>0$ for all $j$, the map
$\Phi\mapsto\operatorname{diag}(\Phi)^{-1/2}\Phi\operatorname{diag}(\Phi)^{-1/2}$
is continuous at $\Phi_{\ell}$, and $\widehat{R}_{\ell}\to_PR_{\ell}$
follows from Proposition~\ref{Prop:VarConsistency} and the continuous
mapping theorem. By Theorem~\ref{thm:local-expansion},
$\sqrt{Th}(\widehat{\bm\lambda}_{g\ell}-\bm{\theta}_{\ell}\bm\gamma_{\ell})\xrightarrow{d}\mathcal{N}(\bm{0},\Phi_{\ell})$
jointly for all $D$ components; the convergence is joint with
$\widehat{\Phi}_{\ell}\to_P\Phi_{\ell}$ because the latter converges to a
constant. For $j\in\mathcal{H}_{0}$, $\widehat t_{j,\ell}=\sqrt{Th}\,\widehat\lambda_{g\ell,j}/\widehat{\Phi}_{\ell,jj}^{1/2}$
and Slutsky's theorem gives the joint Gaussian limit of
$(\widehat t_{j,\ell})_{j\in\mathcal{H}_{0}}$ with covariance
$R_{\ell,\mathcal{H}_{0}\mathcal{H}_{0}}$. For $j\notin\mathcal{H}_{0}$,
$\widehat\lambda_{g\ell,j}\to_P\lambda_{g\ell,j}\neq0$ while
$\sqrt{Th}\to\infty$ and $\widehat{\Phi}_{\ell,jj}\to_P\Phi_{\ell,jj}<\infty$,
so $|\widehat t_{j,\ell}|\to_P\infty$. \rule{0.5em}{0.5em}

    \subsection{Auxiliary Lemmas}\label{APP:lemmas}

    \begin{lemma}\label{Lemma:1}
Suppose that Assumption~\ref{A:1},~\ref{A:2},~\ref{A:3} and~\ref{A:4} hold. Then
\begin{enumerate}
    \item[(i)] \(\left\| H^{(\ell)} \right\| = O_{P}\left(1\right) \).

    \item[(ii)]  \(
    \frac{1}{T}\left\|\widehat{\bm{V}}^{\left(\ell\right)} - \bm{V}^{\left(\ell\right)} H^{(\ell)}\right\|^{2}  = O_{P}\left(N^{-1} + T^{-1}h^{-1} + h^{2} \right).
    \)
    \item[(iii)]  \(\frac{1}{T} \left\|\left(\widehat{\bm{V}}^{\left(\ell\right)} - \bm{V}^{\left(\ell\right)} H^{\left(\ell\right)}\right)^{\prime }\bm{V}^{\left(\ell\right)} H^{\left(\ell\right)} \right\| = O_{P}\left(N^{-1} + T^{-1}h^{-1} + h^{2}\right).
    \)
    \item[(iv)] \( \frac{1}{T}\left\| \left(\widehat{\bm{V}}^{\left(\ell\right)}- \bm{V}^{\left(\ell\right)}H^{\left(\ell\right)}\right)^{\prime }\widehat{\bm{V}}^{\left(\ell\right)} \right\| = O_{P}\left(N^{-1} + T^{-1}h^{-1} + h^{2}\right)\).

    \item[(v)] \(N^{-1}\sum_i\|T^{-1}(\widehat{\bm V}^{(\ell)}-\bm V^{(\ell)}H^{(\ell)})^{\prime}\bm u_i^{(\ell)}\|^2=O_P(N^{-1}+(Th)^{-1}+h^2)\).
\end{enumerate}
\end{lemma}

\noindent \textbf{Proof of Lemma~\ref{Lemma:1}(i):} By the definition of the rotation matrix $H^{(\ell)}$ and the sub-multiplicativity of the matrix norm, we have:
\begin{align*}
\left\| H^{(\ell)} \right\| &= \left\| \left(\frac{1}{N} \bm{\beta}_{\ell}^{\prime }\bm{\beta}_{\ell} \right) \left(\frac{1}{T} \bm{V}^{(\ell)\prime }\widehat{\bm{V}}^{(\ell)} \right) \bm S_{NT}^{(\ell)-1} \right\| \\
&\leq \left\| \frac{1}{N} \bm{\beta}_{\ell}^{\prime }\bm{\beta}_{\ell} \right\| \left\| \frac{1}{T} \bm{V}^{(\ell)\prime }\widehat{\bm{V}}^{(\ell)} \right\| \left\| \bm S_{NT}^{(\ell)-1} \right\| = O_{P}(1) \cdot O_{P}(1) \cdot O_{P}(1) = O_{P}(1).
\end{align*}
(the last two bounds are established in the proof of (ii)--(iii) below).

\medskip
\noindent\textbf{Proof of Lemma~\ref{Lemma:1}(ii)--(iii).}
Fix an interior date \(\ell\). Put \(a_t=k_{h,t\ell}/T\), \(n=Th\),
\(\rho=N^{-1/2}+n^{-1/2}+h\), and \(\bm B=\bm\beta_\ell\).
The demeaned observation has the exact unweighted representation
\begin{align*}
 \dot{\bm r}_t&=\bm B\bm v_t+\bm D_t\bm v_t+\bm u_t+\bm\epsilon_t,\quad
 \bm D_t=\bm\beta_t-\bm B,\\
 \bm\epsilon_t&=\bm\mu_t-L_t\bm\mu-L_t(\bm\beta\bm v)-L_t\bm u,
 \quad \bm\mu_t=\bm\beta_t\bm\gamma_t.
\end{align*}
Multiply each row by \(\sqrt{k_{h,t\ell}}\). Write \(\bm X,\bm V,\bm U,\bm\Delta,\bm F\) for the resulting matrices with rows \(\dot{\bm r}_t^{\prime},\bm v_t^{\prime},\bm u_t^{\prime},(\bm D_t\bm v_t)^{\prime},\bm\epsilon_t^{\prime}\), respectively. Thus \(\bm X=\bm V\bm B^{\prime}+\bm P\), where \(\bm P=\bm U+\bm\Delta+\bm F\). Write \(\widehat{\bm V}=\widehat{\bm V}^{(\ell)}\), \(\bm S=S_{NT}^{(\ell)}\), \(H=H^{(\ell)}\) and \(\bm G=\widehat{\bm V}-\bm V H\).

\noindent\emph{Step 1 (error bounds).} On the support of the outer weights, both local windows are interior for all sufficiently large \(T\). Their normalized weights are \(O(n^{-1})\) and sum to one. Symmetry eliminates the first derivative of \(\mu\), so \(N^{-1/2}\|\mu_t-L_t\mu\|=O(h^2)\). The covariance row sums in Assumptions~\ref{A:2}(ii) and~\ref{A:4}(i) yield
\[
 N^{-1}\mathbb E\|L_t(\bm\beta\bm v)\|^2+
 N^{-1}\mathbb E\|L_t\bm u\|^2=O(n^{-1}).
\]
The first bound uses uniformly bounded loading rows. Averaging these second moments with \(a_t\) and using smoothness of the loadings gives
\[
 \frac{\|\bm F\|_F}{\sqrt{NT}}=O_P(h^2+n^{-1/2}),\quad\text{and}\quad \frac{\|\bm\Delta\|_F}{\sqrt{NT}}=O_P(h),\quad
 \frac{\|\bm U\|_F}{\sqrt{NT}}+\frac{\|\bm V\|_F}{\sqrt T}=O_P(1).
\]

Set \(\bm A=\bm P\bm B/N\). Assumption~\ref{A:4}(v) bounds
\(\|\bm U\bm B\|_F/(N\sqrt T)=O_P(N^{-1/2})\), hence \(\|\bm A\|_F/\sqrt T=O_P(\rho)\).
The expected matrix \(\mathbb E(\bm U\bm U^{\prime})/(NT)\) has operator norm \(O(n^{-1})\) by the absolute row sums in Assumption~\ref{A:4}(i). Assumption~\ref{A:4}(iii) gives
\(\mathbb E\|\bm U\bm U^{\prime}-\mathbb E(\bm U\bm U^{\prime})\|_F^2/(NT)^2=O(N^{-1})\).
Expanding \(\bm P\bm P^{\prime}\) and applying the preceding Frobenius bounds to the terms containing \(\bm\Delta\) or \(\bm F\) gives \(\|\bm P\bm P^{\prime}/(NT)\|_{\rm op}=O_P(\rho)\).
It follows that \(\bm X\bm X^{\prime}/(NT)\) differs from \(\bm V(\bm B^{\prime}\bm B/N)\bm V^{\prime}/T\) by \(O_P(\rho)\) in operator norm. The latter's \(K\) positive eigenvalues are bounded away from zero in probability by Assumptions~\ref{A:1}(iii) and~\ref{A:2}, since \(V^{\prime}V/T\to_P\Sigma_{\bm v}\) (the deterministic grid bound is given in the proof of Lemma~\ref{Lemma:2}(ii)). Thus \(\|\bm S^{-1}\|_{\rm op}=O_P(1)\).

\noindent\emph{Step 2 (the PCA remainder equation).} The PCA equation and the definition of \(H\) give
\begin{equation}
 \bm G\bm S=\left(\frac{\bm V\bm A^{\prime}+\bm A\bm V^{\prime}}{T}+\frac{\bm P\bm P^{\prime}}{NT}\right)\widehat{\bm V}.
 \label{eq:local-pca-remainder}
\end{equation}
Since \(\widehat{\bm V}^{\prime}\widehat{\bm V}/T=\mathbb I_K\), this gives \(\|\bm G\|_F/\sqrt T=O_P(\rho)\), proving (ii).

\noindent\emph{Step 3 (the projected product).} For (iii), we first show \(\|\bm V^{\prime}\bm A/T\|=O_P(\rho^2)\). The contribution of \(\bm U\) is \(O_P((Nn)^{-1/2})\) by Assumption~\ref{A:4}(vi). For \(\bm\Delta\), the entries are finite sums of weighted products \(v_{it}v_{jt}\) times entries of \(\bm D_t^{\prime}\bm B/N\). These coefficients are \(O(h)\) on the window. The centered products have bounded covariance row sums by Assumption~\ref{A:2}(ii)--(iii), giving a standard deviation \(O(h/\sqrt n)\). The constant second moment \(\Sigma_{\bm v}\) leaves a deterministic weighted loading difference of order \(h^2\) by symmetry and a second-order Taylor expansion.

For \(\bm F\), the smooth mean term contributes \(O_P(h^2)\). Projecting \(L_t\bm u\) onto \(\bm B/N\) gives an \(L^2\) norm \(O((Nn)^{-1/2})\) by Assumption~\ref{A:4}(ii). In the loading-weighted local mean, replacing \(\bm\beta_s\) by \(\bm B\) after projection costs \(O(h/\sqrt n)\) in \(L^2\), since \(|s-\ell|\le2n\) and the marginal covariance operator of \(\bm v\) is bounded. Weighted Cauchy--Schwarz gives these same orders after multiplication by \(\bm v_t\) and averaging. The remaining entries are proportional to \(\sum_t a_t v_{it} L_t v_j\). Its weights \(\bm M_{ts}=a_tw_{h,st}\) have maximum \(O(n^{-2})\) and squared Frobenius norm \(O(n^{-2})\). Its mean is \(O(n^{-1})\) by absolute covariance summability. In its variance each covariance pairing is bounded by \(C\|\bm M\|_F^2\) by the marginal operator bounds, and the fourth-cumulant sum is \(O(n^{-3})\) by Assumption~\ref{A:2}(iii). Thus this term is \(O_P(n^{-1})\), completing the bound for \(\bm V^{\prime}\bm A/T\).

Finally, \(\bm J=\bm V^{\prime}\bm P/(T\sqrt N)=O_P(\rho)\) in Frobenius norm by Assumption~\ref{A:4}(iv) for \(\bm U\) and the preceding bounds for \(\bm\Delta,\bm F\). Substituting \(\widehat{\bm V}=\bm V H+\bm G\) gives \(\bm P^{\prime}\widehat{\bm V}/(T\sqrt N)=O_P(\rho)\) and \(\bm A^{\prime}\widehat{\bm V}/T=O_P(\rho^2)\). Premultiplying~\eqref{eq:local-pca-remainder} by \(\bm V^{\prime}/T\) gives
\[
 \frac{\bm V^{\prime}\bm G\bm S}{T}=
 \frac{\bm V^{\prime}\bm V}{T}\frac{\bm A^{\prime}\widehat{\bm V}}{T}
 +\frac{\bm V^{\prime}\bm A}{T}\frac{\bm V^{\prime}\widehat{\bm V}}{T}
 +\bm J\frac{\bm P^{\prime}\widehat{\bm V}}{T\sqrt N}=O_P(\rho^2).
\]
Since \(\rho^2\asymp\tau_{NT}\), this proves (iii).
\medskip
\noindent \textbf{Proof of Lemma~\ref{Lemma:1}(iv):} By the Cauchy--Schwarz inequality and Lemma~\ref{Lemma:1}(ii)--(iii),
\begin{align*}
\frac{1}{T}\left\| \left(\widehat{\bm{V}}^{(\ell)}- \bm{V}^{(\ell)}H^{(\ell)}\right)^{\prime }\widehat{\bm{V}}^{(\ell)} \right\| &= \frac{1}{T}\left\| \left(\widehat{\bm{V}}^{(\ell)}- \bm{V}^{(\ell)}H^{(\ell)}\right)^{\prime }\left(\widehat{\bm{V}}^{(\ell)} - \bm{V}^{(\ell)}H^{(\ell)}\right) \right. \\
& +\left. \left(\widehat{\bm{V}}^{(\ell)}- \bm{V}^{(\ell)}H^{(\ell)}\right)^{\prime }\bm{V}^{(\ell)}H^{(\ell)}\right\|\\
& \leq \frac{1}{T}\left\|\widehat{\bm{V}}^{(\ell)}- \bm{V}^{(\ell)}H^{(\ell)}\right\|^{2} +\frac{1}{T} \left\|\left(\widehat{\bm{V}}^{(\ell)}- \bm{V}^{(\ell)}H^{(\ell)}\right)^{\prime }\bm{V}^{(\ell)}H^{(\ell)}\right\| \\
& = O_{P}\left(N^{-1} + T^{-1}h^{-1} + h^{2}\right).
\end{align*}
For (v), Cauchy--Schwarz bounds the panel average by
\(\big(\|\bm G\|_F^2/T\big)\big(\|\bm U\|_F^2/(NT)\big)=O_P(\rho^2)\).
This completes the proof. \rule{0.5em}{0.5em}

    \medskip
    \begin{lemma} \label{Lemma:2}
    Suppose that Assumption~\ref{A:1},~\ref{A:2},~\ref{A:3} and~\ref{A:4} hold. Then
    \begin{enumerate}
    \item[(i)]
    \(
    \frac{1}{N}\left\| \widehat{\bm{\beta}}_{\ell} - \bm{\beta}_{\ell}H^{(\ell)-1\prime } \right\|^{2} = O_P\left(T^{-1}h^{-1}+N^{-1}+h^2\right)
    \)
    \item [(ii)] \(\left\|H^{(\ell)}H^{(\ell)\prime } - \Sigma_{\bm{v}}^{-1} \right\| = O_{P}\left(N^{-1} + T^{-1/2}h^{-1/2} + h^{2}\right)\)
    \end{enumerate}
    \end{lemma}

\noindent \textbf{Proof of Lemma~\ref{Lemma:2}(i):}
Let \(\bm\Delta_i,\bm F_i,\bm U_i\) be the \(i\)-th columns of the weighted matrices from Lemma~\ref{Lemma:1}. In the following identity they are denoted by \(\bm\Delta_i^{(\ell)},\bm\epsilon_i^{(\ell)},\bm u_i^{(\ell)}\), respectively. From \(\widehat{\bm B}=\bm X^{\prime}\widehat{\bm V}/T\),
\begin{align*}
& \widehat{\bm{\beta}}_{i\ell} - H^{(\ell)-1} \bm{\beta}_{i\ell} \\
= &   T^{-1} \widehat{\bm{V}}^{(\ell)\prime } \left( \bm{V}^{(\ell)} - \widehat{\bm{V}}^{(\ell)}H^{(\ell)-1}  \right)\bm{\beta}_{i\ell} +  T^{-1} H^{(\ell)\prime }\bm{V}^{(\ell)\prime }\bm{u}_{i}^{(\ell)} + T^{-1} \left(\widehat{\bm{V}}^{(\ell)} - \bm{V}^{(\ell)}H^{(\ell)}\right)^{\prime }\bm{u}_{i}^{(\ell)} \\
& + T^{-1} H^{(\ell)\prime }\bm{V}^{(\ell)\prime }\bm\Delta_{i}^{(\ell)} + T^{-1} \left(\widehat{\bm{V}}^{(\ell)} - \bm{V}^{(\ell)}H^{(\ell)}\right)^{\prime }\bm\Delta_{i}^{(\ell)} + T^{-1} H^{(\ell)\prime }\bm{V}^{(\ell)\prime }\bm{\epsilon}_{i}^{(\ell)} \\
& + T^{-1} \left(\widehat{\bm{V}}^{(\ell)} - \bm{V}^{(\ell)}H^{(\ell)}\right)^{\prime }\bm{\epsilon}_{i}^{(\ell)}
\equiv \sum_{j=1}^{7}\bm B_j\left(i,\ell\right).
\end{align*}

Part (ii), proved below directly from Lemma~\ref{Lemma:1}, gives \(\|H^{-1}\|=O_P(1)\). In the seven-term identity above, \(\bm B_1\) contributes \(O_P(\rho^4)\) to the panel average of squared norms by Lemma~\ref{Lemma:1}(iv). For \(\bm B_2\), Assumption~\ref{A:4}(iv) gives
\(\frac{1}{NT^2}\sum_i \mathbb E\|\bm V^{\prime}\bm u_i^{(\ell)}\|^2=O(n^{-1})\)
and \(\frac1N\sum_i\|\bm B_2(i,\ell)\|^2=O_P(n^{-1})\).
The corresponding bound for \(\bm B_3\) is \(O_P(\rho^2)\) by Lemma~\ref{Lemma:1}(v). Group \(\bm B_4+\bm B_5\) and \(\bm B_6+\bm B_7\) before squaring. By the PCA normalization, the two panel averages are bounded by \(\|\bm\Delta\|_F^2/(NT)=O_P(h^2)\) and \(\|\bm F\|_F^2/(NT)=O_P(n^{-1}+h^4)\), respectively. These bounds prove (i).

    \medskip
\noindent\textbf{Proof of Lemma~\ref{Lemma:2}(ii).}
Extend \(k\) by zero and put \(S_\ell=T^{-1}\sum_t k_{h,t\ell}\). At a fixed interior date this is a full grid sum with mesh \(1/n\). On every grid cell the error of the rectangle rule is at most the mesh times the variation on that cell. Therefore
\(|S_\ell-1|\leq \operatorname{TV}(k)/n\) and \(\mathbb E(\bm V^{\prime}\bm V/T)=S_\ell\Sigma_{\bm v}\).
The Epanechnikov kernel has bounded variation. Bounded covariance row sums for the products \(v_{it}v_{jt}\), as in Lemma~\ref{Lemma:1}(iii), and \(\sum_t a_t^2=O(n^{-1})\) give
\(\|\bm V^{\prime}\bm V/T-S_\ell\Sigma_{\bm v}\|=O_P(n^{-1/2})\).
Using \(\widehat{\bm V}^{\prime}\widehat{\bm V}/T=\mathbb I_K\) and parts (iii)--(iv) of Lemma~\ref{Lemma:1}, we obtain
\[
 H^{\prime}\Sigma_{\bm v}H=\mathbb I_K+O_P(N^{-1}+n^{-1/2}+h^2).
\]
Since \(\Sigma_{\bm v}\) is positive definite, the smallest singular value of \(H\) is bounded away from zero in probability. Inverting the last display and multiplying on the left by \(H\) and on the right by \(H^{\prime}\) yields
    \[
    \left\|H^{(\ell)}H^{(\ell)\prime } - \Sigma_{\bm{v}}^{-1}\right\| = O_{P}\left(N^{-1} +  T^{-1/2}h^{-1/2} + h^{2}\right).
    \]
    The proof of Lemma~\ref{Lemma:2} is complete. \rule{0.5em}{0.5em}

    \medskip
    \begin{lemma}\label{Lemma:3}  Suppose that Assumption~\ref{A:1},~\ref{A:2},~\ref{A:3} and~\ref{A:4} hold. For the cross-sectional regression of locally smoothed returns (Step~2 of Section~\ref{Sec:NP3PE}):
    \begin{enumerate}
    \item[(i)] \(N^{-1}\|H^{-1}\bm B^{\prime}\bar{\bm u}_\ell\|=O_P((Nn)^{-1/2})\), where \(\bm B=\bm\beta_\ell,\ H=H^{(\ell)},\ n=Th\), and \(\rho=N^{-1/2}+n^{-1/2}+h\).
        \item[(ii)] \( \frac{1}{N} \left\| \left( \widehat{\bm{\beta}}_{\ell} - \bm{\beta}_{\ell} H^{(\ell)-1\prime } \right)^{\prime } \bm{\beta}_{\ell} H^{(\ell)-1\prime } \right\| = O_{P} \left(N^{-1} + T^{-1}h^{-1} + h^{2}\right) \).
    \item[(iii)] \(N^{-1}\|\bm E_B^{\prime}\bar{\bm u}_\ell\|=O_P(\rho/\sqrt n)\), where \(\bm E_B=\widehat{\bm\beta}_\ell-\bm BH^{-1\prime }\).
        \item[(iv)] \(\frac{1}{N} \left\| H^{(\ell)-1}\bm{\beta}_{\ell}^{\prime }\left(\widehat{\bm{\beta}}_{\ell} - \bm{\beta}_{\ell}H^{(\ell)-1\prime }\right)\bar{\bm{v}}_{\ell}\right\| = O_{P}\left(N^{-1}T^{-1/2}h^{-1/2} + T^{-3/2}h^{-3/2} + T^{-1/2}h^{3/2} \right)\).
    \item[(v)] \(N^{-1}\|H^{-1}\bm B^{\prime}\bm\delta_\ell\|=O_P(h/\sqrt n+h^2+(Nn)^{-1/2})\).
    \item[(vi)] \(N^{-1}\|\bm E_B^{\prime}\bm\delta_\ell\|=O_P(\rho^2)\).
    \end{enumerate}
    \end{lemma}

\noindent\textbf{Proof of Lemma~\ref{Lemma:3}(i)--(iii).}
For (i), let \(w_t=w_{h,t\ell}\). Bounded loading rows and Assumption~\ref{A:4}(ii) give
\[
 \mathbb E\|\bm B^{\prime}\bar{\bm u}_\ell/N\|^2
 \leq \frac C{N^2}\sum_t w_t\max_s w_s
       \sum_{s,i,j}|\mathbb E(u_{it}u_{js})|=O((Nn)^{-1}).
\]
The rotation inverse is bounded in probability by Lemma~\ref{Lemma:2}(ii).
For (ii), \(\widehat{\bm B}=\bm X^{\prime}\widehat{\bm V}/T\) and \(\bm X=\bm V\bm B^{\prime}+\bm P\) give the exact equality
\(\bm E_B^{\prime}\bm B/N=(\widehat{\bm V}^{\prime}\bm V/T-H^{-1})\,\bm B^{\prime}\bm B/N+\widehat{\bm V}^{\prime}\bm A/T\), with \(\bm A=\bm P\bm B/N\).
The first term is \(O_P(\rho^2)\) by \(\widehat{\bm V}^{\prime}\widehat{\bm V}/T=\mathbb I_K\) and Lemma~\ref{Lemma:1}(iv). The second is \(O_P(\rho^2)\) by the projected bound in the proof of Lemma~\ref{Lemma:1}(iii), which includes both loading variation and local demeaning. This proves (ii). For (iii), Assumption~\ref{A:4}(i) gives \(N^{-1}\mathbb E\|\bar{\bm u}_\ell\|^2=O(n^{-1})\). Apply Cauchy--Schwarz with \(\|\bm E_B\|_F/\sqrt N=O_P(\rho)\) from Lemma~\ref{Lemma:2}(i).

\medskip
\noindent\textbf{Proof of Lemma~\ref{Lemma:3}(iv).}
Assumption~\ref{A:2}(ii) and \(\sum_t w_{h,t\ell}^2=O(n^{-1})\) give
\(\mathbb E\|\bar{\bm v}_\ell\|^2=O(n^{-1})\). Multiply the transposed bound in (ii) by \(\|\bar{\bm v}_\ell\|=O_P(n^{-1/2})\).

    \medskip
\noindent\textbf{Proof of Lemma~\ref{Lemma:3}(v)--(vi).}
Write \(\bm\delta_\ell=\bm d+\bm b+\bar{\bm u}_\ell\), with \(\bm d=L_\ell(\bm D_s\bm v_s)\) and \(\bm b=L_\ell\bm\mu-\bm\mu_\ell\), as in the second-pass normal equations. Since each row of \(\bm D_s\) has norm \(O(h)\) in the window and the temporal covariance operator of each latent component is bounded,
\(N^{-1}\mathbb E\|\bm d\|^2=O(h^2/n)\) and \(N^{-1/2}\|\bm b\|=O(h^2)\).
The second bound uses kernel symmetry and bounded second derivatives of \(\mu\). For Lemma~\ref{Lemma:3}(v), project \(\bm d+\bm b\) by \(H^{-1}\bm B^{\prime}/N\), then apply Lemma~\ref{Lemma:3}(i) to the remaining error mean. For Lemma~\ref{Lemma:3}(vi), multiply the bounds for \(\bm d+\bm b\) by \(\|\bm E_B\|_F/\sqrt N=O_P(\rho)\) and apply Lemma~\ref{Lemma:3}(iii) to \(\bar{\bm u}_\ell\). This gives \(O_P(\rho(h/\sqrt n+h^2+n^{-1/2}))=O_P(\rho^2)\).
The proof of Lemma~\ref{Lemma:3} is complete. \rule{0.5em}{0.5em}

    \medskip
    \begin{lemma} \label{Lemma:4}  Suppose that Assumptions~\ref{A:1}--\ref{A:5} hold. For the time-series local constant regression (TSLCR):
    \begin{enumerate}
    \item[(i)] \(T^{-1}\|(\widehat{\bm V}^{(\ell)}-\bm V^{(\ell)}H^{(\ell)})^{\prime}\bm Z^{(\ell)}\|=O_P(N^{-1}+(Th)^{-1}+h^2)\).
    \item[(ii)] \(T^{-1}\|(\widehat{\bm V}^{(\ell)}-\bm V^{(\ell)}H^{(\ell)})^{\prime}\bm E^{(\ell)}\|
                  =O_P(\rho((Th)^{-1/2}+h))\), where \(\rho=N^{-1/2}+(Th)^{-1/2}+h\).
        \item[(iii)] \(\frac{1}{T}\left\| H^{(\ell)\prime }\bm{V}^{(\ell)\prime }\bm{Z}^{(\ell)} \right\| = O_{P}\left(T^{-1/2}h^{-1/2}\right) \).
        \item[(iv)] \(\frac{1}{T}\left\| H^{(\ell)\prime }\bm{V}^{(\ell)\prime }\bm{E}^{(\ell)} \right\| = O_{P}\left(h^{2} + T^{-1}h^{-1} \right) \).
        \item[(v)] \(\left\| \bm{\theta}_{\ell} (H^{(\ell)})^{-1\prime }\left( H^{(\ell)\prime }\bm{V}^{(\ell)\prime }- \widehat{\bm{V}}^{(\ell)\prime }\right)\widehat{\bm{V}}^{(\ell)}\left(\widehat{\bm{V}}^{(\ell)\prime }\widehat{\bm{V}}^{(\ell)} \right)^{-1}\right\| = O_{P}\left(N^{-1} + T^{-1}h^{-1} + h^{2}\right)\).
    \end{enumerate}
    \end{lemma}

\noindent\textbf{Proof of Lemma~\ref{Lemma:4}(i).}
Use the weighted matrices \(\bm X,\bm V,\bm P,\bm U,\bm\Delta,\bm F\) from Lemma~\ref{Lemma:1} and write \(\bm Z=\bm Z^{(\ell)}\), \(\widehat{\bm B}=\bm X^{\prime}\widehat{\bm V}/T\). The PCA identity \(\widehat{\bm V}\bm S=\bm X\widehat{\bm B}/N\) and \(H=(\bm B^{\prime}\bm B/N)(\bm V^{\prime}\widehat{\bm V}/T)\bm S^{-1}\) give
\[
 \frac{\bm Z^{\prime}\bm G\bm S}{T} =\frac{\bm Z^{\prime}\bm V}{T}\frac{\bm B^{\prime}\bm P^{\prime}\widehat{\bm V}}{NT} +\frac{\bm Z^{\prime}\bm P}{T}\frac{\widehat{\bm B}}{N},\quad\text{with}\quad \bm G=\widehat{\bm V}-\bm V H.
\]
The first product is \(O_P(n^{-1/2}\rho)\) by Assumption~\ref{A:5}(i); Lemma~\ref{Lemma:1} gives \(\bm P^{\prime}\widehat{\bm V}/(T\sqrt N)=O_P(\rho)\). For the second, write \(\widehat{\bm B}=\bm B H^{-1\prime }+\bm E_B\).
Assumption~\ref{A:5}(ii) gives \(N^{-1/2}\|\bm Z^{\prime}\bm U/T\|_F=O_P(n^{-1/2})\). Cauchy--Schwarz and the weighted bounds for \(\bm\Delta,\bm F\) give \(N^{-1/2}\|\bm Z^{\prime}(\bm\Delta+\bm F)/T\|_F=O_P(h+n^{-1/2})\). Multiplication by \(\bm E_B/\sqrt N\) thus contributes \(O_P(\rho^2)\).

It remains to bound \(\bm Z^{\prime}\bm P\bm B/(NT)\). The three groups are as follows.
\begin{enumerate}
\item For \(\bm U\), Assumption~\ref{A:5}(iii) gives \(O_P((Nn)^{-1/2})\).
\item For \(\bm\Delta\), each entry is a sum of weighted products \(z_{jt}v_{kt}\) with deterministic coefficients of order \(h\). These products have mean zero. To bound their covariance row sums, set \(\bm C_{ts}=\mathbb E[v_{kt}z_{js}]\). The marginal covariance matrices have bounded operator norm, hence \(\|\bm C\|_{\rm op}=O(1)\) by Cauchy--Schwarz. In the fourth-moment expansion the mixed pairing has absolute row sum \(\sum_s|\bm C_{ts}\bm C_{st}|\leq\|\bm C\|_{\rm op}^2\). The marginal pairing and the fourth cumulants have bounded row sums by Assumption~\ref{A:2}(ii)--(iii). The squared weights therefore give variance \(O(h^2/n)\).
\item For \(\bm F\), its smooth mean and projected \(L_t\bm u\) terms give \(O_P(h^2+(Nn)^{-1/2})\) by the same weighted Cauchy--Schwarz bounds as in Lemma~\ref{Lemma:1}(iii), now with \(\bm z_t\) in the outer average. In \(\bm B^{\prime}L_t(\bm\beta\bm v)/N\), replacing \(\bm\beta_s\) by \(\bm B\) again costs \(O(h/\sqrt n)\) in \(L^2\). The remaining sum has entries \(\sum_t a_t z_{jt}L_t v_k\). This uses the transpose of the weight matrix in the calculation for \(\bm A_6\) in Lemma~\ref{Lemma:4}(iv) below. Its centered variance is \(O(n^{-2})\) by the same fourth-moment identity, and its mean is \(O(n^{-1})\) by the second ordering in Assumption~\ref{A:5}(iv).
\end{enumerate}
All these orders are \(O_P(\rho^2)\). Since \(\bm S^{-1}=O_P(1)\), this proves (i).

\medskip
\noindent\textbf{Proof of Lemma~\ref{Lemma:4}(ii).}
The unweighted residual is
\[
 \bm e_t=(\bm\theta_t-\bm\theta_\ell)\bm v_t+(\bm c_t-L_t\bm c)-L_t(\bm\theta\bm v)-L_t\bm z.
\]
The weighted root mean square is \(O_P(h)\) for the loading drift and \(O(h^2)\) for the smooth mean term. Each local stochastic mean is \(O_P(n^{-1/2})\) in this norm. These follow from Assumption~\ref{A:1}(ii), symmetry, and the covariance row sums in Assumption~\ref{A:2}(ii). With \(E=\bm E^{(\ell)}\), Cauchy--Schwarz gives
\(\|G^{\prime}E/T\|\le(\|G\|_F/\sqrt T)(\|E\|_F/\sqrt T)=O_P(\rho(h+n^{-1/2}))\).

    \medskip
    \noindent \textbf{Proof of Lemma~\ref{Lemma:4}(iii):} By Assumption~\ref{A:5}(i), \(\mathbb E\left\|\frac{h^{1/2}}{\sqrt{T}}\sum_{t=1}^{T}k_{h,t\ell}\bm{v}_{t}\bm{z}_{t}^{\prime }\right\|^{2} \leq M < \infty\). Hence
    \begin{align*}
    \frac{1}{T}\left\| H^{(\ell)\prime }\bm{V}^{(\ell)\prime }\bm{Z}^{(\ell)} \right\| &\leq \left\|H^{(\ell)}\right\| \left\| \frac{1}{T}\sum_{t=1}^{T}k_{h,t\ell}\bm{v}_{t}\bm{z}_{t}^{\prime } \right\|\\
    & = \left\|H^{(\ell)}\right\| \frac{1}{\sqrt{Th}} \left\| \frac{h^{1/2}}{\sqrt{T}}\sum_{t=1}^{T}k_{h,t\ell}\bm{v}_{t}\bm{z}_{t}^{\prime } \right\|\\
    & = O_{P}(1) \cdot \frac{1}{\sqrt{Th}} \cdot O_{P}(1) \\
    & = O_{P}\left(T^{-1/2}h^{-1/2}\right).
    \end{align*}

\medskip
\noindent \textbf{Proof of Lemma~\ref{Lemma:4}(iv):} Recalling the decomposition of \(\bm e_t\), we write
\begin{align*}
&\frac{1}{T}\bm V^{(\ell)\prime }\bm E^{(\ell)} \\
= &
\frac{1}{T}\sum_{t=1}^{T}k_{h,t\ell}\bm v_t\left(\bm c_t-\bar{\bm c}_t\right)^{\prime}  +
\frac{1}{T}\sum_{t=1}^{T}k_{h,t\ell}\bm v_t\bm v_t^{\prime}
\left(\bm\theta_t-\bm\theta_\ell\right)^{\prime} \\
& -
\frac{1}{T}\sum_{t=1}^{T}k_{h,t\ell}\bm v_t
\left(
\sum_{s=1}^{T}w_{h,st}\left(\bm\theta_s-\bm\theta_t\right)\bm v_s
\right)^{\prime} -
\frac{1}{T}\sum_{t=1}^{T}k_{h,t\ell}\bm v_t\bar{\bm v}_t^{\prime}
\left(\bm\theta_t-\bm\theta_\ell\right)^{\prime} \\
& -
\frac{1}{T}\sum_{t=1}^{T}k_{h,t\ell}\bm v_t\bar{\bm v}_t^{\prime}\bm\theta_\ell^{\prime}  -
\frac{1}{T}\sum_{t=1}^{T}k_{h,t\ell}\bm v_t\bar{\bm z}_t^{\prime} \equiv
\bm A_1+\bm A_2-\bm A_3-\bm A_4-\bm A_5-\bm A_6.
\end{align*}
For \(\bm A_1\), by Cauchy--Schwarz,
\begin{align*}
\left\|\bm A_1\right\|
&\le
\left(
\frac{1}{T}\sum_{t=1}^{T}k_{h,t\ell}\|\bm v_t\|^2
\right)^{1/2}
\left(
\frac{1}{T}\sum_{t=1}^{T}k_{h,t\ell}\|\bm c_t-\bar{\bm c}_t\|^2
\right)^{1/2} \\
&=
O_P(1)\cdot O_P(h^2)
=
O_P(h^2).
\end{align*}
For \(\bm A_2\), split \(\bm v_t\bm v_t^{\prime}\) into \(\Sigma_{\bm v}\) and its centered part. The weighted sum of \(\bm\theta_t-\bm\theta_\ell\) is \(O(h^2)\) by symmetry. The centered part has standard deviation \(O(h/\sqrt n)\) because its covariance row sums are bounded and its weights have squared sum \(O(h^2/n)\), as in Lemma~\ref{Lemma:1}(iii). Hence \(\bm A_2=O_P(h^2+h/\sqrt n)\).
For \(\bm A_3\), using the bound established above,
\begin{align*}
\left\|\bm A_3\right\|
&\le
\left(
\frac{1}{T}\sum_{t=1}^{T}k_{h,t\ell}\|\bm v_t\|^2
\right)^{1/2}
\left(
\frac{1}{T}\sum_{t=1}^{T}k_{h,t\ell}
\left\|
\sum_{s=1}^{T}w_{h,st}\left(\bm\theta_s-\bm\theta_t\right)\bm v_s
\right\|^2
\right)^{1/2} \\
&=
O_P(1)\cdot O_P\left(T^{-1/2}h^{1/2}\right)
=
O_P\left(T^{-1/2}h^{1/2}\right).
\end{align*}
For \(\bm A_4\), by Cauchy--Schwarz,
\begin{align*}
\left\|\bm A_4\right\|
&\le
\left(
\frac{1}{T}\sum_{t=1}^{T}k_{h,t\ell}\|\bm v_t\|^2\|\bm\theta_t-\bm\theta_\ell\|^2
\right)^{1/2}
\left(
\frac{1}{T}\sum_{t=1}^{T}k_{h,t\ell}\|\bar{\bm v}_t\|^2
\right)^{1/2} \\
&=
O_P(h)\cdot O_P\left(T^{-1/2}h^{-1/2}\right)
=
O_P\left(T^{-1/2}h^{1/2}\right).
\end{align*}
\medskip
For \(A_{5}\), we have the decomposition
\[
\bm A_5 = \underbrace{\frac{1}{T}\sum_{t=1}^{T}\sum_{s=1}^{T} k_{h,t\ell}\,w_{h,st}\,\mathbb E[\bm{v}_t\bm{v}_s^{\prime}]\,\bm{\theta}_\ell^{\prime}}_{\equiv\, \bm I_1}
\;+\;
\underbrace{\frac{1}{T}\sum_{t=1}^{T}\sum_{s=1}^{T} k_{h,t\ell}\,w_{h,st}\bigl(\bm{v}_t\bm{v}_s^{\prime}-\mathbb E[\bm{v}_t\bm{v}_s^{\prime}]\bigr)\bm{\theta}_\ell^{\prime}}_{\equiv\, \bm I_2}.
\]

\medskip
\noindent\emph{Bounding $\bm I_1$.}\;
Assumption~\ref{A:2}(ii), \(\max_{s,t}w_{h,st}=O(n^{-1})\) on the local block, and \(\sum_t a_t=O(1)\) imply \(\|\bm I_1\|=O(n^{-1})\).

\medskip
\noindent\emph{Bounding $\bm I_2$.}\;
Put \(C_w = \max_{s,t}|w_{h,st}|\). Since \(\bm{\theta}_\ell\) is uniformly bounded, for some \(C<\infty\),
\begin{align*}
\mathbb E\|\bm I_2\|^2
&\leq \frac{C}{T^2}\sum_{t=1}^{T}\sum_{s=1}^{T}\sum_{u=1}^{T}\sum_{v=1}^{T}
|k_{h,t\ell}|\,|w_{h,st}|\,|k_{h,u\ell}|\,|w_{h,vu}|
\sum_{i,j\leq K}
\bigl|\operatorname{Cov}\!\bigl(v_{i,t}v_{j,s},\,v_{i,u}v_{j,v}\bigr)\bigr|.
\end{align*}

For zero-mean variables,
\begin{equation}
\operatorname{Cov}(v_{i,t}v_{j,s},\,v_{i,u}v_{j,v}) = \mathbb E[v_{i,t}v_{j,s}v_{i,u}v_{j,v}] - \mathbb E[v_{i,t}v_{j,s}]\mathbb E[v_{i,u}v_{j,v}]. \label{eq:cov_def}
\end{equation}
By the cumulant--moment identity,
\begin{align}
\mathbb E[v_{i,t}v_{j,s}v_{i,u}v_{j,v}] =\;& \mathrm{cum}(v_{i,t},v_{j,s},v_{i,u},v_{j,v})
+\mathbb E[v_{i,t}v_{j,s}]\mathbb E[v_{i,u}v_{j,v}] \notag \\
&+\mathbb E[v_{i,t}v_{i,u}]\mathbb E[v_{j,s}v_{j,v}]
+\mathbb E[v_{i,t}v_{j,v}]\mathbb E[v_{j,s}v_{i,u}]. \label{eq:cum_decomp}
\end{align}
Substituting~\eqref{eq:cum_decomp} into~\eqref{eq:cov_def}, writing \(\gamma_{ab}(\tau)=\mathbb E[v_{a,t}v_{b,t+\tau}]\), and applying the triangle inequality yields
\begin{align*}
\bigl|\operatorname{Cov}(v_{i,t}v_{j,s},\,v_{i,u}v_{j,v})\bigr| \;\leq\; &\bigl|\mathrm{cum}(v_{i,t},v_{j,s},v_{i,u},v_{j,v})\bigr|
+|\gamma_{ii}(u-t)|\,|\gamma_{jj}(v-s)| \\
&+|\gamma_{ij}(v-t)|\,|\gamma_{ji}(u-s)|.
\end{align*}
Substituting this inequality into the expression for $\mathbb E\|\bm I_2\|^2$ decouples the bound into three components: $\mathbb E\|\bm I_2\|^2 \leq J_1 + J_2 + J_3$.

\noindent\emph{Bounding $J_1$.}\;
Extracting the uniform weight bound $|w_{h,st}|\,|w_{h,vu}|\leq C_w^2$ and applying the absolute summability of the fourth-order cumulants over all lags from Assumption~\ref{A:2}(iii), the quadruple sum collapses:
\begin{align*}
J_1
&\leq \frac{C\,C_w^2}{T^2}\Big(\sum_{t=1}^{T}|k_{h,t\ell}|\Big)^{2}
\underbrace{\sum_{s=1}^{T}\sum_{u=1}^{T}\sum_{v=1}^{T}\bigl|\mathrm{cum}(v_{i,t},v_{j,s},v_{i,u},v_{j,v})\bigr|}_{\leq\, M}
\;\leq\;
\frac{C\,C_w^2\,M}{T^2}\Big(\sum_{t=1}^{T}|k_{h,t\ell}|\Big)^{2}.
\end{align*}

\medskip

\noindent\emph{Bounding $J_2$ and $J_3$.}\;
By \(w_{h,st}\ge0\), \(\sum_{s=1}^T w_{h,st}=1\), and \(w_{h,st}\le C_w\),
\begin{align*}
J_2 &\leq \frac{C}{T^2} \sum_{t=1}^T \sum_{u=1}^T |k_{h,t\ell}\,k_{h,u\ell}|\,|\gamma_{ii}(u-t)| \left( \sum_{s=1}^T w_{h,st} \sum_{v=1}^T w_{h,vu} |\gamma_{jj}(v-s)| \right).
\end{align*}
By the absolute summability of the autocovariance (Assumption~\ref{A:2}(ii)), the inner sum over $v$ is bounded by $\sum_{v=1}^T w_{h,vu} |\gamma_{jj}(v-s)| \leq C_w M$. Because the weights sum to one, the summation over $s$ evaluates to $\sum_{s=1}^T w_{h,st} (C_w M) = C_w M$, so the quadruple sum collapses into a double sum:
\begin{align*}
J_2 &\leq \frac{C\,C_w M}{T^2} \sum_{t=1}^T \sum_{u=1}^T |k_{h,t\ell}\,k_{h,u\ell}|\,|\gamma_{ii}(u-t)|.
\end{align*}
The arithmetic mean--geometric mean (AM-GM) inequality, $|k_{h,t\ell}\,k_{h,u\ell}| \leq \frac{1}{2}(k_{h,t\ell}^2 + k_{h,u\ell}^2)$, together with the symmetry and absolute summability of $\gamma_{ii}$, gives the sharp rate:
\begin{align*}
J_2 &\leq \frac{C\,C_w M^2}{T^2} \sum_{t=1}^T k_{h,t\ell}^2 \;=\; O(T^{-2}) \cdot O(T^{-1}h^{-1}) \cdot O(Th^{-1}) \;=\; O(T^{-2}h^{-2}).
\end{align*}
By a symmetric argument, \(J_3=O(T^{-2}h^{-2})\).

\medskip
\noindent\emph{Total Variance of $\bm A_5$.}\;
Hence \(\mathbb E\|\bm I_2\|^2=O(T^{-2}h^{-2})\). By Markov's inequality, we obtain the sharp bound $\|\bm I_2\| = O_P(T^{-1}h^{-1})$. Thus the overall rate is:
\[
\|\bm A_5\| \leq \|\bm I_1\| + \|\bm I_2\| = O_P(T^{-1}h^{-1}).
\]

\medskip
\noindent\emph{Bounding \(\bm A_6\).}
Fix components \(x_t=v_{i,t}\) and \(y_s=z_{j,s}\), put \(n=Th\), and write the corresponding entry as
\(Z=\bm x^{\prime}\bm M\bm y\), with \(M_{ts}=a_t w_{h,st}\) and \(a_t=k_{h,t\ell}/T\).
Only \(O(n)\) rows and \(O(n)\) columns are active. At a fixed interior date the inner weights in those rows have the common denominator
\(d_n=\sum_{r\in\mathbb Z}k(r/n)\sim n\), so \(M_{ts}=a_t k((t-s)/n)/d_n\).
In particular, \(\max_{ts}|M_{ts}|=O(n^{-2})\) and \(\|\bm M\|_F=O(n^{-1})\).

Let \(\bm V=\mathbb E(\bm x\bm x^{\prime})\), \(\bm Y=\mathbb E(\bm y\bm y^{\prime})\) and \(\bm C=\mathbb E(\bm x\bm y^{\prime})\) on the local block.
Assumption~\ref{A:2}(ii) bounds the absolute row sums and hence the operator norms of \(\bm V\) and \(\bm Y\).
Cauchy--Schwarz for linear forms gives \(\|\bm C\|_{\rm op}\le\sqrt{\|\bm V\|_{\rm op}\|\bm Y\|_{\rm op}}=O(1)\).
The fourth-moment identity, summed with the signed weights \(M_{ts}M_{ur}\), gives
\[
 \mathbb E Z^2
 =\left(\sum_{ts} M_{ts} C_{ts}\right)^2
  +\operatorname{tr}(\bm M^{\prime}\bm V\bm M\bm Y)
  +\operatorname{tr}\{(\bm M^{\prime}\bm C)^2\}
  +\sum_{tsur}M_{ts}M_{ur}\,\mathrm{cum}(x_t,y_s,x_u,y_r).
\]
The second term is bounded by \(\|\bm V\|_{\rm op}\|\bm Y\|_{\rm op}\|\bm M\|_F^2\).
The third term, from the pairing \(C_{tr}C_{us}\), is bounded in absolute value by
\(\|\bm M^{\prime}\bm C\|_F^2\le\|\bm C\|_{\rm op}^2\|\bm M\|_F^2\). Both are \(O(n^{-2})\).
For each active \(t\), Assumption~\ref{A:2}(iii) bounds the absolute sum of the mixed cumulants over \(s,u,r\). Their total weighted contribution is \(O(n\max_{ts}|M_{ts}|^2)=O(n^{-3})\).

\noindent\emph{First pairing (the squared mean).} Assumption~\ref{A:5}(iv) gives the required
\(O(n^{-2})\) bound. For the Epanechnikov kernel this follows from the marginal covariance bounds alone.
To see this, extend \(k\) by zero on \([-4,4]\) and then periodically, and denote its Fourier coefficients by \(c_b\).
This extension is continuous and piecewise \(C^1\) with square-integrable derivative. Parseval and Cauchy--Schwarz give
\(\sum_b|c_b|\le [\sum_b(1+b^2)|c_b|^2]^{1/2}[\sum_b(1+b^2)^{-1}]^{1/2}<\infty\).
Restrict \(t\) to \(|t-\ell|\le n\) and \(s\) to \(|s-\ell|\le2n\). For these pairs
\(|t-s|\le3n\), so the periodic series equals the original zero-extended kernel there.
Each Fourier mode factors into a phase in \(t\) and a phase in \(s\).
After multiplication by \(a_t\), the two vectors have Euclidean norms
\(\|a\|_2=O(n^{-1/2})\) and \(O(\sqrt n)\). Applying the operator bound for \(\bm C\) mode by mode yields
\[
 |\mathbb E Z|\le d_n^{-1}\sum_b|c_b|\,\|a\|_2\|\bm C\|_{\rm op}\,O(\sqrt n)=O(n^{-1}).
\]
With the local mean applied to \(x\), the scalar is \(\bm x^{\prime}\bm M^{\prime}\bm y\). Apply the same calculation with \(\bm M^{\prime}\) in place of \(\bm M\). Transposition preserves the operator and Frobenius bounds, and the mixed cumulant sum can still be anchored on an active \(x\)-date. This establishes both mean bounds for the Epanechnikov kernel and, more generally, for any kernel with an absolutely convergent Fourier representation.
For a general kernel another sufficient condition for both orientations is that the absolute row and column sums of \(\bm C\) are uniformly bounded, since
\(\sum_t|a_t|=O(1)\) and \(\max_{st}w_{h,st}=O(n^{-1})\).
The distinction for unrestricted kernels concerns the mean: for the rectangular kernel, \(d_n\mathbb EZ/\sum_t a_t\) is proportional to the symmetric partial sum of the cross-spectrum's Fourier series at zero. Such sums need not be bounded even for continuous real even spectra: the partial-sum functionals have norms proportional to the unbounded \(L^1\) norms of the Dirichlet kernels, so the uniform boundedness principle yields a continuous spectrum whose partial sums are unbounded. Subtract its mean and rescale its supremum norm below one. It can then serve as the cross-spectrum of two jointly Gaussian series with unit marginal spectra and zero contemporaneous covariance. Their mixed fourth cumulants vanish, and square summability of the cross-covariances gives the product moment bound in Assumption~\ref{A:5}(i).

Summing the entrywise bounds over the fixed dimensions gives
\(\mathbb E\|\bm A_6\|_F^2=O((Th)^{-2})\) and \(\bm A_6=O_P((Th)^{-1})\).

Having bounded all six components, we apply the triangle inequality:
\begin{align*}
\frac{1}{T}\left\| H^{(\ell)\prime }\bm{V}^{(\ell)\prime }\bm{E}^{(\ell)} \right\| &\leq \sum_{m=1}^6 \|A_m\| \\
&= O_P\left( h^2 \right) + O_P\left( T^{-1/2}h^{1/2} + h^2 \right) + O_P\left( T^{-1/2}h^{1/2} \right) \\
&\quad + O_P\left( T^{-1/2}h^{1/2} \right) + O_P\left( T^{-1}h^{-1} \right) + O_P\left( T^{-1}h^{-1} \right) \\
&= O_P\left( h^2 + T^{-1/2}h^{1/2} + T^{-1}h^{-1} \right).
\end{align*}
By AM-GM,
\[
T^{-1/2}h^{1/2} = \left(T^{-1/2}h^{-1/2}\right) h \leq \frac{1}{2}\left(T^{-1}h^{-1} + h^2\right).
\]
Absorbing the cross term into the pure squared terms, we obtain the sharp bound:
\[
\frac{1}{T}\left\| H^{(\ell)\prime }\bm{V}^{(\ell)\prime }\bm{E}^{(\ell)} \right\| = O_P\left( h^2 + T^{-1}h^{-1} \right).
\]
\medskip
    \noindent \textbf{Proof of Lemma~\ref{Lemma:4}(v):} Recalling the local PCA normalization \(\frac{1}{T}\widehat{\bm{V}}^{(\ell)\prime }\widehat{\bm{V}}^{(\ell)} = \mathbb{I}_{K}\), which implies \(\|(\widehat{\bm{V}}^{(\ell)\prime }\widehat{\bm{V}}^{(\ell)})^{-1}\| = \frac{1}{T}\), we apply the sub-multiplicativity of the matrix norm. Lemma~\ref{Lemma:1}(iv) bounds the projected error. Lemma~\ref{Lemma:2}(ii) and positive definiteness of \(\Sigma_{\bm v}\) give \(\|(H^{(\ell)})^{-1}\|=O_P(1)\). Thus
    \begin{align*}
     & \left\| \bm{\theta}_{\ell} (H^{(\ell)})^{-1\prime }\left( H^{(\ell)\prime }\bm{V}^{(\ell)\prime }- \widehat{\bm{V}}^{(\ell)\prime }\right)\widehat{\bm{V}}^{(\ell)}\left(\widehat{\bm{V}}^{(\ell)\prime }\widehat{\bm{V}}^{(\ell)} \right)^{-1}\right\| \\
     \leq &\left\|\bm{\theta}_{\ell}\right\| \left\| (H^{(\ell)})^{-1}\right\| \frac{1}{T}\left\|\left( \widehat{\bm{V}}^{(\ell)} - \bm{V}^{(\ell)}H^{(\ell)}\right)^{\prime }\widehat{\bm{V}}^{(\ell)}\right\|\\
    = & O_{P}(1) \cdot O_{P}(1) \cdot O_{P}\left(N^{-1} + T^{-1}h^{-1} + h^{2}\right) \\
    = & O_{P}\left(N^{-1} + T^{-1}h^{-1} + h^{2}\right).
    \end{align*}
The proof of Lemma~\ref{Lemma:4} is complete. \rule{0.5em}{0.5em}

\Needspace{3\baselineskip}
\begin{lemma}\label{Lemma:6}
Suppose Assumptions~\ref{A:1} through~\ref{A:6} and Assumption~\ref{A:7}(iii) hold, and let
$\ell$ be a fixed interior point. Write
$\bm{d}_{t}:=\widehat{\bm{v}}_{t}^{(\ell)}-H^{(\ell)\prime }k_{h,t\ell}^{1/2}\bm{v}_{t}$ and
$\bm{r}_{t}:=\widehat{\bm{z}}_{t}^{(\ell)}-k_{h,t\ell}^{1/2}\bm{z}_{t}$, with
$\widehat{\bm{z}}_{t}^{(\ell)}$ defined in (\ref{eq:zhat}). Then
\begin{enumerate}
    \item [(i)] $\|H^{(\ell)}\|=O_{P}(1)$ and $\|(H^{(\ell)})^{-1}\|=O_{P}(1)$;
    \item [(ii)] $T^{-1}\sum_{t=1}^{T}\|\bm{r}_{t}\|^{2}=O_{P}(\tau_{NT})$ and
    $T^{-1}\sum_{t=1}^{T}\|\bm{r}_{t}\|^{4}=O_{P}(h^{-1}\tau_{NT}^{2})$;
    \item [(iii)] $h\,T^{-1}\sum_{t=1}^{T}\|\widehat{\bm{v}}_{t}^{(\ell)}\|^{4}=O_{P}(1)$ and
    $h\,T^{-1}\sum_{t=1}^{T}k_{h,t\ell}^{2}\big(\|\bm{z}_{t}\|^{4}+\|\bm{v}_{t}\|^{4}\big)=O_{P}(1)$.
\end{enumerate}
\end{lemma}

\begingroup\setlength{\emergencystretch}{3em}
\noindent \textbf{Proof of Lemma~\ref{Lemma:6}(i):} $\|H^{(\ell)}\|=O_{P}(1)$ is
Lemma~\ref{Lemma:1}(i). By Lemma~\ref{Lemma:2}(ii),
$H^{(\ell)}H^{(\ell)\prime }\to_P\Sigma_{\bm{v}}^{-1}$, which is
positive definite by Assumption~\ref{A:2}(i); hence
$\lambda_{\min}(H^{(\ell)}H^{(\ell)\prime })$ is bounded away from zero with
probability approaching one and
$\|(H^{(\ell)})^{-1}\|=\|H^{(\ell)\prime }(H^{(\ell)}H^{(\ell)\prime })^{-1}\|=O_{P}(1)$.
\par\endgroup

\noindent \textbf{Proof of Lemma~\ref{Lemma:6}(ii):} Write the locally demeaned
observable factor as
\[
\dot{\bm{g}}_{t}=\bm{\theta}_{\ell}\bm{v}_{t}+\bm{z}_{t}+\bm{e}_{t},\quad\text{with}\quad \bm{e}_{t}:=(\bm{c}_{t}-\bar{\bm{c}}_{t})+(\bm{\theta}_{t}-\bm{\theta}_{\ell})\bm{v}_{t} -\sum_{s=1}^{T}w_{h,st}\bm{\theta}_{s}\bm{v}_{s}-\bar{\bm{z}}_{t},
\]
so that $k_{h,t\ell}^{1/2}\bm{e}_{t}$ is the $t$-th row of the matrix
$\bm{E}^{(\ell)}$ of Lemma~\ref{Lemma:4}. Substituting into (\ref{eq:zhat}),
\[
\bm{r}_{t}=-\bm{\theta}_{\ell}(H^{(\ell)})^{-1\prime }\bm{d}_{t}
+\big(\bm{\theta}_{\ell}(H^{(\ell)})^{-1\prime }-\widehat{\bm{\theta}}_{\ell}\big)\widehat{\bm{v}}_{t}^{(\ell)}
+k_{h,t\ell}^{1/2}\bm{e}_{t}.
\]
By Theorem~\ref{thm:local-expansion} and Assumption~\ref{A:6},
$\|\widehat{\bm{\theta}}_{\ell}-\bm{\theta}_{\ell}(H^{(\ell)})^{-1\prime }\|=O_{P}\big((Th)^{-1/2}+\tau_{NT}\big)=O_{P}(\tau_{NT}^{1/2})$.
By Lemma~\ref{Lemma:1}(ii) and Lemma~\ref{Lemma:6}(i), $T^{-1}\sum_{t}\|\bm{d}_{t}\|^{2}=O_{P}(\tau_{NT})$;
by the PCA normalization, $T^{-1}\sum_{t}\|\widehat{\bm{v}}_{t}^{(\ell)}\|^{2}=K$.
For the last term, on the support of the kernel $|t/T-\ell/T|\le h$,
Assumption~\ref{A:1}(ii) gives $\|\bm{\theta}_{t}-\bm{\theta}_{\ell}\|\le Mh$
and, by the symmetry of the kernel (Assumption~\ref{A:3}(i)) and the interior
location of $\ell$, $\|\bm{c}_{t}-\bar{\bm{c}}_{t}\|\le Mh^{2}$; the two local
averages are $O_{P}((Th)^{-1/2})$ in $L^{2}$ by Assumption~\ref{A:2}(ii).
Hence $T^{-1}\sum_{t}k_{h,t\ell}\|\bm{e}_{t}\|^{2}=O_{P}\big(h^{2}+(Th)^{-1}\big)=O_{P}(\tau_{NT})$,
and the $L^{2}$ bound in (ii) follows from the $c_{r}$-inequality.
For the fourth-moment bound, the same decomposition gives
\begin{align*}
 T^{-1}\sum_t\|\bm r_t\|^4
 &\le 27\Big[\|\bm\theta_\ell(H^{(\ell)})^{-1\prime }\|^4\,T^{-1}\sum_t\|\bm d_t\|^4\\
 &\quad+\|\widehat{\bm\theta}_\ell-\bm\theta_\ell(H^{(\ell)})^{-1\prime }\|^4
                 T^{-1}\sum_t\|\widehat{\bm v}_t^{(\ell)}\|^4
       +T^{-1}\sum_t k_{h,t\ell}^2\|\bm e_t\|^4\Big].
\end{align*}
The first term is $O_{P}(h^{-1}\tau_{NT}^{2})$ by Assumption~\ref{A:7}(iii)
and Lemma~\ref{Lemma:6}(i); the second is $O_{P}(\tau_{NT}^{2})\cdot O_{P}(h^{-1})$ by Lemma~\ref{Lemma:6}(iii) below. For the third, the eighth-moment bound in Assumption
\ref{A:2}(i), the fourth-order cumulant summability in Assumption
\ref{A:2}(iii) for the two local averages, and
$\sum_{t}k_{h,t\ell}^{2}=O(T/h)$ give
$T^{-1}\sum_{t}k_{h,t\ell}^{2}\|\bm{e}_{t}\|^{4}=O_{P}\big(h^{-1}(h^{4}+(Th)^{-2})\big)=O_{P}(h^{-1}\tau_{NT}^{2})$.

\noindent \textbf{Proof of Lemma~\ref{Lemma:6}(iii):} Since
$\|\widehat{\bm{v}}_{t}^{(\ell)}\|^{4}\le8\big(\|\bm{d}_{t}\|^{4}+k_{h,t\ell}^{2}\|H^{(\ell)}\|^{4}\|\bm{v}_{t}\|^{4}\big)$,
Assumption~\ref{A:7}(iii), Lemma~\ref{Lemma:6}(i), and $\mathbb E\|\bm{v}_{t}\|^{4}\le M$
with $\sum_{t}k_{h,t\ell}^{2}=O(T/h)$ give
$h\,T^{-1}\sum_{t}\|\widehat{\bm{v}}_{t}^{(\ell)}\|^{4}=O_{P}(\tau_{NT}^{2})+O_{P}(1)=O_{P}(1)$.
The second statement follows from
$\mathbb E\|\bm{z}_{t}\|^{4}+\mathbb E\|\bm{v}_{t}\|^{4}\le M$ and the same
bound on $\sum_{t}k_{h,t\ell}^{2}$.

The proof of Lemma~\ref{Lemma:6} is complete. \rule{0.5em}{0.5em}

\section{Boundary-Point Estimation and Inference}\label{App:Boundary}

The pointwise theory of Section~\ref{sec:pointwise} concerns interior dates,
where the kernel window is complete and symmetric. We now extend estimation and
inference to boundary dates. Following \citet{Su2017}, who build on
\citet{Hong2005} and \citet[p.~31]{LiRacine2007}, we renormalize the kernel
over the available observations, and we replace the local constant smoothers of
the second and third passes by local linear ones, which are design-adaptive at
the boundary \citep{Fan1992,FanGijbels1996}. Within the three-pass structure of
\citet{Giglio2021}, two further modifications are needed: the one-sided window
tilts the local PCA loadings toward the window average, so the second pass uses
a drift-corrected loading, and the third pass absorbs the exposure drift by an
interaction column. The modified passes are used throughout the boundary bands
$\ell/(Th)\in[a_0,1)$ and $(T-\ell)/(Th)\in[a_0,1)$; dates within $a_0Th$
observations of the endpoints are excluded to keep the band constant
$a_0\in(0,1)$ fixed. Throughout,
$\tau_{NT}:=N^{-1}+T^{-1}h^{-1}+h^{2}$, as in Section~\ref{Sec:Asymptotic}.
We first define the modified passes, then state the boundary assumptions and
auxiliary rates, and finally prove the boundary CLT and feasible inference.

\subsection{Setting and Modified Passes}\label{Sec:BoundarySetup}

\noindent\emph{Boundary regions.} Let
$B_L:=\{\ell:1\le\ell<\lfloor Th\rfloor\}$,
$B_R:=\{\ell:T-\lfloor Th\rfloor<\ell\le T\}$, and, for the estimable
subregions, $B_L(a_0):=\{\ell:a_0\le\ell/(Th)<1\}$ and
$B_R(a_0):=\{\ell:a_0\le(T-\ell)/(Th)<1\}$ for any prespecified $a_0\in(0,1)$;
write $B(a_0):=B_L(a_0)\cup B_R(a_0)$ and $a_\ell:=\ell/(Th)$ on $B_L$,
$a_\ell:=(T-\ell)/(Th)$ on $B_R$. Beyond $a_\ell=1$ the drift constant vanishes ($M_1^{*}(a)\equiv0$ for
$a\ge1$), and the modified passes reduce to the estimator of
Section~\ref{Sec:NP3PE}.
All results below are stated and proved for $B_L(a_0)$; the right-boundary
versions follow by the reflection $t\mapsto T+1-t$, $\ell\mapsto T+1-\ell$,
under which the local window argument $u=(t-\ell)/(Th)$ changes sign (and the
rescaled date maps to $1-u$), using the symmetry of $k$, with identical
constants.

\noindent\emph{Boundary kernel.} The renormalized one-sided kernel is
\begin{equation}
k_{h,t\ell}^{*}=h^{-1}K_{\ell}^{*}\!\left(\frac{t-\ell}{Th}\right),\quad
K_{\ell}^{*}(v)=
\begin{cases}
k(v)\big/\int_{-1}^{\ell/(Th)}k(w)\,dw, & \ell\in B_L,\\[4pt]
k(v), & \ell\in[\lfloor Th\rfloor,\,T-\lfloor Th\rfloor],\\[4pt]
k(v)\big/\int_{-1}^{(T-\ell)/(Th)}k(w)\,dw, & \ell\in B_R,
\end{cases}
\label{eq:BoundaryKernel}
\end{equation}
which coincides with $k_{h,t\ell}$ at interior dates (the normalizers equal
$1$ once $\ell/(Th)\ge1$, up to $O((Th)^{-1})$). Since $k\ge0$ is symmetric with $\int k=1$, each
normalizer is at least $\int_{-1}^{0}k=\tfrac12$, so $K_\ell^{*}\le2k(1+o(1))$
pointwise, uniformly in $\ell$.

\noindent\emph{Boundary weights.} With $u_{t\ell}:=(t-\ell)/(Th)$ and the design vector
$\bm x_{t\ell}:=(1,u_{t\ell})^{\prime}$, the local weight is
$w_{h,t\ell}^{*}:=k_{h,t\ell}^{*}/\sum_{s=1}^{T}k_{h,s\ell}^{*}$, and the local
linear (equivalent-kernel) weights are
\begin{equation}
p_{h,t\ell}^{*}:=\bm e_1^{\prime}\Big(\textstyle\sum_{s=1}^{T}k_{h,s\ell}^{*}\bm x_{s\ell}\bm x_{s\ell}^{\prime}\Big)^{-1}\bm x_{t\ell}\,k_{h,t\ell}^{*},
\quad
\tilde p_{h,t\ell}^{*}:=T\,p_{h,t\ell}^{*},
\label{eq:B:weights}
\end{equation}
with $\bm e_1:=(1,0)^{\prime}$; the rescaled weight
$\tilde p_{h,t\ell}^{*}=O(h^{-1})$ is the $k$-scale equivalent kernel, with
$\sum_t\tilde p_{h,t\ell}^{*}=T$, $\sum_t\tilde p_{h,t\ell}^{*}u_{t\ell}=0$
and $\sum_t\tilde p_{h,t\ell}^{*2}=O(Th^{-1})$ (Lemma~\ref{Lemma:B1}).

\noindent\emph{Asymptotic boundary objects.} At a fraction $a\in[a_0,1]$, define
\begin{equation}
K_{a}^{*}(v):=\frac{k(v)}{\int_{-1}^{a}k(w)\,dw},\quad
\mu_j^{*}(a):=\int_{-a}^{1}v^{j}K_{a}^{*}(v)\,dv\ (j=0,1,2),
\label{eq:B:limits}
\end{equation}
with $\int_{-1}^{a}k=\int_{-a}^{1}k$ by symmetry, and
$c_k(a):=\int K_{a}^{*}(v)^{2}\,dv$; the equivalent kernel is
\begin{equation}
p_a^{*}(v):=\bm e_1^{\prime}\bigl(\textstyle\int_{-a}^{1}K_{a}^{*}(w)x(w)x(w)^{\prime}dw\bigr)^{-1}x(v)K_{a}^{*}(v),
\label{eq:B:eqkernel}
\end{equation}
with $\bm x(v):=(1,v)^{\prime}$ and $c_p(a):=\int p_a^{*}(v)^{2}\,dv$;
$p_a^{*}(v)=\big(\mu_2^{*}(a)-\mu_1^{*}(a)v\big)K_{a}^{*}(v)\allowbreak/\big(\mu_2^{*}(a)-\mu_1^{*}(a)^{2}\big)$,
and $\mu_2^{*}(a)-\mu_1^{*}(a)^{2}\ge c(a_0)>0$ on $[a_0,1]$. For $a\ge1$ the
objects reduce to the interior ones ($K_{a}^{*}=k$, $p_a^{*}=k$, $c_p(a)=c_k(a)=\int k^{2}$).

\noindent\emph{Drift constants.} The one-sided loading-drift constant of
the local PCA step is
\begin{equation}
M_1^{*}(a):=\mu_1^{*}(a),\quad\text{and}\quad \tilde M_1^{*}(a):=\frac{M_1^{*}(a)}{1+M_1^{*\prime }(a)},\quad a\in[a_0,1],
\label{eq:B:tiltconst}
\end{equation}
extended by $M_1^{*}(a)\equiv0$ for $a\ge1$; the drift-chain denominator
satisfies $1+M_1^{*\prime }(a)\neq0$ on $[a_0,1]$.

With these objects in hand, the modified passes are as follows.

\noindent\emph{Step 1 (local PCA).} The pass is unchanged in form, with
$k^{*}$ substituted for $k$: the locally smoothed return is
$\bar r_{it}^{*}:=\sum_{s=1}^{T}w_{h,st}^{*}r_{is}$, the $t$-th entry of the
$i$-th column of $\dot{\bm R}^{(\ell)}$ is $k_{h,t\ell}^{*1/2}(r_{it}-\bar r_{it}^{*})$,
$\widehat{\bm V}^{(\ell)}$ collects $\sqrt{T}$ times the eigenvectors of the $K$
largest eigenvalues of $\dot{\bm R}^{(\ell)}\dot{\bm R}^{(\ell)\prime }$, ordered
by descending eigenvalue and normalized so that
$\widehat{\bm V}^{(\ell)\prime }\widehat{\bm V}^{(\ell)}/T=\mathbb I_K$, and
$\widehat{\bm\beta}_\ell:=\dot{\bm R}^{(\ell)\prime }\widehat{\bm V}^{(\ell)}/T$.
Per \citet{Su2017}, the rotational version of the factors has no boundary bias in the factor space, and $k^{*}$ restores the uniform Riemann errors (Lemma~\ref{Lemma:B1}(i)); there is no
local linear smoothing in Step~1.

\noindent\emph{Step 2 (cross-section; modified).} Let
$\bar{\bm r}_\ell^{*}:=\sum_{s=1}^{T}p_{h,s\ell}^{*}\bm r_s$ be the local linear
smoother of returns at $\ell$, and let
$\dot{\widehat{\bm\beta}}_\ell:=h^{-1}\big([0,\mathbb I_K]\big(\mathbb I_K\otimes\textstyle\sum_{s=1}^{T}k_{h,s\ell}^{*}\bm x_{s\ell}\bm x_{s\ell}^{\prime}\big)^{-1}\sum_{t=1}^{T}k_{h,t\ell}^{*}(\mathbb I_K\otimes\bm x_{t\ell})\widehat{\bm\beta}_t^{\prime}\big)^{\prime}$
be the local linear slope of the loadings in $\tau=(t-\ell)/(Th)$, built
from the Step~1 loadings $\widehat{\bm\beta}_t$ at each date $t$ in the window and
estimating $(1+M_1^{*\prime }(a_\ell))\,d\bm\beta_\ell/du$ in the rotated coordinates
(the drift chain). The one-sided window makes $\widehat{\bm\beta}_\ell$ estimate the
window-averaged loading
$(\bm\beta_\ell+hM_1^{*}(a_\ell)\dot{\bm\beta}_\ell)(H^{(\ell)})^{-1\prime }$
(with the projection rotation $H^{(\ell)}$ of~\eqref{eq:B:Hstar} below)
rather than $\bm\beta_\ell(H^{(\ell)})^{-1\prime }$ (Lemma~\ref{Lemma:B2}(v));
the drift-corrected loading
\begin{equation}
\widehat{\bm\Lambda}_{N,\ell}:=\Big(\frac{\widehat{\bm\beta}_\ell^{\prime}\widehat{\bm\beta}_\ell}{N}\Big)^{-1}\frac{\widehat{\bm\beta}_\ell^{\prime}\dot{\widehat{\bm\beta}}_\ell}{N},\quad
\widehat{\bm\beta}_\ell^{\mathrm{tar}}:=\widehat{\bm\beta}_\ell\big(\mathbb I_K-h\,\tilde M_1^{*}(a_\ell)\,\widehat{\bm\Lambda}_{N,\ell}\big),\quad
\dot{\widehat{\bm\beta}}_\ell^{\perp}:=\dot{\widehat{\bm\beta}}_\ell-\widehat{\bm\beta}_\ell\widehat{\bm\Lambda}_{N,\ell}
\label{eq:B:Step2}
\end{equation}
recenters the second pass at the target date. Regressing on the augmented
design $\tilde{\bm X}_\ell:=[\widehat{\bm\beta}_\ell^{\mathrm{tar}},\ \dot{\widehat{\bm\beta}}_\ell^{\perp}]$
($N\times2K$; if $\dot{\bm\beta}_\ell^{\perp}\equiv0$ the second column is
omitted and the pure-rotation case is handled by $\widehat{\bm\beta}_\ell^{\mathrm{tar}}$ alone),
\begin{equation}
\widehat{\bm\gamma}_\ell:=[\mathbb I_K,0]\big(\tilde{\bm X}_\ell^{\prime}\tilde{\bm X}_\ell\big)^{-1}\tilde{\bm X}_\ell^{\prime}\bar{\bm r}_\ell^{*}.
\label{eq:B:gamma}
\end{equation}
The Gram matrix $\tilde{\bm X}_\ell^{\prime}\tilde{\bm X}_\ell$ is block diagonal exactly: $\dot{\widehat{\bm\beta}}_\ell^{\perp}$ is orthogonal to $\widehat{\bm\beta}_\ell$ and $\widehat{\bm\beta}_\ell^{\mathrm{tar}}$ lies in its span.

\noindent\emph{Step 3 (time series; modified).} With
$\dot{\bm\theta}_\ell:=d\bm\theta(\ell/T)/du$ denoting the exposure derivative
in rescaled-time units, the exposure drift within the window is
$\dot{\bm\theta}_\ell(t-\ell)\bm v_t/T=h\dot{\bm\theta}_\ell u_{t\ell}\bm v_t$.
Demean the observable factor with the local linear weights,
$\bar{\bm g}_t^{*}:=\sum_{s=1}^{T}p_{h,st}^{*}\bm g_s$ and
$\dot{\bm g}_t^{*}:=\bm g_t-\bar{\bm g}_t^{*}$; the $t$-th row of
$\dot{\bm G}^{(\ell)}$ is $k_{h,t\ell}^{*1/2}\dot{\bm g}_t^{*\prime }$. Regress on
the estimated factors augmented by their interaction with
$u_{t\ell}:=(t-\ell)/(Th)$:
\begin{equation}
\tilde{\bm V}_a:=\big[\widehat{\bm V}^{(\ell)},\ \widehat{\bm V}^{(\ell)}\odot\bm u_\ell\big]\quad\text{with}\quad \bm u_\ell:=(u_{t\ell})_{t=1}^{T}\quad\text{and}\quad
\widehat{\bm\theta}_\ell:=\dot{\bm G}^{(\ell)\prime }\tilde{\bm V}_a\big(\tilde{\bm V}_a^{\prime}\tilde{\bm V}_a\big)^{-1}[\mathbb I_K,0]^{\prime},
\label{eq:B:Step3}
\end{equation}
the coefficient block on the un-interacted estimated factors, transposed so
that $\widehat{\bm\theta}_\ell$ is $D\times K$ as in Section~\ref{Sec:NP3PE} and
$\widehat{\bm\lambda}_{g\ell}=\widehat{\bm\theta}_\ell\widehat{\bm\gamma}_\ell$ is
$D\times1$ (equivalently, $\widehat{\bm\theta}_\ell^{\prime}$ is the first $K$ rows
of the $2K\times D$ coefficient matrix
$(\tilde{\bm V}_a^{\prime}\tilde{\bm V}_a)^{-1}\tilde{\bm V}_a^{\prime}\dot{\bm G}^{(\ell)}$).
The companion slope block $\widehat{\bm\theta}_\ell^{\mathrm{slope}}:=\dot{\bm G}^{(\ell)\prime }\tilde{\bm V}_a(\tilde{\bm V}_a^{\prime}\tilde{\bm V}_a)^{-1}[0,\mathbb I_K]^{\prime}$ ($D\times K$) estimates $h\dot{\bm\theta}_\ell(H^{(\ell)})^{-1\prime }$, the $\mu_2^{*}/(\mu_2^{*}-\mu_1^{*2})$ factors of the equivalent kernel canceling in the coefficient (see~\eqref{eq:B:equivkernel}); the local linear demeaning reduces the intercept drift to $O(h^{2})$ (Lemma~\ref{Lemma:B1}(v)). The final estimate is
\begin{equation}
\widehat{\bm\lambda}_{g\ell}=\widehat{\bm\theta}_\ell\widehat{\bm\gamma}_\ell,\quad \ell\in B(a_0).
\label{eq:B:final}
\end{equation}

\noindent\emph{The projection rotation.} For the proofs we use
\begin{equation}
H^{(\ell)}:=\Big(\frac{\bm V^{(\ell)\prime }\bm V^{(\ell)}}{T}\Big)^{-1}\frac{\bm V^{(\ell)\prime }\widehat{\bm V}^{(\ell)}}{T},
\label{eq:B:Hstar}
\end{equation}
where $\bm V^{(\ell)}$ has rows $k_{h,t\ell}^{*1/2}\bm v_t^{\prime}$. At interior
dates $k^{*}=k$, and $H^{(\ell)}$ coincides with the interior rotation of
Section~\ref{sec:pointwise} up to $O_P(N^{-1}+T^{-1}h^{-1}+h^{2})$ by
Lemma~\ref{Lemma:1}(iii). At boundary
dates it absorbs the one-sided $O(h)$ drift in the factor space exactly, since
$\bm V^{(\ell)\prime }(\widehat{\bm V}^{(\ell)}-\bm V^{(\ell)}H^{(\ell)})=0$
identically: Lemma~\ref{Lemma:B2}(ii) gives
$T^{-1}\|\widehat{\bm V}^{(\ell)}-\bm V^{(\ell)}H^{(\ell)}\|^{2}=O_P(\tau_{NT})$,
and Lemma~\ref{Lemma:B2}(vi) the residual rotation deviation
$H^{(\ell)}H^{(\ell)\prime }-\Sigma_{\bm v}^{-1}=O_P(N^{-1}+(Th)^{-1/2}+h^{2})$. Steps 2--3 use the same local PCA output
$\widehat{\bm V}^{(\ell)}$ and the same window weights at the same date $\ell$:
$\widehat{\bm\beta}_\ell^{\mathrm{tar}}\approx\bm\beta_\ell(H^{(\ell)})^{-1\prime }$,
$\dot{\widehat{\bm\beta}}_\ell^{\perp}\approx\dot{\bm\beta}_\ell^{\perp}(H^{(\ell)})^{-1\prime }(1+M_1^{*\prime }(a_\ell))$,
and the interaction column $\widehat{\bm v}_t^{(\ell)}u_{t\ell}$ is the
same-rotation image of $\bm v_tu_{t\ell}$. The second-pass projection is
therefore equivariant under $H^{(\ell)}$ ($\widehat{\bm\gamma}_\ell$ estimates
$H^{(\ell)\prime }\bm\gamma_\ell$) and $\widehat{\bm\theta}_\ell$ estimates
$\bm\theta_\ell(H^{(\ell)})^{-1\prime }$; the product cancels $H^{(\ell)}$ exactly (Remark~\ref{Rem:LocalCoord}).

\noindent\emph{Design.} The boundary correction removes three biases.

\emph{(a) Target smoothing.} The local linear smoother gives
$\mathbb E[\bar{\bm r}_\ell^{*}]=\bm\beta_\ell\bm\gamma_\ell+O(h^{2})$ uniformly on
$B(a_0)$ (design adaptation, \citet{Fan1992}); a local constant smoother
would leave the one-sided bias $h\mu_1^{*}(a_\ell)\,\dot{\bm r}(\ell/T)$.

\emph{(b) Rotation tilt.} The projection rotation removes the common
one-sided tilt of the factor space.

\emph{(c) Loading tilt.} The drift-corrected loading removes the
non-rotation loading tilt, which would otherwise enter the premium as
$-hM_1^{*}(a_\ell)\bm\theta_\ell\bm\Lambda_{N,\ell}^{\prime}\bm\gamma_\ell$; here
$\bm\Lambda_{N,\ell}^{\prime}$ denotes
$\big(\dot{\bm\beta}_\ell^{\prime}\bm\beta_\ell/N\big)\big(\bm\beta_\ell^{\prime}\bm\beta_\ell/N\big)^{-1}$,
the transpose of the in-span projection coefficient. The rotation argument cannot absorb this term because the premium is rotation-invariant. All
remaining cross terms satisfy
$O_P(h(Th)^{-1/2})=O_P(h^{2}+T^{-1}h^{-1})$ by $2|ab|\le a^{2}+b^{2}$.

\subsection{Assumptions and Boundary Rates}\label{Sec:BoundaryAssumptions}

The following assumptions specialize Assumptions~\ref{A:1}--\ref{A:7} to the
boundary bands.

\begin{bassumption}\label{A:B1} Boundary smoothness and design:
\begin{enumerate}
\item[(i)] The functions $\bm\beta_i(\cdot)$, $\bm\gamma(\cdot)$, $\bm c(\cdot)$,
$\bm\theta(\cdot)$ are $C^{2}$ on the closed interval $[0,1]$, with derivatives
at $0,1$ in the one-sided sense and uniformly bounded first and second
derivatives on $[0,1]$.
\item[(ii)] $k(0)>0$ (holds for the Epanechnikov and quartic kernels); the
bounded variation of $k$ is Assumption~\ref{A:3}(i).
\item[(iii)] Uniformly over $\ell\in B(a_0)$,
$\lambda_{\min}\big(N^{-1}[\bm\beta_\ell,\dot{\bm\beta}_\ell^{\perp}]^{\prime}[\bm\beta_\ell,\dot{\bm\beta}_\ell^{\perp}]\big)\ge C>0$,
where $\dot{\bm\beta}_\ell^{\perp}:=\dot{\bm\beta}_\ell-\bm\beta_\ell(\bm\beta_\ell^{\prime}\bm\beta_\ell/N)^{-1}\bm\beta_\ell^{\prime}\dot{\bm\beta}_\ell/N$;
if $\dot{\bm\beta}_\ell^{\perp}\equiv0$ the drift column is omitted and the
condition reduces to Assumption~\ref{A:1}(iii).
\end{enumerate}
\end{bassumption}

As in Assumption~\ref{A:6}, the boundary long-run covariance limits are
assumed to exist:
\begin{equation}
\Pi^{b}(u,a)=\begin{pmatrix}\Pi_{11}^{b}(u,a) & \Pi_{12}^{b}(u,a)\\ \Pi_{21}^{b}(u,a) & \Pi_{22}^{b}(u,a) \end{pmatrix}\quad\text{with}\quad \Pi_{21}^{b}(u,a)=\Pi_{12}^{b}(u,a)^{\prime},
\label{eq:B:PiB}
\end{equation}
where
\begin{align}
\Pi_{11}^{b}(u,a)&=\lim_{T\to\infty}\frac{h}{T}\,\mathbb E\Bigg[\Big(\sum_{t=1}^{T}\tilde p_{h,t\ell_T}^{*}\operatorname{vec}(\bm z_t\bm v_t^{\prime})\Big)\Big(\sum_{s=1}^{T}\tilde p_{h,s\ell_T}^{*}\operatorname{vec}(\bm z_s\bm v_s^{\prime})\Big)^{\prime}\Bigg],\label{eq:B:PiBblocks}\\
\Pi_{22}^{b}(u,a)&=\lim_{T\to\infty}(Th)\,\mathbb E\big[\bar{\bm v}_{\ell_T}^{*}\bar{\bm v}_{\ell_T}^{*\prime }\big],\notag\\
\Pi_{12}^{b}(u,a)&=\lim_{T\to\infty}\frac{h}{T}\,\mathbb E\Bigg[\Big(\sum_{t=1}^{T}\tilde p_{h,t\ell_T}^{*}\operatorname{vec}(\bm z_t\bm v_t^{\prime})\Big)\Big(\sum_{s=1}^{T}\tilde p_{h,s\ell_T}^{*}\bm v_s\Big)^{\prime}\Bigg].\notag
\end{align}
The local linear equivalent kernel gives $\Pi_{11}^{b}(u,a)=c_p(a)$ times the
unweighted long-run variance of $\operatorname{vec}(\bm z_t\bm v_t^{\prime})$;
under stationarity of the second moments of $\bm v_t$ (as in the interior case, by the limit form together with Assumption~\ref{A:2}(ii)),
$\Pi_{22}^{b}(u,a)=c_p(a)\sum_{\tau\in\mathbb Z}\mathbb E[\bm v_t\bm v_{t-\tau}^{\prime}]$.
Since $\tilde p_{h,t\ell}^{*}=Tp_{h,t\ell}^{*}=k_{h,t\ell}(1+O((Th)^{-1}))$ at
interior dates, $\Pi^{b}(u,a)$ for $a\ge1$ matches the interior matrix
$\Pi^{(\ell)}$ of~\eqref{eq:Pi_l}.

\begin{bassumption}\label{A:B2} Boundary joint central limit theorem. For
$u\in\{0,1\}$, $a\in[a_0,1]$, and any sequence $\ell_T$ with
$\ell_T/(Th)\to a$ ($u=0$) or $(T-\ell_T)/(Th)\to a$ ($u=1$),
\begin{equation}
\sqrt{Th}\begin{pmatrix}\operatorname{vec}\!\Big(T^{-1}\sum_{t=1}^{T}\tilde p_{h,t\ell_T}^{*}\bm z_t\bm v_t^{\prime}\Big)\\[2pt]
\bar{\bm v}_{\ell_T}^{*}
\end{pmatrix}\overset{d}{\longrightarrow}\mathcal N\!\left(\begin{pmatrix}\bm0\\\bm0\end{pmatrix},\Pi^{b}(u,a)\right),
\label{eq:B:CLT}
\end{equation}
where $\Pi^{b}(u,a)$ of~\eqref{eq:B:PiB} is positive definite, with
$\bar{\bm v}_{\ell}^{*}:=\sum_{s=1}^{T}p_{h,s\ell}^{*}\bm v_s$.
\end{bassumption}

\begin{bassumption}\label{A:B3} Boundary HAC regularity:
\begin{enumerate}
\item[(i)] Let $(x,y)\in\{(\bm v,\bm z),(\bm z,\bm v)\}$. The one-sided double-weight means satisfy
\[
\sup_{\ell\in B(a_0)}\big\| T^{-1}\textstyle\sum_{t,s}k_{h,t\ell}^{*}w_{h,st}^{*}\mathbb E[\bm x_t\bm y_s^{\prime}]\big\|=O((Th)^{-1}),
\]
and the same holds with $p_{h,st}^{*}$ in place of $w_{h,st}^{*}$, and with
$k_{h,t\ell}^{*}u_{t\ell}$ in place of $k_{h,t\ell}^{*}$.
\item[(ii)] The truncation lag satisfies $q_L\to\infty$ and $q_L\,\tau_{NT}^{1/2}\to0$.
\item[(iii)] For the true process, the boundary Newey--West estimator
$\check\Pi^{b,0}(\ell_T)$ of~\eqref{eq:B:PihatB} computed from
$\bm\xi_t^{*0}:=\big(\tilde p_{h,t\ell_T}^{*}\operatorname{vec}(\bm z_t\bm v_t^{\prime})^{\prime},\ \tilde p_{h,t\ell_T}^{*}\bm v_t^{\prime}\big)^{\prime}$
converges in probability to $\Pi^{b}(u,a)$ along the sequences of
Assumption~\ref{A:B2}.
\item[(iv)] $\sup_{\ell\in B(a_0)}T^{-1}\sum_{t=1}^{T}\big\|\widehat{\bm v}_t^{(\ell)}-H^{(\ell)\prime }k_{h,t\ell}^{*1/2}\bm v_t\big\|^{4}=O_P\big(h^{-1}\tau_{NT}^{2}\big)$,
where $\widehat{\bm v}_t^{(\ell)\prime }$ is the $t$-th row of $\widehat{\bm V}^{(\ell)}$.
\end{enumerate}
\end{bassumption}

Throughout this appendix, the kernel-weighted moment conditions of Assumptions~\ref{A:4}(iv),(vi) and~\ref{A:5}(i)--(iii) are re-read with $k_{h,t\ell}^{*}$ (and, where the smoother
is local linear, $p_{h,t\ell}^{*}$) in place of $k_{h,t\ell}$; since
$k^{*}\le(2+o(1))k$ pointwise, $\sum_t p_{h,t\ell}^{*2}=O((Th)^{-1})$ and
$\sup_t|p_{h,t\ell}^{*}|=O((Th)^{-1})$ (Lemma~\ref{Lemma:B1}(ii),(iv)), the same
uniform constants absorb the change. The bandwidth conditions of
Assumption~\ref{A:3}(ii) are unchanged; $Th^{5}\to0$ provides
$\sqrt{Th}\,h^{2}\to0$. Assumption~\ref{A:B3}(ii)--(iii) are the boundary
counterparts of Assumption~\ref{A:7}(i)--(ii) and of the HAC conditions in
\citet{Andrews1991}; for $h\asymp T^{-1/3}$,
$q_L=o(\min\{N^{1/2},T^{1/3}\})$.

\begin{lemma}\label{Lemma:B1} Under Assumptions~\ref{A:3}(i) and~\ref{A:B1}(ii):
\begin{enumerate}
\item[(i)] $\sup_{\ell\in[1,T]}\big|T^{-1}\sum_{t=1}^{T}k_{h,t\ell}^{*}-1\big|=O((Th)^{-1})$;
\item[(ii)] $\sup_{\ell,t}k_{h,t\ell}^{*}=O(h^{-1})$, $\sup_{\ell,t}w_{h,t\ell}^{*}=O((Th)^{-1})$, and, for $\ell\in B(a_0)$, $\sup_{t}|p_{h,t\ell}^{*}|=O((Th)^{-1})$ (equivalently $\sup_{t}|\tilde p_{h,t\ell}^{*}|=O(h^{-1})$);
\item[(iii)] for $\ell=\lfloor aTh\rfloor$,
$T^{-1}\sum_{t}k_{h,t\ell}^{*}u_{t\ell}^{j}=\mu_j^{*}(a)+O((Th)^{-1})$,
$j=0,1,2$, uniformly in $a\in[a_0,1]$; moreover
$\sum_t p_{h,t\ell}^{*}=1$ and $\sum_t p_{h,t\ell}^{*}u_{t\ell}=0$ exactly,
and $\sum_t p_{h,t\ell}^{*}u_{t\ell}^{2}=O(1)$; in the $k$-scale form
$\sum_t\tilde p_{h,t\ell}^{*}=T$, $\sum_t\tilde p_{h,t\ell}^{*}u_{t\ell}=0$,
$\sum_t\tilde p_{h,t\ell}^{*}u_{t\ell}^{2}=O(T)$;
\item[(iv)] $\sum_t k_{h,t\ell}^{*2}=O(Th^{-1})$,
$\sum_t p_{h,t\ell}^{*2}=O((Th)^{-1})$, and
$\sum_t\tilde p_{h,t\ell}^{*2}=O(Th^{-1})$, uniformly;
\item[(v)] for $f\in C^{2}([0,1])$,
$T^{-1}\sum_t k_{h,t\ell}^{*}f(t/T)=f(\ell/T)+h\mu_1^{*}(a_\ell)f^{\prime}(\ell/T)+O(h^{2}+(Th)^{-1})$
and $T^{-1}\sum_t\tilde p_{h,t\ell}^{*}f(t/T)=\sum_t p_{h,t\ell}^{*}f(t/T)=f(\ell/T)+O(h^{2})$, uniformly over
$\ell\in B(a_0)$.
\end{enumerate}
\end{lemma}

\begingroup\setlength{\emergencystretch}{3em}
\noindent\textbf{Proof of Lemma~\ref{Lemma:B1}.}
The Riemann-sum argument of \citet{Su2017},
$\frac{1}{Th}\sum_{t=1}^{T}K_{r}^{*}\!\big(\frac{t-r}{Th}\big)=1+O((Th)^{-1})$
uniformly in $r/T\in(0,1]$, gives (i). Applied to $u^{j}K_{\ell}^{*}(u)$, of
variation $O(1)$ uniformly in $a\in[a_0,1]$ since $K_\ell^{*}\le2k$, it gives
(iii), the Riemann sums running over the available window
$[-(a-1/(Th)),1]$.
\par\endgroup

Part (ii) follows: $\sup_{t}k_{h,t\ell}^{*}=O(h^{-1})$
since $K_\ell^{*}\le2k$; then, with $\sum_t
k_{h,t\ell}^{*}=T(1+O((Th)^{-1}))$ by (i),
$\sup_{\ell,t}w_{h,t\ell}^{*}\le
2h^{-1}\sup_{t}k_{h,t\ell}/\sum_t k_{h,t\ell}^{*}
=O((Th)^{-1})$; for
the local linear normalizer, (iii) gives
$T^{-1}\sum_s k_{h,s\ell}^{*}\bm x_{s\ell}\bm x_{s\ell}^{\prime}\to\big[\begin{smallmatrix}1&\mu_1^{*}(a)\\\mu_1^{*}(a)&\mu_2^{*}(a)\end{smallmatrix}\big]$,
invertible with determinant $\mu_2^{*}(a)-\mu_1^{*}(a)^{2}\ge c(a_0)>0$ on
$[a_0,1]$, so its inverse is $O(c(a_0)^{-1})$.

The exact identities $\sum_t p_{h,t\ell}^{*}=1$ and
$\sum_t p_{h,t\ell}^{*}u_{t\ell}=0$ are algebra
($\bm e_1^{\prime}(X^{\prime}X)^{-1}X^{\prime}X\bm e_j=\bm e_1^{\prime}\bm e_j$,
$j=1,2$), and they give $\sum_t p_{h,t\ell}^{*}u_{t\ell}^{2}=O(1)$; (iv) is
$\sum_t k_{h,t\ell}^{*2}=O(Th^{-1})$ plus the quadratic form
$\bm e_1^{\prime}(X^{\prime}X)^{-1}\big(\sum_t k_{h,t\ell}^{*2}\bm x_{t\ell}\bm x_{t\ell}^{\prime}\big)(X^{\prime}X)^{-1}\bm e_1=O(T^{-2})\,O(Th^{-1})\,O(1)=O((Th)^{-1})$,
the $\tilde p^{*}$ versions following by multiplication by $T,T^{2}$.

Part (v)
is the standard equivalent-kernel expansion (cf.\ \citet{FanGijbels1996}): the
moment identities leave the remainder
$\tfrac12 f^{\prime\prime} h^{2}\sum_t p_{h,t\ell}^{*}u_{t\ell}^{2}+O\big(h^{3}\sum_t|p_{h,t\ell}^{*}|\big)=O(h^{2})$
with $\sum_t|p_{h,t\ell}^{*}|=O(1)$ by (ii)--(iii); the local constant display
uses (i) and (iii). \rule{0.5em}{0.5em}

\medskip
\begin{lemma}\label{Lemma:B2} Suppose Assumptions~\ref{A:1}--\ref{A:4} and~\ref{A:B1} hold. Then, uniformly over $\ell\in B(a_0)$:
\begin{enumerate}
\item[(i)] $\|H^{(\ell)}\|=O_P(1)$ and $\|(H^{(\ell)})^{-1}\|=O_P(1)$;
\item[(ii)] $T^{-1}\big\|\widehat{\bm V}^{(\ell)}-\bm V^{(\ell)}H^{(\ell)}\big\|^{2}=O_P(\tau_{NT})$;
\item[(iii)] $T^{-1}\big\|\big(\widehat{\bm V}^{(\ell)}-\bm V^{(\ell)}H^{(\ell)}\big)^{\prime}\bm V^{(\ell)}H^{(\ell)}\big\|=O_P(\tau_{NT})$ and
$T^{-1}\big\|\big(\widehat{\bm V}^{(\ell)}-\bm V^{(\ell)}H^{(\ell)}\big)^{\prime}\widehat{\bm V}^{(\ell)}\big\|=O_P(\tau_{NT})$;
\item[(iv)] $N^{-1}\sum_i\big\|T^{-1}\big(\widehat{\bm V}^{(\ell)}-\bm V^{(\ell)}H^{(\ell)}\big)^{\prime}\bm u_i^{*(\ell)}\big\|^{2}=O_P(\tau_{NT})$;
\item[(v)] $N^{-1}\big\|\widehat{\bm\beta}_\ell-\big(\bm\beta_\ell+hM_1^{*}(a_\ell)\dot{\bm\beta}_\ell\big)(H^{(\ell)})^{-1\prime }\big\|^{2}=O_P(\tau_{NT})$;
\item[(vi)] $\big\|H^{(\ell)}H^{(\ell)\prime }-\Sigma_{\bm v}^{-1}\big\|=O_P\big(N^{-1}+T^{-1/2}h^{-1/2}+h^{2}\big)$.
\end{enumerate}
If in addition Assumptions~\ref{A:5},~\ref{A:B2} and
\ref{A:B3}(i),(iv) hold, then with
$\bm d_t:=\widehat{\bm v}_t^{(\ell)}-H^{(\ell)\prime }k_{h,t\ell}^{*1/2}\bm v_t$ and
$\bm r_t^{*}:=\widehat{\bm z}_t^{*(\ell)}-k_{h,t\ell}^{*1/2}\bm z_t$, where
$\widehat{\bm z}_t^{*(\ell)}:=\dot{\bm g}_t^{*}-\widehat{\bm\theta}_\ell\widehat{\bm v}_t^{(\ell)}-\widehat{\bm\theta}_\ell^{\mathrm{slope}}\big(u_{t\ell}\widehat{\bm v}_t^{(\ell)}\big)$
with $\widehat{\bm\theta}_\ell^{\mathrm{slope}}:=\dot{\bm G}^{(\ell)\prime }\tilde{\bm V}_a(\tilde{\bm V}_a^{\prime}\tilde{\bm V}_a)^{-1}[0,\mathbb I_K]^{\prime}$
($D\times K$, estimating $h\dot{\bm\theta}_\ell(H^{(\ell)})^{-1\prime }$):
\begin{enumerate}
\item[(vii)] $T^{-1}\sum_t\|\bm r_t^{*}\|^{2}=O_P(\tau_{NT})$,
$T^{-1}\sum_t\|\bm r_t^{*}\|^{4}=O_P\big(h^{-1}\tau_{NT}^{2}\big)$,
$h\,T^{-1}\sum_t\|\widehat{\bm v}_t^{(\ell)}\|^{4}=O_P(1)$, and
$h\,T^{-1}\sum_t k_{h,t\ell}^{*2}\big(\|\bm z_t\|^{4}+\|\bm v_t\|^{4}\big)=O_P(1)$.
\end{enumerate}
\end{lemma}

The $h^{2}$ component of $\tau_{NT}$ is the analogue of the $O(h^{2})$ bias
component of the corrected uniform rates of \citet[Theorem~2.5]{SuWang2020};
our stochastic remainders carry no logarithmic factor because the uniformity
here is over $B(a_0)$ and the distribution results of
Theorem~\ref{Thm:BoundaryCLT} are along sequences, as in
Assumption~\ref{A:B2}.

\noindent\textbf{Proof of Lemma~\ref{Lemma:B2}.}
The proof follows that of Lemmas~\ref{Lemma:1}--\ref{Lemma:2} and~\ref{Lemma:6} in Appendix~\ref{APP:lemmas} with $k^{*},p^{*}$ in place of $k$ and the supremum over $B(a_0)$; all moment bounds carry over unchanged because $\sup_{s,t}w_{h,st}^{*}=O((Th)^{-1})$ and $\sum_s w_{h,st}^{*}=1$ (Lemma~\ref{Lemma:B1}(ii)--(iii)), the outer normalizations $\sum_t k_{h,t\ell}^{*}=T(1+O((Th)^{-1}))$ and $\sum_t k_{h,t\ell}^{*2}=O(Th^{-1})$ (Lemma~\ref{Lemma:B1}(i),(iv)) replace the interior ones, and Assumptions~\ref{A:4}(iv),(vi) and~\ref{A:5}(i)--(iii) are re-read with $k^{*},p^{*}$. Parts (i)--(iv) follow from the PCA remainder equation, (v) identifies the loading drift, (vi) the rotation deviation, and (vii) the score bounds.

\emph{(i)--(iv).} Write $\widehat{\bm V}=\widehat{\bm V}^{(\ell)}$, $\bm V=\bm V^{(\ell)}$, $H=H^{(\ell)}$, $\bm G=\widehat{\bm V}-\bm V H$, and decompose the weighted demeaned panel as in the proof of Lemma~\ref{Lemma:1}, $\bm X=\bm V\bm B^{\prime}+\bm P$, $\bm P=\bm U+\bm\Delta+\bm F$, with the boundary row definitions of $\bm U,\bm\Delta,\bm F$; the PCA equation
\begin{equation}
\bm G\bm S=\Big(\frac{\bm V\bm A^{\prime}}{T}+\frac{\bm A\bm V^{\prime}}{T}+\frac{\bm P\bm P^{\prime}}{NT}\Big)\widehat{\bm V},\quad\text{with}\quad \bm A=\frac{\bm P\bm B}{N},\quad \bm S=\bm S_{NT}^{(\ell)},
\label{eq:B:pcaremainder}
\end{equation}
is unchanged.

The only new deterministic input is the one-sided mean of the loading drift. Since $\mathbb E[\bm v_t\bm v_s^{\prime}]=0$ for $t\neq s$ up to the covariance terms handled in Lemma~\ref{Lemma:1}(iii), and $\sum_s w_{h,st}^{*}\tau_{st}=\mu_1^{*}(a_t)+O((Th)^{-1})$, Lemma~\ref{Lemma:B1}(iii) gives
\begin{equation}
\frac{\mathbb E[\bm V^{\prime}\bm\Delta\bm B]}{NT}=\Sigma_{\bm v}\Big[T^{-1}\sum_t k_{h,t\ell}^{*}\big(D_t-\textstyle\sum_s w_{h,st}^{*}D_s\big)^{\prime}\Big]\frac{\bm B}{N}
=h\,M_1^{*}(a_\ell)\,\Sigma_{\bm v}\frac{\dot{\bm\beta}_\ell^{\prime}\bm\beta_\ell}{N}+O\big(h^{2}+(Th)^{-1}\big),
\label{eq:B:driftmean}
\end{equation}
the inner-demean part of the bracket being $O((Th)^{-1}+T^{-1})$ by
$\sup_{s,t}w_{h,st}^{*}=O((Th)^{-1})$ and the covariance summability in
Assumption~\ref{A:2}(ii); this lies in $\operatorname{span}(\bm V)$ from the left. Because $H$ is the projection rotation, $\bm V^{\prime}\bm G=\bm V^{\prime}\widehat{\bm V}-\bm V^{\prime}\bm V H=0$ identically; premultiplying~\eqref{eq:B:pcaremainder} by $\bm V^{\prime}/T$ therefore annihilates the deterministic drift exactly.

The remaining analysis is identical to that of Lemma~\ref{Lemma:1}(ii)--(v) with the weight bounds of Lemma~\ref{Lemma:B1}(ii),(iv); only $\bm F$ changes, its level $\bm\mu_t-L_t^{*}\bm\mu$ being $O(h)$ at boundary dates (the symmetry cancellation of the smooth mean fails there) with zero mean in projections onto $\bm V$, since $\mathbb E[\bm v_t]=\bm0$, absorbed in $\rho:=N^{-1/2}+(Th)^{-1/2}+h$. Hence $\|\bm F\|_F/\sqrt{NT}=O_P(h+(Th)^{-1/2})$, $\|\bm\Delta\|_F/\sqrt{NT}=O_P(h)$, $\|\bm U\|_F/\sqrt{NT}=O_P(1)$, $\|\bm V\|_F/\sqrt T=O_P(1)$ and $\bm S^{-1}=O_P(1)$ as in Lemma~\ref{Lemma:1}, and~\eqref{eq:B:pcaremainder} with $\widehat{\bm V}^{\prime}\widehat{\bm V}/T=\mathbb I_K$ gives $\|\bm G\|_F/\sqrt T=O_P(\rho)$, proving (ii).

Lemma~\ref{Lemma:B2}(iii) and~(iv) follow exactly as Lemma~\ref{Lemma:1}(iii)--(v) with Assumptions~\ref{A:4}(iv),(vi) re-read with $k^{*}$, the one-sided drift contributing only through~\eqref{eq:B:driftmean} and annihilated by $\bm V^{\prime}\bm G=0$; Lemma~\ref{Lemma:B2}(i) then follows from $\|H\|\le\|\bm V^{\prime}\widehat{\bm V}/T\|\,\|(\bm V^{\prime}\bm V/T)^{-1}\|=O_P(1)$ and from Lemma~\ref{Lemma:B2}(vi) below.

\emph{(v).} From $\widehat{\bm\beta}_\ell=\bm X^{\prime}\widehat{\bm V}/T$,
\begin{align}
\widehat{\bm\beta}_\ell-\big(\bm\beta_\ell+hM_1^{*}(a_\ell)\dot{\bm\beta}_\ell\big)(H^{(\ell)})^{-1\prime }
&=\bm\beta_\ell\Big(\frac{\bm V^{\prime}\widehat{\bm V}}{T}\Big)
+\frac{\bm\Delta^{\prime}\widehat{\bm V}}{T}+\frac{\bm U^{\prime}\widehat{\bm V}}{T}+\frac{\bm F^{\prime}\widehat{\bm V}}{T}\nonumber\\
&\quad-\big(\bm\beta_\ell+hM_1^{*}(a_\ell)\dot{\bm\beta}_\ell\big)(H^{(\ell)})^{-1\prime }.\label{eq:B:betahat}
\end{align}
Here $\bm V^{\prime}\widehat{\bm V}/T=(\bm V^{\prime}\bm V/T)H$ exactly, since $\bm V^{\prime}\bm G=0$; (vi) below gives
\[
\bm\beta_\ell\Sigma_{\bm v}H=\bm\beta_\ell(H^{(\ell)})^{-1\prime }\big(H^{(\ell)\prime }\Sigma_{\bm v}H^{(\ell)}\big)=\bm\beta_\ell(H^{(\ell)})^{-1\prime }+O_P(\tau_{NT}+(Th)^{-1/2}).
\] By~\eqref{eq:B:driftmean}, the mean of $\bm\Delta^{\prime}\widehat{\bm V}/T$ is $hM_1^{*}(a_\ell)\dot{\bm\beta}_\ell\Sigma_{\bm v}H$ up to $O(h^{2}+(Th)^{-1}+h\tau_{NT}^{1/2})=O_P(\tau_{NT})$, canceling the drift term by the same identity. The centered parts of the $\bm\Delta$ and $\bm U$ blocks are $O_P((Th)^{-1/2}+h(Th)^{-1/2})$ and $O_P((Th)^{-1/2})$ by Assumptions~\ref{A:2}(ii)--(iii) and~\ref{A:4}(iv); the $\bm F$ block has $\|\bm F\|_F^{2}/(NT)=O_P(h^{2}+(Th)^{-1})$ with vanishing mean. Squaring and averaging over $i$ gives (v).

\emph{(vi).} Part (vi) follows as in the proof of Lemma~\ref{Lemma:2}(ii): by Lemma~\ref{Lemma:B1}(i),(iv), $\mathbb E(\bm V^{\prime}\bm V/T)=T^{-1}\sum_t k_{h,t\ell}^{*}\Sigma_{\bm v}=\Sigma_{\bm v}(1+O((Th)^{-1}))$ and $\|\bm V^{\prime}\bm V/T-T^{-1}\sum_t k_{h,t\ell}^{*}\Sigma_{\bm v}\|=O_P((Th)^{-1/2})$ by the bounded covariance row sums; with $\widehat{\bm V}^{\prime}\widehat{\bm V}/T=\mathbb I_K$ and (iii), $H^{\prime}\Sigma_{\bm v}H=\mathbb I_K+O_P(N^{-1}+(Th)^{-1/2}+h^{2})$, and inverting and multiplying by $H$ on the left and $H^{\prime}$ on the right, using that $\lambda_{\min}(\Sigma_{\bm v})>0$ forces $\lambda_{\min}(HH^{\prime})$ away from zero, gives (vi).

\emph{(vii).} Part (vii) follows from the proof of Lemma~\ref{Lemma:6}(ii)--(iii) with the one-sided decomposition and the interaction column substituted as above:
\begin{equation}
\bm e_t^{*}:=(\bm c_t-\tilde{\bm c}_t^{*})+\big(\bm\theta_t-\bm\theta_\ell-h\dot{\bm\theta}_\ell u_{t\ell}\big)\bm v_t-\bm\theta_\ell\tilde{\bm v}_t^{*}-h\dot{\bm\theta}_\ell u_{t\ell}\tilde{\bm v}_t^{*}-h\dot{\bm\theta}_\ell\textstyle\sum_s p_{h,st}^{*}(\tau_{st}-\tau_{tt})\bm v_s-\tilde{\bm z}_t^{*}+O_P(h^{2}),
\label{eq:B:third-decomp}
\end{equation}
of the locally demeaned factor, where $\tilde{\bm v}_t^{*}:=\sum_s p_{h,st}^{*}\bm v_s$, $\tilde{\bm c}_t^{*},\tilde{\bm z}_t^{*}$ are the local linear smoothers, and the exact identity $\sum_s p_{h,st}^{*}\tau_{st}=\tau_{tt}=0$ (Lemma~\ref{Lemma:B1}(iii)) was used; the interaction column absorbs the exposure drift, with $\widehat{\bm\theta}_\ell^{\mathrm{slope}}$ estimating $h\dot{\bm\theta}_\ell(H^{(\ell)})^{-1\prime }$ and satisfying the expansion~\eqref{eq:B:exptheta}.

By Lemma~\ref{Lemma:B1}(v), $T^{-1}\sum_t k_{h,t\ell}^{*}\|\bm c_t-\tilde{\bm c}_t^{*}\|^{2}=O(h^{4})$ and the $\bm\theta$-drift remainder contributes $O(h^{4})$; the double-weight means of the $\tilde{\bm v}_t^{*},\tilde{\bm z}_t^{*}$ terms are $O((Th)^{-1})$ by Assumption~\ref{A:B3}(i), and their centered parts are $O_P((Th)^{-1})$ by the cumulant-summation argument of Lemma~\ref{Lemma:4}(iv) with $\sup_t|p_{h,st}^{*}|=O((Th)^{-1})$ and $\sum_t|p_{h,st}^{*}|=O(1)$ (Lemma~\ref{Lemma:B1}(ii)--(iii)), so $T^{-1}\sum_t k_{h,t\ell}^{*}\|\bm e_t^{*}\|^{2}=O_P(h^{2}+(Th)^{-1})=O_P(\tau_{NT})$.

Next substitute
$\bm r_t^{*}=k_{h,t\ell}^{*1/2}\bm e_t^{*}-\bm\theta_\ell(H^{(\ell)})^{-1\prime }\bm d_t-\big(\widehat{\bm\theta}_\ell-\bm\theta_\ell(H^{(\ell)})^{-1\prime }\big)\widehat{\bm v}_t^{(\ell)}\allowbreak-h\dot{\bm\theta}_\ell u_{t\ell}(H^{(\ell)})^{-1\prime }\bm d_t\allowbreak-\big(\widehat{\bm\theta}_\ell^{\mathrm{slope}}-h\dot{\bm\theta}_\ell(H^{(\ell)})^{-1\prime }\big)u_{t\ell}\widehat{\bm v}_t^{(\ell)}$.
Use $\|\widehat{\bm\theta}_\ell-\bm\theta_\ell(H^{(\ell)})^{-1\prime }\|^{2}=O_P((Th)^{-1}+\tau_{NT})$ (and the same for the slope block). Also use $|u_{t\ell}|\le1+o(1)$, $T^{-1}\sum_t\|\widehat{\bm v}_t^{(\ell)}\|^{2}=K$, and $T^{-1}\sum_t\|\bm d_t\|^{2}=O_P(\tau_{NT})$ by (ii); the $c_r$-inequality gives $T^{-1}\sum_t\|\bm r_t^{*}\|^{2}=O_P(\tau_{NT})$.

The fourth-moment bound uses the same decomposition. Assumption~\ref{A:B3}(iv) gives $T^{-1}\sum_t\|\bm d_t\|^{4}=O_P(h^{-1}\tau_{NT}^{2})$, (iii) of Lemma~\ref{Lemma:6} gives $T^{-1}\sum_t\|\widehat{\bm v}_t^{(\ell)}\|^{4}=O_P(h^{-1})$, and $T^{-1}\sum_t k_{h,t\ell}^{*2}\|\bm e_t^{*}\|^{4}=O_P(h^{-1}\tau_{NT}^{2})$ by the eighth-moment bound of Assumption~\ref{A:2}(i), the fourth-cumulant summability of Assumption~\ref{A:2}(iii), and $\sum_t k_{h,t\ell}^{*2}=O(Th^{-1})$; hence $T^{-1}\sum_t\|\bm r_t^{*}\|^{4}=O_P(h^{-1}\tau_{NT}^{2})$. The two remaining bounds follow exactly as in Lemma~\ref{Lemma:6}(iii) with $k^{*}$. This completes the proof. \rule{0.5em}{0.5em}

\subsection{Asymptotic Distribution and Inference}\label{Sec:BoundaryResults}

\medskip
\begin{proposition}\label{Prop:Bexpansion} Suppose Assumptions~\ref{A:1}--\ref{A:5},
\ref{A:B1} and~\ref{A:B3}(i) hold. Then, uniformly
over $\ell\in B_L(a_0)\cup B_R(a_0)$,
\begin{align}
\widehat{\bm\gamma}_\ell-H^{(\ell)\prime }\bm\gamma_\ell&=H^{(\ell)\prime }\bar{\bm v}_\ell^{*}+O_P\big(N^{-1}+T^{-1}h^{-1}+h^{2}\big),\label{eq:B:expgamma}\\
\widehat{\bm\theta}_\ell-\bm\theta_\ell(H^{(\ell)})^{-1\prime }&=T^{-1}\sum_{t=1}^{T}\tilde p_{h,t\ell}^{*}\bm z_t\bm v_t^{\prime}H^{(\ell)}+O_P\big(N^{-1}+T^{-1}h^{-1}+h^{2}\big).\label{eq:B:exptheta}
\end{align}
\end{proposition}
\noindent\textbf{Proof of Proposition~\ref{Prop:Bexpansion}.}
\emph{Second pass: proof of~\eqref{eq:B:expgamma}.} The proof has three blocks: the remainder order, the drift cancellation, and the resulting expansion. Decompose
$\bar{\bm r}_\ell^{*}=\bm\beta_\ell\big(\bm\gamma_\ell+\bar{\bm v}_\ell^{*}\big)+\bm\delta_\ell^{*}$, where
\begin{equation}
\bm\delta_\ell^{*}:=\Big(\textstyle\sum_s p_{h,s\ell}^{*}\bm\beta_s\bm\gamma_s-\bm\beta_\ell\bm\gamma_\ell\Big)+\Big(\textstyle\sum_s p_{h,s\ell}^{*}\bm\beta_s\bm v_s-\bm\beta_\ell\textstyle\sum_s p_{h,s\ell}^{*}\bm v_s\Big)+\textstyle\sum_s p_{h,s\ell}^{*}\bm u_s.
\label{eq:B:delta2}
\end{equation}

\emph{Remainder order.} By Lemma~\ref{Lemma:B1}(v) the first term is $O(h^{2})$. The second is mean zero with
\[
\mathbb E\big\|N^{-1/2}\textstyle\sum_s p_{h,s\ell}^{*}(\bm\beta_s-\bm\beta_\ell)\bm v_s\big\|^{2}=O\big(h^{2}(Th)^{-1}\big),
\]
because $\sum_s(p_{h,s\ell}^{*}\tau_{s\ell})^{2}=O((Th)^{-1})$ by Lemma~\ref{Lemma:B1}(ii)--(iii) and the covariance operator of $\bm v$ is bounded. Hence it is $O_P(h(Th)^{-1/2})$. The third is $O_P((NTh)^{-1/2})$ by Assumptions~\ref{A:4}(i)--(ii). Thus
\begin{equation}
N^{-1}\widehat{\bm\beta}_\ell^{\mathrm{tar}\prime }\bm\delta_\ell^{*}=O_P\big(h^{2}+h(Th)^{-1/2}+(NTh)^{-1/2}\big)=O_P\big(\tau_{NT}\big),
\label{eq:B:delorder}
\end{equation}
the equality by the AM-GM absorption $2h(Th)^{-1/2}\le h^{2}+T^{-1}h^{-1}$.

\emph{Drift cancellation.} The identity is
\[
\bm\beta_\ell\big(\bm\gamma_\ell+\bar{\bm v}_\ell^{*}\big)=\big[\widehat{\bm\beta}_\ell^{\mathrm{tar}}-h\,\tilde M_1^{*}(a_\ell)\,\dot{\widehat{\bm\beta}}_\ell^{\perp}\big](H^{(\ell)})^{\prime}\big(\bm\gamma_\ell+\bar{\bm v}_\ell^{*}\big)+O(h^{2}),
\]
up to stochastic errors bounded in what follows. It holds because $\widehat{\bm\beta}_\ell^{\mathrm{tar}}-h\tilde M_1^{*}\dot{\widehat{\bm\beta}}_\ell^{\perp}=\widehat{\bm\beta}_\ell-h\tilde M_1^{*}\dot{\widehat{\bm\beta}}_\ell$ exactly, while Lemma~\ref{Lemma:B2}(v) and its slope counterpart give $\widehat{\bm\beta}_\ell=(\bm\beta_\ell+hM_1^{*}\dot{\bm\beta}_\ell)(H^{(\ell)})^{-1\prime }+\bm E$ and $\dot{\widehat{\bm\beta}}_\ell=\dot{\bm\beta}_\ell(H^{(\ell)})^{-1\prime }(1+M_1^{*\prime })+\bm E_s$, with $N^{-1}\|\bm E\|^{2}=O_P(\tau_{NT})$ and $\bm E_s=O(h)+O_P(\tau_{NT}^{1/2})$ (the drift chain $1+M_1^{*\prime }$), and $\tilde M_1^{*}(1+M_1^{*\prime })=M_1^{*}$ cancels the in-span drift exactly.

\emph{Expansion.} Since $\widehat{\bm\beta}_\ell^{\mathrm{tar}\prime }\dot{\widehat{\bm\beta}}_\ell^{\perp}=0$ exactly and $\widehat{\bm\beta}_\ell^{\mathrm{tar}}$ lies in the span of $\widehat{\bm\beta}_\ell$, the Gram $\tilde{\bm X}_\ell^{\prime}\tilde{\bm X}_\ell$ is block diagonal and the normal equations reduce blockwise; substituting the identity into~\eqref{eq:B:delta2} (the drift term vanishing exactly by $\widehat{\bm\beta}_\ell^{\mathrm{tar}\prime }\dot{\widehat{\bm\beta}}_\ell^{\perp}=0$), the first block then follows the proof of Lemma~\ref{Lemma:3} with $\bar{\bm r}_\ell^{*}$ and the block-diagonal design, giving
\begin{align}
\widehat{\bm\gamma}_\ell&=\Big(\frac{\widehat{\bm\beta}_\ell^{\mathrm{tar}\prime }\widehat{\bm\beta}_\ell^{\mathrm{tar}}}{N}\Big)^{-1}\frac{\widehat{\bm\beta}_\ell^{\mathrm{tar}\prime }\bar{\bm r}_\ell^{*}}{N}\nonumber\\
&=H^{(\ell)\prime }\big(\bm\gamma_\ell+\bar{\bm v}_\ell^{*}\big)+\Big(\frac{\widehat{\bm\beta}_\ell^{\mathrm{tar}\prime }\widehat{\bm\beta}_\ell^{\mathrm{tar}}}{N}\Big)^{-1}\frac{\widehat{\bm\beta}_\ell^{\mathrm{tar}\prime }\bm\delta_\ell^{*}}{N}
+O_P\big(\tau_{NT}+h^{2}+h\tau_{NT}^{1/2}(1+(Th)^{-1/2})\big).\label{eq:B:gammacompute}
\end{align}

The error $\bm E$ in $\widehat{\bm\beta}_\ell^{\mathrm{tar}}=\bm\beta_\ell R+hM_1^{*}(a_\ell)\dot{\bm\beta}_\ell^{\perp}R+\bm E$, with $R:=(H^{(\ell)})^{-1\prime }$, contributes through the projection $\widehat{\bm\beta}_\ell^{\mathrm{tar}\prime }\bm E/N=R^{\prime}\bm\beta_\ell^{\prime}\bm E/N+hM_1^{*}R^{\prime}\dot{\bm\beta}_\ell^{\perp\prime }\bm E/N+\bm E^{\prime}\bm E/N=O_P(\tau_{NT})$, with $H^{(\ell)\prime }(\bm\gamma_\ell+\bar{\bm v}_\ell^{*})=O_P(1)$ and no drift coefficient; here $\bm\beta_\ell^{\prime}\bm E/N=O_P(\tau_{NT})$ follows from the proof of Lemma~\ref{Lemma:B2}(v) via~\eqref{eq:B:betahat}, $\bm E^{\prime}\bm E/N=O_P(\tau_{NT})$, and $hM_1^{*}\dot{\bm\beta}_\ell^{\perp\prime }\bm E/N=O_P(h\tau_{NT}^{1/2})=O_P(\tau_{NT})$. Only $\bm E_s$ multiplies the drift coefficient, as $h\tilde M_1^{*}\bm E_s$, contributing $O_P(h\tau_{NT}^{1/2})=O_P(\tau_{NT})$ by $2h\tau_{NT}^{1/2}\le h^{2}+\tau_{NT}$. The last term is $O_P(h^{2}+h(Th)^{-1/2}+(NTh)^{-1/2})=O_P(\tau_{NT})$ by~\eqref{eq:B:delorder}. Since $\|\bar{\bm v}_\ell^{*}\|=O_P((Th)^{-1/2})$, this proves~\eqref{eq:B:expgamma}.

\emph{Third pass: proof of~\eqref{eq:B:exptheta}.} The proof has three blocks: the Schur decomposition, the moments and equivalent kernel, and the error block.

\emph{Schur decomposition.} With $\bm e_t^{*}$ of~\eqref{eq:B:third-decomp} and $\bm Z^{(\ell)}$ the matrix with rows
$k_{h,t\ell}^{*1/2}\bm z_t^{\prime}$, the model reads
\[
\dot{\bm G}^{(\ell)}=\tilde{\bm V}_a\big[(\bm\theta_\ell(H^{(\ell)})^{-1\prime })^{\prime},(h\dot{\bm\theta}_\ell(H^{(\ell)})^{-1\prime })^{\prime}\big]^{\prime}+\bm Z^{(\ell)}+\bm E^{(\ell)}
\]
up to the PCA error. Writing $Q:=\widehat{\bm V}^{(\ell)\prime }\widehat{\bm V}^{(\ell)}/T=\mathbb I_K$, $Q_1:=\widehat{\bm V}^{(\ell)\prime }\operatorname{diag}(\bm u_\ell)\widehat{\bm V}^{(\ell)}/T$ and $Q_2:=\widehat{\bm V}^{(\ell)\prime }\operatorname{diag}(\bm u_\ell^{2})\widehat{\bm V}^{(\ell)}/T$, the block inverse with Schur complement $S_1:=T(Q-Q_1Q_2^{-1}Q_1)$ gives, for the $D\times K$ coefficient block,
\begin{align}
\widehat{\bm\theta}_\ell={}&\bm\theta_\ell(H^{(\ell)})^{-1\prime }+\big[\bm Z^{(\ell)\prime }\widehat{\bm V}^{(\ell)}-\bm Z^{(\ell)\prime }\operatorname{diag}(\bm u_\ell)\widehat{\bm V}^{(\ell)}\,Q_2^{-1}Q_1\big]S_1^{-1}\nonumber\\
&+\big[\bm E^{(\ell)\prime }\widehat{\bm V}^{(\ell)}-\bm E^{(\ell)\prime }\operatorname{diag}(\bm u_\ell)\widehat{\bm V}^{(\ell)}\,Q_2^{-1}Q_1\big]S_1^{-1}+O_P(\tau_{NT}),
\label{eq:B:schur}
\end{align}
the drift coefficients $\bm\theta_\ell$ and $h\dot{\bm\theta}_\ell$ canceling exactly: the interaction column absorbs the exposure drift, with $\widehat{\bm\theta}_\ell^{\mathrm{slope}}$ estimating $h\dot{\bm\theta}_\ell(H^{(\ell)})^{-1\prime }$. The $O_P(\tau_{NT})$ term collects the contributions with $G=\widehat{\bm V}^{(\ell)}-\bm V^{(\ell)}H^{(\ell)}$ bounded as in Lemma~\ref{Lemma:4}(i),(v) with Assumptions~\ref{A:5}(i)--(iii) re-read.

\emph{Moments and equivalent kernel.} By Lemma~\ref{Lemma:B1}(iii) and Lemma~\ref{Lemma:B2}(vi), $Q_1=\mu_1^{*}(a_\ell)\mathbb I_K+o_P(1)$ and $Q_2=\mu_2^{*}(a_\ell)\mathbb I_K+o_P(1)$, so $S_1/T=(1-\mu_1^{*2}/\mu_2^{*})\mathbb I_K+o_P(1)$ is invertible on $B(a_0)$ (since $\mu_2^{*}-\mu_1^{*2}\ge c(a_0)>0$). The $k$-scale equivalent-kernel identity
\begin{equation}
\tilde p_{h,t\ell}^{*}=T\,p_{h,t\ell}^{*}=\frac{1-\mu_1^{*}(a_\ell)\mu_2^{*}(a_\ell)^{-1}u_{t\ell}}{1-\mu_1^{*}(a_\ell)^{2}\mu_2^{*}(a_\ell)^{-1}}\,k_{h,t\ell}^{*}\big(1+O((Th)^{-1})\big),
\label{eq:B:equivkernel}
\end{equation}
uniform in $t$ on the window, follows from Lemma~\ref{Lemma:B1}(iii) and the $2\times2$ inverse, so the leading term is
\[
\big[\bm Z^{(\ell)\prime }\widehat{\bm V}^{(\ell)}-\bm Z^{(\ell)\prime }\operatorname{diag}(\bm u_\ell)\widehat{\bm V}^{(\ell)}Q_2^{-1}Q_1\big]S_1^{-1}=T^{-1}\textstyle\sum_t \tilde p_{h,t\ell}^{*}\bm z_t\bm v_t^{\prime}H^{(\ell)}+o_P((Th)^{-1/2}).
\]

\emph{Error block.} For the $\bm E^{(\ell)}$ block, the deterministic parts are $O(h^{2})$ by Lemma~\ref{Lemma:B1}(v), the double-weight means are $O((Th)^{-1})$ by Assumption~\ref{A:B3}(i), and the centered parts are $O_P((Th)^{-1})$ by the cumulant-summation argument used for~\eqref{eq:B:third-decomp} in the proof of Lemma~\ref{Lemma:B2}(vii); hence $\big[\bm E^{(\ell)\prime }\widehat{\bm V}^{(\ell)}-\bm E^{(\ell)\prime }\operatorname{diag}(\bm u_\ell)\widehat{\bm V}^{(\ell)}Q_2^{-1}Q_1\big]S_1^{-1}=O_P(h^{2}+(Th)^{-1})=O_P(\tau_{NT})$. This proves~\eqref{eq:B:exptheta} and completes the proof. \rule{0.5em}{0.5em}

\medskip
\begin{theorem}\label{Thm:BoundaryCLT}
Suppose Assumptions~\ref{A:1}--\ref{A:5},
\ref{A:B1},~\ref{A:B2} and~\ref{A:B3}(i) hold. For $\ell_T$ as in
Assumption~\ref{A:B2},
\begin{equation}
\sqrt{Th}\big(\widehat{\bm\lambda}_{\ell_T}-\bm\theta_{\ell_T}\bm\gamma_{\ell_T}\big)\xrightarrow{d}\mathcal N\big(\bm0,\Phi^{b}(u,a)\big),
\label{eq:B:PhiB}
\end{equation}
where $\Phi^{b}(u,a):=\bm W_u\Pi^{b}(u,a)\bm W_u^{\prime}$,
$\bm W_u:=\big(\bm\gamma(u)^{\prime}\Sigma_{\bm v}^{-1}\otimes\mathbb I_D,\ \bm\theta(u)\big)$, and
$\|\bm W_{\ell_T}-\bm W_u\|=O(h)=o(1)$ with
$\bm W_\ell:=(\bm\gamma_\ell^{\prime}\Sigma_{\bm v}^{-1}\otimes\mathbb I_D,\bm\theta_\ell)$.
\end{theorem}
\noindent\textbf{Proof of Theorem~\ref{Thm:BoundaryCLT}.} The proof has three steps: the product expansion, the linearization, and Slutsky's theorem.

\emph{Step 1 (product expansion).} Multiplying~\eqref{eq:B:expgamma} and~\eqref{eq:B:exptheta}, the rotations cancel by
$(H^{(\ell)})^{-1\prime }H^{(\ell)\prime }=\mathbb I_K$, and the cross terms
$(Th)^{-1/2}\tau_{NT}^{1/2}$ are absorbed in $\tau_{NT}$, giving
\begin{equation}
\widehat{\bm\lambda}_{g\ell}-\bm\theta_\ell\bm\gamma_\ell
=\bm\theta_\ell\bar{\bm v}_\ell^{*}
+T^{-1}\textstyle\sum_t \tilde p_{h,t\ell}^{*}\bm z_t\bm v_t^{\prime}\,H^{(\ell)}H^{(\ell)\prime }\bm\gamma_\ell
+O_P\big(\tau_{NT}+(Th)^{-1}\big),
\label{eq:B:prod}
\end{equation}

\emph{Step 2 (linearization).} By Lemma~\ref{Lemma:B2}(vi),
$H^{(\ell)}H^{(\ell)\prime }\bm\gamma_\ell=\Sigma_{\bm v}^{-1}\bm\gamma_\ell+o_P(1)$, so the vectorization identity
$(\bm\gamma_\ell^{\prime}\Sigma_{\bm v}^{-1}\otimes\mathbb I_D)\operatorname{vec}(\bm M)=\bm M\Sigma_{\bm v}^{-1}\bm\gamma_\ell$ gives
\begin{equation}
\sqrt{Th}\big(\widehat{\bm\lambda}_{\ell_T}-\bm\theta_{\ell_T}\bm\gamma_{\ell_T}\big)=\bm W_{\ell_T}\,\sqrt{Th}\Big(\operatorname{vec}\!\big(T^{-1}\textstyle\sum_t \tilde p_{h,t\ell_T}^{*}\bm z_t\bm v_t^{\prime}\big)^{\prime},\ \bar{\bm v}_{\ell_T}^{*\prime }\Big)^{\prime}+o_P(1),
\label{eq:B:Wform}
\end{equation}
the remainder being $o_P(1)$ because $\sqrt{Th}\,\tau_{NT}=o(1)$ by
Assumption~\ref{A:3}(ii) (in particular $Th^{5}\to0$ and $Th/N^{2}\to0$) and
$\bm W_{\ell_T}\to \bm W_u$ by Assumption~\ref{A:B1}(i).

\emph{Step 3 (Slutsky).} Assumption~\ref{A:B2} and Slutsky's theorem then give~\eqref{eq:B:PhiB}. \rule{0.5em}{0.5em}

\medskip
\begin{proposition}\label{Prop:BoundaryVar}
Suppose Assumptions~\ref{A:1}--\ref{A:5} and
\ref{A:B1}--\ref{A:B3} hold. For $\ell_T$ as in Assumption~\ref{A:B2},
$\widehat\Phi_\ell^{b}\to_P\Phi^{b}(u,a)$, where
$\widehat\Phi_\ell^{b}:=\widehat{\bm W}_\ell^{b}\,\widehat\Pi^{b(\ell)}\,\widehat{\bm W}_\ell^{b\prime }$
is the boundary Newey--West \citep{Newey1987} covariance built from the
estimated local scores
\begin{equation}
\widehat{\bm\xi}_t^{*(\ell)}:=\begin{pmatrix}\widehat{\bm a}_t^{*(\ell)}\\[2pt]\widehat{\bm b}_t^{*(\ell)}\end{pmatrix}\quad\text{with}\quad \widehat{\bm a}_t^{*(\ell)}:=\rho_{h,t\ell}^{\circ}\operatorname{vec}\big(\widehat{\bm z}_t^{*(\ell)}\widehat{\bm v}_t^{(\ell)\prime }\big)\quad\text{and}\quad
\widehat{\bm b}_t^{*(\ell)}:=\rho_{h,t\ell}^{*}\widehat{\bm v}_t^{(\ell)},
\label{eq:B:xihatB}
\end{equation}
with $\rho_{h,t\ell}^{\circ}:=\tilde p_{h,t\ell}^{*}/k_{h,t\ell}^{*}=Tp_{h,t\ell}^{*}/k_{h,t\ell}^{*}$
and $\rho_{h,t\ell}^{*}:=\tilde p_{h,t\ell}^{*}/k_{h,t\ell}^{*1/2}=Tp_{h,t\ell}^{*}/k_{h,t\ell}^{*1/2}$
(both defined as $0$ where $k_{h,t\ell}^{*}=0$; equivalently, in the unweighted
residual $\widehat{\bm z}_t$ and factor $\widehat{\bm v}_t$,
$\widehat{\bm a}_t^{*(\ell)}=\tilde p_{h,t\ell}^{*}\operatorname{vec}(\widehat{\bm z}_t\widehat{\bm v}_t^{\prime})$
and $\widehat{\bm b}_t^{*(\ell)}=\tilde p_{h,t\ell}^{*}\widehat{\bm v}_t$), and
$\widehat{\bm z}_t^{*(\ell)}:=\dot{\bm g}_t^{*}-\widehat{\bm\theta}_\ell\widehat{\bm v}_t^{(\ell)}-\widehat{\bm\theta}_\ell^{\mathrm{slope}}(u_{t\ell}\widehat{\bm v}_t^{(\ell)})$:
\begin{equation}
\widehat\Pi^{b(\ell)}:=\frac{h}{T}\Bigg[\sum_{t=1}^{T}\widehat{\bm\xi}_t^{*(\ell)}\widehat{\bm\xi}_t^{*(\ell)\prime }+\sum_{m=1}^{q_L}w_m\sum_{t=m+1}^{T}\Big(\widehat{\bm\xi}_t^{*(\ell)}\widehat{\bm\xi}_{t-m}^{*(\ell)\prime }+\widehat{\bm\xi}_{t-m}^{*(\ell)}\widehat{\bm\xi}_t^{*(\ell)\prime }\Big)\Bigg]
\label{eq:B:PihatB}
\end{equation}
with $w_m:=1-m/(q_L+1)$ and $\widehat{\bm W}_\ell^{b}:=\big(\widehat{\bm\gamma}_\ell^{\prime}\otimes\mathbb I_D,\ \widehat{\bm\theta}_\ell\big)$.
At interior dates $\tilde p_{h,t\ell}^{*}=k_{h,t\ell}(1+O((Th)^{-1}))$, so
$\widehat{\bm\xi}_t^{*(\ell)}$ equals the score vector $\widehat{\bm\xi}_t^{(\ell)}$ of~\eqref{eq:xihat} up to $O((Th)^{-1})$ Riemann errors, and
these definitions reduce exactly to~\eqref{eq:Pihat}--\eqref{eq:Phihat}. Equivalently, $\widehat\Phi_\ell^{b}$ is the
Newey--West estimator of the $D$-dimensional score series
\begin{equation}
\widehat{\bm s}_t^{*(\ell)}:=\widehat{\bm W}_\ell^{b}\widehat{\bm\xi}_t^{*(\ell)}=\rho_{h,t\ell}^{\circ}\widehat{\bm z}_t^{*(\ell)}\big(\widehat{\bm v}_t^{(\ell)\prime }\widehat{\bm\gamma}_\ell\big)+\widehat{\bm\theta}_\ell\rho_{h,t\ell}^{*}\widehat{\bm v}_t^{(\ell)},
\label{eq:B:scoreB}
\end{equation}
whose average $T^{-1}\sum_t\widehat{\bm s}_t^{*(\ell)}$ linearizes to the leading
terms of~\eqref{eq:B:prod}:
$T^{-1}\sum_t\widehat{\bm s}_t^{*(\ell)}=T^{-1}\sum_t \tilde p_{h,t\ell}^{*}\bm z_t\bm v_t^{\prime}\Sigma_{\bm v}^{-1}\bm\gamma_\ell+\bm\theta_\ell T^{-1}\sum_t \tilde p_{h,t\ell}^{*}\bm v_t+o_P((Th)^{-1/2})$.
\end{proposition}
\noindent\textbf{Proof of Proposition~\ref{Prop:BoundaryVar}.}
The proof follows Steps~0--3 of the proof of Proposition~\ref{Prop:VarConsistency}, with $H^{(\ell)}$ in place of $H$ and the sequence $\ell_T$ in place of the fixed interior $\ell$. Step~0 reduces the claim by rotation invariance to the two conditions that Steps~1--3 verify: (a) $\widehat{\bm W}_\ell^{b}-\tilde{\bm W}_\ell^{b}=o_P(1)$ with $\tilde{\bm W}_\ell^{b}=O_P(1)$; and (b) $\widehat\Pi^{b(\ell)}-\tilde\Pi^{b(\ell)}=o_P(1)$ with $\tilde\Pi^{b(\ell)}=O_P(1)$.

\emph{Step~0 (rotation invariance):} with $\mathcal H:=\operatorname{diag}\big(H^{(\ell)\prime }\otimes\mathbb I_D,\,H^{(\ell)\prime }\big)$, $\tilde{\bm W}_\ell^{b}\mathcal H=\bm W_\ell^{0}\to \bm W_u$ and $\tilde{\bm W}_\ell^{b}\tilde\Pi^{b(\ell)}\tilde{\bm W}_\ell^{b\prime }\to\Phi^{b}(u,a)$ (Assumption~\ref{A:B2}, Lemma~\ref{Lemma:B2}(i),(vi)), reducing the claim to
\begin{align}
\widehat\Phi_\ell^{b}-\Phi^{b}(u,a)={}&\big(\widehat{\bm W}_\ell^{b}-\tilde{\bm W}_\ell^{b}\big)\widehat\Pi^{b(\ell)}\widehat{\bm W}_\ell^{b\prime }+\tilde{\bm W}_\ell^{b}\big(\widehat\Pi^{b(\ell)}-\tilde\Pi^{b(\ell)}\big)\widehat{\bm W}_\ell^{b\prime }\nonumber\\
&+\tilde{\bm W}_\ell^{b}\tilde\Pi^{b(\ell)}\big(\widehat{\bm W}_\ell^{b}-\tilde{\bm W}_\ell^{b}\big)^{\prime}+o_P(1)=o_P(1),
\label{eq:B:Phi_decomp}
\end{align}
and conditions (a)--(b).

\emph{Step~1 (the weights):} $\tilde{\bm W}_\ell^{b}=O_P(1)$ by Lemma~\ref{Lemma:B2}(i),(vi). For the premium weight, $\widehat{\bm\gamma}_\ell-(H^{(\ell)})^{-1}\Sigma_{\bm v}^{-1}\bm\gamma_\ell$ equals $(\widehat{\bm\gamma}_\ell-H^{(\ell)\prime }\bm\gamma_\ell)+(H^{(\ell)})^{-1}(H^{(\ell)}H^{(\ell)\prime }-\Sigma_{\bm v}^{-1})\bm\gamma_\ell$, which is $O_P((Th)^{-1/2}+\tau_{NT})=o_P(1)$ by Proposition~\ref{Prop:Bexpansion} and Lemma~\ref{Lemma:B2}(vi); for the exposure weight,~\eqref{eq:B:exptheta} gives $\widehat{\bm\theta}_\ell-\bm\theta_\ell(H^{(\ell)})^{-1\prime }=O_P((Th)^{-1/2}+\tau_{NT})=o_P(1)$ by Assumption~\ref{A:B2}. This proves (a).

\emph{Step~2 (the infeasible HAC):} $\check\Pi^{b(\ell)}=\mathcal H\check\Pi^{b,0}\mathcal H^{\prime}$ since $\mathcal H$ does not depend on $t$, and $\check\Pi^{b(\ell)}-\tilde\Pi^{b(\ell)}=\mathcal H(\check\Pi^{b,0}-\Pi^{b}(u,a))\mathcal H^{\prime}=o_P(1)$ by Assumption~\ref{A:B3}(iii) and Lemma~\ref{Lemma:B2}(i).

\emph{Step~3 (replacing $\bm\xi_t^{*}$ by $\widehat{\bm\xi}_t^{*(\ell)}$):} the decomposition $\bm\delta_t:=\widehat{\bm\xi}_t^{*(\ell)}-\bm\xi_t^{*}$ is unchanged in form (the score weights $\rho_{h,t\ell}^{\circ},\rho_{h,t\ell}^{*}$ of~\eqref{eq:B:xihatB} replace $k_{h,t\ell}^{1/2}$), and the two weight bounds used there hold here because $\sup_t|\rho_{h,t\ell}^{\circ}|=O(c(a_0)^{-1})$ by~\eqref{eq:B:equivkernel} (uniform in $t$ on the window) and $\sum_t\rho_{h,t\ell}^{*4}=O(Th^{-1})$ (since $\rho^{*}=\rho^{\circ}k^{*1/2}$ and $\sum_t k_{h,t\ell}^{*2}=O(Th^{-1})$ by Lemma~\ref{Lemma:B1}(iv)); the first bound covers the $\rho_{h,t\ell}^{\circ}$-weighted term of $\bm\delta_{a,t}$ and the second the $\rho_{h,t\ell}^{*}$-weighted terms, giving
\begin{align}
h\,T^{-1}\textstyle\sum_t\|\bm\delta_{b,t}\|^{2}&\le h\Big(T^{-1}\sum_t\rho_{h,t\ell}^{*4}\Big)^{1/2}\Big(T^{-1}\sum_t\|\bm d_t\|^{4}\Big)^{1/2}\nonumber\\
&=h\cdot O(h^{-1/2})\cdot O_P\big(h^{-1/2}\tau_{NT}\big)=O_P(\tau_{NT}),
\label{eq:B:rhobound}
\end{align}
for the second block ($\bm\delta_{b,t}=\rho_{h,t\ell}^{*}\bm d_t$) and its first-block counterpart,
$\bm\delta_{a,t}=\rho_{h,t\ell}^{*}\operatorname{vec}(\bm z_t\bm d_t^{\prime})+\rho_{h,t\ell}^{\circ}\operatorname{vec}(\bm r_t^{*}\widehat{\bm v}_t^{\prime})$,
exactly as in the interior proof. With Assumption~\ref{A:B3}(iii),(iv) in place of Assumption~\ref{A:7}(ii),(iii) and Lemma~\ref{Lemma:B2}(vii) in place of Lemma~\ref{Lemma:6}, $h\,T^{-1}\sum_t\|\bm\delta_t\|^{2}=O_P(\tau_{NT})$. The level bounds follow as there, using
\[
h\,T^{-1}\textstyle\sum_t\tilde p_{h,t\ell}^{*2}\big(\|\bm z_t\|^{2}\|\bm v_t\|^{2}+\|\bm v_t\|^{2}\big)=O_P(1)
\]
(with $\|\bm z\|^{2}\|\bm v\|^{2}\le\tfrac12(\|\bm z\|^{4}+\|\bm v\|^{4})$, Assumption~\ref{A:2}(i), and $hT\sum_t p_{h,t\ell}^{*2}=O(1)$ by Lemma~\ref{Lemma:B1}(iv)). Next, for the lag-wise identity $\widehat{\bm\xi}_t^{*(\ell)}\widehat{\bm\xi}_{t-m}^{*(\ell)\prime }-\bm\xi_t^{*}\bm\xi_{t-m}^{*\prime }=\bm\delta_t\widehat{\bm\xi}_{t-m}^{*(\ell)\prime }+\bm\xi_t^{*}\bm\delta_{t-m}^{\prime}$, Cauchy--Schwarz yields $\big\|\widehat\Pi^{b(\ell)}-\check\Pi^{b(\ell)}\big\|\le(2q_L+1)\max_{0\le m\le q_L}h\|S_m\|$. This is $O_P\big(q_L\,\tau_{NT}^{1/2}\big)=o_P(1)$ by Assumption~\ref{A:B3}(ii); it proves (b), and~\eqref{eq:B:Phi_decomp} yields the claim. At interior dates $\rho^{\circ}=1+O((Th)^{-1})$ and $\rho^{*}=k_{h,t\ell}^{1/2}(1+O((Th)^{-1}))$, so the estimator reduces to~\eqref{eq:Pihat}--\eqref{eq:Phihat} (Remark~\ref{Rem:BoundaryInterior}). \rule{0.5em}{0.5em}

\medskip
\begin{corollary}\label{Cor:BoundaryTstat}
Suppose the conditions of Proposition~\ref{Prop:BoundaryVar} hold and
$\Phi^{b}(u,a)_{jj}>0$ for $j=1,\dots,D$. Let
$\widehat R_\ell^{b}:=\operatorname{diag}(\widehat\Phi_\ell^{b})^{-1/2}\widehat\Phi_\ell^{b}\operatorname{diag}(\widehat\Phi_\ell^{b})^{-1/2}$
and $R^{b}(u,a)$ its population counterpart. Then
$\widehat R_\ell^{b}\to_PR^{b}(u,a)$, and under
$H_0:\lambda_{g\ell,j}=0$ at the boundary date the $t$-statistic
$\widehat t_{j,\ell}=\sqrt{Th}\,\widehat\lambda_{g\ell,j}/\big(\widehat\Phi_{\ell,jj}^{b}\big)^{1/2}$
satisfies $\widehat t_{j,\ell}\xrightarrow{d}\mathcal N(0,1)$. More generally,
writing $\mathcal H_0\subseteq\{1,\dots,D\}$ for the set of indices with
$\lambda_{g\ell,j}=0$, the subvector $(\widehat t_{j,\ell})_{j\in\mathcal H_0}$
converges in distribution to
$\mathcal N\big(\bm0,R^{b}(u,a)_{\mathcal H_0\mathcal H_0}\big)$ jointly with
$\widehat R_\ell^{b}\to_PR^{b}(u,a)$, and
$|\widehat t_{j,\ell}|\to_P\infty$ for $j\notin\mathcal H_0$.
\end{corollary}
\noindent\textbf{Proof of Corollary~\ref{Cor:BoundaryTstat}.}
The proof follows that of Corollary~\ref{Cor:tstat}, with Theorem~\ref{Thm:BoundaryCLT} in place of Theorem~\ref{thm:local-expansion} and Proposition~\ref{Prop:BoundaryVar} in place of Proposition~\ref{Prop:VarConsistency}; its preconditions are verified because the map $\Phi\mapsto\operatorname{diag}(\Phi)^{-1/2}\Phi\operatorname{diag}(\Phi)^{-1/2}$ is continuous at $\Phi^{b}(u,a)$ (the diagonal entries are positive by hypothesis) and the convergence is joint since $\widehat\Phi_\ell^{b}$ converges to a constant. \rule{0.5em}{0.5em}

\begin{remark}[Relation to \citet{Su2017,SuWang2020}]\label{Rem:SuWangBoundary}
In \citet{Su2017} the estimands are rotational, so their local PCA estimator has no boundary bias in the factor space; the boundary kernel of \citet{Hong2005} and \citet[p.~31]{LiRacine2007} restores only the uniform Riemann errors $O((Th)^{-1})$. \citet{SuWang2020} correct the omitted loading bias, $B_{\Lambda}(i,r)=O(h^{2})$, with corrected uniform rates $O_P((Th/\ln T)^{-1/2}+h^{2})$ and rotation shift $\bar H(t)-H(t)=O_P(h^{2})$ (their Theorems~2.2,~2.5 and~2.3). Our three corrections are the three-pass analogue of theirs, as summarized in the Design paragraph. In particular, the $O(h)$ one-sided loading drift removed by our drift-corrected loading parallels the loading-drift term $\bar C_1^{(r)}(t-r)/T$ of their intermediate factor bias $B_t^{(r)}$, which their rotation absorbs in the factor space and which drops out of their corrected loading bias. In the three-pass premium product this drift survives and is removed by this loading, because the second pass regresses the window-averaged loading.
\end{remark}

\begin{remark}[One-step bias correction as an alternative]\label{Rem:OneStepBC}
A local constant boundary path could instead be corrected in one step:
$\widehat{\bm\lambda}_{g\ell}^{BC}=\widehat{\bm\lambda}_{g\ell}^{LC}-h\mu_1^{*}(a_\ell)\dot{\widehat{\bm\lambda}}_g(\ell/T)$,
where $\dot{\widehat{\bm\lambda}}$ is $T$ times the local linear slope of the local constant path in calendar time (the slope in $t$ estimates $\big(1+\mu_1^{*\prime }(a)\big)\dot{\bm\lambda}/T$), divided by the bias-chain factor $1+\mu_1^{*\prime }(a_\ell)$. The correction is variance-increasing and leaves the loading tilt of
Remark~\ref{Rem:SuWangBoundary} untouched; reflection and jackknife
alternatives are discussed in \citet{Jones1993}.
\end{remark}

\begin{remark}[Boundary date versus endpoint limit]\label{Rem:BoundaryLimit}
With $h\asymp T^{-1/3}$ and a fixed boundary fraction $a$, the boundary date
$\ell=\lfloor aTh\rfloor$ has $\ell/T=aT^{-1/3}$, so
\[
\sqrt{Th}\,\big|\bm\theta(\ell/T)\bm\gamma(\ell/T)-\bm\theta(0)\bm\gamma(0)\big|=O\big(T^{1/2}h^{3/2}\big)=O(1).
\]
The endpoint premium $\bm\theta(0)\bm\gamma(0)$ is thus not $\sqrt{Th}$-estimable at the paper's bandwidth without undersmoothing $h=o(T^{-1/3})$; the figures mark the estimable region $[a_0h,h)\cup(1-h,1-a_0h]$ on the boundary path.
\end{remark}

\begin{remark}[Interior invariance]\label{Rem:BoundaryInterior}
At interior dates $K_\ell^{*}\equiv k$ and
$\tilde p_{h,t\ell}^{*}=Tp_{h,t\ell}^{*}=k_{h,t\ell}(1+O((Th)^{-1}))$. For
dates with $\ell/(Th)\ge1$ the window is complete, so
$M_1^{*}(a_\ell)=\tilde M_1^{*}(a_\ell)=0$ and the modified passes coincide
with the original three-pass estimator of Section~\ref{Sec:NP3PE} up to
$o_P((Th)^{-1/2})$. All interior results---Theorem~\ref{thm:local-expansion},
Propositions~\ref{Prop:VarConsistency} and Corollary~\ref{Cor:tstat}, the
constancy test on intervals $I\subset(0,1)$, and the screening
procedure---as well as the empirical figures are therefore untouched, and
$\Phi^{b}(u,a)$ for $a\ge1$ matches the interior covariance $\Phi_\ell$ of~\eqref{eq:Pi_l}.
\end{remark}

\section{Full-Path Test of Premium Constancy}\label{app:path}
We use the notation and Assumptions~\ref{ass:path-model}--\ref{ass:path-multiplier} of Section~\ref{Sec:Constancy}. With $R_k=\int k^2$, $c_k(x)=\int k(y)k(y+x)\,dy$ and $J_k=\int c_k(x)^2dx$, the constants are
\begin{equation}\label{npct:constants}
 \npctB=\frac{R_k}{L}\int_{\mathcal I}\omega(u)\,du,\quad\text{and}\quad \npctV=\frac{2J_k}{L^2}\int_{\mathcal I}\omega(u)^2\,du.
\end{equation}

\paragraph{Parzen taper and lag choice.}
The covariance matrix $R_q$ has $(t,s)$ entry $p((t-s)/q)$, where
\[
 p(x)=\begin{cases}
  1-6x^2+6|x|^3,& |x|\le1/2,\\
  2(1-|x|)^3,&1/2<|x|\le1,\\
  0,& |x|>1.
 \end{cases}
\]
The normalized autocorrelation of a triangular function gives this taper, so $R_q$ is positive semidefinite. For example, $N\asymp T$, $h\asymp T^{-1/3}$, $b_{NT}=O(T^{-1/3})$, $q\asymp T^{1/8}$ meet these additional rate restrictions. The theoretical quantile is conditional on the panel; the simulation-based quantile converges to the same limit as the number of draws tends to infinity.

\subsection{Proof of the Full-Path Inference Theorem}\label{app:path-proof}
\paragraph{Reduction to the observable-factor score.}
Write $\bm d_\ell=\bm d(\tau_\ell)$ and $G_\ell=n^{-1}\sum_t f_{\ell t}$. Let $\bm P=I_m-\mathbf{1}\mathbf{1}^{\prime}/m$ and $\|x\|_m^2=x^{\prime} x/m$. Every bounded weighted sum of $O(n)$ consecutive components of $X_t$ has variance $O(n)$ by covariance summability. Its fourth cumulant is $O(n)$ by Assumption~\ref{ass:path-dependence}, so its fourth moment is $O(n^2)$. In particular $\|A_\ell\|_4+\|C_\ell\|_4=O(n^{-1/2})$ uniformly. The rotations cancel in the scalar product. Multiplying the two expansions in Assumption~\ref{ass:path-expansion} yields $\widehat\lambda_{g\ell,j}=\lambda_{gj}(\tau_\ell)+G_\ell+r_\ell$, where
\[
 r_\ell=\bm\theta_j(\tau_\ell)^{\prime}\bm e_{\gamma\ell}
       +\bm e_{\theta\ell}^{\prime}\bm\gamma(\tau_\ell)
       +(\Sigma_{\bm v}^{-1}\bm C_\ell+\bm e_{\theta\ell})^{\prime}(\bm A_\ell+\bm e_{\gamma\ell}).
\]
H\"older's inequality gives $\sup_\ell\|r_\ell\|_2=O(\tau_{NT})$. Averaging the second moments gives $\|r\|_m=O_P(\tau_{NT})$ and $\|G\|_m=O_P(n^{-1/2})$. Under $H_0$, $\bm P\lambda_{gj}=0$. Hence for $Q^o=\|\bm P G\|_m^2$,
\[
 |Q_j-Q^o|\le 2\|G\|_m\|r\|_m+\|r\|_m^2
     =o_P\{(T\sqrt h)^{-1}\}.
\]
The cross term uses $\sqrt T\,\tau_{NT}\to0$. This argument requires moment bounds at deterministic dates rather than a realized maximum over the path.

\paragraph{Centering and oracle variance scale.}
Extend $k$ by zero. In $\npctE G_\ell^2$, replacing $w_{\ell,t-s}$ by $w_{\ell t}$ costs $O(n^{-2})$, uniformly in $\ell$, by Lipschitz continuity and $\sum_s|s|\|\Gamma_s\|<\infty$. A Riemann sum of $k^2$ gives $n\npctE G_\ell^2=R_k\omega(\tau_\ell)+O(n^{-1})$. The coefficient on any $X_t$ in $\bar G$ is $O(m^{-1})$, whence $\npctE\bar G^2=O(T^{-1})$. Averaging in $u$ gives
\[
 \npctE Q^o=\npctB/n+O(n^{-2}+n^{-1}T^{-1}+T^{-1}).
\]
At the scale $T\sqrt h$ the error vanishes by Assumption~\ref{ass:path-model}.

For the stochastic term, restrict the time indices in the kernel sums temporarily to the $m$ evaluation dates. Only $O(n)$ rows near the two ends change. Bounds of order $n^{-1}$ for both second moments show that the average difference of squares is $O(T^{-1})$ in $L^1$. Removing $\bar G^2$ incurs the same order. By stationarity the shifted $m$ consecutive observations may be indexed from 1 to $m$. Set $\beta_m=n/m$ and define, for $s\in[0,1]$,
\[
 \bm U_m(s)=\frac{1}{n}\sum_{t=1}^m k\{(t/m-s)/\beta_m\}\bm X_t,\quad\text{and}\quad \bm W(s)=\bm d(a+Ls)\bm d(a+Ls)^{\prime}.
\]
At $s=i/m$ the coefficient replacement costs $O((nT)^{-1})$ in the average of squares in $L^1$, since the original and rescaled dates differ by $O(T^{-1})$. For $F(s)=\bm U_m(s)^{\prime} \bm W(s)\bm U_m(s)$, covariance summability gives $\npctE\|\bm U_m(s)\|^2\le C/n$ and $\npctE\|\bm U_m^{\prime}(s)\|^2\le C/(n\beta_m^2)$ almost everywhere. Thus $m^{-1}\npctE\int_0^1|F^{\prime}(s)|ds=O(n^{-2})$, controlling the Riemann error including its expectation.

Apply Lemma~A.5 of \citet{ZhangWu2012} to $\int_0^1F(s)\,ds$. Its process is $\bm X_t$, constant in rescaled time, its weight is the continuous symmetric matrix $\bm W$, and its fourth-order physical-dependence condition follows from Assumption~\ref{ass:path-dependence}. Here $m\beta_m^{3/2}\to\infty$. The variance at scale $m\sqrt{\beta_m}$ is $2J_k\int_0^1\mathrm{tr}\{[\bm W(s)\bm\Omega]^2\}\,ds$; the kernel in their notation is $K^*(x)=c_k(2x)$, giving $4\int K^*(x)^2dx=2J_k$. Since $\mathrm{tr}\{[\bm W(s)\bm\Omega]^2\}=\omega(a+Ls)^2$ and $T\sqrt h/(m\sqrt{\beta_m})\to L^{-1/2}$,~\eqref{npct:constants} follows. All earlier $L^1$ errors vanish at this scale, proving the null law.

\paragraph{Feasible covariance over overlapping windows.}
Let $\widehat f_\ell$ and $f_\ell$ denote column vectors over the time index, and define
\[
 \widehat{\bm D}_{\ell r}=n\operatorname{Cov}^*(G_\ell^*,G_r^*) =n^{-1}\widehat f_\ell^{\prime} R_q\widehat f_r,\quad\text{and}\quad \bm D^0_{\ell r}=n^{-1}\sum_t w_{\ell t}w_{rt}\,\bm d_\ell^{\prime}\bm\Omega\bm d_r.
\]
We first show $\sup_{\ell,r}\|\widehat{\bm D}_{\ell r}-\bm D^0_{\ell r}\|_2\le C\eta_T$. The absolute row sums of $R_q$ are $O(q)$. The Euclidean norms of the true rows divided by $\sqrt n$ are bounded in $L^4$ by Assumption~\ref{ass:path-dependence}, and the same holds for the fitted rows by Assumption~\ref{ass:path-score}. Replacing the two fitted rows therefore costs $O(qb_{NT})$ in $L^2$. In the true-row quadratic form at lag $s$, the centered weighted sum of score products divided by $n$ has $L^2$ norm $O(n^{-1/2})$, uniformly in $s,\ell,r$. Indeed, covariance of two such products splits into a fourth cumulant and two covariance products. The sum of their absolute values over time separation is bounded uniformly by Assumption~\ref{ass:path-dependence}. Only $O(n)$ time indices carry nonzero weights. Summing over $O(q)$ lags costs $O(q/\sqrt n)$. In the expectation, aligning the second kernel weight costs $O(n^{-1}\sum_s |s|\|\Gamma_s\|)$. Replacing the taper by one costs $O(q^{-2}\sum_s s^2\|\Gamma_s\|)$, including lags outside its support.

Both matrices vanish outside $|\ell-r|\le 2n+q$. With $\bm E_D=\widehat{\bm D}-\bm D^0$, summation over this band gives
\[
 m^{-1}|\npcttr\bm E_D|=O_P(\eta_T),\quad\text{and}\quad \|\bm E_D\|_F=O_P(\sqrt{mn}\,\eta_T).
\]
The comparator has bounded entries, bandwidth $2n$, and operator norm $O(n)$. The diagonal calculation gives $\npcttr(\bm D^0)/m=\npctB+O(n^{-1}+T^{-1})$. Put $\bm D_P=\bm P\widehat{\bm D}\bm P$. For $v=\mathbf{1}/\sqrt m$, projection changes a trace by $v^{\prime}\widehat{\bm D}v$. Bound the perturbation by $\|\bm E_D\|_F$ and the comparator by $O(n)$. It follows that
\[
 n\npctE^*Q_j^*=\npcttr(\bm D_P)/m
       =\npctB+O_P(\eta_T+h+n^{-1}+T^{-1})=\npctB+o_P(\sqrt h).
\]

\paragraph{Conditional variance and quantile.}
On the support of $\bm D^0$, $n^{-1}\sum_t w_{\ell t}w_{rt}=c_k((r-\ell)/n)+O(n^{-1})$ uniformly, by bounded variation, and $\bm d_r=\bm d_\ell+O(h)$. Squaring entries and summing the row lags gives
\[
 \frac{\|\bm D^0\|_F^2}{mn}\longrightarrow
     \frac{J_k}{L}\int_{\mathcal I}\omega(u)^2\,du.
\]
Discarding the $O(n)$ end rows in this limit incurs $O(n/m)$. Projection changes $\bm D^0$ by a matrix of rank at most two and Frobenius norm $O(n)$. Hence $\|\bm D_P-\bm D^0\|_F=o_P(\sqrt{mn})$ and $\|\bm D_P\|_{\rm op}=o_P(\sqrt{mn})$. Gaussianity gives
\[
 T^2h\,\operatorname{Var}^*(Q_j^*)
       =\frac{2T^2h}{m^2n^2}\|\bm D_P\|_F^2\ \to_P\ \npctV.
\]
Let $\mu_i$ be the nonnegative eigenvalues of $\bm D_P$. Given the data, $mnQ_j^*$ has law $\sum_i\mu_iZ_i^2$ for independent standard normal $Z_i$. The maximum eigenvalue divided by $(\sum_i\mu_i^2)^{1/2}$ tends to zero in probability, by the operator bound and $\npctV>0$. This implies the conditional Lyapunov condition since $\sum_i\mu_i^4/(\sum_i\mu_i^2)^2\le\max_i\mu_i^2/\sum_i\mu_i^2$. The conditional CLT, the trace bound and continuity of the limiting cdf give
\[
 \sup_x\left|{\Pr}^*\{T\sqrt h(Q_j^*-\npctB/n)\le x\}
          -\Phi(x/\sqrt{\npctV})\right|\ \to_P\ 0.
\]
Thus $T\sqrt h(c_{1-\alpha}^*-\npctB/n)\to_P\sqrt{\npctV}z_{1-\alpha}$. Approximating the conditional cdf by independent simulation draws contributes $o_P(1)$ on the probability scale as the number of draws $M\to\infty$. Combining with the null law gives the stated size.

Under a fixed alternative the reduction gives $\|\widehat\lambda_{gj}-\lambda_{gj}\|_m=O_P(n^{-1/2}+\tau_{NT})$. Projection is a contraction and the squared norm of the centered true grid path converges to $D_{\mathcal I}(\lambda_{gj})$. The bootstrap covariance proof holds with this alternative's $d(u)$ and implies $c^*_{1-\alpha}=O_P(n^{-1})$. This proves fixed-alternative consistency. \hfill\rule{0.5em}{0.5em}

\begin{corollary}[Smooth local departures]\label{npct:local}
Let $\lambda_{gjT}=c_T+\delta_T g$ on $\mathcal I$, with bounded $c_T$, fixed continuously differentiable $g$, and $T\sqrt h\,\delta_T^2\to\rho<\infty$. Keep the law of $X_t$ fixed. Impose Assumptions~\ref{ass:path-model}--\ref{ass:path-multiplier} uniformly along the sequence, with uniformly bounded derivatives of $d_T$ and $\sup_{\mathcal I}\|d_T-d_0\|=O(|\delta_T|)$ for a fixed smooth $d_0$ yielding variance $\mathcal V_{I,0}>0$. Then
\[
 \Pr(Q_j>c^*_{1-\alpha})\longrightarrow
    1-\Phi\!\left(z_{1-\alpha}-\rho D_{\mathcal I}(g)/\sqrt{\mathcal V_{I,0}}\right).
\]
\end{corollary}
\begin{proof}
Covariance summability gives $\|G_T-G_0\|_m=O_P(|\delta_T|/\sqrt n)$, hence the two oracle squared norms differ by $O_P(|\delta_T|/n)$. The corresponding centering constants differ by $O(|\delta_T|)$. At the fluctuation scale both errors vanish since $|\delta_T|/\sqrt h=O((Th^{3/2})^{-1/2})$. The trace and variance bounds hold uniformly with the sequence-specific center. Each score coefficient in $m^{-1}(Pg)^{\prime} G_T$ is $O(T^{-1})$, giving order $O_P(T^{-1/2})$; the corresponding remainder term is $o_P(T^{-1/2})$. Their contributions multiplied by $T\sqrt h\,\delta_T$ vanish because $\sqrt{Th}|\delta_T|=O(h^{1/4})$. The deterministic contribution tends to $\rho D_{\mathcal I}(g)$. The null fluctuation calculation and the bootstrap quantile limit give the claim.
\end{proof}
\subsection{A Sufficient Panel Specification for the Path Assumptions}\label{app:gaussian}
The main theorem applies to any other panel law satisfying its stated conditions.

\paragraph{P. Gaussian short-memory panel.}
Take $N\asymp T$, $h\asymp T^{-1/3}$ and the Epanechnikov kernel. Write $\bm B(u)=\bm\beta(u)/\sqrt N$ and $\bm B_t=\bm B(\tau_t)$. On a neighborhood of $\mathcal I$, $\bm B$ and its first two derivatives are uniformly bounded in operator norm and the eigenvalues of $\bm B^{\prime}\bm B$ lie in $[c_0,C_0]$ with $c_0>0$. Take these loadings as deterministic, or condition on an independent regular loading design. The levels and first two derivatives of $\bm\gamma,\bm\theta_j,c_j$ are bounded there. The return and observed-factor equations are
\[
 \bm r_t=\sqrt N \bm B_t(\bm\gamma_t+\bm v_t)+\bm\epsilon_t,\quad\text{and}\quad g_{jt}=c_{jt}+\bm\theta_{jt}^{\prime}\bm v_t+z_{jt}.
\]
The processes $\bm v_t,z_{jt}$ are centered stationary Gaussian, independent of one another as processes, with absolutely summable lag covariance norms and $\Sigma_{\bm v}$ positive definite. Asset errors are independent across dates and independent of these processes, with $\bm\epsilon_t\sim N(0,\sigma^2 I_N)$ and $0<c_0\le\sigma^2\le C_0$. Continue to impose Assumptions~\ref{ass:path-dependence} and~\ref{ass:path-multiplier} for bootstrap inference. This sufficient specification involves only one observed-factor residual.

\begin{proposition}[First-stage bounds]\label{npct:firststage}
Under P the ordinary fixed-rank NP3PE fits obey Assumption~\ref{ass:path-expansion} with $\tau_{NT}=N^{-1}+n^{-1}+h^2$ and Assumption~\ref{ass:path-score} with $b_{NT}=N^{-1/2}+n^{-1/2}+h$. In particular the conditions allow $q\asymp T^{1/8}$. For random loadings the moment statement is conditional on regular designs with common bounds.
\end{proposition}
\begin{proof}
In this proof use the finite-grid weights $\widetilde w_{\ell t}=nw_{\ell t}/\sum_s w_{\ell s}$ in each fitted quantity, writing $w_{\ell t}$ for these weights. On the interior the normalization factor is $1+O(n^{-1})$, which leaves the bounds in Assumptions~\ref{ass:path-expansion} and~\ref{ass:path-score} unchanged. At date $\ell$ suppress the argument $\tau_\ell$ and write $\langle a\rangle=n^{-1}\sum_t w_{\ell t}a_t$. Let $\bm S$ be the row-normalized kernel smoother used at each observation's own date, and put $\bm y_t=(\bm r_t-\bar{\bm r}_t)/\sqrt N$, $s_t=g_{jt}-\bar g_{jt}$, $\bm x=\bar{\bm r}_\ell/\sqrt N$, $\bm M_0=\bm B\Sigma_{\bm v}\bm B^{\prime}$, $\bm M_y=\langle \bm y\bm y^{\prime}\rangle$ and $\bm b_y=\langle \bm y s\rangle$. The $K$ leading orthonormal eigenvectors $\bm U$ of $\bm M_y$ have eigenvalues $\bm\Lambda$. Set $\bm D=\bm U\bm\Lambda^{1/2}$ and $\bm J=\bm U\bm\Lambda^{-1}\bm U^{\prime}$. A superscript $+$ denotes the Moore--Penrose inverse. The singular value decomposition of the matrix with rows $\sqrt{w_{\ell t}/h}\,\bm y_t^{\prime}$ gives $\sqrt h\,\widehat v_t^{(\ell)}=\sqrt{w_{\ell t}}\bm D^+\bm y_t$. Substitution in the two least-squares fits yields
\[
 \widehat{\bm\gamma}=\bm D^+\bm x,\quad\text{and}\quad \widehat{\bm\theta}_j=\bm D^+\bm b_y,\quad
 \widehat f_{\ell t}=w_{\ell t}\{(s_t-\widehat{\bm a}^{\prime}\bm y_t)\bm y_t^{\prime}\widehat{\bm d}+\widehat{\bm a}^{\prime}\bm y_t\},
 \quad \widehat{\bm a}=\bm J\bm b_y,\quad \widehat{\bm d}=\bm J\bm x.
\]
Write $\bm x_0=\bm B\bm\gamma$, $\bm b_0=\bm B\Sigma_{\bm v}\bm\theta_j$, $\bm J_0=\bm M_0^+$, $\bm a_0=\bm J_0\bm b_0=(\bm B^+)^{\prime}\bm\theta_j$ and $\bm d_0=\bm J_0\bm x_0=(\bm B^+)^{\prime}\Sigma_{\bm v}^{-1}\bm\gamma$. In this proof put $\delta=b_{NT}$ and $\varepsilon=\tau_{NT}\asymp\delta^2$. All moment bounds below hold uniformly at deterministic evaluation dates.

\emph{Local moments.} For each fixed $p\ge2$,
\begin{align}
 \|\bm M_y-\bm M_0\|_p+\|\bm b_y-\bm b_0\|_p+\|\bm x-\bm x_0\|_p&=O(\delta),\label{npct:rough}\\
 \|\bm B^+(\bm x-\bm x_0)-\bm A_\ell\|_p+
 \|\bm B^+(\bm b_y-\bm M_y\bm a_0)-\bm C_\ell\|_p&=O(\varepsilon).\label{npct:fine}
\end{align}
For~\eqref{npct:rough}, freeze $\bm B_t,\bm\theta_{jt}$ at $\ell$ on the kernel support. Replacing $\bm y_t,s_t$ by $\bm Y_t=\bm B\bm v_t+\bm\epsilon_t/\sqrt N$ and $\bm\theta_j^{\prime}\bm v_t+z_{jt}$ costs $O_{L^p}(h+n^{-1/2})$, where $O_{L^p}$ refers to the $L^p$ norm defined in the main text. A local average has centered $L^p$ norm $O(n^{-1/2})$ by summable covariances and Gaussian moments; symmetry bounds deterministic smoothing bias by $O(h^2)$. These arguments also show $\|\bm B^+\bm y_t-\bm v_t\|_p+\|s_t-\bm a_0^{\prime}\bm y_t-z_{jt}\|_p=O(\delta)$ and bounded $\|\bm y_t\|_p+\|s_t\|_p$. For covariance averages of the frozen process, the nuclear norms of its lag covariances are summable uniformly in $N$: the factor component has fixed rank and the lag-zero asset noise has covariance $\sigma^2 I_N/N$. Gaussian pairing then bounds the sum of entrywise variances of the weighted sample covariance by $O(n^{-1})$. Gaussian quadratic-form moment bounds applied entrywise and Minkowski on squared entries give the same root order in $L^p$ Frobenius norm. Augmenting $\bm Y_t$ by the scalar frozen factor gives the cross-moment bound. The mean noise covariance has operator norm $O(N^{-1})$, and $\langle1\rangle=1+O(n^{-1})$.

For the price term in~\eqref{npct:fine}, projected smoothing bias, variation in $\bm B_t\bm v_t$ about $\bm B\bm v_t$, projected asset noise, and kernel renormalization are respectively $O_{L^p}(h^2)$, $O_{L^p}(h/\sqrt n)$, $O_{L^p}((Nn)^{-1/2})$, and $O_{L^p}(n^{-3/2})$. For the exposure term, set $\bm p_t=\bm B^+\bm y_t$, $e_t=s_t-\bm\theta_j^{\prime}\bm p_t$. Then $\bm B^+(\bm b_y-\bm M_y\bm a_0)=\langle \bm p e\rangle$. Before local demeaning their innovations are $L_t\bm v_t+\bm\eta_t$ and $z_{jt}+\bm k_t^{\prime}\bm v_t-\bm\theta_j^{\prime}\bm\eta_t$, where $L_t=\bm B^+\bm B_t$, $\bm k_t=\bm\theta_{jt}-L_t^{\prime}\bm\theta_j$, and $\bm\eta_t=\bm B^+\bm\epsilon_t/\sqrt N$. Over the kernel support $L_t-I$ and $\bm k_t$ are $O(h)$ and vanish at $\ell$. In the average covariance, the first derivative of $L_t\Sigma_{\bm v}\bm k_t$ cancels by symmetry, leaving $O(h^2)$. The projected noise covariance is $O(N^{-1})$; each covariance involving a smoothed innovation is $O(n^{-1})$ by lag summability and the size of the weights. Both demeaned deterministic means are $O(h^2)$.

For the centered part of $\langle \bm p e-\bm v z_j\rangle$, put $\bm W_\ell=\operatorname{diag}(w_{\ell t}/n)$. The smoother has bounded operator norm by its absolute row and column sums. The bounds $\|\bm W_\ell\|_F=O(n^{-1/2})$ and $\|\bm W_\ell \bm S\|_F=\|\bm S^{\prime} \bm W_\ell\|_F=O(n^{-1})$ follow from $O(n)$ weights of size $O(n^{-1})$ per row. Expand each demeaning operator as $I_T-\bm S$. Terms with a smoother have quadratic-form coefficient of Frobenius order $n^{-1}$; after subtracting $\bm v_t z_{jt}$, unsmoothed terms have order $(h+N^{-1/2})/\sqrt n$ from $L_t-I,\bm k_t$ or the projected noise. The stacked fixed-dimensional Gaussian input has a bounded temporal covariance operator after rescaling the projected asset noise by $\sqrt N$. Whitening and the Gaussian quadratic-form moment bound give $O_{L^p}(\varepsilon)$ for these terms. Linear terms involving deterministic smoothing residuals are $O_{L^p}(h^2)$.

\emph{Inverse control.} Let $\bm P_0=\bm B\bm B^+$, $\widehat{\bm P}=\bm U\bm U^{\prime}$ and $\bm E=\bm M_y-\bm M_0$. On $\{\|\bm E\|\le c\}$ for sufficiently small fixed $c$, a contour enclosing the positive spectral block of $\bm M_0$ stays separated from zero. The resolvent identity, integrated with weights $1$ and $1/z$, yields
\[
 \|\widehat{\bm P}-\bm P_0\|+\|\bm J-\bm J_0\|\le C\|\bm E\|,\quad\text{and}\quad \bm B^{\prime}(\bm J-\bm J_0)\bm b_0=-\bm B^{\prime}\bm J_0\bm E\bm a_0+O(\|\bm E\|^2).
\]
The second identity follows by restricting the linear perturbation of the inverse to the positive block. Ties within the block are allowed. By~\eqref{npct:rough} the complement has probability $O(\delta^p)$ at arbitrarily high fixed orders.

To control inverse moments there, choose $d\asymp n$ central dates with weights bounded below. For their selector $\bm E_d$, $\|\bm E_d\bm S\|_F^2=O(1)$, so $\bm E_d(I_T-\bm S)$ has at least $d-O(1)$ singular values no smaller than $1/2$. Indeed, on left directions orthogonal to the $O(1)$ singular directions of $\bm E_d\bm S$ above $1/2$, the transpose of $\bm E_d$ is an isometry and the transpose perturbation has norm at most $1/2$. Restrict to the first $K$ asset coordinates and condition on $\bm v$. In the retained left subspace project away the conditional mean matrix, losing at most $K$ additional directions. The remaining $d^{\prime}\asymp n$ coordinates of the $K$ asset-noise columns are independent Gaussians with common covariance bounded below by $\sigma^2 I_{d^{\prime}}/(4N)$. Gram matrix monotonicity and interlacing imply that $\lambda_K(\bm M_y)$ dominates, in this representation, a constant times $\lambda_{\min}(\bm Z^{\prime}\bm Z)/(Nn)$ for $\bm Z$ a standard $d^{\prime}\times K$ Gaussian matrix. The diagonal entries of $(\bm Z^{\prime}\bm Z)^{-1}$ have inverse chi-square laws with $d^{\prime}-K+1$ degrees of freedom. Bounding the operator norm by the trace gives $\|\lambda_K(\bm M_y)^{-1}\|_p\le C_p N$. Together with the arbitrarily small polynomial probability of the exceptional event, H\"older gives negligible contributions to any fixed target moment of the fitted coefficients.

\emph{Passes and score.} On the good event choose $H_\ell^{\prime}=\bm D^+\bm B$, extending $H_\ell$ by $I_K$ on the complement. The matrix $L_H=(\bm B^{\prime}\widehat{\bm P}\bm B)^{-1}\bm B^{\prime}\widehat{\bm P}$ satisfies $L_H\bm B=I_K$ and $L_H=\bm B^++O(\|\bm E\|)$. Thus $H_\ell^{-1\prime }\widehat{\bm\gamma}=L_H\bm x=\bm\gamma+\bm A_\ell+O_{L^4}(\varepsilon)$ by~\eqref{npct:rough}--\eqref{npct:fine}. Also
\[
 H_\ell\widehat{\bm\theta}_j-\bm\theta_j
   =\bm B^{\prime}\bm J_0(\bm b_y-\bm M_y\bm a_0)+O_{L^4}(\varepsilon)
   =\Sigma_{\bm v}^{-1}\bm C_\ell+O_{L^4}(\varepsilon),
\]
since $\bm B^{\prime}\bm J_0=\Sigma_{\bm v}^{-1}\bm B^+$. The exceptional-event bound extends both conclusions to the whole sample space. Similarly $\|\widehat{\bm a}-\bm a_0\|_p+\|\widehat{\bm d}-\bm d_0\|_p=O(\delta)$ for any fixed $p$. In the exact score expression, the residual and the price and exposure projections therefore approximate $z_{jt}$, $\bm v_t^{\prime}\Sigma_{\bm v}^{-1}\bm\gamma$ and $\bm\theta_j^{\prime}\bm v_t$ in $L^8$ with error $O(\delta)$. Expand the product and use H\"older; the scalar score error is bounded by $Cw_{\ell t}\delta$ in $L^4$. Minkowski on the sum of squares and $n^{-1}\sum_tw_{\ell t}^2=O(1)$ give Assumption~\ref{ass:path-score}.
\end{proof}

\section{Determination of the Number of Latent Factors}\label{Sec:FactorNum}

We evaluate the information criterion separately at each interior date. Proposition~\ref{Prop:FactorNumber} gives pointwise selection consistency under the maintained factor model. Appendix~\ref{app:dimension} takes the maximum selected number of factors over the evaluation interval and refits the monthly path at that fixed rank.

The local criterion builds on the information criteria of \citet{Bai2002} for constant loadings and \citet{Pelger2022} for state-varying loadings. Assumption~\ref{A:1}(iii) bounds the smallest eigenvalue of the limiting loading Gram matrix away from zero uniformly over dates.

Define the sum of squared residuals at time point $\ell$ as:
\[
\texttt{SSR}_{\ell}(\kappa) = \min_{\{\bm{\beta}_{i\ell}^{\kappa}\}_{i=1}^{N},\{\bm{v}_{t}^{\kappa}\}_{t=1}^{T}} \frac{1}{NT}\sum_{i=1}^{N}\sum_{t=1}^{T}\left[\dot{r}_{it} - \bm{\beta}_{i\ell}^{\kappa\prime }\bm{v}_{t}^{\kappa}\right]^{2}k_{h}\left(\frac{t-\ell}{T}\right).
\]
For each candidate $\kappa$, $\texttt{SSR}_{\ell}(\kappa)$ is obtained by applying the same local principal components procedure as in Step~1 of Section~\ref{Sec:NP3PE} with $\kappa$ latent factors. The information criterion is:
\[
\texttt{IC}_{\ell}(\kappa) = \ln \texttt{SSR}_{\ell}(\kappa) + \kappa \cdot m(N,T,h),
\]
where $m(N,T,h)$ is a penalty function that depends on the cross-sectional dimension $N$, time dimension $T$, and bandwidth $h$. The estimated number of factors at time $\ell$ is
\[
\widehat K_\ell = \mathop{\arg\min}\limits_{\kappa \in \{1,\ldots,\kappa_{\max}\}} \texttt{IC}_{\ell}(\kappa),
\]
where \(\kappa_{\max}\) is fixed and includes the true rank among the candidates. To construct a valid criterion, the penalty function $m(N,T,h)$ must scale with the convergence rate of the mean squared error. In static factor models, this error rate is proportional to $[\min(N,T)]^{-1}$ \citep{Bai2002}. For local factor models, \citet{Pelger2022} impose the strict undersmoothing condition $Th^{3}\to 0$, which renders the $O(h^{2})$ nonparametric smoothing bias negligible, reducing the error rate to $[\min(N,Th)]^{-1}$. We do not impose this undersmoothing condition and retain the bias explicitly, so the mean squared error is set by the slowest-converging of the cross-sectional variance, the local time-series variance, and the smoothing bias, and the local penalty scales with \(C_{NT,h} = \min\!\left(\sqrt{N},\,\sqrt{Th},\, h^{-1}\right).\)

Following \citet{Bai2002}, natural penalty choices yield the three information criteria:
\begin{align*}
\texttt{IC}_{\ell}^{1}(\kappa) &= \ln\texttt{SSR}_{\ell}(\kappa) + \kappa\cdot \left[N^{-1}+(Th)^{-1}+h^{2}\right] \ln\!\left(\frac{1}{N^{-1}+(Th)^{-1}+h^{2}}\right), \\
\texttt{IC}_{\ell}^{2}(\kappa) &= \ln\texttt{SSR}_{\ell}(\kappa) +  \kappa\cdot \left[N^{-1}+(Th)^{-1}+h^{2}\right] \ln\!\left(C_{NT,h}^{2}\right), \\
\texttt{IC}_{\ell}^{3}(\kappa) &= \ln\texttt{SSR}_{\ell}(\kappa) +  \kappa\cdot C_{NT,h}^{-2} \ln\!\left(C_{NT,h}^{2}\right).
\end{align*}
All three penalties have order \(C_{NT,h}^{-2}\log(C_{NT,h}^{2})\) and satisfy the penalty conditions in Proposition~\ref{Prop:FactorNumber}.

\paragraph{Idiosyncratic variation for the log criterion.}
At a fixed interior date put \(n=Th\), \(a_t=k_{h,t\ell}/T\), \(J=\{t:|t-\ell|\le 2n\}\), and
\(\delta=N^{-1/2}+n^{-1/2}+h\). Write \(\bm U_J\) for the matrix with rows \(\bm u_t^{\prime}\), \(t\in J\).
For rank selection assume
\begin{equation}\label{eq:ic-noise}
 \liminf_{N,T}\sum_t a_t\,N^{-1}\mathbb E\|\bm u_t\|^2>0,\quad\text{and}\quad \frac{\|\bm U_J\|_{\rm op}}{\sqrt{Nn}}=O_P(\delta).
\end{equation}
The first condition ensures the residual variation needed to take logarithms. The second bounds the gain from fitting an extra noise component at the scale used to choose the penalty. For the independent standard Gaussian asset errors in the simulations, the first quantity converges to one and \(\|\bm U_J\|_{\rm op}=O_P(\sqrt{N}+\sqrt n)\).

\begin{proposition}[Pointwise rank selection]\label{Prop:FactorNumber}
At a fixed interior date let \(K\) be the true rank. Suppose Assumptions~\ref{A:1}--\ref{A:4} and~\eqref{eq:ic-noise} hold. If \(m(N,T,h)\to0\) and \(C_{NT,h}^2 m(N,T,h)\to\infty\), then
\[
 \Pr\{\widehat K_\ell=K\}\longrightarrow1.
\]
\end{proposition}

\begin{lemma}[Local residual loss]\label{Lemma:5}
Let \(S_k=\texttt{SSR}_\ell(k)\) denote the locally minimized residual sum of squares.
Under Assumptions~\ref{A:1}--\ref{A:4}, for each \(k<K\) there is \(d_k>0\) such that
\(\Pr(S_k-S_K\ge d_k)\to1\).
Under~\eqref{eq:ic-noise} as well, \(S_K\) is bounded away from zero with probability tending to one and
\(0\le S_K-S_k=O_P(\delta^2)\) for \(K<k\le\kappa_{\max}\).
\end{lemma}

\begin{proof}[Proof of Lemma~\ref{Lemma:5}]
Work with the matrix \(\bm Y\) whose rows are \(\sqrt{a_t/N}\,\dot{\bm r}_t^{\prime}\).
The rank-\(k\) least-squares fit gives \(S_k=\|\bm Y\|_F^2-\sum_{j=1}^k s_j(\bm Y)^2\),
where \(s_j\) denotes the \(j\)th singular value in decreasing order.
Freeze the common component at \(\ell\):
\[
 \bm Y=\bm M+\bm E+\bm R,\quad \bm M=\bm F\bm B^{\prime},\quad \bm F_{t\cdot}=\sqrt{a_t}\,\bm v_t^{\prime},\quad \bm B=\bm\beta_\ell/\sqrt N,
\]
where \(\bm E_{t\cdot}=\sqrt{a_t/N}\,(\bm u_t-\bar{\bm u}_t)^{\prime}\).
Assumption~\ref{A:1}(iii) gives \(\lambda_{\min}(\bm B^{\prime}\bm B)\ge b>0\) for large \(N\).
Also \(\bm F^{\prime}\bm F\to_P\Sigma_{\bm v}\): \(\sum a_t\to1\) and the variance of each weighted covariance is \(O(n^{-1})\) by the covariance and cumulant sums in Assumption~\ref{A:2}.
Thus for some \(s_*>0\), \(\Pr\{s_K(\bm M)\ge s_*\}\to1\), and \(\|\bm M\|_F=O_P(1)\).

The term \(\bm R\) comprises the variation of the common loadings, the locally demeaned deterministic mean, and the local average of the common innovations. On \(J\), smoothness bounds each loading change and each within-window mean change by \(O(h)\). The variance of each asset's locally averaged common innovation is \(O(n^{-1})\), by bounded loadings, the covariance sums and \(\max_{st}w_{h,st}=O(n^{-1})\) on the interior windows. After summing the second moments with weights \(a_t/N\), these bounds give
\(\|\bm R\|_F=O_P(h+n^{-1/2})\).

To establish the underfitting result, it suffices that \(\|\bm E\|_{\rm op}=o_P(1)\), which follows from the maintained assumptions. The
expectation of \(\bm U_J\bm U_J^{\prime}/(Nn)\) has operator norm \(O(n^{-1})\) by the absolute row sums in Assumption~\ref{A:4}(i).
By (iii), each centered entry has second moment \(O(1/(Nn^2))\), so the centered matrix has Frobenius norm \(O_P(N^{-1/2})\).
The local demeaning matrix on the active rows has bounded operator norm: each normalized kernel row has sum one and contains \(O(n)\) entries, and the column sums on this block are bounded.
Since \(\max a_t=O(n^{-1})\), \(\|\bm E\|_{\rm op}\le C\|\bm U_J\|_{\rm op}/\sqrt{Nn}=o_P(1)\).
Under the second part of~\eqref{eq:ic-noise}, this last bound strengthens to \(O_P(\delta)\).

Let \(\bm P_k\) project onto the first \(k\) right singular vectors of \(\bm M\), taking nested subspaces at ties, and let \(O_k=\|\bm Y(I-\bm P_k)\|_F^2\) for \(k\le K\).
Since \(\|\bm Y-\bm M\|_{\rm op}=o_P(1)\), singular-value perturbation and \(\|(\bm Y-\bm M)\bm P_k\|_F\le\sqrt{k}\|\bm Y-\bm M\|_{\rm op}\) give \(S_k-O_k=o_P(1)\).
For \(k<K\) the omitted subspace incurs the loss
\[
 O_k-O_K=\|Y(P_K-P_k)\|_F^2
 =\sum_{j=k+1}^K s_j(\bm M)^2+o_P(1).
\]
Consequently the identity
\[
 S_k-S_K=(S_k-O_k)+(O_k-O_K)+(O_K-S_K)
\]
gives the asserted bound, for example with \(d_k=(K-k)s_*^2/2\).

For the correct rank, put \(\bm E^0_{t\cdot}=\sqrt{a_t/N}\,\bm u_t^{\prime}\).
Assumption~\ref{A:4}(iii) at \(s=t\) bounds the \(L^2\) difference between \(\|\bm E^0\|_F^2\) and its expectation by \(O(N^{-1/2})\), using the weighted triangle inequality.
By (i), \(\mathbb E\|\bar{\bm u}_t\|^2/N=O(n^{-1})\) on the active rows, so \(\|\bm E-\bm E^0\|_F=O_P(n^{-1/2})\).
Since \(\|\bm E^0\|_F=O_P(1)\) and \(\|\bm E\bm P_K\|_F=o_P(1)\), it follows that
\(S_K=O_K+o_P(1)=\|\bm E^0\|_F^2+o_P(1)\).
The first part of~\eqref{eq:ic-noise} supplies the positive lower bound.
Finally, under its second part \(\|\bm E+\bm R\|_{\rm op}=O_P(\delta)\). Since \(\bm M\) has rank \(K\),
\[
 S_K-S_k=\sum_{j=K+1}^k s_j(\bm Y)^2\le(k-K)\|\bm E+\bm R\|_{\rm op}^2
 \quad (k>K).
\]
\end{proof}

\begin{proof}[Proof of Proposition~\ref{Prop:FactorNumber}]
For \(k<K\), \(\log(S_k/S_K)=\log(1+(S_k-S_K)/S_K)\) dominates the vanishing penalty difference with probability tending to one, by Lemma~\ref{Lemma:5} and \(S_K=O_P(1)\).
For \(k>K\), the lemma gives \(\log(S_k/S_K)=-O_P(\delta^2)\).
The penalty increase \((k-K)m(N,T,h)\) dominates this gain because \(\delta^2\asymp C_{NT,h}^{-2}\). The candidate set is finite.
\end{proof}


\section{Multiple Testing at a Fixed Date}
\label{Sec:Screening}

\citet{Giglio2021} effectively estimate the marginal effect of
each factor conditional on latent factors, as implied by their estimation
procedure. Our framework inherits this property. Testing the significance of
$D$ observable factors at each interior date is therefore a multiple testing
problem, requiring control of the false discovery rate (FDR)
when the $D$ test statistics are dependent.

\paragraph{Structure of the dependence.}
The factor-level statistics are dependent because they are estimated from
the same panel of test assets, use the same local kernel window, and share
the locally estimated latent factors. Theorem~\ref{thm:local-expansion}
makes this dependence explicit. In local coordinates,
\begin{equation}
\widehat{\bm\lambda}_{g\ell}-\bm{\theta}_{\ell}\bm\gamma_{\ell}
\approx \underbrace{\bm{\theta}_{\ell}\,\bar{\bm{v}}_{\ell}}_{\text{common}}
+\underbrace{T^{-1}\bm{Z}^{(\ell)\prime }\bm{V}^{(\ell)}\Sigma_{\bm{v}}^{-1}\bm\gamma_{\ell}}_{\text{factor-specific}}.
\label{eq:dep_structure}
\end{equation}
The first term is the sampling error in the local mean of the latent factors. It enters the estimate for factor \(j\) through its loading \(\bm\theta_{j\ell}\). The second term involves the projection residual \(z_{j,t}\). Residuals for different factors may be strongly correlated. The full covariance matrix \(\Phi_\ell\) incorporates both sources of dependence and their cross-covariances. The screening procedure uses the consistent estimate of Proposition~\ref{Prop:VarConsistency}.

\paragraph{Why the standard adjustments are inadequate here.}
The Benjamini--Hochberg procedure \citep{benjamini1995} controls the FDR under
independence or positive regression dependence
\citep{BenjaminiYekutieli2001}. The common latent innovations in
(\ref{eq:dep_structure}) can induce mixed-sign dependence, and our model
does not impose the positive dependence conditions sufficient for the Benjamini--Hochberg (BH) procedure.
The Benjamini--Yekutieli (BY) correction \citep{BenjaminiYekutieli2001} is valid
under arbitrary dependence, but it divides the threshold by
$L_{D}=\sum_{i=1}^{D}i^{-1}\approx 5.88$ for a family of $D=200$, a loss of power that
reflects worst-case dependence rather than the dependence actually present.
Both procedures discard the information in $\widehat{\Phi}_{\ell}$.

\paragraph{The screening procedure.}

\begin{enumerate}
    \item \emph{Joint estimation.}
    At each interior date $\ell$, apply NP3PE to the full candidate set to obtain
    $\widehat{\bm\lambda}_{g\ell}\in\mathbb{R}^{D}$, the $D\times D$ covariance
    estimate $\widehat{\Phi}_{\ell}$ of Appendix~\ref{Sec:Feasible Inference}, the
    vector of $t$-statistics $\widehat{\bm{t}}_{\ell}$ with
    $\widehat t_{j,\ell}=\sqrt{Th}\,\widehat\lambda_{g\ell,j}/\widehat{\Phi}_{\ell,jj}^{1/2}$,
    and the implied correlation matrix
    $\widehat{R}_{\ell}:=\operatorname{diag}(\widehat{\Phi}_{\ell})^{-1/2}\widehat{\Phi}_{\ell}\operatorname{diag}(\widehat{\Phi}_{\ell})^{-1/2}$.
    Under the joint null, $\widehat{\bm{t}}_{\ell}$ is asymptotically
    $\mathcal{N}(\bm{0},R_{\ell})$, and $\widehat{R}_{\ell}\to_PR_{\ell}$ by
    Corollary~\ref{Cor:tstat}. Because $\widehat{\Phi}_{\ell}$ is a
    Bartlett-kernel estimator, it is positive semidefinite by construction,
    so whenever its diagonal elements are positive, $\widehat{R}_{\ell}$ is a
    correlation matrix (possibly rank-deficient when $D$ exceeds the
    effective local sample size).

    \item \emph{Dependence-adjusted multiple testing.}
    Test $H_{0}:\lambda_{g\ell,j}=0$, $j=1,\dots,D$, at FDR level $\alpha$ using
    the dependence-adjusted Benjamini--Yekutieli procedure of
    \mbox{\citet{FithianLei2022}} with two iterations of recursive refinement,
    $\mathrm{dBY}^{2}(\alpha)$, treating $\widehat{\bm{t}}_{\ell}$ as a multivariate
    Gaussian vector with correlation $\widehat{R}_{\ell}$. The procedure calibrates
    a separate $q$-value threshold for each hypothesis $j$ by conditioning
    on $S_{j}=\widehat{\bm{t}}_{-j,\ell}-\widehat{R}_{-j,j}\widehat t_{j,\ell}$. In the
    reference model in which the statistics are exactly Gaussian with known
    correlation $R_{\ell}$, $S_{j}$ is independent of the $j$-th statistic
    under the null, and the threshold is chosen so that the conditional
    contribution of $H_{j}$ to the FDR is at most $\alpha/D$. Our feasible
    procedure applies this calibration to the estimated statistics and the
    estimated correlation matrix; its asymptotic validity is established
    in Proposition~\ref{Prop:FDR}. A factor is declared significantly priced
    at time $\ell$ if its calibrated threshold is met.

    \item \emph{Aggregation.}
    Period-by-period screening indicators can be aggregated in event time.
    Section~\ref{Sec:Application_Screening} illustrates this aggregation
    using $\mathrm{dBY}^2$ selections for the daily calendar and reporting BH and BY alongside $\mathrm{dBY}^2$ for the monthly comparison, with BH used for the event-time benchmark.
\end{enumerate}

\paragraph{Validity.}
With known $R_{\ell}$, $\mathrm{dBY}^{2}(\alpha)$ controls the FDR at level
$\alpha$ in finite samples under arbitrary dependence, requires no
randomization, and is uniformly more powerful than the Benjamini--Yekutieli
correction; in the simulations of \citet{FithianLei2022} its power is close
to that of the Benjamini--Hochberg procedure. The procedure
uses $R_{\ell}$ only through the vectors $R_{-j,j}$ that define $S_{j}$ and a
one-dimensional conditional integral, so no matrix inversion is required
and a rank-deficient $\widehat{R}_{\ell}$ is admissible. With $\widehat{R}_{\ell}$ and
$\widehat{\bm{t}}_{\ell}$ in place of their population counterparts,
Proposition~\ref{Prop:FDR} shows that, under a non-degeneracy condition
on the limiting Gaussian problem (Assumption~\ref{A:screen}), the FDR is
asymptotically controlled at level $\alpha$ for a fixed number of candidate
factors at each fixed interior date.
First, the FDR is controlled at each time
period, not jointly over
time: estimates at neighboring dates are highly correlated through the
overlapping kernel windows, and the aggregated results should be read as a
sequence of per-period screens. Second, the guarantee is for interior
dates $\ell/T\in[h,1-h]$; at boundary dates the local constant estimator
retains a first-order smoothing bias that is not removed by kernel
renormalization and is of the same order as the standard error when
$h\asymp T^{-1/3}$ (see Remark~\ref{Rem:Boundary}), so the screening is
applied to interior dates only and boundary estimates are reported as
descriptive.

This screening exercise is related to \citet{Feng2020}, who develop a
double Lasso procedure to evaluate newly proposed factors against an
existing benchmark library. In contrast, we use NP3PE to reassess the
pricing relevance of the entire factor zoo in the presence of latent
factors, and our framework allows for time variation, whereas their framework is
static. Our setting is also related to the large-scale alpha testing
problem of \citet{giglio2021thousands}. There, projecting out the latent
factors renders the alpha test statistics weakly dependent; here the object
of interest is the risk premium, and the latent risk prices enter the
estimation error through $\bar{\bm{v}}_{\ell}$, so an explicit
dependence adjustment is required.

The final step is to pass from the consistency of $(\widehat{\bm{t}}_{\ell},\widehat{R}_{\ell})$
to the false discovery rate of the feasible screening procedure, which
applies $\mathrm{dBY}^{2}(\alpha)$ to estimated rather than true inputs.
Throughout, we treat the procedure as a map from a vector of
\emph{signed} statistics and a correlation matrix to a rejection set,
$(\bm{t},R)\mapsto\mathcal{P}(\bm{t},R)\subseteq\{1,\dots,D\}$, defined in
Appendix~\ref{APP:FDR}; it uses the signs of the statistics through the
conditioning statistics $S_{j}$, not only the two-sided $p$-values. Let
$\mathcal{R}_{\ell}:=\mathcal{P}(\widehat{\bm{t}}_{\ell},\widehat{R}_{\ell})$ and
$\mathrm{FDR}_{\ell}:=\mathbb E\big[|\mathcal{R}_{\ell}\cap\mathcal{H}_{0}|/(|\mathcal{R}_{\ell}|\vee1)\big]$.

\begin{screenassumption}\label{A:screen} Non-degeneracy of the limiting testing problem:
$R_{\ell}$ is positive definite and $R_{\ell,jk}\neq0$ for all $j\neq k$.
\end{screenassumption}

Positive definiteness concerns the long-run covariance of the complete
influence vector: linear dependence among projection residuals alone
does not imply that $\Phi_{\ell}$ is singular, because the common-factor
component also contributes. Removing near-duplicate factors is a practical
safeguard, not a verification of Assumption~\ref{A:screen}.

\begin{proposition}[Asymptotic FDR control]\label{Prop:FDR}
Suppose the conditions of Corollary~\ref{Cor:tstat} and Assumption
\ref{A:screen} hold, $0<\alpha<1/4$, $D$ is fixed, $\ell$ is a fixed interior
point, and $\lambda_{g\ell,j}\neq0$ is fixed for $j\notin\mathcal{H}_{0}$.
For the capped procedure of Appendix~\ref{APP:FDR} with exact calibration
integrals, the false discovery rate satisfies
$\limsup_{N,T\to\infty}\mathrm{FDR}_{\ell}\le\alpha$.
\end{proposition}

\begingroup\small
\subsection{Proof of Asymptotic FDR Control}\label{APP:FDR}

\subsubsection{The Calibration Problem}\label{app:calibration-map}

We consider a generic multiple testing problem with $m^{\prime}$ \emph{active}
coordinates and $m_{1}\ge0$ \emph{frozen} coordinates, $m=m^{\prime}+m_{1}$. The
active coordinates carry a vector $\bm{t}\in\mathbb{R}^{m\prime }$ of signed
statistics and a correlation matrix $R$ of order $m^{\prime}$; the frozen
coordinates have $p$-values identically zero. The feasible procedure of
Section~\ref{Sec:Screening} is the case $m^{\prime}=m=D$, $m_{1}=0$; the limiting
problem of Appendix~\ref{app:limiting-screen} is the case $m^{\prime}=m_{0}$, $m_{1}=m-m_{0}$. All
objects below depend on $(m^{\prime},m_{1})$, which we suppress.

For $\bm{t}\in\mathbb{R}^{m\prime }$ let $p_{j}(\bm{t})=2[1-\Phi(|t_{j}|)]$ for active
$j$ and $p_{j}=0$ for frozen $j$. Let
$\mathcal{R}^{\mathrm{BH}(c)}(\bm{t})$ be the rejection set of the step-up
procedure with thresholds $cr/m$, $r\in[m]$, applied to
$(p_{1},\dots,p_{m})$, and let $R^{\mathrm{BH}(c)}(\bm{t})$ denote its
cardinality. For active $j$ let
\begin{equation}
q_{j}(\bm{t}):=\min\{c\in[0,1]:\ j\in\mathcal{R}^{\mathrm{BH}(c)}(\bm{t})\}
=\min_{k\ \text{active}:\ p_{k}\ge p_{j}}\ \frac{m\,p_{k}}{\#\{l\in[m]:\ p_{l}\le p_{k}\}}\label{eq:qvalue}
\end{equation}
be the BH $q$-value of $H_{j}$ (frozen $p$-values enter only through the
counts in the denominator, since $p_{j}>0$ for every finite $t_{j}$). For
active $i$, the conditioning statistic and the reconstruction line of
$H_{i}$ are
\[
S_{i}(\bm{t},R):=\bm{t}_{-i}-R_{-i,i}t_{i}\in\mathbb{R}^{m\prime -1},\quad\text{and}\quad \bm{\xi}_{i}(u;S_{i},R):=\big(u,\ S_{i}+R_{-i,i}u\big)\in\mathbb{R}^{m\prime },\quad u\in\mathbb{R},
\]
with $u$ in position $i$. Let $L_{m}=\sum_{r=1}^{m}r^{-1}$,
$\gamma:=1/L_{m}$, and let $\bar{c}:=2\alpha$ be the threshold cap of the
implementation of \citet[Appendix C.2.2]{FithianLei2022}; we assume
$0<\alpha<1/4$ as in Proposition~\ref{Prop:FDR}, so that $\bar{c}<1$.

\emph{Stage one.} For $c\in[0,\bar{c}]$ define
\begin{equation}
\begin{aligned}
g_{i}^{(i)}(c;S_{i},R)&:=\int_{\mathbb{R}}\frac{\mathbf{1}\{q_{i}(\bm{\xi}_{i}(u;S_{i},R))\le c\}}
{\big|\mathcal{R}^{\mathrm{BH}(\gamma\alpha)}(\bm{\xi}_{i}(u;S_{i},R))\cup\{i\}\big|}\,\phi(u)\,du,\\
c_{i}^{*}(S_{i},R)&:=\sup\big\{c\in[0,\bar{c}]:\ g_{i}^{(i)}(c;S_{i},R)\le\alpha/m\big\},
\end{aligned}\label{eq:g1}
\end{equation}
and the stage-one rejection set
\begin{equation}
\mathcal{P}^{(i)}(\bm{t},R):=\{i\ \text{active}:\ q_{i}(\bm{t})\le c_{i}^{*}(S_{i}(\bm{t},R),R)\}\ \cup\ \{j\ \text{frozen}\}.\label{eq:P1}
\end{equation}

\emph{Stage two.} Define
\begin{equation}
\begin{aligned}
g_{i}^{(ii)}(c;S_{i},R)&:=\int_{\mathbb{R}}\frac{\mathbf{1}\{q_{i}(\bm{\xi}_{i}(u;S_{i},R))\le c\}}
{\big|\mathcal{P}^{(i)}(\bm{\xi}_{i}(u;S_{i},R),R)\cup\{i\}\big|}\,\phi(u)\,du,\\
c_{i}^{*(2)}(S_{i},R)&:=\sup\big\{c\in[0,\bar{c}]:\ g_{i}^{(ii)}(c;S_{i},R)\le\alpha/m\big\},
\end{aligned}\label{eq:g2}
\end{equation}
and
\begin{equation}
\begin{aligned}
\mathcal{P}(\bm{t},R)&:=\{i\ \text{active}:\ q_{i}(\bm{t})\le c_{i}^{*(2)}(S_{i}(\bm{t},R),R)\}
\cup\{j\ \text{frozen}\},\\
\mathrm{FDP}(\bm{t},R)&:=\frac{|\mathcal{P}(\bm{t},R)\cap\mathcal{H}_{0}|}{|\mathcal{P}(\bm{t},R)|\vee1}.
\end{aligned}\label{eq:P2}
\end{equation}

When $m_{1}=0$ and $\bm{t}\sim\mathcal{N}(\bm{\mu},R)$ with $R$ known, (\ref{eq:g1})
is the conditional FDR contribution of $H_{i}$ given $S_{i}$ under
$\mu_{i}=0$ for the capped effective BH threshold, computed by integrating
over the reconstruction line \citep[Sections 2.2--2.3 and 4.1]{FithianLei2022},
$c_{i}^{*}$ is the least upper bound of the admissible calibration
parameters, and (\ref{eq:P1}) is the $\mathrm{dBY}(\alpha)$ rejection set
provided $c_{i}^{*}$ is maximal in the sense of \citet[Section 2.2]{FithianLei2022},
i.e.\ provided $g_{i}^{(i)}(c_{i}^{*};S_{i},R)\le\alpha/m$; Lemma
\ref{Lem:stability}(c) shows that this holds under Assumption~\ref{A:screen}.
The same applies to (\ref{eq:g2})--(\ref{eq:P2}) and $\mathrm{dBY}^{2}(\alpha)$
with the recursively refined estimator of \citet[Section 2.5]{FithianLei2022}.
Two elementary facts: $q_{j}\ge p_{j}$ for active $j$,
since every ratio in (\ref{eq:qvalue}) is at least $p_{k}\ge p_{j}$; and
for every $(S_{i},R)$ and $c\le\alpha/m$,
\begin{equation}
\begin{aligned}
 g_i^{(k)}(c;S_i,R)&\le\int\mathbf{1}\{p_i(u)\le c\}\phi(u)\,du=c\le\alpha/m,\\
 \min\{c_i^*(S_i,R),c_i^{*(2)}(S_i,R)\}&\ge\alpha/m.
\end{aligned}\label{eq:cstar_lb}
\end{equation}

\subsubsection{The limiting problem}\label{app:limiting-screen}

Let $m_{0}=|\mathcal{H}_{0}|$. The \emph{limiting problem} has
$m^{\prime}=m_{0}$ active coordinates indexed by $\mathcal{H}_{0}$ and $m_{1}=m-m_{0}$
frozen coordinates. We write $\bm{Z}\sim\mathcal{N}(\bm{0},R_{\ell})$,
$\bm{Z}_{0}:=\bm{Z}_{\mathcal{H}_{0}}$, $R_{\ell,0}:=R_{\ell,\mathcal{H}_{0}\mathcal{H}_{0}}$,
and denote the objects of the limiting problem by a superscript $\infty$:
$q_{i}^{\infty}$, $g_{i}^{(k),\infty}$, $c_{i}^{*,\infty}$, $c_{i}^{*(2),\infty}$,
$\mathcal{P}^{\infty}$, $\mathrm{FDP}^{\infty}$. The limiting problem does not
involve the correlations between null and non-null statistics.

\subsubsection*{Stability of the calibrated rule}

Let $\mathcal{C}_{m^{\prime}}$ denote the set of correlation matrices of order $m^{\prime}$
that are positive definite with all off-diagonal entries nonzero. Under
Assumption~\ref{A:screen}, $R_{\ell}\in\mathcal{C}_{m}$ and $R_{\ell,0}\in\mathcal{C}_{m_{0}}$.

\begin{lemma}[Stability]\label{Lem:stability}
Consider the generic problem of Appendix~\ref{app:calibration-map} with $m^{\prime}\ge1$ active
coordinates, and let $\bm{Z}\sim\mathcal{N}(\bm{0},R)$ with $R\in\mathcal{C}_{m^{\prime}}$.
\begin{itemize}
\item[(a)] $\bm{t}\mapsto q_{j}(\bm{t})$ is continuous on $\mathbb{R}^{m\prime }$ for every
active $j$. Moreover, if $\bm{t}^{(n)}\in\mathbb{R}^{m}$ is a vector of the problem
with $m$ active coordinates whose coordinates in a set $\mathcal{A}$
converge to $\bm{t}\in\mathbb{R}^{|\mathcal{A}|}$ while $|t_{j}^{(n)}|\to\infty$ for
$j\notin\mathcal{A}$, then $q_{j}(\bm{t}^{(n)})\to q_{j}^{\mathcal{A}}(\bm{t})$ for
$j\in\mathcal{A}$, where $q^{\mathcal{A}}$ is the $q$-value of the problem with
active set $\mathcal{A}$ and $m-|\mathcal{A}|$ frozen coordinates.
\item[(b)] For every active $i$, every $(S_{i},R)\in\mathbb{R}^{m\prime -1}\times\mathcal{C}_{m^{\prime}}$
and every $c\in(0,1]$, the level set
$\{u\in\mathbb{R}:\ q_{i}(\bm{\xi}_{i}(u;S_{i},R))=c\}$ is finite, and so is the set
$\{u:\ p_{k}(\bm{\xi}_{i}(u;S_{i},R))=c^{\prime}r/m\ \text{for some active }k,\ r\in[m]\}$
for every $c^{\prime}>0$.
\item[(c)] For every active $i$, $(c,S_{i},R)\mapsto g_{i}^{(i)}(c;S_{i},R)$ is
continuous on $[0,\bar{c}]\times\mathbb{R}^{m\prime -1}\times\mathcal{C}_{m^{\prime}}$ and strictly
increasing in $c$ on $(0,\bar{c}]$ with $g_{i}^{(i)}(0;S_{i},R)=0$. Consequently
$(S_{i},R)\mapsto c_{i}^{*}(S_{i},R)$ is continuous, $g_{i}^{(i)}(c_{i}^{*};S_{i},R)\le\alpha/m$,
and $c_{i}^{*}$ is maximal in the sense of \citet[Section 2.2]{FithianLei2022}.
\item[(d)] Let $B_{i}:=\{\bm{z}\in\mathbb{R}^{m\prime }:\ q_{i}(\bm{z})=c_{i}^{*}(S_{i}(\bm{z},R),R)\}$ be
the stage-one rejection boundary of $H_{i}$. Then $\Pr(\bm{Z}\in B_{i})=0$,
and the indicator $(\bm{z},R^{\prime})\mapsto\mathbf{1}\{i\in\mathcal{P}^{(i)}(\bm{z},R^{\prime})\}$ is
continuous at every $(\bm{z},R)$ with $\bm{z}\notin B_{i}$.
\item[(e)] For every active $i$, with probability one over $\bm{Z}$: the
set $N_{i}:=\{u\in\mathbb{R}:\ \bm{\xi}_{i}(u;S_{i}(\bm{Z},R),R)\in\bigcup_{k\ \text{active}}B_{k}\}$
has Lebesgue measure zero; $(c,S,R^{\prime})\mapsto g_{i}^{(ii)}(c;S,R^{\prime})$ is continuous
at $(c,S_{i}(\bm{Z},R),R)$ for every $c\in[0,\bar{c}]$ and strictly increasing
in $c$; $(S,R^{\prime})\mapsto c_{i}^{*(2)}(S,R^{\prime})$ is continuous at $(S_{i}(\bm{Z},R),R)$;
$g_{i}^{(ii)}(c_{i}^{*(2)};S_{i}(\bm{Z},R),R)\le\alpha/m$; and
$\Pr\big(q_{i}(\bm{Z})=c_{i}^{*(2)}(S_{i}(\bm{Z},R),R)\big)=0$, so that the
indicator $(\bm{z},R^{\prime})\mapsto\mathbf{1}\{i\in\mathcal{P}(\bm{z},R^{\prime})\}$ is continuous at
$(\bm{Z},R)$ with probability one.
\end{itemize}
\end{lemma}

\begin{proof}
(a) Fix active $j$. On each region of $(0,1]^{m\prime }$ on which the ordering
of the active $p$-values is fixed, (\ref{eq:qvalue}) is the minimum of
finitely many continuous functions of $\bm{p}$. At a boundary between two
regions some $p$-values tie, and the ratios in (\ref{eq:qvalue})
corresponding to tied $p$-values coincide because the denominator counts
all $p_{l}\le p_{k}$, so the two expressions agree on the boundary. Hence
$q_{j}$ is continuous in $\bm{p}$, and $\bm{p}$ is continuous in $\bm{t}$. For the
second statement, $p_{j}(\bm{t}^{(n)})\to0$ for $j\notin\mathcal{A}$, so for
$n$ large these $p$-values are below every $p_{k}$, $k\in\mathcal{A}$, that
attains the minimum in (\ref{eq:qvalue}) (the minimum over
$k\in\mathcal{A}$ is bounded below by $p_{j}(\bm{t}^{(n)})\to p_{j}(\bm{t})>0$), and
coordinates outside $\mathcal{A}$ then contribute to (\ref{eq:qvalue}) exactly
as frozen zeros do: they are counted in every denominator and never
attain the minimum. The claim follows from the continuity just proved,
applied to the problem with active set $\mathcal{A}$.

(b) Fix $(S_{i},R)$ and $c>0$. Along the line, $p_{i}(u)=2[1-\Phi(|u|)]$ and,
for active $k\ne i$, $p_{k}(u)=2[1-\Phi(|S_{ik}+R_{ki}u|)]$ with $R_{ki}\ne0$.
If $q_{i}(\bm{\xi}_{i}(u))=c$, then by (\ref{eq:qvalue}) there are an active $k$
and an integer $r\in[m]$ with $m\,p_{k}(u)/r=c$, i.e. $p_{k}(u)=cr/m$. For
each of the finitely many pairs $(k,r)$, the equation $p_{k}(u)=cr/m$ has
at most two solutions in $u$, because $u\mapsto|S_{ik}+R_{ki}u|$ (or
$|u|$) is strictly monotone on each side of its zero and $\Phi$ is strictly
increasing. Hence the level set is finite. The second set is a finite
union of such solution sets.

(c) \emph{Continuity.} Fix $(c,S_{i},R)$ and let $(c^{\prime},S^{\prime},R^{\prime})\to(c,S_{i},R)$
within $[0,\bar{c}]\times\mathbb{R}^{m\prime -1}\times\mathcal{C}_{m^{\prime}}$. For fixed $u$,
$\bm{\xi}_{i}(u;S^{\prime},R^{\prime})\to\bm{\xi}_{i}(u;S_{i},R)$ coordinatewise. Let $E(u)$ be the
event that some active $p$-value along the line at $(S_{i},R)$ equals a
threshold $c^{\prime\prime} r/m$ with $c^{\prime\prime} \in\{c,\gamma\alpha\}$, $r\in[m]$, or that
$q_{i}(\bm{\xi}_{i}(u;S_{i},R))=c$. By (b), $\{u:\ E(u)\}$ is finite. For $u$
outside it, the BH rejection set at level $\gamma\alpha$ along the line is
locally constant in $(S^{\prime},R^{\prime})$ (no $p$-value sits on a threshold, and the
$p$-values and the thresholds move continuously), so the denominator of
(\ref{eq:g1}) converges; and $\mathbf{1}\{q_{i}(\bm{\xi}_{i}(u;S^{\prime},R^{\prime}))\le c^{\prime}\}$
converges by (a) because $q_{i}(\bm{\xi}_{i}(u;S_{i},R))\ne c$. The integrand is
bounded by one, so dominated convergence gives continuity of
$g_{i}^{(i)}$.

\emph{Strict monotonicity.} Let $A_{c}:=\{u:\ q_{i}(\bm{\xi}_{i}(u;S_{i},R))\le c\}$.
Since the denominator in (\ref{eq:g1}) is at most $m$,
$g_{i}^{(i)}(c^{\prime})-g_{i}^{(i)}(c)\ge m^{-1}\int_{A_{c^{\prime}}\setminus A_{c}}\phi$ for
$c^{\prime}>c$. The function $u\mapsto q_{i}(\bm{\xi}_{i}(u;S_{i},R))$ is continuous by
(a); at $u=0$ it equals $1$, because $p_{i}(0)=1$ is a largest $p$-value
and every $k$ with $p_{k}=1$ has denominator $m$ in (\ref{eq:qvalue}); and
it tends to $0$ as $|u|\to\infty$, because $q_{i}\le m\,p_{i}(u)$ once
$p_{i}(u)$ is a smallest active $p$-value (its denominator then counts at
least itself and the frozen coordinates). By the intermediate value
theorem $\{u:\ c<q_{i}(\bm{\xi}_{i}(u))<c^{\prime}\}$ is a nonempty open set, which has
positive Gaussian measure. Hence $g_{i}^{(i)}$ is strictly increasing on
$(0,\bar{c}]$; $g_{i}^{(i)}(0)=0$ since $q_{i}>0$.

\emph{The calibration parameter.} For fixed $(S_{i},R)$,
$c\mapsto g_{i}^{(i)}(c;S_{i},R)$ is continuous and strictly increasing from
$0$, so $c_{i}^{*}=\bar{c}$ if $g_{i}^{(i)}(\bar{c})\le\alpha/m$ and otherwise
$c_{i}^{*}$ is the unique root of $g_{i}^{(i)}(c)=\alpha/m$ in $(0,\bar{c})$. In
both cases $g_{i}^{(i)}(c_{i}^{*})\le\alpha/m$, so the supremum in
(\ref{eq:g1}) is attained and $c_{i}^{*}$ is maximal. Continuity of
$c_{i}^{*}$ in $(S_{i},R)$: if $(S^{\prime},R^{\prime})\to(S_{i},R)$ and $c_{i}^{*}(S_{i},R)\in(0,\bar{c})$,
then for every small $\epsilon>0$,
$g_{i}^{(i)}(c_{i}^{*}-\epsilon;S^{\prime},R^{\prime})\to g_{i}^{(i)}(c_{i}^{*}-\epsilon;S_{i},R)<\alpha/m$
and $g_{i}^{(i)}(c_{i}^{*}+\epsilon;S^{\prime},R^{\prime})\to g_{i}^{(i)}(c_{i}^{*}+\epsilon;S_{i},R)>\alpha/m$,
so eventually $c_{i}^{*}(S^{\prime},R^{\prime})\in(c_{i}^{*}-\epsilon,c_{i}^{*}+\epsilon)$; the boundary
cases $c_{i}^{*}=\bar{c}$ and $c_{i}^{*}\downarrow0$ (the latter excluded by
(\ref{eq:cstar_lb})) are handled by the same one-sided argument.

(d) Condition on $S_{i}=S_{i}(\bm{Z},R)$. Since $\bm{Z}$ is Gaussian and
$\operatorname{Cov}(Z_{i},S_{i})=0$, $Z_{i}\sim\mathcal{N}(0,1)$ is independent of $S_{i}$,
and $\bm{Z}=\bm{\xi}_{i}(Z_{i};S_{i},R)$. Given $S_{i}$, $c_{i}^{*}(S_{i},R)$ is a
constant in $(0,\bar{c}]$ and $\{\bm{Z}\in B_{i}\}=\{Z_{i}\in\Lambda\}$ with
$\Lambda$ the level set of $u\mapsto q_{i}(\bm{\xi}_{i}(u;S_{i},R))$ at
$c_{i}^{*}$, which is finite by (b). Hence
$\Pr(\bm{Z}\in B_{i}\mid S_{i})=0$ and $\Pr(\bm{Z}\in B_{i})=0$. The
indicator equals $\mathbf{1}\{q_{i}(\bm{z})\le c_{i}^{*}(S_{i}(\bm{z},R^{\prime}),R^{\prime})\}$; both
sides of the inequality are continuous in $(\bm{z},R^{\prime})$ by (a) and (c), so the
indicator is continuous wherever they differ, i.e. off $B_{i}$.

(e) \emph{The exceptional set $N_{i}$ is Lebesgue-null.} Let $U\sim\mathcal{N}(0,1)$
be independent of $\bm{Z}$. By the Gaussian decomposition in (d),
$\bm{\xi}_{i}(U;S_{i}(\bm{Z},R),R)$ has the same distribution as $\bm{Z}$. Hence,
for every active $k$,
\[
\mathbb E\Big[\int_{\mathbb{R}}\mathbf{1}\{\bm{\xi}_{i}(u;S_{i}(\bm{Z},R),R)\in B_{k}\}\,\phi(u)\,du\Big]
=\Pr\big(\bm{\xi}_{i}(U;S_{i}(\bm{Z},R),R)\in B_{k}\big)=\Pr(\bm{Z}\in B_{k})=0
\]
by (d). The integral inside the expectation is a nonnegative random
variable with zero mean, so it vanishes almost surely; since $\phi>0$, the
set $\{u:\ \bm{\xi}_{i}(u;S_{i}(\bm{Z},R),R)\in B_{k}\}$ has Lebesgue measure zero
almost surely. A finite union over $k$ gives the claim for $N_{i}$.

\emph{Continuity of $g_{i}^{(ii)}$.} Fix a realization with $\mathrm{Leb}(N_{i})=0$
and $\bm{Z}\notin\bigcup_{k}B_{k}$ (a probability-one event by (d)), write
$S_{i}=S_{i}(\bm{Z},R)$, and let $(c^{\prime},S^{\prime},R^{\prime})\to(c,S_{i},R)$. For $u\notin N_{i}$
and outside the finite set of (b) for the pair $(c,S_{i},R)$, every stage-one
indicator $\mathbf{1}\{k\in\mathcal{P}^{(i)}(\bm{\xi}_{i}(u;S^{\prime},R^{\prime}),R^{\prime})\}$ converges to
$\mathbf{1}\{k\in\mathcal{P}^{(i)}(\bm{\xi}_{i}(u;S_{i},R),R)\}$ by (d), because
$\bm{\xi}_{i}(u;S^{\prime},R^{\prime})\to\bm{\xi}_{i}(u;S_{i},R)\notin B_{k}$; hence the denominator of
(\ref{eq:g2}) converges, and the numerator converges by (a)--(b) as in (c).
Dominated convergence gives continuity of $g_{i}^{(ii)}$ at
$(c,S_{i},R)$ for every $c$. Strict monotonicity in $c$ follows exactly as in
(c) because the denominator is at most $m$, and $g_{i}^{(ii)}(0)=0$.
Continuity of $c_{i}^{*(2)}$ at $(S_{i},R)$ and $g_{i}^{(ii)}(c_{i}^{*(2)})\le\alpha/m$
follow by the argument of (c). Finally, conditioning on
$S_{i}$ as in (d), $c_{i}^{*(2)}(S_{i},R)$ is a constant in $(0,\bar{c}]$ and the
level set of $u\mapsto q_{i}(\bm{\xi}_{i}(u;S_{i},R))$ at that constant is finite by
(b), so $\Pr(q_{i}(\bm{Z})=c_{i}^{*(2)}(S_{i}(\bm{Z},R),R))=0$, and the
stage-two indicator is continuous at $(\bm{Z},R)$ by the argument of (d).
\end{proof}

\subsubsection*{Coupling the feasible procedure to the limiting problem}

\begin{lemma}[Convergence of the feasible rejection indicators]\label{Lem:divergent}
Let Assumption~\ref{A:screen} hold. Let $(\bm{t}^{(n)},R^{(n)})$ be a sequence of
random elements of $\mathbb{R}^{m}\times\mathcal{C}_{m}$ such that
$(\bm{t}^{(n)}_{\mathcal{H}_{0}},R^{(n)})\xrightarrow{d}(\bm{Z}_{0},R_{\ell})$ jointly and
$|t^{(n)}_{j}|\to_P\infty$ for every $j\notin\mathcal{H}_{0}$. Then
\[
\mathrm{FDP}\big(\bm{t}^{(n)},R^{(n)}\big)\xrightarrow{d}\mathrm{FDP}^{\infty}\big(\bm{Z}_{0},R_{\ell,0}\big),
\quad\text{and}\quad
\Pr\big(j\in\mathcal{P}(\bm{t}^{(n)},R^{(n)})\big)\to1\ \text{ for } j\notin\mathcal{H}_{0}.
\]
The same conclusions hold with almost sure convergence in place of
convergence in distribution and in probability.
\end{lemma}

\begin{proof}
If $m_{0}=0$, both FDPs are identically zero, and eventual rejection of
every hypothesis under almost sure divergence follows from
$q_{j}\le m p_{j}\to0$ and (\ref{eq:cstar_lb}); under divergence in
probability the rejection probabilities tend to one. Assume henceforth
that $m_{0}\ge1$.

\emph{Reduction to almost sure convergence.} By the subsequence
criterion for convergence in distribution it suffices to show that every
subsequence has a further subsequence along which
$\mathrm{FDP}(\bm{t}^{(n)},R^{(n)})\xrightarrow{d}\mathrm{FDP}^{\infty}(\bm{Z}_{0},R_{\ell,0})$.
To retain the joint law of all inputs, augment the null coordinates and
matrix by $\bm{a}^{(n)}:=(\arctan t_{j}^{(n)})_{j\notin\mathcal{H}_{0}}$.
The sequence
$\big(\bm{t}^{(n)}_{\mathcal{H}_{0}},R^{(n)},\bm{a}^{(n)}\big)$ is tight in
$\mathbb{R}^{m_{0}}\times\mathbb{R}^{m\times m}\times[-\pi/2,\pi/2]^{m-m_{0}}$.
Every subsequence therefore has a further subsequence converging weakly
to $(\bm{Z}_{0},R_{\ell},\bm{A})$, where $|A_{j}|=\pi/2$ almost surely
because $|t_{j}^{(n)}|\to_P\infty$.
Apply Skorokhod's representation theorem to this augmented subsequence
and recover each non-null coordinate as $t_{j}^{(n)}=\tan a_{j}^{(n)}$.
The represented inputs have the same full joint distribution at every
$n$, and on the new probability space
$(\bm{t}^{(n)}_{\mathcal{H}_{0}},R^{(n)})\to(\bm{Z}_{0},R_{\ell})$ and
$|t_{j}^{(n)}|\to\infty$ for all $j\notin\mathcal{H}_{0}$ almost surely.
If the original inputs already satisfy these almost sure convergences,
the pathwise argument below applies directly, without recoupling.
With probability one,
$\mathbf{1}\{i\in\mathcal{P}(\bm{t}^{(n)},R^{(n)})\}\to\mathbf{1}\{i\in\mathcal{P}^{\infty}(\bm{Z}_{0},R_{\ell,0})\}$
for every $i\in\mathcal{H}_{0}$ and every $j\notin\mathcal{H}_{0}$ is eventually
rejected; since $\mathrm{FDP}$ is a function of these indicators, the claim
follows. Fix a realization in the probability-one event on which the
convergences above hold and on which, for the limiting problem,
$\bm{Z}_{0}\notin\bigcup_{k\in\mathcal{H}_{0}}B_{k}^{\infty}$, $q_{i}^{\infty}(\bm{Z}_{0})\ne c_{i}^{*(2),\infty}(S_{i}(\bm{Z}_{0},R_{\ell,0}),R_{\ell,0})$
and $\mathrm{Leb}(N_{i}^{\infty})=0$ for all $i\in\mathcal{H}_{0}$, as provided by
Lemma~\ref{Lem:stability}(d)--(e) applied to the limiting problem.

\emph{Non-null hypotheses.} For $j\notin\mathcal{H}_{0}$,
$q_{j}(\bm{t}^{(n)})\le m\,p_{j}(t_{j}^{(n)})\to0$, while
$c_{j}^{*(2)}(S_{j}(\bm{t}^{(n)},R^{(n)}),R^{(n)})\ge\alpha/m$ by (\ref{eq:cstar_lb}).
Hence $j\in\mathcal{P}(\bm{t}^{(n)},R^{(n)})$ for all large $n$.

\emph{Stage-one calibration of a null hypothesis along a line.} Fix
$i\in\mathcal{H}_{0}$, $u\in\mathbb{R}$, and consider the point
$\bm{\xi}^{(n)}(u):=\bm{\xi}_{i}(u;S_{i}(\bm{t}^{(n)},R^{(n)}),R^{(n)})\in\mathbb{R}^{m}$. Its null
coordinates converge to those of
$\bm{\xi}^{\infty}(u):=\bm{\xi}_{i}(u;S_{i}(\bm{Z}_{0},R_{\ell,0}),R_{\ell,0})\in\mathbb{R}^{m_{0}}$,
and its non-null coordinates $S_{ij}^{(n)}+R_{ji}^{(n)}u$ diverge in absolute
value, because $|S_{ij}^{(n)}|\ge|t_{j}^{(n)}|-|t_{i}^{(n)}|\to\infty$ and
$|R_{ji}^{(n)}u|\le|u|$. We claim that for every null $k$ and every $c$,
\begin{equation}
g_{k}^{(i)}\big(c;S_{k}(\bm{\xi}^{(n)}(u),R^{(n)}),R^{(n)}\big)\to g_{k}^{(i),\infty}\big(c;S_{k}(\bm{\xi}^{\infty}(u),R_{\ell,0}),R_{\ell,0}\big).\label{eq:g1_conv}
\end{equation}
Indeed, along the line of $H_{k}$ through $\bm{\xi}^{(n)}(u)$, at each fixed
$u^{\prime}$ the null coordinates converge to those of the limiting line through
$\bm{\xi}^{\infty}(u)$, while the non-null coordinates diverge: their
conditioning entries diverge and the slopes are bounded. By Lemma
\ref{Lem:stability}(a), the $q$-value of $H_{k}$ converges to its limiting
value, and the BH rejection set at level $\gamma\alpha$ converges: the
non-null $p$-values tend to zero and are eventually rejected exactly as
frozen zeros, while the null $p$-values converge. This holds at every
$u^{\prime}$ outside the finite exceptional set where a limiting null
$p$-value sits on a threshold or the limiting $q$-value equals $c$
(Lemma~\ref{Lem:stability}(b)).
Dominated convergence gives (\ref{eq:g1_conv}). By the root argument in
Lemma~\ref{Lem:stability}(c), which uses only pointwise convergence in $c$
together with the strict monotonicity and continuity of the limit,
(\ref{eq:g1_conv}) implies
$c_{k}^{*}(S_{k}(\bm{\xi}^{(n)}(u),R^{(n)}),R^{(n)})\to c_{k}^{*,\infty}(S_{k}(\bm{\xi}^{\infty}(u),R_{\ell,0}),R_{\ell,0})$.
Together with the convergence of $q_{k}(\bm{\xi}^{(n)}(u))$ to
$q_{k}^{\infty}(\bm{\xi}^{\infty}(u))$, the stage-one indicator of $H_{k}$ at
$\bm{\xi}^{(n)}(u)$ converges to that of the limiting problem at
$\bm{\xi}^{\infty}(u)$ whenever $\bm{\xi}^{\infty}(u)\notin B_{k}^{\infty}$, i.e. for all
$u\notin N_{i}^{\infty}$. Non-null hypotheses are rejected at stage one
along the line for all large $n$ by the argument of the previous
paragraph applied at $\bm{\xi}^{(n)}(u)$. Hence for every $u\notin N_{i}^{\infty}$,
\[
\big|\mathcal{P}^{(i)}(\bm{\xi}^{(n)}(u),R^{(n)})\cup\{i\}\big|\ \to\
\big|\mathcal{P}^{(i),\infty}(\bm{\xi}^{\infty}(u),R_{\ell,0})\cup\{i\}\big|.
\]

\emph{Stage-two calibration of a null hypothesis.} Since
$\mathrm{Leb}(N_{i}^{\infty})=0$ and, by Lemma~\ref{Lem:stability}(a)--(b),
$\mathbf{1}\{q_{i}(\bm{\xi}^{(n)}(u))\le c\}\to\mathbf{1}\{q_{i}^{\infty}(\bm{\xi}^{\infty}(u))\le c\}$
for all $u$ outside a finite set, dominated convergence yields, for every
$c\in[0,\bar{c}]$,
\[
g_{i}^{(ii)}\big(c;S_{i}(\bm{t}^{(n)},R^{(n)}),R^{(n)}\big)\to g_{i}^{(ii),\infty}\big(c;S_{i}(\bm{Z}_{0},R_{\ell,0}),R_{\ell,0}\big),
\]
and the root argument gives
{\thinmuskip=0mu\thickmuskip=2mu\relax $c_{i}^{*(2)}(S_{i}(\bm{t}^{(n)},R^{(n)}),R^{(n)})\to c_{i}^{*(2),\infty}(S_{i}(\bm{Z}_{0},R_{\ell,0}),R_{\ell,0})$}.
By Lemma~\ref{Lem:stability}(a), $q_{i}(\bm{t}^{(n)})\to q_{i}^{\infty}(\bm{Z}_{0})$.
Since the realization satisfies
$q_{i}^{\infty}(\bm{Z}_{0})\ne c_{i}^{*(2),\infty}(S_{i}(\bm{Z}_{0},R_{\ell,0}),R_{\ell,0})$,
the stage-two indicator of $H_{i}$ converges. This holds for every
$i\in\mathcal{H}_{0}$, which completes the proof.
\end{proof}

\subsubsection*{Proof of Proposition~\ref{Prop:FDR}}

If $m_{0}=0$, then $\mathrm{FDP}_{\ell}=0$ identically. We therefore assume
$m_{0}\ge1$ throughout the remaining proof.

\noindent \emph{Step 1: The finite-sample bound and its limit.} For
$\bm{\mu}\in\mathbb{R}^{m}$ with $\mu_{j}=0$ for $j\in\mathcal{H}_{0}$, let
$\bm{Z}^{\bm{\mu}}:=\bm{Z}+\bm{\mu}$ with $\bm{Z}\sim\mathcal{N}(\bm{0},R_{\ell})$, and consider
the problem with $m$ active coordinates and $R=R_{\ell}\in\mathcal{C}_{m}$. The
two-sided $p$-values are conditionally uniform given $S_{i}$ under
$\mu_{i}=0$. Since $R_{\ell}$ is positive definite,
$\mathcal{N}(\bm{0},R_{\ell})$ and $\mathcal{N}(\bm{\mu},R_{\ell})$ are
mutually absolutely continuous. Thus the almost sure calibration
properties in Lemma~\ref{Lem:stability}(c) and (e) also hold under every
fixed $\bm{\mu}$, so the calibration parameters are maximal. By
\citet[Theorems 2--4]{FithianLei2022}, the capped
$\mathrm{dBY}^{2}(\alpha)$ procedure is safe and
\[
\mathbb E\big[\mathrm{FDP}(\bm{Z}^{\bm{\mu}},R_{\ell})\big]\le\alpha\,m_{0}/m\le\alpha
\quad\text{for every such }\bm{\mu}.
\]
Now take $\mu_{j}=\mu\,\mathrm{sgn}(\lambda_{g\ell,j})$ for $j\notin\mathcal{H}_{0}$ and
$\mu\to\infty$. The sequence $(\bm{Z}^{\bm{\mu}},R_{\ell})$ satisfies the
hypotheses of Lemma~\ref{Lem:divergent} with almost sure convergence
(the null coordinates are fixed at $\bm{Z}_{0}$ and the non-null coordinates
diverge deterministically), so
$\mathrm{FDP}(\bm{Z}^{\bm{\mu}},R_{\ell})\to\mathrm{FDP}^{\infty}(\bm{Z}_{0},R_{\ell,0})$ almost
surely, and bounded convergence gives
\begin{equation}
\mathbb E\big[\mathrm{FDP}^{\infty}(\bm{Z}_{0},R_{\ell,0})\big]\le\alpha.\label{eq:frozen_bound}
\end{equation}

\noindent \emph{Step 2: The feasible procedure.} By Corollary
\ref{Cor:tstat}, $(\widehat{\bm{t}}_{\mathcal{H}_{0},\ell},\widehat{R}_{\ell})\xrightarrow{d}(\bm{Z}_{0},R_{\ell})$
jointly and $|\widehat t_{j,\ell}|\to_P\infty$ for $j\notin\mathcal{H}_{0}$; by
Assumption~\ref{A:screen} and Corollary~\ref{Cor:tstat},
$\widehat{R}_{\ell}\in\mathcal{C}_{m}$ with probability tending to one, and on the
complement the procedure may be defined arbitrarily without affecting
the limit. Lemma~\ref{Lem:divergent} gives
$\mathrm{FDP}_{\ell}=\mathrm{FDP}(\widehat{\bm{t}}_{\ell},\widehat{R}_{\ell})\xrightarrow{d}\mathrm{FDP}^{\infty}(\bm{Z}_{0},R_{\ell,0})$.

\noindent \emph{Step 3: Passage to expectations.} Since
$0\le\mathrm{FDP}_{\ell}\le1$, convergence in distribution implies convergence
of expectations, and (\ref{eq:frozen_bound}) yields
\[
\lim_{N,T\to\infty}\mathrm{FDR}_{\ell}=\mathbb E\big[\mathrm{FDP}^{\infty}(\bm{Z}_{0},R_{\ell,0})\big]\le\alpha.
\quad\rule{0.5em}{0.5em}
\]

\begin{remark}
\emph{The proof shows that $\mathrm{FDR}_{\ell}$ converges to the FDR of the
limiting problem, which is at most $\alpha m_{0}/m$. Assumption~\ref{A:screen}
enters through the independence of $Z_{i}$ and $S_{i}$ with a density,
through the finiteness of the exceptional sets in Lemma
\ref{Lem:stability}(b), which uses the nonzero correlations, and through
the strict monotonicity of the calibration functionals. The argument for
the recursive refinement stage rests on the Gaussian conditional
decomposition in Lemma~\ref{Lem:stability}(e) and does not require any
smoothness of the calibrated thresholds in the conditioning statistics.
The result is for exact evaluation of the integrals (\ref{eq:g1}) and
(\ref{eq:g2}); the implementation of \citet{FithianLei2022} evaluates them
numerically, and extending the result to the numerical procedure would
require the integration tolerance to decrease with the sample size
together with a stability argument for the resulting decisions, which we
do not pursue.}
\end{remark}
\par\endgroup

\section{Simulation Design and Additional Results}
\label{app:simulation}

\subsection{Data Generating Process}
\label{app:sim-model}

\noindent\textit{Benchmark design.}
At $u=t/T$, we generate asset returns and observable factors as
\[
\begin{aligned}
  r_{it} &= \bigl(\bm\beta_{i,0}+\bm s(u)\bigr)^{\prime}
           \bigl(\bm\gamma(u)+\bm v_t\bigr)+u_{it},\\
  g_{jt} &= \bm\theta_j(u)^{\prime}\bm v_t+z_{jt}.
\end{aligned}
\]
The base loadings $\bm\beta_{i,0}$ are independent
$\mathcal N(\bm 0,\mathbb I_3)$ draws. The common shift in
loadings and the latent risk prices are
\[
  \bm s(u)= \left(0.3\sin(2\pi u),\,0.6u,\, \frac{0.3\cos(2\pi u)}{1+u}\right)^{\prime},\quad\text{and}\quad \bm\gamma(u)=(a(u),0,0)^{\prime}.
\]
Section~\ref{sec:simdgp} specifies $a(u)$ and the first exposure
$\theta_{j1}(u)$ for each premium path. The other two exposures are
\[
  \theta_{j2}(u)=0.3[1+0.4\cos(2\pi u)],\quad\text{and}\quad \theta_{j3}(u)=0.2[1+0.5(2u-1)].
\]

The latent factors are independent stationary Gaussian AR(1) processes
with unit variance and coefficients
$(\phi_1,\phi_2,\phi_3)=(0.2,0.3,0.4)$.
The errors $u_{it}$ are independent standard normal draws across assets
and dates. The vectors $\bm z_t$ are independent across dates
with distribution $\mathcal N(\bm 0,\Sigma_{\bm z})$, where
\[
  \Sigma_{\bm z}=0.5\mathbb I_D+0.5\mathbf{1}_D\mathbf{1}_D^{\prime}.
\]
The base loadings, latent factors, and the two error processes are
mutually independent.

\noindent\phantomsection\textit{Long-panel extension.}
\label{app:long-size}
We add four independent standardized Gaussian AR(1) factors with
coefficients $(0.2,0.3,0.4,0.2)$. Their asset loadings are independent
standard normal draws held fixed over time. Their latent risk prices and the
observable factors' exposures to them are zero.

\noindent\textit{Path estimation and constancy testing.}
In the path constancy experiments, we generate $D=2$ observable
factors under each constant premium specification and use both as
targets. In the screening configurations, the last $20\%$ of the
observable factors have nonzero premia under the time-varying
alternative. For power and path RMSE in
Table~\ref{tab:full_path_size_power}, we use factors $j=41,42$
in the benchmark design ($D=50$) and $j=161,162$ in the long-panel
design ($D=200$). Panel B of Figure~\ref{fig:simpath} reports
the results for factor 41.

For each bootstrap draw, we use a common multiplier sequence across
all evaluation dates and demean each bootstrap path over $\mathcal I$.
At lag $s$, we evaluate the Parzen taper at $|s|/q$, with
$q=5,6,7,9$ for $T=200,500,1000,10,000$, respectively.
The replication code provides the random seeds used to generate the simulated panels and bootstrap multipliers.

\subsection{Local Two-Pass Benchmark}
\label{app:local-two-pass}

For Panel A of Figure~\ref{fig:simpath}, both estimators use the same
panels, target factors and kernel weights. Let
$w_{h,t\ell}=k_{h,t\ell}/\sum_{s=1}^T k_{h,s\ell}$ and
$\bar r_{i\ell}=\sum_{t=1}^T w_{h,t\ell}r_{it}$.
For each factor $j$, we estimate
\[
\begin{aligned}
  (\widehat\alpha_{ij\ell},\widehat b_{ij\ell})
  &=\operatorname*{arg\,min}_{\alpha,b}
    \sum_{t=1}^T w_{h,t\ell}(r_{it}-\alpha-b g_{jt})^2,\\
  (\widehat c_{j\ell},\widehat\lambda^{\mathrm{2P}}_{j\ell})
  &=\operatorname*{arg\,min}_{c,\lambda}
    \sum_{i=1}^N(\bar r_{i\ell}-c-\lambda\widehat b_{ij\ell})^2.
\end{aligned}
\]
The cross-sectional slope $\widehat\lambda^{\mathrm{2P}}_{j\ell}$
is the local two-pass estimate.

At the population level, with time-constant loadings and
cross-sectional centering so that the intercepts drop out, the
time-series beta of asset $i$ on the full vector of observable
factors is $\bm\beta_{g,i}=\Sigma_{\bm g}^{-1}\bm\theta\Sigma_{\bm v}\bm\beta_i$
with $\Sigma_{\bm g}:=\mathbb E[\bm g_t\bm g_t^{\prime}]$. Since
$\mathbb E[r_i]=\bm\beta_i^{\prime}\bm\gamma$, the cross-sectional
slope on these betas is
\[
\bm\lambda^{*}=\big(\mathbb E[\bm\beta_{g,i}\bm\beta_{g,i}^{\prime}]\big)^{-1}\mathbb E\big[\bm\beta_{g,i}\,\mathbb E[r_i]\big]
=\Sigma_{\bm g}\big(\bm\theta\Sigma_{\bm v}G\Sigma_{\bm v}\bm\theta^{\prime}\big)^{-1}\bm\theta\Sigma_{\bm v}G\bm\gamma,
\]
with $G:=\mathbb E[\bm\beta_i\bm\beta_i^{\prime}]$, whereas the true
projection premium is $\bm\theta\bm\gamma$. In the orthonormal
benchmark $G=\mathbb I_\kappa$, $\Sigma_{\bm v}=\mathbb I_\kappa$
and $\Sigma_{\bm z}=\sigma_z^{2}\mathbb I_D$, the single-factor
regression on factor $j$ alone gives
$\bm\beta_{g,i}=\bm\beta_i^{\prime}\bm\theta_j/(\|\bm\theta_j\|^{2}+\sigma_z^{2})$,
and the two-pass slope is
$(1+\sigma_z^{2}/\|\bm\theta_j\|^{2})\,\bm\theta_j^{\prime}\bm\gamma$:
the estimator attributes a risk premium to the factor's entire
variance, including the unpriced component $z_{jt}$.

\subsection{Pointwise Estimation and Inference}
\label{app:pointwise-sim}

For pointwise inference and simultaneous factor screening, we
consider all $D$ observable factors in each configuration described
in Section~\ref{sec:simdgp}. The all-null and mixed configurations
share the same underlying random draws within each of 1,000
independent replications. In the long-panel design, the $D=150$
subset comprises factors 1--120 and 161--190 from the $D=200$ panel.

For these experiments, we select the number of latent factors
in the benchmark design by minimizing local $\mathrm{IC}^{1}$
over $1,\ldots,20$, including the $h^2$ term in the penalty.
The long-panel design uses a fixed $K=7$.
We employ the Epanechnikov kernel with bandwidth $h=T^{-1/3}$
and the Bartlett HAC estimator with truncation lag
$\lceil 2(Th)^{1/4}\rceil$.

Table~\ref{tab:time_varying_estimation} reports results at three
evaluation dates. Mean interval width decreases with sample size
at each date in both configurations.


\begin{table}[!htbp]
\centering
\small
\caption{Pointwise Estimation Accuracy and Coverage}
\label{tab:time_varying_estimation}

\renewcommand{\arraystretch}{1.16}
\setlength{\tabcolsep}{3pt}

\resizebox{\linewidth}{!}{%
\begin{tabular}{@{}rrr*{12}{r}@{}}
\toprule
& & &
\multicolumn{4}{c}{$\ell/T=0.25$} &
\multicolumn{4}{c}{$\ell/T=0.50$} &
\multicolumn{4}{c}{$\ell/T=0.75$}\\
\cmidrule(lr){4-7}
\cmidrule(lr){8-11}
\cmidrule(lr){12-15}
$T$ & $N$ & $D$
& Bias & RMSE & Width & CP
& Bias & RMSE & Width & CP
& Bias & RMSE & Width & CP\\
\midrule
\multicolumn{15}{@{}l}{\textit{Panel A. All-null configuration}} \\
$200$ & 100 & 50
& -0.001 & 0.118 & 0.451 & 91.37
& -0.001 & 0.098 & 0.375 & 92.01
& -0.006 & 0.091 & 0.367 & 92.91 \\
$200$ & 100 & 100
& -0.004 & 0.119 & 0.450 & 91.02
& 0.005 & 0.096 & 0.376 & 92.76
& 0.005 & 0.090 & 0.365 & 93.20 \\
$500$ & 250 & 50
& 0.000 & 0.086 & 0.334 & 92.10
& 0.001 & 0.068 & 0.275 & 93.89
& 0.000 & 0.061 & 0.261 & 94.10 \\
$500$ & 250 & 100
& 0.001 & 0.085 & 0.337 & 92.75
& 0.001 & 0.067 & 0.272 & 93.43
& -0.002 & 0.063 & 0.260 & 93.73 \\
$1000$ & 500 & 50
& -0.002 & 0.067 & 0.272 & 93.25
& 0.001 & 0.054 & 0.216 & 93.43
& 0.000 & 0.049 & 0.205 & 93.82 \\
$1000$ & 500 & 100
& 0.003 & 0.067 & 0.272 & 93.67
& -0.001 & 0.053 & 0.214 & 93.52
& -0.001 & 0.049 & 0.204 & 93.13 \\
\addlinespace[2pt]
$10,000$ & 200 & 150
& -0.001 & 0.031 & 0.130 & 94.81
& 0.000 & 0.024 & 0.101 & 94.44
& 0.000 & 0.022 & 0.096 & 94.31 \\
$10,000$ & 200 & 200
& -0.001 & 0.031 & 0.130 & 94.82
& 0.000 & 0.024 & 0.101 & 94.50
& 0.000 & 0.022 & 0.096 & 94.31 \\
\midrule
\multicolumn{15}{@{}l}{\textit{Panel B. Mixed configuration}} \\
$200$ & 100 & 50
& -0.007 & 0.125 & 0.466 & 90.61
& -0.003 & 0.103 & 0.388 & 91.45
& -0.004 & 0.094 & 0.373 & 92.57 \\
$200$ & 100 & 100
& -0.011 & 0.126 & 0.465 & 90.15
& 0.004 & 0.101 & 0.388 & 92.05
& 0.007 & 0.093 & 0.372 & 93.07 \\
$500$ & 250 & 50
& -0.005 & 0.091 & 0.347 & 91.79
& 0.001 & 0.071 & 0.285 & 93.75
& 0.001 & 0.063 & 0.267 & 93.97 \\
$500$ & 250 & 100
& -0.003 & 0.091 & 0.350 & 92.22
& 0.000 & 0.071 & 0.282 & 93.11
& -0.001 & 0.064 & 0.265 & 93.58 \\
$1000$ & 500 & 50
& -0.004 & 0.071 & 0.282 & 92.97
& 0.001 & 0.057 & 0.224 & 93.25
& 0.001 & 0.050 & 0.209 & 93.79 \\
$1000$ & 500 & 100
& 0.001 & 0.070 & 0.283 & 93.46
& -0.002 & 0.056 & 0.222 & 93.19
& -0.001 & 0.050 & 0.209 & 93.08 \\
\addlinespace[2pt]
$10,000$ & 200 & 150
& -0.002 & 0.033 & 0.135 & 94.56
& 0.000 & 0.026 & 0.105 & 94.36
& 0.000 & 0.023 & 0.098 & 94.25 \\
$10,000$ & 200 & 200
& -0.002 & 0.033 & 0.135 & 94.58
& 0.000 & 0.026 & 0.105 & 94.42
& 0.000 & 0.023 & 0.098 & 94.25 \\
\bottomrule
\end{tabular}%
}

\par\smallskip
\begin{minipage}{\linewidth}
\footnotesize
\textit{Notes.} Bias, mean interval width and coverage probability
(CP, in percent) are averaged over factors and replications.
We compute RMSE across factors within each replication and then
average over replications. The nominal coverage level is $95\%$.
\end{minipage}
\end{table}

\noindent\textit{Dimension selection and covariance estimation.}
Let $\bm\Theta_3(u)$ collect the first three exposure
coefficients of each observable factor in a $D\times 3$ matrix.
In both designs, the asymptotic covariance matrix is
\[
  \Phi(u)=\frac35\left\{
  \bm\Theta_3(u)
  \operatorname{diag}_{k=1,2,3}\!
  \left(\frac{1+\phi_k}{1-\phi_k}\right)
  \bm\Theta_3(u)^{\prime} + a(u)^2\Sigma_{\bm z}
  \right\}.
\]
Standardizing $\Phi(u)$ and $\widehat\Phi(u)$ to unit diagonal
gives $R(u)$ and $\widehat R(u)$, respectively.

At the midpoint, local $\mathrm{IC}^{1}$ selects three factors in
every benchmark replication (Table~\ref{tab:time_varying_covariance}).
With $D=100$ in the mixed configuration, the mean relative covariance
error falls from $0.715$ to $0.459$ as $T$ increases from 200 to 1,000.
At $T=200$, only 69 dates receive positive kernel weight, so the rank
of $\widehat R$ is at most 69. In the long panel, $\widehat R$ has
full rank in every replication at all three dates.


\begin{table}[!htbp]
\centering
\small
\caption{Factor Dimension Selection and Covariance Estimation
at $\ell/T=0.50$}
\label{tab:time_varying_covariance}

\renewcommand{\arraystretch}{1.18}
\setlength{\tabcolsep}{2pt}

\begin{tabular*}{\linewidth}
{@{\extracolsep{\fill}}rrr*{8}{r}@{}}
\toprule
& & &
\multicolumn{4}{c}{All null} &
\multicolumn{4}{c}{Mixed}\\
\cmidrule(lr){4-7}
\cmidrule(lr){8-11}
$T$ & $N$ & $D$
& $P_K$ & $e_\Phi$ & $e_R$ & Rank
& $P_K$ & $e_\Phi$ & $e_R$ & Rank \\
\midrule
$200$ & 100 & 50
& 1.000 & 0.693 & 0.830 & 50.00
& 1.000 & 0.709 & 0.850 & 50.00 \\
$200$ & 100 & 100
& 1.000 & 0.699 & 0.937 & 68.95
& 1.000 & 0.715 & 0.953 & 68.95 \\
$500$ & 250 & 50
& 1.000 & 0.533 & 0.632 & 50.00
& 1.000 & 0.547 & 0.660 & 50.00 \\
$500$ & 250 & 100
& 1.000 & 0.521 & 0.729 & 100.00
& 1.000 & 0.538 & 0.752 & 100.00 \\
$1000$ & 500 & 50
& 1.000 & 0.440 & 0.519 & 50.00
& 1.000 & 0.456 & 0.547 & 50.00 \\
$1000$ & 500 & 100
& 1.000 & 0.445 & 0.582 & 100.00
& 1.000 & 0.459 & 0.615 & 100.00 \\
\midrule
$10,000$ & 200 & 150
& -- & 0.231 & 0.303 & 150.00
& -- & 0.240 & 0.327 & 150.00 \\
$10,000$ & 200 & 200
& -- & 0.231 & 0.314 & 200.00
& -- & 0.240 & 0.339 & 200.00 \\
\bottomrule
\end{tabular*}

\par\smallskip
\begin{minipage}{\linewidth}
\footnotesize
\textit{Notes.} $P_K$ is the frequency of correct selection.
Dashes indicate fixed $K$. The remaining columns report means of
the relative covariance error
$e_\Phi=\|\widehat\Phi-\Phi\|_F/\|\Phi\|_F$,
the maximum correlation error
$e_R=\max_{j,k}|\widehat R_{jk}-R_{jk}|$
and the rank of $\widehat R$.
\end{minipage}
\end{table}

In the long-panel design, the mean relative covariance
error ranges from $0.231$ to $0.240$, and the mean maximum
correlation error ranges from $0.303$ to $0.339$ across
both configurations and factor dimensions.

\subsection{Simultaneous Factor Screening}
\label{app:screen-sim}

At $\ell/T=0.5$, we test $H_{0j}:\lambda_{gj}(0.5)=0$ for
$j=1,\ldots,D$ at a nominal FDR level of $5\%$. All nonzero
premia equal $0.24$ at this date. We compare BH, BY, and two
versions of $\mathrm{dBY}^{2}$ that apply conditional calibration to the same
studentized statistics using $R$ or $\widehat R$. Both versions
use two iterations of the refinement (\texttt{niter=2}), implemented in the \texttt{R}
package \texttt{dbh} of \mbox{\citet{FithianLei2022}}, with
\texttt{gamma=NULL}, \texttt{qcap=2}, \texttt{gridsize=20} and
\texttt{eps=0.05}.

Table~\ref{tab:time_varying_fdr} shows that, for $D=100$, the
all-null FDR of feasible $\mathrm{dBY}^{2}$ falls from $11.10\%$ to $5.20\%$
as $T$ increases from 200 to 1,000. Over the same range, its power
in the mixed configuration rises from $22.83\%$ to $82.62\%$.
In the long-panel design, replacing $R$ with $\widehat R$ changes
the empirical FDR by at most 0.05 percentage points across both
configurations and factor dimensions. Both versions of $\mathrm{dBY}^{2}$
attain full power.


\begin{table}[!htbp]
\centering
\small
\caption{False Discovery Rates and Screening Power at $\ell/T=0.50$}
\label{tab:time_varying_fdr}

\setlength{\tabcolsep}{2pt}

\begin{tabular*}{\linewidth}
{@{\extracolsep{\fill}}rrrcccc@{}}
\toprule
$T$ & $N$ & $D$
& BH & BY & $\mathrm{dBY}^{2}$ ($R$) & $\mathrm{dBY}^{2}$ ($\widehat R$)\\
\midrule
\multicolumn{7}{@{}l}{\textit{Panel A. All-null FDR}} \\
$200$ & 100 & 50
& 11.00 (0.99) & 5.10 (0.70)
& 10.90 (0.99) & 11.30 (1.00) \\
$200$ & 100 & 100
& 11.10 (0.99) & 5.50 (0.72)
& 11.80 (1.02) & 11.10 (0.99) \\
$500$ & 250 & 50
& 6.50 (0.78) & 2.10 (0.45)
& 6.30 (0.77) & 6.20 (0.76) \\
$500$ & 250 & 100
& 7.50 (0.83) & 3.00 (0.54)
& 7.40 (0.83) & 7.40 (0.83) \\
$1000$ & 500 & 50
& 5.60 (0.73) & 1.40 (0.37)
& 4.90 (0.68) & 4.80 (0.68) \\
$1000$ & 500 & 100
& 5.80 (0.74) & 1.90 (0.43)
& 5.40 (0.72) & 5.20 (0.70) \\
\addlinespace[2pt]
$10,000$ & 200 & 150
& 3.40 (0.57) & 0.60 (0.24)
& 2.20 (0.46) & 2.20 (0.46) \\
$10,000$ & 200 & 200
& 2.90 (0.53) & 0.70 (0.26)
& 2.00 (0.44) & 2.00 (0.44) \\
\midrule
\multicolumn{7}{@{}l}{\textit{Panel B. Mixed FDR}} \\
$200$ & 100 & 50
& 8.25 (0.73) & 3.73 (0.53)
& 8.37 (0.74) & 8.19 (0.73) \\
$200$ & 100 & 100
& 7.27 (0.64) & 3.11 (0.46)
& 6.95 (0.64) & 7.30 (0.66) \\
$500$ & 250 & 50
& 4.83 (0.50) & 1.33 (0.27)
& 4.78 (0.51) & 4.60 (0.49) \\
$500$ & 250 & 100
& 5.78 (0.56) & 2.18 (0.39)
& 5.63 (0.58) & 5.34 (0.55) \\
$1000$ & 500 & 50
& 4.87 (0.45) & 1.45 (0.26)
& 4.49 (0.46) & 4.48 (0.44) \\
$1000$ & 500 & 100
& 5.20 (0.45) & 1.41 (0.25)
& 4.60 (0.45) & 4.72 (0.45) \\
\addlinespace[2pt]
$10,000$ & 200 & 150
& 3.98 (0.36) & 0.82 (0.14)
& 4.44 (0.38) & 4.41 (0.38) \\
$10,000$ & 200 & 200
& 3.97 (0.35) & 0.75 (0.13)
& 4.45 (0.38) & 4.40 (0.37) \\
\midrule
\multicolumn{7}{@{}l}{\textit{Panel C. Mixed power}} \\
$200$ & 100 & 50
& 23.55 (1.07) & 11.67 (0.75)
& 23.25 (1.06) & 23.37 (1.06) \\
$200$ & 100 & 100
& 23.13 (1.05) & 11.30 (0.73)
& 22.31 (1.01) & 22.83 (1.04) \\
$500$ & 250 & 50
& 54.92 (1.30) & 34.78 (1.21)
& 54.86 (1.27) & 55.19 (1.28) \\
$500$ & 250 & 100
& 55.39 (1.26) & 32.13 (1.16)
& 54.50 (1.24) & 54.93 (1.24) \\
$1000$ & 500 & 50
& 84.31 (0.91) & 67.43 (1.21)
& 84.16 (0.90) & 84.36 (0.90) \\
$1000$ & 500 & 100
& 82.51 (0.97) & 63.68 (1.23)
& 82.18 (0.96) & 82.62 (0.95) \\
\addlinespace[2pt]
$10,000$ & 200 & 150
& 100.00 (0.00) & 100.00 (0.00)
& 100.00 (0.00) & 100.00 (0.00) \\
$10,000$ & 200 & 200
& 100.00 (0.00) & 100.00 (0.00)
& 100.00 (0.00) & 100.00 (0.00) \\
\bottomrule
\end{tabular*}

\par\smallskip
\begin{minipage}{\linewidth}
\footnotesize
\textit{Notes.} FDR is the mean false discovery proportion.
Power is the mean fraction of nonzero premia selected. Entries are
percentages based on 1,000 panels, with Monte Carlo standard errors
in percentage points in parentheses.
\end{minipage}
\end{table}

\section{Additional Empirical Results}\label{app:empirical}
\subsection{Monthly Risk Premium Paths}\label{app:monthly-paths}
\begin{figure}[!htbp]\centering
\includegraphics[width=\linewidth]{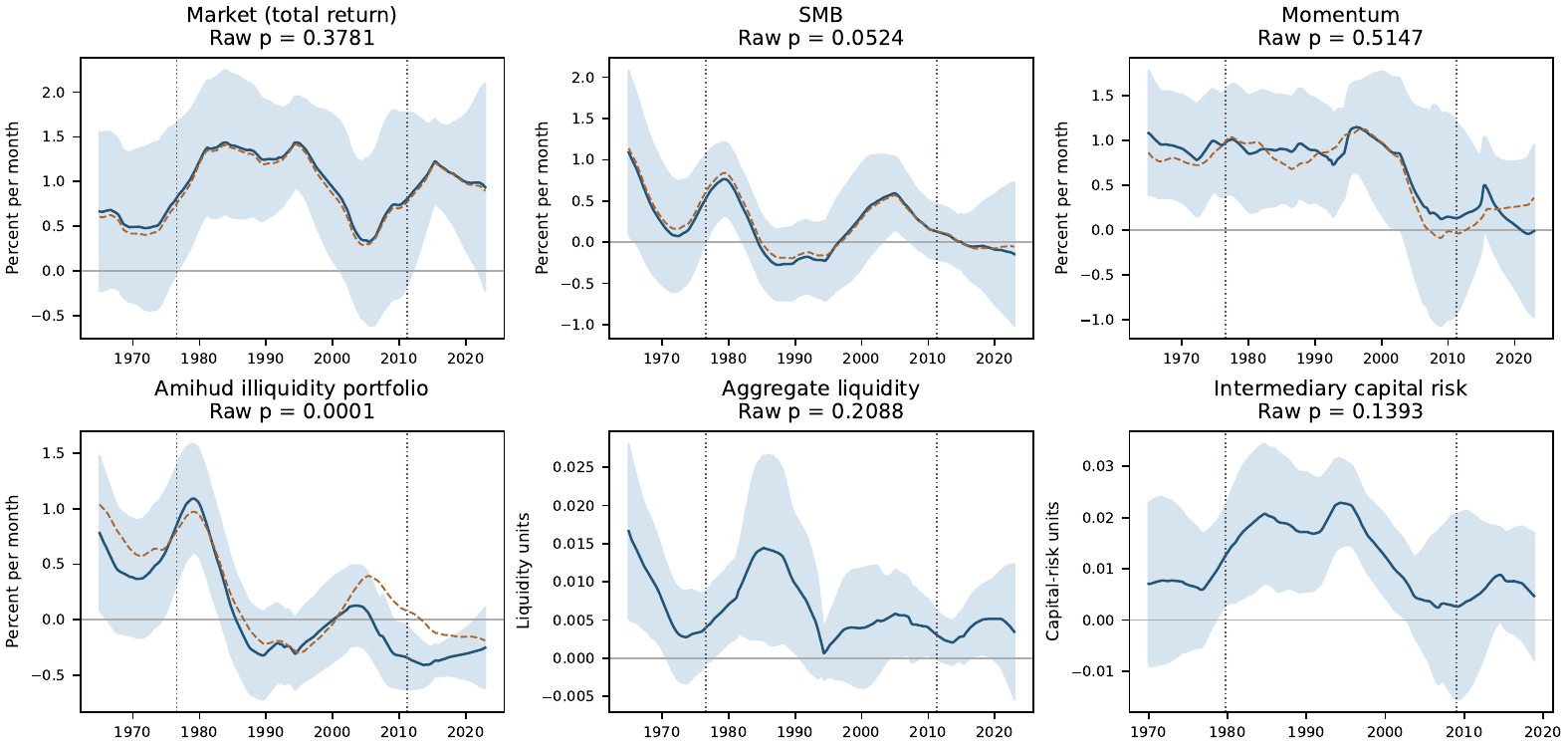}
\caption{Monthly Risk Premia and the Interval Used to Test Constancy}\label{fig:monthly_paths}
\begin{minipage}{.95\linewidth}\footnotesize\textit{Notes.} Solid lines show NP3PE estimates and dashed lines local mean traded returns. Portfolio premia are in percent per month and state-variable premia in their original units. Shading gives pointwise estimates plus or minus 1.96 Bartlett HAC standard errors. Dotted lines delimit the evaluation interval. The individual $p$-values refer to the test of constancy over that interval.\end{minipage}
\end{figure}

The monthly return panel comprises 202 US portfolios with 696 observations from January 1965 to December 2022. The market series is a total return. We use French SMB and momentum, the Amihud portfolio from the Open Source Asset Pricing (OSAP) database, the aggregate liquidity innovation of \citet{PastorStambaugh2003}, and the capital-risk factor of \citet*{He2017}. The first five paths use the full panel. Monthly capital risk begins in January 1970 and ends in November 2018. Figure~\ref{fig:monthly_paths} gives the monthly counterparts to main-text Figure~\ref{fig:dayconstant}, with aggregate liquidity in the position occupied by daily changes in the VIX.

\clearpage
\subsection{Coverage and Constancy Tests}\label{app:daily}
Table~\ref{tab:coverage} gives the estimation dates and the dates on which each null restricts the premium to a constant. The modern Cboe VIX close (FRED series VIXCLS) yields 8,308 changes between consecutive equity trading days from January 1990 through December 2022. Three missing closes remove six differences. We use the longest complete segment, December 1997--December 2022, comprising 6,313 observations. The underlying index uses S\&P 500 options \citep{CboeVixClose}, whereas \citet*{Ang2006b} use the earlier index based on S\&P 100 options. For capital risk we use the original daily capital-risk shock of \citet{He2017}. All 3,777 observations from January 2, 2008 through December 30, 2022 match the return panel. The outer window spans 683 trading days for VIX and 485 for capital risk. Daily momentum and the Amihud long--short portfolio come from the Open Source Asset Pricing database of \citet{Chen2022} and are used over their full daily coverage, January 1965--December 2022 (the August 2023 release updates portfolios to the end of 2022).

The constancy test uses 9,999 Gaussian multiplier paths with Parzen weights evaluated at the lag divided by $q$. At daily frequency $q=\lfloor6(T/500)^{1/8}+0.5\rfloor$ and at monthly frequency $q=6$. The pointwise intervals use a Bartlett HAC with lag $\lceil2(Th)^{1/4}\rceil$. Each frequency has its own six-factor Holm family. The daily and monthly market factors both use total returns. The daily return panel uses 192 excess returns and OSAP momentum, while the monthly comparison uses 202 portfolios as supplied and French momentum. The daily and monthly trims also imply different calendar periods for the individual tests.

\begin{table}[!htbp]\centering
\scriptsize\setlength{\tabcolsep}{3pt}
\caption{Coverage and Constancy Tests by Sampling Frequency}\label{tab:coverage}
\begin{tabular}{@{}lrllrrrrr@{}}\toprule
Factor & $T$ & Estimation dates & Test dates & $m$ & $q_L$ & $q$ & Raw & Holm\\\midrule
\multicolumn{9}{l}{\emph{Daily, 15\% trim}}\\
Market & 14,600 & 1965-01-04--2022-12-30 & 1973-10-17--2014-04-22 & 10,221 & 10 & 9 & 0.7075 & 1.0000\\
SMB & 14,600 & 1965-01-04--2022-12-30 & 1973-10-17--2014-04-22 & 10,221 & 10 & 9 & 0.0225 & 0.1125\\
Momentum & 14,600 & 1965-01-04--2022-12-30 & 1973-10-17--2014-04-22 & 10,221 & 10 & 9 & 0.4042 & 1.0000\\
Amihud portfolio & 14,600 & 1965-01-04--2022-12-30 & 1973-10-17--2014-04-22 & 10,221 & 10 & 9 & 0.0027 & 0.0162\\
Change in VIX & 6,313 & 1997-12-01--2022-12-30 & 2001-08-31--2019-03-29 & 4,420 & 9 & 8 & 0.2608 & 1.0000\\
Capital risk & 3,777 & 2008-01-02--2022-12-30 & 2010-04-01--2020-09-30 & 2,644 & 8 & 8 & 0.7507 & 1.0000\\
\midrule
\multicolumn{9}{l}{\emph{Monthly, 20\% trim}}\\
Market & 696 & 1965-01--2022-12 & 1976-08--2011-04 & 417 & 6 & 6 & 0.3781 & 0.7562\\
SMB & 696 & 1965-01--2022-12 & 1976-08--2011-04 & 417 & 6 & 6 & 0.0524 & 0.2620\\
Momentum & 696 & 1965-01--2022-12 & 1976-08--2011-04 & 417 & 6 & 6 & 0.5147 & 0.7562\\
Amihud portfolio & 696 & 1965-01--2022-12 & 1976-08--2011-04 & 417 & 6 & 6 & 0.0001 & 0.0006\\
Aggregate liquidity & 696 & 1965-01--2022-12 & 1976-08--2011-04 & 417 & 6 & 6 & 0.2088 & 0.6264\\
Capital risk & 587 & 1970-01--2018-11 & 1979-10--2009-01 & 352 & 6 & 6 & 0.1393 & 0.5572\\
\bottomrule\end{tabular}\par\smallskip
\begin{minipage}{.94\linewidth}\footnotesize\textit{Notes.} $m$ counts evaluation dates. $q_L$ is the Bartlett lag and $q$ is the Parzen lag. Holm adjusts the six hypotheses separately at each frequency.\end{minipage}\end{table}

Panel~A of Table~\ref{tab:common-premia} separates the effect of extending the sample from that of widening the evaluation interval. For each estimation sample, the market, capital-risk and volatility series share the same trading dates, local principal components, latent risk prices and bandwidth. At 20\% trimming, extending the sample raises the market--capital premium correlation from 0.83 to 0.87. On the extended sample the 15\% interval gives 0.77. Both volatility-premium correlations remain negative in each comparison. Dropping the 2020 evaluation dates also preserves all three signs. Panel~B tests constancy for each of the three premia on the 2,644 evaluation dates in the fourth row of Panel~A. Each statistic falls below its own 95\% bootstrap critical value.

\begin{table}[!htbp]\centering\footnotesize\setlength{\tabcolsep}{3.8pt}
\caption{Daily Factor Correlations and Tests of Premium Constancy on Common Samples}\label{tab:common-premia}
\begin{tabular}{lrrrrrrrr}\toprule
\multicolumn{9}{l}{\textit{Panel A. Correlations of raw factors and estimated premia}}\\[2pt]
& & & \multicolumn{2}{c}{Market--capital} & \multicolumn{2}{c}{Market--VIX} & \multicolumn{2}{c}{Capital--VIX}\\
\cmidrule(lr){4-5}\cmidrule(lr){6-7}\cmidrule(lr){8-9}
Sample & Trim & Days & Raw & Premia & Raw & Premia & Raw & Premia\\\midrule
Through Nov. 2018 & 20\% & 1,651 & 0.79 & 0.83 & -0.85 & -0.96 & -0.66 & -0.86\\
Through Nov. 2018 & 15\% & 1,925 & 0.78 & 0.85 & -0.84 & -0.90 & -0.64 & -0.81\\
Through Dec. 2022 & 20\% & 2,266 & 0.76 & 0.87 & -0.84 & -0.92 & -0.62 & -0.77\\
Through Dec. 2022 & 15\% & 2,644 & 0.79 & 0.77 & -0.82 & -0.93 & -0.63 & -0.71\\
Omit 2020 dates & 15\% & 2,455 & 0.77 & 0.83 & -0.84 & -0.91 & -0.63 & -0.76\\
\bottomrule\end{tabular}\par\medskip
\begin{tabular}{lrrr}\toprule
\multicolumn{4}{l}{\textit{Panel B. Tests of a constant premium on the common evaluation dates}}\\[2pt]
Factor & $Q_j$ & 95\% bootstrap critical value & Raw $p$\\\midrule
Market total return & $6.669\times 10^{-8}$ & $4.509\times 10^{-7}$ & 0.9576\\
Intermediary capital risk & $2.027\times 10^{-7}$ & $7.570\times 10^{-7}$ & 0.7507\\
Change in VIX & $8.309\times 10^{-4}$ & $7.966\times 10^{-3}$ & 0.9931\\
\bottomrule\end{tabular}\par\smallskip
\begin{minipage}{.94\linewidth}\footnotesize\textit{Notes.} Panel A uses total market returns, capital shocks and changes in VIX. Its last row excludes 2020 evaluation dates, although the retained windows can include 2020 observations. Panel B uses the 2,644 trading days in the fourth row of Panel A (April 1, 2010--September 30, 2020). All three estimates share local principal components and estimated latent risk prices, so their estimation errors may be correlated. Each test uses 9,999 Parzen multiplier draws with $q=8$. Statistics and critical values are in squared factor units. The three $p$-values are unadjusted.\end{minipage}\end{table}

\subsection{Sensitivity to the Number of Latent Factors}\label{app:dimension}
On the monthly panel, the local IC searches dimensions 1 through 20 with penalty $x\log(1/x)$, where $x=1/202+1/(696h)$ omits the $h^{2}$ term of $\texttt{IC}_{\ell}^{1}$, of the same order as $(Th)^{-1}$ at $h\asymp T^{-1/3}$. It selects six factors in 42 evaluation months, seven in 228, and eight in 147. Table~\ref{tab:dimconstant} compares the baseline with a model that fixes the dimension at this maximum of eight. At both frequencies, the individual decisions and the six-factor Holm decisions at 5\% agree across ranks. The theory treats $K$ as known throughout; Table~\ref{tab:dimconstant} reports the sensitivity of the decisions to this assumption.

\begin{table}[!htbp]\centering
\small
\caption{Sensitivity to the Number of Latent Factors}\label{tab:dimconstant}
\begin{tabular}{lrrrr}\toprule
Factor & $K=7$, raw & Holm & $K=8$, raw & Holm\\\midrule
\multicolumn{5}{l}{\emph{Daily, 15\% trim}}\\
Market & 0.7075 & 1.0000 & 0.7039 & 1.0000\\
SMB & 0.0225 & 0.1125 & 0.0232 & 0.1160\\
Momentum & 0.4042 & 1.0000 & 0.4511 & 1.0000\\
Amihud portfolio & 0.0027 & 0.0162 & 0.0027 & 0.0162\\
Change in VIX & 0.2608 & 1.0000 & 0.2480 & 0.9920\\
Capital risk & 0.7507 & 1.0000 & 0.7277 & 1.0000\\
\midrule
\multicolumn{5}{l}{\emph{Monthly, 20\% trim}}\\
Market & 0.3781 & 0.7562 & 0.3836 & 0.7672\\
SMB & 0.0524 & 0.2620 & 0.0622 & 0.3110\\
Momentum & 0.5147 & 0.7562 & 0.5712 & 0.7672\\
Amihud portfolio & 0.0001 & 0.0006 & 0.0001 & 0.0006\\
Aggregate liquidity & 0.2088 & 0.6264 & 0.1155 & 0.4620\\
Capital risk & 0.1393 & 0.5572 & 0.1917 & 0.5751\\
\bottomrule\end{tabular}\par\smallskip
\begin{minipage}{.94\linewidth}\footnotesize\textit{Notes.} Each rank uses the same sample, evaluation interval and 9,999 multiplier draws per factor. Holm adjusts the six tests at each rank and frequency.\end{minipage}\end{table}

\clearpage
\subsection{Sensitivity to the Evaluation Interval}\label{app:daily-trim}
Table~\ref{tab:trim-comparison} evaluates each daily path on the central 80\%, 70\%, and 60\% of its sample. Each null concerns constancy over the corresponding interval. We use the central 70\% as the daily benchmark. SMB and Amihud reject individually under all three trims, and Amihud also rejects after adjustment for the six factors. For capital risk, the last two rows distinguish a change of interval on a fixed path from a change in the underlying estimation sample. The shorter fit ends in November 2018, the final month of the monthly capital-risk series.

The Amihud portfolio also belongs to the broader factor library. For the separate library-wide exercise on the central 60\% of each sample, its Holm-, BH- and BY-adjusted $p$-values are 1.0000, 0.3745 and 1.0000 among 212 daily series, and 0.0237, 0.0237 and 0.1433 among 237 monthly series.

\begin{table}[!htbp]\centering
\small
\caption{Daily Constancy Tests across Evaluation Intervals}\label{tab:trim-comparison}
\begin{tabular}{lrrrrrr}\toprule
& \multicolumn{2}{c}{10\% trim} & \multicolumn{2}{c}{15\% trim (main)} & \multicolumn{2}{c}{20\% trim}\\\cmidrule(lr){2-3}\cmidrule(lr){4-5}\cmidrule(lr){6-7}Factor & Raw & Holm & Raw & Holm & Raw & Holm\\\midrule
Market & 0.6643 & 1.0000 & 0.7075 & 1.0000 & 0.7858 & 1.0000\\
SMB & 0.0150 & 0.0750 & 0.0225 & 0.1125 & 0.0213 & 0.1065\\
Momentum & 0.4109 & 1.0000 & 0.4042 & 1.0000 & 0.4796 & 1.0000\\
Amihud portfolio & 0.0037 & 0.0222 & 0.0027 & 0.0162 & 0.0053 & 0.0318\\
Change in VIX & 0.2912 & 1.0000 & 0.2608 & 1.0000 & 0.2358 & 0.9432\\
Capital risk, through 2022 & 0.6449 & 1.0000 & 0.7507 & 1.0000 & 0.5794 & 1.0000\\
Capital risk, through 2018 & 0.6877 & 1.0000 & 0.5591 & 1.0000 & 0.6627 & 1.0000\\
\bottomrule\end{tabular}\par\smallskip
\begin{minipage}{.94\linewidth}\footnotesize\textit{Notes.} All fits use $K=7$. Within each estimation sample the three columns use the same 9,999 multiplier paths, centered anew over each interval. Each Holm family contains six factors. The last row substitutes the shorter capital-risk sample for the extended sample.\end{minipage}\end{table}

\clearpage Table~\ref{tab:trim-dates} gives the dates for each interval. The outer fit uses up to $r$ observations on either side of its target, and local demeaning at each of those dates uses up to $r$ more on either side. With the 15\% trim, every daily evaluation date has both windows complete. With the 10\% trim, some inner windows reach the sample boundary for volatility and capital risk. At the monthly 20\% trim, the outer windows are complete and some inner windows reach the boundary on both the 696- and 587-month samples.

\begin{table}[!htbp]\centering
\footnotesize\setlength{\tabcolsep}{3.5pt}
\caption{Trading Dates and Kernel Support by Daily Evaluation Interval}\label{tab:trim-dates}
\begin{tabular}{lrl lrrc}\toprule
Sample & Trim & First date & Last date & Days & $2r$ & Complete\\\midrule
Four tradable portfolios & 10\% & 1970-11-24 & 2017-03-15 & 11,681 & 1,194 & Yes\\
  & 15\% & 1973-10-17 & 2014-04-22 & 10,221 & 1,194 & Yes\\
  & 20\% & 1976-09-07 & 2011-05-25 & 8,761 & 1,194 & Yes\\
Change in VIX & 10\% & 2000-06-02 & 2020-06-29 & 5,050 & 682 & No\\
  & 15\% & 2001-08-31 & 2019-03-29 & 4,420 & 682 & Yes\\
  & 20\% & 2002-12-09 & 2017-12-22 & 3,788 & 682 & Yes\\
Capital risk, through 2022 & 10\% & 2009-07-01 & 2021-07-01 & 3,022 & 484 & No\\
  & 15\% & 2010-04-01 & 2020-09-30 & 2,644 & 484 & Yes\\
  & 20\% & 2010-12-30 & 2019-12-31 & 2,266 & 484 & Yes\\
Capital risk, through 2018 & 10\% & 2009-02-03 & 2017-10-27 & 2,201 & 392 & No\\
  & 15\% & 2009-08-20 & 2017-04-12 & 1,925 & 392 & Yes\\
  & 20\% & 2010-03-09 & 2016-09-26 & 1,651 & 392 & Yes\\
\bottomrule\end{tabular}\par\smallskip
\begin{minipage}{.94\linewidth}\footnotesize\textit{Notes.} $r$ is the largest offset with strictly positive Epanechnikov weight, in trading days. Both windows are complete when the first and last evaluation dates each lie at least $2r$ trading days from the corresponding sample endpoint. Dates are inclusive.\end{minipage}\end{table}

\clearpage
\subsection{Monthly Pricing Evidence}\label{app:monthly-zoo}
\begin{figure}[!htbp]\centering
\includegraphics[width=.87\linewidth]{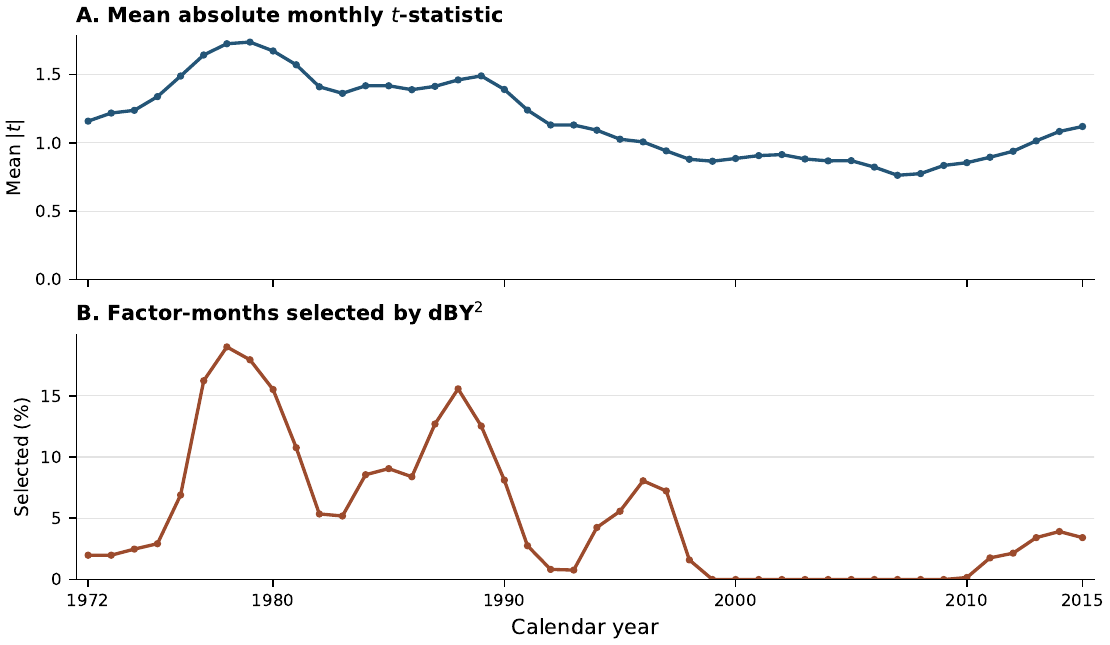}
\caption{Monthly Evidence for Nonzero Factor Premia}\label{fig:monthly-calendar}
\begin{minipage}{.9\linewidth}\footnotesize\textit{Notes.} Monthly $t$-statistics and $\mathrm{dBY}^{2}$ decisions use $K=7$, $h=696^{-1/3}$ and a six-lag Bartlett HAC. Each month is screened at 5\% using all eligible factors. Annual summaries give equal weight to the 1,812 factor-months in the fixed cohort.\end{minipage}
\end{figure}

The monthly library contains 237 series, of which 232 are eligible at least once in the 539 interior months from July 1971 through May 2016. Monthly families range from 152 to 225 series with complete local windows. Figure~\ref{fig:monthly-calendar} and Table~\ref{tab:zoo_calendar_summary} summarize the 151 continuously observed series over the complete calendar years 1972--2015. The mean absolute $t$-statistic falls from 1.43 in 1981--1990 to 0.85 in 2001--2010 and rises to 1.01 in 2011--2015. Over these periods the selected share moves from 9.62\% to 0.02\% and then to 2.94\%. Only three of 18,120 factor-months were selected in 2001--2010.

\begin{table}[!htbp]\centering
\small
\caption{Monthly Calendar-Time Evidence for 151 Portfolios}\label{tab:zoo_calendar_summary}
\begin{tabular}{lrrrrr}\toprule
Years & Months & Mean $|t|$ & BH (\%) & BY (\%) & $\mathrm{dBY}^{2}$ (\%)\\\midrule
1972--1980 & 108 & 1.47 & 10.11 & 3.07 & 9.44\\
1981--1990 & 120 & 1.43 & 11.31 & 2.27 & 9.62\\
1991--2000 & 120 & 1.02 & 3.34 & 0.73 & 3.11\\
2001--2010 & 120 & 0.85 & 0.08 & 0.00 & 0.02\\
2011--2015 & 60 & 1.01 & 2.99 & 1.94 & 2.94\\
\bottomrule\end{tabular}\par\smallskip
\begin{minipage}{.94\linewidth}\footnotesize\textit{Notes.} Each method screens the full eligible family at 5\% before the results are summarized over the fixed 151 portfolios.\end{minipage}\end{table}

\clearpage
\subsection{Further Factor Library Results}\label{app:matched-zoo}

The daily factor library consists of 212 long--short
predictor portfolios from the Open Source Asset Pricing
database of \citet{Chen2022}.
We retain the original portfolio weighting schemes and
align daily returns with the trading calendar of the
192 test portfolios. A portfolio is eligible at date $t$
if its returns are available throughout the local
estimation window and the windows used for local demeaning.
All 212 portfolios are eligible at least once, with daily
family sizes ranging from 144 to 210. We apply
$\mathrm{dBY}^{2}$ to the full eligible family each day
and summarize the results over the 143 continuously
eligible portfolios. Among these, 136 portfolios are
matched to their monthly counterparts
(Table~\ref{tab:matched-library}).

\begin{table}[!htbp]\centering
\small
\caption{Pricing Evidence for Matched Portfolios}\label{tab:matched-library}
\begin{tabular}{lrrrr}\toprule
Period & Daily $|t|$ & Monthly $|t|$ & Daily selected (\%) & Monthly selected (\%)\\\midrule
1972--1980 & 1.35 & 1.43 & 7.45 & 8.57\\
1981--1990 & 0.89 & 1.39 & 0.10 & 8.41\\
1991--2000 & 0.89 & 1.01 & 0.01 & 2.60\\
2001--2010 & 0.89 & 0.83 & 0.00 & 0.02\\
2011--2015 & 1.24 & 1.04 & 4.69 & 2.94\\
\bottomrule\end{tabular}\par\smallskip
\begin{minipage}{.94\linewidth}\footnotesize\textit{Notes.} The 136 long--short portfolios match on identifier, signal definition, direction, and construction metadata. Each frequency retains its own full-family screening decisions. Daily statistics are averaged within each calendar month, with the same 528 months weighted equally across frequencies.\end{minipage}\end{table}

\begin{figure}[!htbp]\centering
\includegraphics[width=\textwidth]{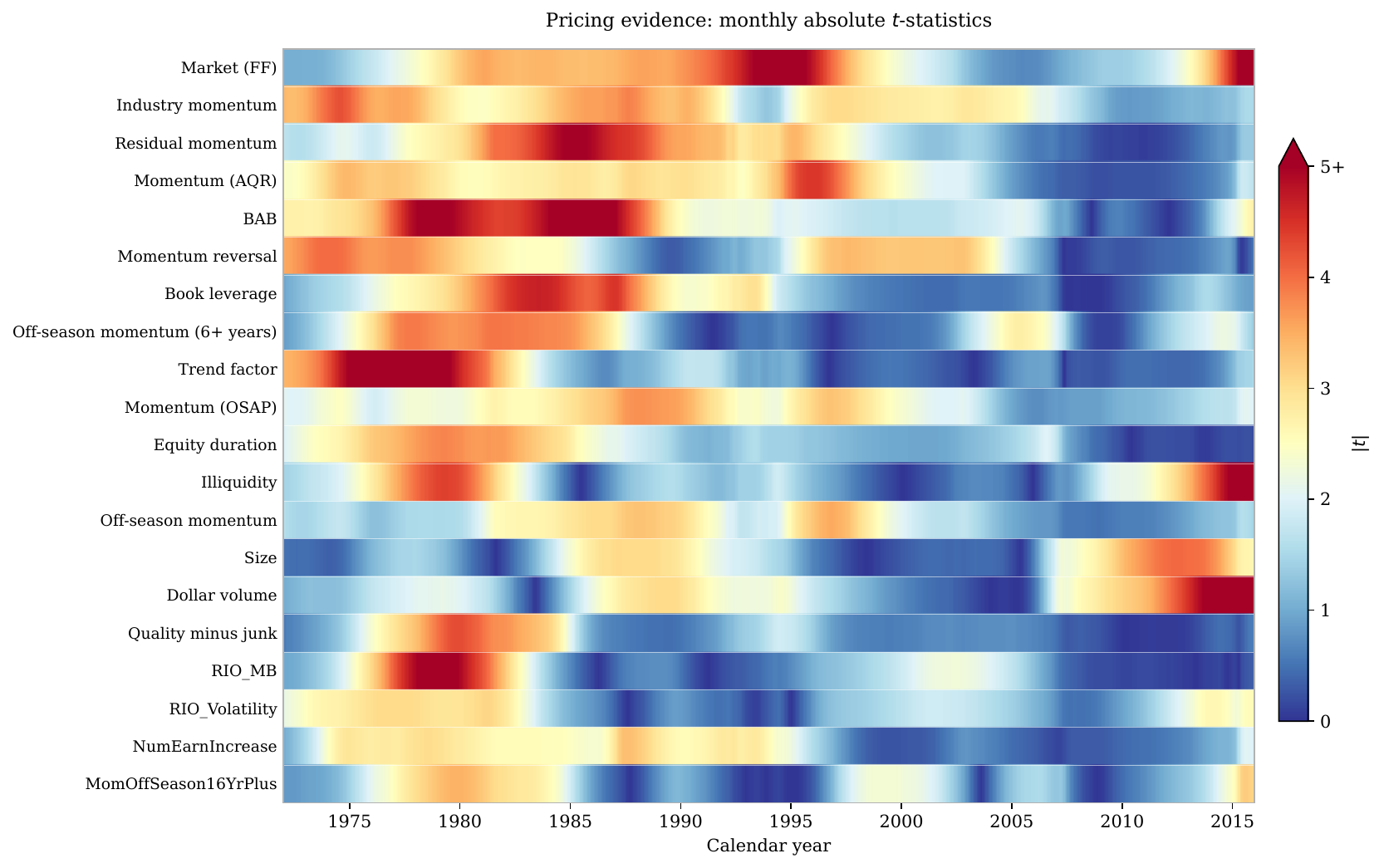}
\caption{Calendar-Time Variation in Factor Pricing Evidence}
\label{fig:zoo_tstat_heatmap}
\par\smallskip\begin{minipage}{0.97\textwidth}\footnotesize
\textit{Notes.} Each cell shows the absolute monthly NP3PE $t$-statistic. Rows are the 20 series with the most $\mathrm{dBY}^{2}$-selected months among the 151 factors observed throughout 1972--2015, ordered by that count. Colors use a common scale from zero to five, with larger values shown at the upper color limit. There is no temporal averaging or interpolation. The color scale measures pointwise evidence rather than multiplicity-adjusted significance. Bandwidth is $h=T^{-1/3}$.
\end{minipage}\end{figure}

\begin{figure}[!htbp]\centering
\includegraphics[width=.84\linewidth]{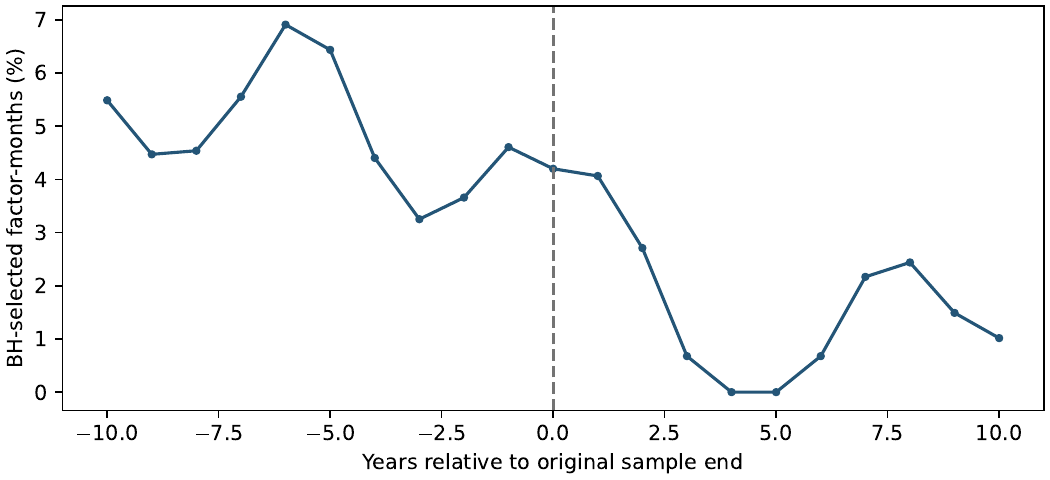}
\caption{BH Selections Around the End of the Original Research Sample}\label{npct:sample-end}
\begin{minipage}{.94\linewidth}\footnotesize\textit{Notes.} Year zero is the documented sample end. The balanced cohort contains 123 factors with twelve observations in each event year from $-10$ through $+10$, after excluding dates before the original sample start. Each point summarizes 1,476 factor-months. BH screens the full eligible family in each month. Two-sided smoothing uses observations on both sides of the evaluation date.\end{minipage}\end{figure}

The heatmap and period counts show where the monthly selections occurred (Figure~\ref{fig:zoo_tstat_heatmap} and Table~\ref{tab:zoo_selection_periods}). Market excess return and residual momentum were selected in all 120 months of 1981--1990. In 2011--2015 the corresponding counts were 26 and zero out of 60 months. Aligning the monthly evidence by the end of each original research sample, as in \citet{McLeanPontiff2016}, gives the complementary comparison in Figure~\ref{npct:sample-end}.

\begin{table}[!htbp]
\centering\footnotesize
\caption{Calendar-Time Distribution of Factor Selection}
\label{tab:zoo_selection_periods}
\setlength{\tabcolsep}{4pt}
\renewcommand{\arraystretch}{1.15}
\begin{tabular}{@{}lrrrrrr@{}}
\toprule
  & \multicolumn{6}{c}{Months selected by $\mathrm{dBY}^{2}$ (\%)} \\
\cmidrule(lr){2-7}
Factor & 1972--1980 & 1981--1990 & 1991--2000 & 2001--2010 & 2011--2015 & All months \\
\midrule
Market excess return & 25.9 & 100.0 & 71.7 & 0.0 & 43.3 & 49.2 \\
Industry momentum & 86.1 & 75.8 & 22.5 & 0.0 & 0.0 & 40.0 \\
Residual momentum & 25.0 & 100.0 & 37.5 & 0.0 & 0.0 & 36.4 \\
Momentum (AQR) & 61.1 & 56.7 & 44.2 & 0.0 & 0.0 & 35.4 \\
BAB & 58.3 & 83.3 & 0.0 & 0.0 & 0.0 & 30.9 \\
Momentum reversal & 100.0 & 4.2 & 28.3 & 0.0 & 0.0 & 27.8 \\
Book leverage & 37.0 & 80.8 & 0.0 & 0.0 & 0.0 & 25.9 \\
Off-season mom. (6+ years) & 53.7 & 56.7 & 0.0 & 0.0 & 0.0 & 23.9 \\
Trend factor & 100.0 & 13.3 & 0.0 & 0.0 & 0.0 & 23.5 \\
Momentum (OSAP) & 0.0 & 63.3 & 30.8 & 0.0 & 0.0 & 21.4 \\
\bottomrule\end{tabular}
\par\smallskip\begin{minipage}{0.97\textwidth}\footnotesize
\textit{Notes.} The ten series with the most $\mathrm{dBY}^{2}$-selected months in the 151-series fixed cohort over 1972--2015. Entries are within-factor selection frequencies; all-month frequencies weight months equally. Each monthly test retains the full available candidate family and nominal level 5\%.
\end{minipage}\end{table}

\end{document}